\documentclass[11pt]{article}

\usepackage[letterpaper,margin=1in]{geometry}
\usepackage[T1]{fontenc}
\usepackage{lmodern}
\usepackage{amsmath,amssymb,amsthm,mathtools}
\usepackage{array}
\usepackage{microtype}
\usepackage{enumitem}
\usepackage[colorlinks=true,
            linkcolor=blue,
            citecolor=blue,
            bookmarksnumbered=true,
            pdfdisplaydoctitle=true,
            urlcolor=blue]{hyperref}
\usepackage[nameinlink,capitalise,noabbrev]{cleveref}
\usepackage{tikz}
\usetikzlibrary{arrows.meta}
\theoremstyle{plain}
\newtheorem{theorem}{Theorem}[section]
\newtheorem{lemma}[theorem]{Lemma}
\newtheorem{proposition}[theorem]{Proposition}
\newtheorem{corollary}[theorem]{Corollary}

\newtheorem{fact}[theorem]{Fact}

\theoremstyle{definition}
\newtheorem{definition}[theorem]{Definition}
\newtheorem{example}[theorem]{Example}

\theoremstyle{remark}
\newtheorem{remark}[theorem]{Remark}

\crefname{definition}{Definition}{Definitions}
\Crefname{definition}{Definition}{Definitions}
\crefname{fact}{Fact}{Facts}
\Crefname{fact}{Fact}{Facts}
\crefname{remark}{Remark}{Remarks}
\Crefname{remark}{Remark}{Remarks}

\newcommand{\Z}{\mathbb{Z}}
\newcommand{\Q}{\mathbb{Q}}
\newcommand{\R}{\mathbb{R}}

\newcommand{\F}{\mathbb{F}}
\newcommand{\E}{\mathbb{E}}

\DeclarePairedDelimiterX{\inner}[2]{\langle}{\rangle}{#1,#2}
\newcommand{\ket}[1]{\lvert #1\rangle}

\DeclareMathOperator{\Tr}{Tr}

\DeclareMathOperator{\rank}{rank}
\DeclareMathOperator{\Span}{span}
\DeclareMathOperator{\supp}{supp}
\DeclareMathOperator{\diag}{diag}
\DeclareMathOperator{\id}{id}
\DeclareMathOperator{\Sym}{Sym}
\DeclareMathOperator{\SL}{SL}
\DeclareMathOperator{\GL}{GL}
\DeclareMathOperator{\EL}{EL}
\DeclareMathOperator{\Ad}{Ad}

\hypersetup{
  pdftitle={LIN-MIP* = RE with Perfect Completeness and Optimal Communication},
  pdfsubject={Binary linear constraint-variable games},
  pdfkeywords={entangled games, communication complexity, perfect zero knowledge, arithmetic tables, property (T)}
}

\title{$\mathrm{LIN\text{-}MIP}^*=\mathrm{RE}$ with Perfect Completeness\\
and Optimal Communication}
\author{Haochen Xu\\[0.5ex]
\normalsize Department of Computer Science and Engineering\\
\normalsize The Pennsylvania State University\\
\normalsize \href{mailto:hpx5065@psu.edu}{\texttt{hpx5065@psu.edu}}}
\date{}

\begin{document}
\maketitle

\begin{abstract}
In a linear system game, a verifier asks one prover to assign values to the variables of a random linear equation over $\mathbb F_2$ and another prover to assign a value to one of these variables. For classical provers, Gaussian elimination decides whether an explicitly given game of this kind can be won with certainty. We prove that with entangled provers these games capture every recursively enumerable language, with perfect completeness and a constant gap. That is, there is a constant $s<1$ such that $\mathrm{LIN\text{-}MIP}^*_{1,s}=\mathrm{RE}$.

Previously, Taller and Vidick (2025) proved such a theorem with completeness $1-\varepsilon$, where the loss comes from the noise in H{\aa}stad's long-code test. We avoid this test. Our starting point is the method of finite arithmetic tables, introduced in joint work with Fu, Qin, and Yao (2026). We show that noncommuting operators can express the nonlinear conditions on these tables exactly by linear equations.

Every equation in our games has at most four variables. On inputs of length $n$, the verifier uses at most $\log n-\log\log n+O(1)$ random bits and questions of at most this length, and we show that both bounds are optimal up to an additive constant for such games. It follows that it is $\mathrm{RE}$-complete to decide whether an explicitly given linear system game has a perfect finite-dimensional strategy. It also follows that every language in $\mathrm{RE}$ has a two-prover, one-round $\mathrm{MIP}^*$ protocol with perfect completeness, a constant gap, logarithmic-length questions and constant-length answers, answering a question of Fu, Mastel and Zhang (2025). Finally, we give a general transformation that makes such linear system games perfect zero knowledge while preserving perfect completeness, a constant gap and, up to additive constants, the question length and randomness.
\end{abstract}

\clearpage
\tableofcontents
\clearpage

\section{Introduction}
\label{sec:introduction}

\subsection{Background}
\label{subsec:background}

Systems of linear equations over $\mathbb F_2$ occupy a special place in
complexity theory. Gaussian elimination decides in polynomial time whether all
equations of a system can be satisfied simultaneously. The problem changes
completely once a small fraction of the equations may be violated.
H{\aa}stad~\cite{Hastad01} proved that, even if every equation has three
variables, it is $\mathrm{NP}$-hard to distinguish systems in which a
$1-\varepsilon$ fraction of the equations can be satisfied from systems in
which no assignment satisfies more than a $1/2+\varepsilon$ fraction. The
constant $\varepsilon>0$ can be arbitrarily small, but it cannot be zero unless
$\mathrm{P}=\mathrm{NP}$. For linear equations, the difference between perfect
and almost perfect satisfiability is thus a difference in computational
complexity.

This phenomenon has a natural interpretation in terms of proof verification.
Ben-Or, Goldwasser, Kilian and Wigderson~\cite{BGKW88} introduced proof
systems in which a verifier questions several provers who cannot communicate
with one another, and Babai, Fortnow and Lund~\cite{BFL91} showed that such
systems capture nondeterministic exponential time, that is,
$\mathrm{MIP}=\mathrm{NEXP}$. The PCP theorem~\cite{AS98,ALMSS98} brought
these ideas to $\mathrm{NP}$, whose proofs can be verified by reading only a
constant number of bits. In this language, H{\aa}stad's theorem says that the
verifier need only test the parity of three bits. The price is that a valid
proof is sometimes rejected. A verifier with $O(\log n)$ random bits that
checks only linear equations and always accepts valid proofs can decide
nothing beyond $\mathrm{P}$.

Entanglement calls this picture into question. Bell~\cite{Bell64}
showed that separated parties who share entanglement can produce correlations
that no classical strategy can explain. For linear equations the effect can be
extreme. The magic square of Mermin and Peres~\cite{Mermin90,Peres90} gives a
system of linear equations that has no solution, although two entangled
provers can answer every question about it consistently and with certainty.
Gaussian elimination therefore no longer determines whether the provers can
succeed perfectly. This does not mean that linear checks become more powerful,
since entanglement also helps dishonest provers. Cleve, H{\o}yer, Toner and
Watrous~\cite{CHTW04}, who initiated the study of proof systems with entangled
provers, showed that it can even weaken them. If each of two provers returns a
single bit and the verifier looks only at the parity of the two bits, then the
proof system captures $\mathrm{NEXP}$ with classical provers, for suitable
completeness and soundness parameters, but only languages in $\mathrm{EXP}$
with entangled ones.

For general checks, the power of entangled provers is now understood. Let
$\mathrm{MIP}^*$ denote the class of languages that can be verified with
entangled provers. Ito and Vidick~\cite{IV12} proved that
$\mathrm{NEXP}\subseteq\mathrm{MIP}^*$, and Natarajan and Wright~\cite{NW19}
showed that $\mathrm{MIP}^*$ even contains nondeterministic doubly exponential
time. Finally, Ji, Natarajan, Vidick, Wright and Yuen~\cite{JNVWY20} proved
that
\[
    \mathrm{MIP}^*=\mathrm{RE}.
\]
A classical polynomial-time verifier can therefore check that a Turing machine
halts by asking one question to each of two entangled provers. If the machine
halts, the provers succeed with certainty, and otherwise every strategy fails
with constant probability. The verifier in this protocol, however, applies
nonlinear checks to the answers. This leads to the central question of this
paper.
\begin{quote}
\emph{Can entangled provers convince a verifier of every statement in
$\mathrm{RE}$ if the verifier checks only linear equations over $\mathbb F_2$
and must accept valid proofs with certainty?}
\end{quote}
For classical provers, linear checks and perfect completeness are each
compatible with the full power of the PCP theorem, but the two together are
not. The question is whether entanglement removes this conflict.

\paragraph{Linear system games.}
The magic square is an instance of a general construction. Given a system of
linear equations over $\mathbb F_2$, the verifier samples an equation and one
of its variables. Alice receives the equation and assigns a value to each of
its variables, while Bob receives the variable and assigns a value to it. The
verifier accepts if Alice's assignment satisfies the equation and agrees with
Bob's answer. Classical provers can win this \emph{linear system game} with
certainty if and only if the system has a solution. Cleve and
Mittal~\cite{CM14} found the corresponding criterion for entangled provers.
A perfect finite-dimensional strategy exists if and only if the equations have
an \emph{operator solution}, in which each variable $x_i$ is replaced by a
Hermitian matrix $X_i$ with $X_i^2=I$. The matrices that occur in a common
equation must commute, and an equation $x_{i_1}+\cdots+x_{i_k}=b$ becomes
\[
    X_{i_1}\cdots X_{i_k}=(-1)^b I.
\]
Matrices from different equations need not commute, and this is what makes the
magic square possible. Cleve, Liu and Slofstra~\cite{CLS17} encoded these
relations in a finitely presented group, called the solution group of the
system. Whether the provers can win perfectly then becomes a question about the
representations of this group. In place of Gaussian elimination, one faces
problems from combinatorial group theory, many of which are undecidable.

Linear equations are exceptional in this respect. By Schaefer's
theorem~\cite{Schaefer78}, apart from trivial cases, the Boolean constraint
satisfaction problems that can be solved in polynomial time are 2-SAT,
Horn-SAT, dual Horn-SAT and systems of linear equations, unless
$\mathrm{P}=\mathrm{NP}$. For the first three, allowing
operator solutions does not change which instances are
satisfiable~\cite{Ji13,AKS19}, so these problems remain easy for entangled
provers. Linear equations are the only case in which entanglement turns an easy
problem into a potentially much harder one~\cite{AKS19,PS23}.

\paragraph{Undecidability without a gap.}
Slofstra showed how hard the problem becomes. He first proved that every
finitely presented group embeds in a solution group~\cite{Slo20}. It follows
that no algorithm can decide whether a linear system game has a perfect
strategy in the commuting-operator model, where the provers' measurements act
on a common, possibly infinite-dimensional Hilbert space and are only required
to commute. He then proved that the existence of a perfect finite-dimensional
strategy is undecidable as well~\cite{slofstra2019set}. The same work gives a
linear system game that can be won with probability arbitrarily close to one,
but not with certainty, by finite-dimensional strategies.

These theorems concern the exact existence of a perfect strategy. If there is
none, the provers may still succeed with probability arbitrarily close to one,
and a verifier who plays the game would not notice the difference. A proof
system requires a constant gap. For constants $0<s<c\leq1$, let
$\mathrm{LIN\text{-}MIP}^*_{c,s}$ denote the class of languages that have a
polynomial-time verifier whose games are linear system games, such that the
provers can win with probability at least $c$ on inputs in the language and
with probability at most $s$ on all other inputs. When $c=1$, we require a
perfect finite-dimensional strategy. Slofstra's theorems leave open whether
the hardness of linear system games survives such a gap.

\paragraph{Constant gap and perfect completeness.}
The proof of $\mathrm{MIP}^*=\mathrm{RE}$ provides a constant gap and perfect
completeness, but not linear checks. Several recent works have narrowed this
distance. Culf and Mastel~\cite{CM24} showed that many constraint satisfaction
problems that are $\mathrm{NP}$-complete classically, including all
$\mathrm{NP}$-complete Boolean ones, become $\mathrm{RE}$-complete for
entangled provers when the instances are given succinctly, with perfect
completeness and a constant gap. Their reductions do not apply to linear
equations, whose complexity they left open. In their work on the Aldous--Lyons
conjecture, Bowen, Chapman and Vidick~\cite{BCV24} came closer to linear
checks. In their \emph{tailored} games, the verifier reads a part of the
answers and then checks linear equations that may depend on what it has read.
These games still capture $\mathrm{RE}$ with perfect completeness and a
constant gap, but the choice of the equations is in general not linear.

Taller and Vidick~\cite{TV25} obtained a constant gap with purely linear
checks.\footnote{They mention that O'Donnell and Yuen independently obtained a
similar result in unpublished work.} They proved that H{\aa}stad's long-code test remains
sound against entangled provers and deduced that, for some constant $s<1$ and
all sufficiently small $\varepsilon>0$,
\[
    \mathrm{LIN\text{-}MIP}^*_{1-\varepsilon,s}=\mathrm{RE}.
\]
As in the classical theorem, valid proofs are rejected with a small
probability, because the long-code test adds noise to its queries. There are
two reasons why this loss is difficult to avoid. First, a reduction that
also preserved perfect classical strategies would turn satisfiable instances of
an $\mathrm{NP}$-hard problem into solvable linear systems, and hence would
imply $\mathrm{P}=\mathrm{NP}$. Any proof with perfect completeness must
therefore use entanglement in an essential way, even for the honest provers.
Second, Paddock and Slofstra~\cite{PS23} showed that notions of
satisfiability that coincide for linear systems differ for general Boolean
constraints. Hence there is in general no direct algebraic translation
of constraint games into linear ones. The following question thus remained open.
\begin{quote}
\textbf{Question 1.} \emph{Is there a constant $s<1$ such that}
$\mathrm{LIN\text{-}MIP}^*_{1,s}=\mathrm{RE}$\emph{?}
\end{quote}

Taller and Vidick also observed that a positive answer would imply the
existence of a non-hyperlinear group, that is, a group that cannot be
approximated by finite-dimensional unitary matrices in the normalized
Hilbert--Schmidt norm. Such groups have since been shown to exist by Alekseev,
Liu and Thom~\cite{alekseev2026spectral}, and Gao, Yu and Zhi~\cite{GYZ26} gave
an explicit linear system game that has a perfect commuting-operator strategy
although its finite-dimensional strategies are bounded away from one. These
results separate two models of entanglement by a single group or a single
game. Question~1 asks for more, namely a uniform way to encode every
recursively enumerable language in linear system games.

\paragraph{Question length and zero knowledge.}
If Question~1 has a positive answer, one can ask how efficient such a
verifier can be and what the provers must reveal to it. When every equation
contains a bounded number of variables, the answers have constant length, and
the remaining cost is that of naming an equation and a variable. If
$O(\log n)$ bits suffice for this, then the verifier's questions refer to a
system of only polynomially many equations. For general $\mathrm{MIP}^*$
protocols, the communication has been reduced in several steps. Natarajan and
Zhang~\cite{NZ23} obtained protocols for $\mathrm{RE}$ with questions of
constant length and answers of polylogarithmic length. They also proved that
some language in $\mathrm{RE}$ requires $\Omega(\log n)$ bits of communication,
and asked for a protocol with a constant gap that matches this bound. In the
other direction, Dong et al.~\cite{DFNQXY24} reduced the answers to constant
length, and Fu, Mastel and Zhang~\cite{fu-mastel-zhang} achieved this with
questions of polylogarithmic length. Whether the questions can be shortened to
logarithmic length is one of their open problems.

The protocol of Fu, Mastel and Zhang has a further property, which goes back to
the origin of multiprover proofs. It is perfect zero knowledge, so the verifier
learns nothing from the provers beyond the truth of the statement. Grilo,
Slofstra and Yuen~\cite{GSY19} proved that every language in $\mathrm{MIP}^*$
has a perfect zero-knowledge proof with six entangled provers, and Mastel and
Slofstra~\cite{mastel-slofstra} reduced the number of provers to two, with a
single round of questions. This property does not follow from perfect
completeness. A dishonest verifier may ask Alice about an equation and Bob
about a variable that does not occur in it. The game never tests such a pair,
and the joint answers of a perfect strategy may then be hard to simulate. The
constraints in the known zero-knowledge protocols for $\mathrm{RE}$ are not
linear. This leads to our second question.
\begin{quote}
\textbf{Question 2.} \emph{If} $\mathrm{LIN\text{-}MIP}^*_{1,s}=\mathrm{RE}$,
\emph{can the verifier also use questions of logarithmic length and answers of
constant length, and can the proofs be made perfect zero knowledge?}
\end{quote}
\subsection{Our results}
\label{subsec:our-results}

\paragraph{Linear system games with perfect completeness.}
We answer Question~1 affirmatively. The same verifiers also have the question
and answer lengths asked for in Question~2.

\begin{theorem}[Main theorem]
\label[theorem]{thm:intro-main}
There is a constant $s<1$ such that
\[
    \mathrm{LIN\text{-}MIP}^*_{1,s}=\mathrm{RE}.
\]
More precisely, every language $L\in\mathrm{RE}$ has a two-prover, one-round
verifier whose games are linear system games with one or four variables in each
equation, and which has the following properties on inputs of length $n\geq2$.
\begin{enumerate}[label=(\roman*)]
    \item \textbf{Perfect completeness.} On inputs in $L$, the provers have a
    finite-dimensional strategy that wins with probability $1$.
    \item \textbf{Constant gap.} On inputs outside $L$, every entangled
    strategy wins with probability at most $s$.
    \item \textbf{Communication and randomness.} The verifier uses at most
    $\log n-\log\log n+O_L(1)$ random bits, and each of its questions has at
    most this length. Alice answers with at most four bits and Bob with one.
\end{enumerate}
\end{theorem}

The completeness in \cref{thm:intro-main} is exactly one, whereas it was
$1-\varepsilon$ in the theorem of Taller and Vidick~\cite{TV25}. For classical
provers, this difference separates $\mathrm{NP}$ from $\mathrm{P}$, as we saw
at the beginning of this introduction. For entangled provers it disappears.
The following table shows the languages that can be verified by linear system
games when the verifier uses $O(\log n)$ random bits, each equation has a
bounded number of variables, and the gap is a suitable constant
(see \cref{rem:classical-provers} for the classical entries).
\begin{center}
\begin{tabular}{lcc}
\hline
 & completeness $1-\varepsilon$ & completeness $1$\\
\hline
classical provers & $\mathrm{NP}$ & $\mathrm{P}$\\
entangled provers & $\mathrm{RE}$ & $\mathrm{RE}$\\
\hline
\end{tabular}
\end{center}
With so few random bits, the verifier chooses among only polynomially many
equations. If the provers are classical and must be able to win with certainty,
one can list these equations and solve them by Gaussian elimination. The same
polynomial-size systems encode the halting problem once the provers share
entanglement.

\paragraph{Arithmetic tables instead of compression.}
Our proof does not start from an existing protocol for $\mathrm{RE}$. The
original proof of $\mathrm{MIP}^*=\mathrm{RE}$~\cite{JNVWY20} relies on
recursive compression, in which a verifier delegates to the provers the
sampling of the questions of a larger protocol, and this step is repeated to
reach computations of unbounded length. We build instead on~\cite{arithmetic-tables}, which introduces an entirely different
technique and proves $\mathrm{MIP}^*=\mathrm{RE}$ without recursive
compression. There, a halting computation is expressed by a polynomial equation
over the integers, and the integers that solve it are encoded in finite
\emph{arithmetic tables}. The honest provers store these tables in their
measurement operators, so entanglement carries the witness itself, and the
verifier checks it directly by reading a constant number of bits. The
directness of this encoding is essential for us. It leaves only local
predicates on a bounded number of bits, and the main task of this paper is to enforce
them by linear equations without losing perfect completeness.

\paragraph{Consequences for general protocols.}
The theorem is also new without the restriction to linear checks. It implies
that every language in $\mathrm{RE}$ has a two-prover, one-round
$\mathrm{MIP}^*$ protocol with perfect completeness, a constant gap, questions
of length $O(\log n)$ and answers of length $O(1)$. This answers the question
of Fu, Mastel and Zhang~\cite{fu-mastel-zhang} whether polylogarithmic
questions can be shortened to logarithmic ones. By the lower bound of Natarajan
and Zhang~\cite{NZ23}, the total communication is optimal up to a constant
factor.

\paragraph{Hardness of explicit linear system games.}
Since the verifier uses only $O(\log n)$ random bits, all of its random tapes
can be listed in polynomial time. The reduction can therefore write down the
whole game, and the hardness holds for explicitly given linear systems
(\cref{subsec:explicit-games}).

\begin{corollary}
\label[corollary]{cor:intro-explicit}
Given an explicit linear system game $\mathcal G$ with at most four variables
in each equation and rational probabilities, it is $\mathrm{RE}$-complete under
polynomial-time reductions to decide whether $\mathcal G$ has a perfect
finite-dimensional strategy. It remains $\mathrm{RE}$-hard to distinguish games
that have such a strategy from games with $\omega^*(\mathcal G)\leq s$, where
$s<1$ is the constant of \cref{thm:intro-main}.
\end{corollary}

Slofstra~\cite{slofstra2019set} proved that the exact problem is undecidable.
The corollary identifies its complexity and shows that a constant gap does not
make it easier. It thereby settles, for linear equations, the matrix part of a
conjecture of Paddock and Slofstra~\cite[Conjecture~5.12]{PS23}, and it
determines the complexity of the case left open by Culf and
Mastel~\cite{CM24}. Their hardness results in polynomial time concern
succinctly described games, whereas the systems here are written out in full.
As observed by Taller and Vidick, a gap of this kind also implies the
existence of a non-hyperlinear group. This does not give an independent proof
of the theorem of Alekseev, Liu and Thom~\cite{alekseev2026spectral}, since
our soundness analysis uses one of their results.

\paragraph{Optimal question length and randomness.}
The bound $\log n-\log\log n$ in \cref{thm:intro-main} may look unusual, but
both terms are necessary.

\begin{theorem}[Lower bounds]
\label[theorem]{thm:intro-lower}
There is a decidable language $D_0$ with the following property. Consider any
verifier for $D_0$ whose games are linear system games with at most four
variables in each equation, with perfect finite-dimensional completeness and
soundness strictly below one. For all sufficiently large $n$, it uses
$\Omega(n/\log n)$ equations on some input of length $n$, and
\[
    q_A(n),\,r(n)\geq\log n-\log\log n-O(1),
    \qquad
    q_B(n)\geq\tfrac14\log n-O(1),
\]
where $q_A(n)$ and $q_B(n)$ are the lengths of the questions to Alice and Bob
and $r(n)$ is the number of random bits.
\end{theorem}

The reason is a counting argument. Up to the names of its variables, a system
of $R$ equations with at most four variables each is described by $O(R\log R)$
bits. The language $D_0$ is chosen so that a correct verifier must produce
exponentially many different systems on inputs of length $n$, which forces
$R=\Omega(n/\log n)$. Hence the number of random bits and the maximum question
length in \cref{thm:intro-main} are optimal up to an additive constant, and the
number of equations is optimal up to a constant factor. We do not know the
optimal leading constant for Bob's question or for the total communication.

\paragraph{Perfect zero knowledge.}
Finally, the verifier can be prevented from learning anything beyond the truth
of the statement, at no asymptotic cost.

\begin{theorem}[Perfect zero knowledge]
\label[theorem]{thm:intro-pzk}
There is a constant $s'<1$ such that
\[
    \mathrm{PZK\text{-}LIN\text{-}MIP}^*_{1,s'}=\mathrm{RE}.
\]
The verifiers can be chosen with all the properties listed in
\cref{thm:intro-main}, with $s'$ in place of $s$. For every input in the
language, there is a single perfect finite-dimensional strategy whose joint
answers can be sampled exactly by a classical polynomial-time simulator on
every pair of questions, including pairs that the honest verifier never asks.
\end{theorem}

\cref{thm:intro-pzk} answers Question~2. Its proof does not depend on how the
games in \cref{thm:intro-main} were constructed. We give a general
transformation that turns any linear system game with at most four variables in
each equation into another such game that admits exact simulation. It preserves
perfect completeness and a constant gap. If the original game has $m$ equations,
the new game has at most $210m+1$ equations and $230m+1$ variables
(\cref{thm:pzk-transformation}).
\paragraph{Lean formalization.}
A Lean 4 formalization of the main results of this paper
is available at
\url{https://github.com/haochenxu-tcs/LIN-MIP-RE}.
\subsection{Technical overview}
\label{subsec:technical-overview}

The proof has to reconcile two requirements that pull in opposite directions.
To verify a halting computation, one must check nonlinear conditions, such as
the conjunction of two bits. The verifier, however, can only check linear
equations over $\mathbb F_2$, and we cannot use the long-code test to bridge
this gap, since its noise would destroy perfect completeness. We first describe
the nonlinear tests that certify halting and then explain how entanglement
allows a linear verifier to carry them out.

\paragraph{Starting point: arithmetic tables.}
We begin with the arithmetic tables of~\cite[Section~4]{arithmetic-tables}.
They are the new ingredient that replaces recursive compression in the proof of
$\mathrm{MIP}^*=\mathrm{RE}$ given there. By the
Davis--Putnam--Robinson--Matiyasevich theorem~\cite{Matiyasevich}, a Turing
machine halts if and only if a certain polynomial equation has a solution in
nonnegative integers. Such a solution is a finite witness, but its size admits
no computable bound in terms of the machine. The verifier can therefore not
ask for the integers themselves. We multiply all the integers by a common
nonzero rational $d$ small enough that each scaled value $x$ has
$|x|<3/16$. Choose a common denominator $M$ for these values. The entry
at position $t\in\mathbb Z/M\mathbb Z$ of the table for $x$ is
\[
    W_x(t)=\operatorname{Round}_{\Delta}(tx\bmod 1),
\]
where we round to the nearest multiple of a fixed $\Delta=2^{-50}$
modulo one. However large the integers are, each
entry consists of a constant number of bits. Only the period $M$ grows with the
witness, and the verifier never needs to know it.

Arithmetic relations between the integers become local relations between the
tables. For example, to check $x+y=z$, we choose a uniform
$t\in\mathbb Z/M\mathbb Z$ and test whether
\[
    W_x(t)+W_y(t)\approx W_z(t)\pmod 1.
\]
This comparison involves only three entries. Multiplication
and integrality are checked with additional tables in several variables. In
every case, a test reads a constant number of bits at positions determined by a
common random point and applies a Boolean predicate to them. Conversely, tables
that pass all tests with probability close to one determine integers that
satisfy the equation exactly. The required closeness does not depend on $M$.

The companion paper gives this encoding and its decoding
in~\cite[Sections~4.1--4.3 and~4.5.1--4.5.3]{arithmetic-tables}.
It also shows how to recover
tables with a common period from permutations and colorings that satisfy
the tests only approximately~\cite[Corollary~5.24]{arithmetic-tables}.
In that paper, the verifier evaluates the predicates
directly on the provers' answers. Two new problems arise here. The first is to
specify the input with short questions. We encode it by an error-correcting
code whose symbols are checked separately (\cref{sec:input-binding}). The
resulting tests are summarized in \cref{thm:arithmetic-interface}, and the rest
of the proof uses only the properties stated there. The second and main problem
is that the predicates are not linear. Even the relation for addition above is a
nonlinear condition on the bits of the three entries, because it must
tolerate the rounding. The next step is to express such predicates by
linear equations.

\paragraph{Nonlinear predicates from linear relations.}
Consider three bits $\beta_1,\beta_2,\beta_3$ that should satisfy
$\beta_3=\beta_1\wedge\beta_2$. In an operator solution, bits are
represented by commuting matrices $A_1,A_2,A_3$ with $A_j^2=I$, where the
eigenvalue $(-1)^{\beta_j}$ corresponds to the value $\beta_j$. The predicate
rules out certain joint eigenvalues. For example, the pattern $(1,1,0)$ is
forbidden, and the projection onto the corresponding joint eigenspace is
\begin{equation}
    \label{eq:overview-projection}
    P_{110}=\frac{I-A_1}{2}\cdot\frac{I-A_2}{2}\cdot\frac{I+A_3}{2}.
\end{equation}
We would like to impose $P_{110}=0$, but this is an equation between sums of
matrices, whereas a linear system game only constrains products.

Our idea is to test the projection on a single vector. Fix an odd prime $p$ and
let the $A_j$ act on a vector space over $\mathbb F_p$. We require a common
nonzero vector $f$, which we call the \emph{signal}, such that
\[
    P_\beta f=0\qquad\text{for every forbidden pattern }\beta.
\]
Decompose $f$ into joint eigenvectors of the $A_j$. Each nonzero component
belongs to a pattern that is not forbidden, and hence to an assignment
satisfying the predicate. The same argument applies to many predicates at once,
as long as all of them are tested on the same signal and all the $A_j$
commute. This reduces an arbitrary Boolean predicate to conditions that are
linear in $f$. The products in \cref{eq:overview-projection} are carried out by
the matrices $A_j$, not by the verifier.

It remains to express a linear condition on $f$ through products of
matrices. Suppose that $f$ is a function from a finite set $X$ to
$\mathbb F_p$ and that each $A_j$ permutes $X$. We write the values of $f$
into the phases of a diagonal matrix,
\[
    Y\ket{x}=e^{2\pi i f(x)/p}\ket{x}.
\]
Multiplying such matrices adds the corresponding functions, and conjugating
$Y$ by the permutation matrix of $A_j$ replaces $f$ by $A_jf$. If we expand
\cref{eq:overview-projection} as $\sum_S c_SA_S$, where
$A_S=\prod_{j\in S}A_j$ and $c_S=\pm1/8$ in $\mathbb F_p$, we obtain
\begin{equation}
    \label{eq:overview-word}
    P_{110}f=0
    \qquad\Longleftrightarrow\qquad
    \prod_{S\subseteq\{1,2,3\}}A_S\,Y^{c_S}A_S^{-1}=I.
\end{equation}
The right-hand side is an equation between products of unitary matrices, of a
length that depends only on the predicate and on $p$. Such word equations can be
checked by linear system games, as we explain below. The matrices $A_j$ and $Y$
do not commute in general, since $A_j$ moves the points on which $Y$ is
diagonal. This is how the construction makes use of entanglement.

There is one obvious way to cheat. If $f=0$, then $Y=I$ and every equation of
the form \cref{eq:overview-word} holds, whatever the bits are. We exclude this
by making $Y$ part of a small group. In $\SL_2(\mathbb F_p)$, the matrix
\[
    c=\begin{pmatrix}1&1\\0&1\end{pmatrix}
\]
has order $p$, and $-I_2$ is a product of conjugates of $c$. We
introduce variables for the elements of this group, test its multiplication
table, let $Y$ play the role of $c$, and require the variable for $-I_2$ to
equal $-I$. If $Y$ were close to the identity, then so would be all
products of a bounded number of its conjugates, which contradicts the last
requirement. Hence $f$ is nonzero on a constant fraction of $X$.

None of these steps introduces noise. If the machine halts, its tables satisfy
every predicate at every point. They give a finite set $X$, permutations $A_j$
and a nonzero signal $f$ for which all word equations hold exactly
(\cref{thm:finite-field-word-encoding}). This is the source of perfect
completeness. For soundness, however, the equations hold only approximately,
and we learn only that $P_\beta f$ vanishes at almost all points of $X$, not at
all of them. This does not yet exclude that $f$ consists mainly of forbidden
components. We therefore add further linear conditions that force $f$ to be
close to a codeword of an error-correcting code on which the $A_j$ act. In
such a code, a word that vanishes at almost all points is zero, so approximate
constraints become exact. We return to this point when we discuss
soundness.

\paragraph{From word equations to parity checks.}
It remains to test equations such as \cref{eq:overview-word} by a linear system
game. In an operator solution, every variable is a matrix with square $I$, and
the variables in one equation commute. A word equation need not have
either property. In our honest solution each signed permutation matrix
factors into two reflections. To handle noncommutativity, we introduce
auxiliary variables so that the matrices in each new equation commute.

Consider the conjugacy $ABA=C$ between reflections. When $B$ and $C$
commute, Slofstra's construction~\cite{slofstra2019set} implements it
using six ternary linear equations. We reduce general conjugacies to
this case using auxiliary reflections, with at most $31$ ternary rows
in total per conjugacy (\cref{prop:parity-implementation}).
To reduce a general word equation to conjugacies, we use a second copy
of the variables. Let $w(Y)=Y_1\cdots Y_\ell$ be the word that should equal the
identity. We introduce matrices $Z_1,\ldots,Z_\ell$ that commute with all the
$Y_i$, and a unitary matrix $H$ such that
\[
    HZ_iH^{-1}=Y_iZ_i\quad(1\leq i\leq\ell),
    \qquad
    H\,w(Z)\,H^{-1}=w(Z).
\]
Since the two copies commute with each other, these relations imply
\[
    w(Y)\,w(Z)=(Y_1Z_1)\cdots(Y_\ell Z_\ell)
    =H\,w(Z)\,H^{-1}=w(Z),
\]
and hence $w(Y)=I$. We write $H$ as a product of two matrices with square $I$.
All the relations above can then be expressed by products of commuting
matrices and by conjugations, and thus by linear equations with three
variables.

This reduction has two properties that we need. Every exact solution of the
word equations consisting of signed permutation matrices extends to an exact
operator solution of the linear system, so perfect completeness is preserved.
Conversely, a strategy that loses with probability $\varepsilon$ gives matrices
that satisfy the word equations up to an average squared error of
$O(\sqrt\varepsilon)$ (\cref{thm:word-to-parity}). The constant does not depend
on the input, because the words have bounded length and each of them is replaced
by a bounded number of equations. The only equation with a nonzero right-hand
side fixes the variable for $-I$ from the previous step. We also add
one variable that is fixed to zero to each equation with three variables, so
that the verifier can choose one of the variables with two random bits. This is
why the equations in \cref{thm:intro-main} have one or four variables.

\begin{figure}[ht]
\centering
\begin{tikzpicture}[
    box/.style={draw, rounded corners=2pt, align=center, font=\small,
        text width=3.4cm, minimum height=1.25cm, inner sep=3pt},
    lab/.style={font=\footnotesize, align=center},
    arr/.style={-{Stealth[length=5pt]}, thick}]
  \node[box] (s) at (0,0) {strategy that wins\\with probability $\to1$};
  \node[box] (m) at (6.2,0) {approximate solution\\of the word equations};
  \node[box] (p) at (12.4,0) {points, permutations\\and a signal $f\neq0$};
  \node[box] (c) at (12.4,-2.7) {codeword $g\neq0$ with\\exact constraints};
  \node[box] (b) at (6.2,-2.7) {bits at each point,\\chosen consistently};
  \node[box] (t) at (0,-2.7) {arithmetic tables,\\machine halts};
  \draw[arr] (s) -- node[lab, above] {\cref{thm:word-to-parity}} (m);
  \draw[arr] (m) -- node[lab, above] {Step 1}
      node[lab, below] {\cref{thm:point-model-recovery}} (p);
  \draw[arr] (p) -- node[lab, left] {Step 2\\
      \cref{thm:affine-chamber-code}} (c);
  \draw[arr] (c) -- node[lab, above] {Step 3}
      node[lab, below] {\cref{thm:colored-model-recovery}} (b);
  \draw[arr] (b) -- node[lab, above] {\cref{thm:arithmetic-interface}} (t);
\end{tikzpicture}
\caption{The soundness argument. Each step recovers a part of the honest
strategy from an arbitrary one.}
\label{fig:soundness}
\end{figure}
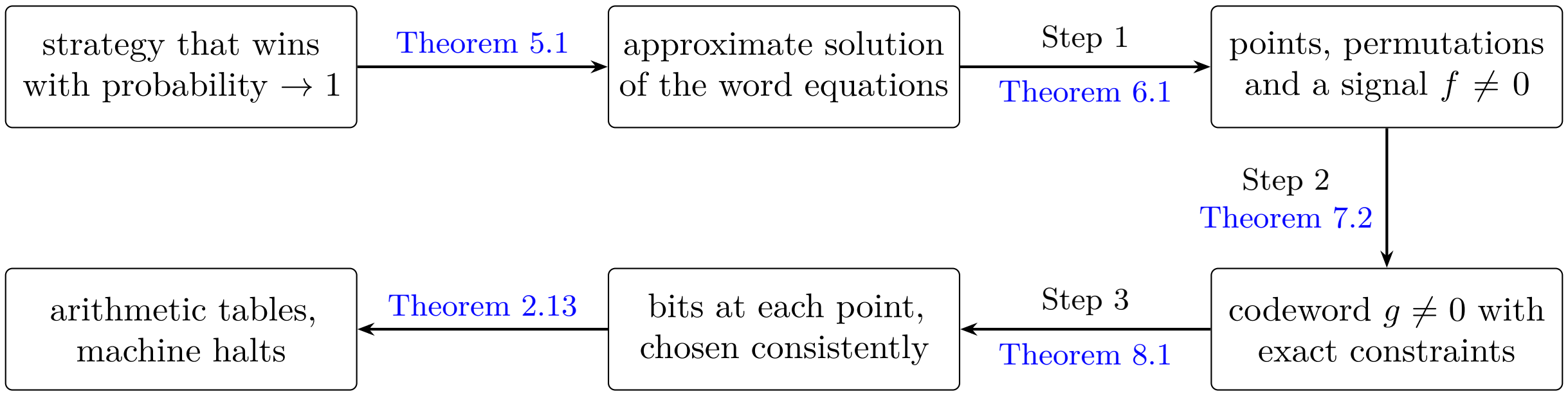

\paragraph{Soundness: from strategies back to tables.}
Suppose that the provers win the game for an input with probability close to
one. We must recover arithmetic tables that pass almost all tests, since these
prove that the machine halts. It suffices to do this for every sequence of
inputs and strategies whose losing probabilities tend to zero. Indeed, if there
were no uniform gap, one could choose such a sequence consisting only of
machines that do not halt, which is a contradiction. The honest
strategy contains a set $X$, permutations $A_j$ and a signal $f$. In an
arbitrary strategy none of these is given. All we have are matrices that
approximately satisfy the word equations. We recover the missing objects in
three steps, summarized in \cref{fig:soundness}.

\emph{Step 1. Finding the points.} In the honest model $Y$ is diagonal,
and the outer generators act by permutations. To recover a point model,
we make $Y$ a central element of a group with Kazhdan's property (T)
and test a fixed finite set of relations. Property (T) provides a spectral gap
independent of the dimension of the strategy. Using the result of
Alekseev, Liu and Thom~\cite{alekseev2026spectral}, we recover matrix
algebras whose centers contain good approximations to $Y$. Each minimal
projection of the center contributes as many points to $X$ as its rank.
Rounding the central approximation to $p$-th roots of unity gives the
signal $f$. We realize the approximate conjugation action on the center
by permutations of $X$. The condition on $-I$ ensures that $f$ is nonzero
on a constant fraction of $X$.

\emph{Step 2. Making the constraints exact.} For each fixed test type,
we bound the fraction of points where the sampled pattern $\beta$ is
forbidden and the ordered product $P_\beta f$ is nonzero. This fraction
is small on average over the test seed and pattern
(\cref{eq:point-forbidden-pattern}). To use this estimate, we also test
that $f$ is affine on the orbits of three small groups. The orbits form
the panels of a two-dimensional complex. As in the codes of Dinur, Liu
and Zhang~\cite{DLZ25}, expansion lets us combine local information.

On each typical expanding component $C$, we lift the signal to
$C\times Q$ for a fixed finite group $Q$ and discard a vanishing
fraction of positions. On the surviving complex
we repair the lifted signal to a codeword $g_C$. The code has positive
relative distance, and the repaired bit operators preserve it. Each
$P_\beta g_C$ is therefore either zero or nonzero on at least a constant
fraction of the positions. The average weight bound now gives an exact
conclusion for typical samples. For each fixed test type, with probability
$1-o(1)$ over the size-weighted component and the test seed, every
forbidden pattern of that sampled predicate satisfies $P_\beta g_C=0$.
Here we use the bounded number of patterns per seed
(\cref{eq:tested-zero-mask-errors}).

\emph{Step 3. Choosing the bits.} On a component with $g_C\ne0$,
the repaired bit operators are commuting involutions. A nonzero joint
eigencomponent of $g_C$ gives a character that annihilates every product
of at most $b$ signed projections that kills $g_C$, where $b$ is the
maximum predicate arity. Any character meeting these constraints assigns
bits that avoid the patterns ruled out by those products.

Internal shifts may move one component to another. Along good matchings,
code distance ensures that the same products of at most $b$ projections
annihilate the two signals after transport. We identify the groups by
choosing frames and select the first compatible character in a fixed
ordering. Identical constraints give identical choices along the retained
matchings (\cref{prop:zero-mask-transport,prop:framed-character-selection}).

The outcome is a finite set with approximate shifts and bits that pass almost
all arithmetic tests. By the indexed recovery argument of
\cite[Section~5.7]{arithmetic-tables} and the input test of
\cref{sec:input-binding}, we recover tables with a common period and
conclude that the machine halts. Since the argument passes to a limit, it
gives a constant $s<1$ that does not depend on the input, but no explicit value.

\paragraph{Short questions.}
The input enters the construction in only one place, namely in the arithmetic
tables that specify which machine is simulated. To keep the questions short, we
encode the input by an error-correcting code of length
$N=\Theta(n/\log n)$ over an alphabet of size $N$. The verifier computes a
random symbol of the encoded input itself and tests that the integer stored in
the tables has the same symbol at this position. Since two different inputs
disagree at a constant fraction of the positions, passing almost all of these
tests determines the input. After reweighting the row distribution
as in \cref{lem:fair-bit-sampling}, the verifier chooses one of $O(N)$
equally likely slots and uses at most two more bits to choose a variable.
This takes $\log n-\log\log n+O(1)$ fair bits in total.

The positions are used as labels that select one of many tables, and we
represent them by elements of a finite group of order $O(N)$. Testing its whole
multiplication table would require about $N^2$ equations and double the
question length. We show that $O(N)$ products suffice, namely the products with
a fixed set of generators and one additional product for each label in a list
used by the tests (\cref{subsec:sparse-multiplication}).

\paragraph{Perfect zero knowledge.}
The last step applies to any linear system game with at most four variables in
each equation. A perfect strategy may produce complicated correlations on
questions that the verifier is not supposed to ask together. To hide them, we
replace every variable $x$ by five shares with
\[
    x=s_1+s_2+s_3+s_4+s_5\pmod 2.
\]
The provers can randomize the shares without changing their sum. We also divide
each equation into a bounded number of short equations by means of auxiliary
variables, which are randomized in the same way. The randomization is
chosen so that Alice's answers are uniform subject to her equation and
the condition $z=0$ whenever the fixed variable $z$ occurs. If Bob is
asked about a variable outside Alice's equation, his answer is an
independent uniform bit unless his variable is $z$, in which case it
is zero. A simulator can therefore sample the answers to any pair of
questions without knowing the strategy. With five shares, any two different
variables receive different randomizations, whereas four would not be
enough. Additional equations between pairs of shares ensure that a nearly
perfect strategy for the new game still yields one for the original game, so the
constant gap is preserved (\cref{thm:pzk-transformation}).

\paragraph{Names used in the body.}
The body of the paper uses more specific names for the objects described
above. \cref{tab:dictionary} lists them, roughly in the order in which they
appear, together with the places where they are introduced.

\begin{table}[ht]
\centering
\small
\renewcommand{\arraystretch}{1.25}
\begin{tabular}{@{}>{\raggedright\arraybackslash}p{0.43\textwidth}
                  >{\raggedright\arraybackslash}p{0.34\textwidth}
                  >{\raggedright\arraybackslash}p{0.15\textwidth}@{}}
\hline
\textbf{Informal description} & \textbf{Name in the body} & \textbf{Introduced in}\\
\hline
Position in a table, and the shifts of it used by a test
  & internal sampling point, internal offset
  & \cref{subsec:prelim-tables}\\
Label that selects one of many tables
  & external address $\ell$
  & \cref{subsec:prelim-tables}\\
Coordinates on which a table depends
  & chart $v_i$
  & \cref{subsec:prelim-tables}\\
Finite set with approximate shifts and with bits at each point
  & indexed colored permutation model
  & \cref{subsec:prelim-chart-groups}\\
Projection $P_\beta$ onto a pattern that violates a predicate
  & forbidden-pattern projection
  & \cref{subsec:predicate-projections}\\
Matrices $A_j$ that represent bits
  & translates of the bit marks $\widehat z_i$
  & \cref{subsec:bit-realization}\\
Three small groups of permutations, and their orbits
  & panel groups $H_1,H_2,H_3$, and panels
  & \cref{subsec:panel-groups}\\
Matrix $Y$ whose phases are the values of the signal
  & phase variable $y$
  & \cref{subsec:phase-word-tests}\\
Small group that forces the signal to be nonzero
  & marker relations
  & \cref{subsec:nonzero-signal}\\
\hline
Points, permutations and signal recovered from a strategy
  & point model
  & \cref{sec:point-model-recovery}\\
Two-dimensional complex formed by the orbits
  & chamber complex, with panels glued into edges and points as triangles
  & \cref{sec:affine-chamber-codes}\\
Finite commutative group containing the $A_j$ on one expanding component $C$
  & group $A_C$, whose elements serve as shift labels
  & \cref{subsec:centralizer-transport,subsec:external-shift-labels}\\
Product of projections $(I\pm A_j)/2$, and the record of which products
annihilate the signal on $C$
  & mask, and zero-mask profile
  & \cref{subsec:zero-mask-profiles}\\
Consistent choice of eigenvalues on different components
  & frames and framed characters
  & \cref{subsec:framed-character-selection}\\
\hline
\end{tabular}
\caption{Names used in the body for the objects of the overview. The first
group belongs to the construction of the game and the second to the soundness
proof.}
\label{tab:dictionary}
\end{table}

\paragraph{Organization of the paper.}
\cref{sec:preliminaries} fixes the notation and states what we need from the
arithmetic tests (\cref{thm:arithmetic-interface}). \cref{sec:input-binding}
encodes the input with short questions and proves parts (i)--(iii) of this
theorem. \cref{sec:finite-field-encoding} expresses the tests by word
equations, and \cref{sec:word-to-parity} expresses word equations by linear
equations. \cref{sec:point-model-recovery,sec:affine-chamber-codes,sec:character-extraction}
carry out the three steps of the soundness proof. \cref{sec:class-equality}
combines these results and proves \cref{thm:intro-main,cor:intro-explicit}.
\cref{sec:perfect-zero-knowledge} proves \cref{thm:intro-pzk}, and
\cref{sec:counting-lower-bounds} proves \cref{thm:intro-lower}. The
appendices contain auxiliary proofs for
\cref{sec:finite-field-encoding,sec:point-model-recovery,sec:affine-chamber-codes,sec:character-extraction}.

Several parts can be read separately. \cref{sec:word-to-parity} applies to
any family of word tests that satisfies the bounds in
\cref{thm:finite-field-word-encoding}(ii). The coding theorem of
\cref{sec:affine-chamber-codes} needs only the panel groups of
\cref{subsec:panel-groups}. \cref{sec:perfect-zero-knowledge} depends on the
construction only through the final games, and
\cref{sec:counting-lower-bounds} does not depend on it at all.
\subsection*{Development of this work and concurrent results}
The author had previously explored the problem of establishing
$\mathrm{LIN\text{-}MIP}^*=\mathrm{RE}$ with perfect completeness
using GPT-6.2, without success.
After developing a new arithmetic-table approach to proving
$\mathrm{MIP}^*=\mathrm{RE}$ in joint work with Honghao Fu,
Minglong Qin, and Penghui Yao~\cite{arithmetic-tables},
the author revisited the problem by providing GPT-6.2 with
an early internal draft of that work.
This led to an initial proof of
$\mathrm{LIN\text{-}MIP}^*=\mathrm{RE}$ with perfect completeness
by GPT-6.2 on December 7, 2026.
On December 17, 2026, this approach yielded a proof with
$O(\log n)$-bit questions, $O(1)$-bit answers, and perfect
zero knowledge while retaining perfect completeness.
From late November through December, the author was also
engaged in verifying the proofs and preparing the manuscript
of the joint work~\cite{arithmetic-tables}, on which the
present paper relies.

Subsequently, Haoyu Wang shared with the author
his unpublished work establishing $\mathrm{MIP}^*=\mathrm{RE}$
with optimal communication complexity via the compression
framework.
The author is grateful to Haoyu Wang for generously sharing
his work.

On December 28, 2026, the author learned of independent and
concurrent work by Honghao Fu, Nengkun Yu, Xingjian Zhang,
and Tianrun Zhao establishing
$\mathrm{LIN\text{-}MIP}^*=\mathrm{RE}$ with perfect completeness.
Following discussions, we agreed to coordinate the public
release of all three manuscripts, including the
work~\cite{arithmetic-tables}.

\subsection*{AI disclosure}
In addition to the role of GPT-6.2 described above,
GPT-6.3 and Claude Opus 5.6 subsequently worked out
nearly all of the proof details and developed the
accompanying Lean formalization.
AI systems were also used in drafting the
manuscript.
The author takes full responsibility for the contents
of this paper.

\paragraph{Acknowledgments.}
The author is grateful to Pei Wu for
helpful discussions and valuable suggestions, and to
Haoyu Wang for his encouragement.
The author acknowledges the concurrent and independent
work of Honghao Fu, Nengkun Yu, Xingjian Zhang, and Tianrun Zhao,
which also establishes
$\mathrm{LIN\text{-}MIP}^*=\mathrm{RE}$.
\section{Preliminaries and arithmetic table interface}
\label{sec:preliminaries}

We use the arithmetic tests and the recovery of indexed tables
from \cite[Sections~4.1--4.3 and~5.7]{arithmetic-tables}. We replace
the machine code test of \cite[Section~4.2.4]{arithmetic-tables} by
the input test in \cref{sec:input-binding}.
A halting computation may require tables of arbitrarily large size. The
verifier, however, need only specify which entries should be compared
and which Boolean predicate they should satisfy.

Our task is to implement these comparisons using binary linear
constraint--variable games. For this purpose we will represent table
entries by colors on a finite set and coordinate shifts by permutations.
We introduce the table tests and this representation in
\cref{subsec:prelim-tables,subsec:prelim-chart-groups}. We state the
properties needed from the arithmetic construction in
\cref{subsec:arithmetic-interface} and prove the input encoding bounds in
\cref{sec:input-binding}. The subsequent reduction uses only these
properties.

\subsection{Notation and conventions}
\label{subsec:prelim-notation}

All logarithms are to base two. For a positive integer $n$, write
$[n]=\{1,\ldots,n\}$, $[n]_0=\{0,\ldots,n-1\}$ and $I_n$ for the
$n\times n$ identity matrix. We write $E_{ij}$ for the matrix unit with a
$1$ in position $(i,j)$ and zeros elsewhere; its dimensions will be clear
from the context. For a finite nonempty set $X$, write $x\sim X$ when $x$
is sampled uniformly from $X$.

For $A\in\mathbb C^{N\times N}$, define the normalized trace and normalized
Hilbert--Schmidt norm by
\begin{equation}
    \label{eq:prelim-matrix-norm}
    \tau(A):=\frac{1}{N}\operatorname{Tr}(A),
    \qquad
    \|A\|_2:=\sqrt{\tau(A^*A)}.
\end{equation}
We denote the operator norm by $\|A\|_{\mathrm{op}}$. 
For a matrix $A\in\mathbb C^{m\times n}$, we write
$\|A\|_F:=\sqrt{\Tr(A^*A)}$ for its unnormalized
Frobenius norm.
In particular, for $A\in\mathbb C^{N\times N}$,
we have $\|A\|_F=\sqrt{N}\|A\|_2$. A reflection is a
Hermitian unitary, i.e., a matrix $A$ satisfying $A=A^*$ and $A^2=I_N$.
We encode a bit $b\in\{0,1\}$ by the sign $(-1)^b$.

For a finite set $X$, let $\operatorname{Sym}(X)$ denote the group of
permutations of $X$. For two maps $f,g:X\to Y$, where $X$ is nonempty,
their normalized Hamming distance is
\begin{equation}
    \label{eq:prelim-hamming}
    d_H(f,g):=\Pr_{x\sim X}[f(x)\neq g(x)].
\end{equation}
For permutations of $X$, this distance is invariant under composition
on either side by a common permutation. For a field-valued function
$f$ on $X$, write $\operatorname{wt}(f):=\Pr_{x\sim X}[f(x)\neq 0]$.

\paragraph{Word conventions.}
Let $\mathcal S$ be a finite set of generator symbols. If a permutation
$\sigma_s$ is specified for each $s\in\mathcal S$, then for a word
$w=s_1\cdots s_m$ over $\mathcal S\cup\mathcal S^{-1}$, we set
\begin{equation}
    \label{eq:prelim-word-evaluation}
    \sigma_w:=\sigma_{s_m}\circ\cdots\circ\sigma_{s_1},
    \qquad \sigma_{s^{-1}}:=\sigma_s^{-1}.
\end{equation}
This is the convention for a right action. When the permutations define
a right action of a group $G$, we write $xg$ for the image of $x$ under
$g\in G$. For a tuple of unitaries $(U_s)_{s\in\mathcal S}$, we instead
write $U_w:=U_{s_1}\cdots U_{s_m}$, with $U_{s^{-1}}:=U_s^*$. Thus,
if $U_s|x\rangle=|\sigma_s^{-1}(x)\rangle$, then $U_w|x\rangle=
|\sigma_w^{-1}(x)\rangle$. Both conventions assign the identity to the
empty word. In a left-action permutation model we instead evaluate
$w=s_1\cdots s_m$ as $\sigma_w=\sigma_{s_1}\circ\cdots\circ\sigma_{s_m}$,
so that $U_s\ket{x}=\ket{\sigma_s(x)}$ gives $U_w\ket{x}=\ket{\sigma_w(x)}$.
We use this left-action convention for the phase and point models, and
retain \cref{eq:prelim-word-evaluation} for the right-action chart models.

All asymptotic statements concern a sequence of finite objects, indexed
by $n\to\infty$. The notation $o(1)$ allows dependence on the fixed data
specified in the statement, but not on parameters over which an estimate
is asserted to be uniform. In particular, the input codes and the
matrix dimensions may vary along such a sequence.
\paragraph{Elementary matrices.}
For a unital ring $R$, let $\GL_d(R)$ be the group of invertible
$d\times d$ matrices over $R$, and let $\EL_d(R)$ be its subgroup
generated by $u_{ab}(c):=I_d+cE_{ab}$, for $a\ne b$ and $c\in R$.
We use the commutator convention $[g,h]=ghg^{-1}h^{-1}$.
For coefficients $r,s\in R$ and distinct indices $a,b,c\in[d]$,
the elementary matrix identities are
\begin{equation}
    \label{eq:panel-root-commutator}
    u_{ab}(r)u_{ab}(s)=u_{ab}(r+s),\qquad
    [u_{ab}(r),u_{bc}(s)]=u_{ac}(rs).
\end{equation}
For a group $\Gamma$, the group ring $R[\Gamma]$ consists of finite
formal $R$-linear combinations of group elements, with multiplication
induced by the group law. A signed permutation matrix has exactly one
nonzero entry in each row and column, equal to $1$ or $-1$.

\paragraph{Semidirect products.}
\begin{definition}[Semidirect product]
\label[definition]{def:semidirect-product}
Let $H$ and $G$ be groups, and let
$\alpha:G\to\operatorname{Aut}(H)$ be a group
homomorphism, where $\operatorname{Aut}(H)$ denotes
the automorphism group of $H$.
The \emph{semidirect product} $H\rtimes_\alpha G$
is the group on $H\times G$ with multiplication
\[
    (h,g)(h',g')
    :=
    (h\alpha_g(h'),gg').
\]
Identifying $H$ and $G$ with their canonical subgroups
in $H\rtimes_\alpha G$, we have
\[
    ghg^{-1}=\alpha_g(h),
    \qquad g\in G,\ h\in H.
\]
We omit the subscript $\alpha$ when the action is
clear from the context.
\end{definition}
\paragraph{Ultrafilters and tracial ultraproducts.}

\begin{definition}[Nonprincipal ultrafilter]
\label[definition]{def:nonprincipal-ultrafilter}
A nonprincipal ultrafilter on $\mathbb N$ is a family
$\omega\subseteq\mathcal P(\mathbb N)$ satisfying
the following properties:
\begin{enumerate}[label=(\roman*)]
    \item No finite set belongs to $\omega$.
    \item If $A,B\in\omega$, then $A\cap B\in\omega$.
    \item If $A\in\omega$ and $A\subseteq B\subseteq
    \mathbb N$, then $B\in\omega$.
    \item For every $A\subseteq\mathbb N$, exactly one
    of $A$ and $\mathbb N\setminus A$ belongs to $\omega$.
\end{enumerate}
\end{definition}

Here $\mathcal P(\mathbb N)$ denotes the power set
of $\mathbb N$.
Fix a nonprincipal ultrafilter $\omega$.
For a bounded scalar sequence $(a_n)_n$, we write
$a_n\to_\omega a$ if
$\{n:|a_n-a|<\varepsilon\}\in\omega$ for every
$\varepsilon>0$.
Every bounded scalar sequence has a unique such limit,
called its \emph{ultralimit} and denoted by
$\lim_\omega a_n$.
Ordinary convergence implies convergence along $\omega$.

\begin{definition}[Tracial matrix ultraproduct]
\label[definition]{def:tracial-matrix-ultraproduct}
Let $(d_n)_n$ be a sequence of positive integers.
The tracial matrix ultraproduct with respect to
$\omega$ is
\begin{equation}
    \label{eq:tracial-matrix-ultraproduct}
    \mathcal M:=
    \prod_{n\to\omega}M_{d_n}(\mathbb C)
    :=
    \frac{\ell^\infty(M_{d_n}(\mathbb C))}
    {\{(x_n)_n:\|x_n\|_2\to_\omega0\}},
\end{equation}
where $\ell^\infty(M_{d_n}(\mathbb C))$ consists of
matrix sequences $(x_n)_n$ with
$\sup_n\|x_n\|_{\mathrm{op}}<\infty$.
We write $[x_n]_\omega$ for the equivalence class
of $(x_n)_n$.
The trace and the associated $2$-norm on $\mathcal M$
are given by
\[
    \tau([x_n]_\omega):=\lim_\omega\tau(x_n),
    \qquad
    \|[x_n]_\omega\|_2:=\lim_\omega\|x_n\|_2.
\]
\end{definition}

In particular, two uniformly bounded matrix sequences
$(x_n)_n$ and $(y_n)_n$ represent the same element of
$\mathcal M$ if and only if
$\|x_n-y_n\|_2\to_\omega0$.
This allows us to express asymptotically satisfied
matrix relations as exact relations in $\mathcal M$.
\subsection{Linear games and word test systems}
\label{subsec:prelim-linear-games}

\begin{definition}[Binary linear constraint--variable game]
    \label[definition]{def:linear-game}
    A binary linear constraint--variable game $\mathcal G$ consists of a finite
    set $\mathcal V$ of variable names, a finite set $\mathcal R$ of row
    names, and a probability distribution on $\mathcal R$. Each row
    $R\in\mathcal R$ specifies a nonempty subset $\mathcal V_R\subseteq
    \mathcal V$ and a right-hand side $b_R\in\{0,1\}$, representing the
    equation
    \[
        \sum_{v\in\mathcal V_R} a_v=b_R\pmod 2.
    \]
    The verifier samples a row $R$ and a uniformly random variable
    $v\in\mathcal V_R$. Alice receives $R$ and returns an assignment
    $a\in\{0,1\}^{\mathcal V_R}$; Bob receives $v$ and returns a bit
    $b\in\{0,1\}$. The verifier accepts iff Alice's assignment satisfies
    the equation and $a_v=b$.

    The arity, or width, of $\mathcal G$ is
    $\max_{R\in\mathcal R}|\mathcal V_R|$, where we discard rows
    of probability zero.
\end{definition}

Distinct row names may specify the same equation. Each row name determines
its ordered list of variables and its right-hand side; each variable name
determines a single question to Bob.

A finite-dimensional quantum strategy for $\mathcal G$ consists of a density
matrix $\rho$ on $\mathcal H_A\otimes\mathcal H_B$, where $\mathcal H_A$
and $\mathcal H_B$ are finite-dimensional complex Hilbert spaces, together
with a POVM $(A_R^a)_a$ for each of Alice's questions $R$ and a POVM
$(B_v^b)_b$ for each of Bob's questions $v$. The conditional probability
of the answers $(a,b)$ on questions $(R,v)$ is
$\operatorname{Tr}(\rho(A_R^a\otimes B_v^b))$. We write $\omega^*(\mathcal G)$ for
the supremum of the acceptance probability over all such strategies.
We say that $\mathcal G$ has a perfect finite-dimensional strategy if this
acceptance probability is attained at $1$. This is stronger than the
condition $\omega^*(\mathcal G)=1$ alone.

\begin{definition}[Operator assignment]
\label[definition]{def:operator-assignment}
Let $\mathcal G$ be a binary linear constraint--variable
game with variable set $\mathcal V$ and row distribution
$\mu$.
An \emph{operator assignment} for $\mathcal G$ is a tuple
$\mathsf A=(A_v)_{v\in\mathcal V}$ of reflections
$A_v\in\mathbb C^{N\times N}$ of a common dimension $N$.

For a row $R$ with ordered variables $v_1,\ldots,v_\ell$
and right-hand side $b_R$, define its residual by
\begin{equation}
    \label{eq:operator-row-residual}
    \begin{aligned}
        \operatorname{err}_R(\mathsf A)
        :=\;&
        \left\|
            A_{v_1}\cdots A_{v_\ell}
            -(-1)^{b_R}I_N
        \right\|_2^2\\
        &+
        \sum_{1\leq i<j\leq\ell}
        \|A_{v_i}A_{v_j}-A_{v_j}A_{v_i}\|_2^2.
    \end{aligned}
\end{equation}
The residual of $\mathsf A$ is defined as
\begin{equation}
    \label{eq:operator-game-residual}
    \operatorname{err}_{\mathcal G}(\mathsf A)
    :=
    \E_{R\sim\mu}\operatorname{err}_R(\mathsf A).
\end{equation}
We call $\mathsf A$ an \emph{exact operator solution}
if $\operatorname{err}_{\mathcal G}(\mathsf A)=0$.
\end{definition}

Thus an exact operator solution assigns pairwise
commuting reflections to the variables of every row
in the support of $\mu$, whose product is the sign
prescribed by that row.
For a fixed $s\in(0,1)$, let $\mathrm{LIN\text{-}MIP}^{*}_{1,s}$ be the
class of languages recognized by uniform polynomial-time binary linear
constraint--variable verifiers with the following guarantees: on a yes
instance there is a perfect finite-dimensional strategy, and on a no
instance the entangled value is at most $s$. Here uniform polynomial
time refers to a fixed verifier which, given the input, samples the
questions using fair random bits, computes the row data, and grades the
answers in polynomial time, with a polynomial bound on every random tape.
For $k\geq 1$, write $\mathrm{LIN\text{-}MIP}^{*}_{1,s}[k]$ for the subclass
with row arity at most $k$. We write $\mathrm{RE}$ for the class of
recursively enumerable languages.

\paragraph{Question length and randomness.}
For a uniform verifier, write $q_A(n)$ and $q_B(n)$ for the maximum
lengths in bits of the questions sent to Alice and Bob, respectively,
and $r(n)$ for the maximum number of fair random bits used. The maxima
are over all inputs of length $n$ and all random tapes. We put
$q(n)=\max\{q_A(n),q_B(n)\}$ and write
$\mathrm{LIN\text{-}MIP}^{*}_{1,s}[k,q\leq f(n)]$ when we also require
$q(n)\leq f(n)$. We use $q$ and $r$ without an argument for the fixed
number of bit types and the sampling dimension in the table construction
below.

\paragraph{Perfect zero knowledge.}
We use the classical question-pair formulation of
\cite[Definition~9.1]{mastel-slofstra} and
\cite[Definition~2.6]{fu-mastel-zhang}.
A verifier has \emph{perfect zero knowledge} if there is a single
probabilistic polynomial-time classical simulator $S$ with the
following property. For every yes input $x$ there is a perfect
finite-dimensional strategy $\mathcal P_x$ such that, for every
row name $R$, variable name $v$ and answer pair $(a,b)$,
\[
    \Pr[S(x,R,v)=(a,b)]=p_{\mathcal P_x}(a,b\mid R,v).
\]
The right-hand side is the distribution obtained by using the two
measurements specified by $R$ and $v$, even if $v\notin\mathcal V_R$.
The same strategy must work for all pairs. We denote the subclass
with this additional requirement by
$\mathrm{PZK\text{-}LIN\text{-}MIP}^{*}_{1,s}$ and use the same
arity and question length notation as above.

\paragraph{Word test systems.}
A word test system $\mathsf W=(\mathcal V,J,\mathcal D)$
consists of a finite set $\mathcal V$ of unitary variable
names, a distinguished reflection variable $J\in\mathcal V$,
and a probability distribution $\mathcal D$ on words over
$\mathcal V\cup\mathcal V^{-1}$.

A unitary assignment is a tuple
$\mathsf U=(U_v)_{v\in\mathcal V}$ of unitary matrices
of a common positive dimension, with $U_J$ a reflection.
Define its residual by
\begin{equation}
    \label{eq:word-system-residual}
    \operatorname{err}_{\mathsf W}(\mathsf U)
    :=
    \E_{w\sim\mathcal D}\|U_w-I\|_2^2
    +\|U_J+I\|_2^2.
\end{equation}
We call $\mathsf U$ an exact solution if
$\operatorname{err}_{\mathsf W}(\mathsf U)=0$.
A solution has finite image if the group generated by
$(U_v)_{v\in\mathcal V}$ is finite.

\subsection{Arithmetic tables and local tests}
\label{subsec:prelim-tables}

Fix a universal recursively enumerable predicate $H$ on positive
integers. If the binary expansion of $E$ is the concatenation
\[
     1\,1^{|e|}\,0\,e\,x,
\]
then $H(E)$ holds if and only if the machine with description $e$
accepts $x$. We reject malformed encodings. The initial $1$ preserves
the length, and the next $|e|+1$ bits specify the length of $e$.
Thus, for a fixed recognizer $e$ and an input $x$ of length $n$,
the bit length $m_E$ of the input code $E$ is $n+2|e|+2$.

There are two kinds of coordinates in the arithmetic construction.
The \emph{internal} coordinates specify a sampling point in the tables;
their common period $M$ is part of the witness and is not given to the
verifier. The \emph{external} addresses are determined by the input
$E$ and specify which member of an indexed family of tables is read.
The number of external addresses will determine the cost of naming
the questions.

Choose $L_E$ to be the least power of two at least $2$ for which
$L_E^8\log(L_E^8)\geq 2m_E$. Then
\begin{equation}
    \label{eq:external-size}
    N_E:=L_E^8,\quad k_E:=N_E/2,\quad I_E:=[N_E]_0,\qquad
    N_E=\Theta\!\left(\frac{m_E}{\log(m_E+2)}\right).
\end{equation}
Indeed, $N_E\log N_E\geq2m_E$, and if $L_E>2$, minimality gives
$(N_E/256)\log(N_E/256)<2m_E$. These inequalities give the stated
estimate since $u\log u$ is increasing for $u\geq1$ and has order
$m_E$ at $u=m_E/\log(m_E+2)$ as $m_E\to\infty$.
In \cref{sec:input-binding} we will use $k_E$ symbols of
$\log N_E$ bits to store $E$ and $N_E$ positions to check it.
A uniform address uses exactly $\log N_E$ fair bits.

\begin{definition}[Chart maps and arithmetic tables]
    \label[definition]{def:arithmetic-table-system}
    Fix the sampling dimension $r=8$, a positive integer $q$, and a
    collection of surjective integer linear maps
    \[
        v_i:\mathbb Z^r\to\mathbb Z^{s_i},
        \qquad i\in[q],\quad 0\leq s_i\leq r.
    \]
    We call $v_i$ the chart map of bit type $i$. Fix a subset
    $J_{\mathrm{ext}}\subseteq[q]$ of externally indexed bit types, and
    for an input code $E$ set
    \[
        I_{i,E}:=
        \begin{cases}
            I_E, & i\in J_{\mathrm{ext}},\\
            \{0\}, & i\notin J_{\mathrm{ext}}.
        \end{cases}
    \]
    An arithmetic table system for $E$ consists of a positive integer
    $M$, called the common period, and functions
    \begin{equation}
        \label{eq:indexed-bit-tables}
        f_{i,\ell}:(\mathbb Z/M\mathbb Z)^{s_i}\to\{0,1\},
        \qquad i\in[q],\quad \ell\in I_{i,E}.
    \end{equation}
    We denote this system by $\mathsf A=(M,(f_{i,\ell})_{i,\ell})$.
    The common sampling space is $(\mathbb Z/M\mathbb Z)^r$.
    At a sampling point $a$ the value of table $(i,\ell)$ is
    $f_{i,\ell}(v_i(a))$, where we also use $v_i$ for its reduction
    modulo $M$.
\end{definition}

A chart specifies which coordinates a table is allowed to depend on.
For example, if $v_i(a)=a_1+a_2$, then the bit must have the same value
at $a$ and $a+e_1-e_2$, where $e_j$ is the $j$-th standard basis vector
of $\mathbb Z^r$. A rank-zero chart stores a constant bit for each
permitted external address.

Since $v_i$ is surjective, it admits an integer right inverse (choose a
preimage of each standard basis vector). Reducing this right inverse
modulo $M$ shows that the reduced chart map is also surjective. The
charts and number of bit types are fixed throughout the reduction.
Neither $E$ nor $M$ is fixed, and no bound on $M$ in terms of the
length of $E$ is assumed.

The arithmetic construction uses finite alphabets for its registers and
probes. We encode each such alphabet by a fixed number of bits with a
fixed total decoding map (unused bit strings are assigned values in the
alphabet), and give all the bits of each individual table the same
chart and indexing type. This replaces a local predicate on alphabet
symbols by a Boolean predicate of bounded arity, as in
\cite[Sections~6 and~8.1]{arithmetic-tables}.

A local test compares a bounded number of table entries, all obtained
from a single internal sampling point. It can choose different external
addresses and shift the internal point by different prescribed offsets
for its different queries. It then applies an arbitrary Boolean predicate
to the resulting bits. The following definition separates the fixed
query pattern from the data that depend on the input.

\begin{definition}[Local arithmetic test type]
    \label[definition]{def:arithmetic-test-type}
    A local arithmetic test type $t$ specifies a list of $k_t$ bit
    types and internal offsets
    \[
        (i_{t,1},b_{t,1}),\ldots,(i_{t,k_t},b_{t,k_t}),
        \qquad b_{t,j}\in\mathbb Z^r.
    \]
    For each input code $E$, it also specifies a probability
    distribution $\nu_{E,t}$ on a finite parameter set. A sampled
    parameter $\xi$ determines an address $\ell_{t,j}(E,\xi)\in
    I_{i_{t,j},E}$ for every $j\in[k_t]$, and a Boolean predicate
    $Q_{E,t,\xi}:\{0,1\}^{k_t}\to\{0,1\}$.

    Given a table system $\mathsf A$, sample $\xi\sim\nu_{E,t}$ and,
    independently, $a\sim(\mathbb Z/M\mathbb Z)^r$. Abbreviate $i_j=i_{t,j}$,
    $b_j=b_{t,j}$ and $\ell_j=\ell_{t,j}(E,\xi)$. The queried bits are
    \begin{equation}
        \label{eq:arithmetic-test-acceptance}
        \beta_j=f_{i_j,\ell_j}(v_{i_j}(a+b_j)),
        \qquad j\in[k_t].
    \end{equation}
    The test accepts iff $Q_{E,t,\xi}(\beta_1,\ldots,\beta_{k_t})=1$.
    Denote its rejection probability by $\operatorname{err}_{E,t}(\mathsf A)$.
\end{definition}

Only the addresses and the predicate may depend on the input and the
sampled parameter; the bit types and internal offsets are fixed for each
test type. For the $j$-th query of type $t$, write $\mu_{E,t,j}$ for its
address marginal, i.e., the law of $\ell_{t,j}(E,\xi)$ when
$\xi\sim\nu_{E,t}$. We use these marginals to control errors at individual
queries, while the rejection probability always uses the original joint
law $\nu_{E,t}$.

\begin{example}[Internal and external queries]
    \label[example]{ex:arithmetic-test}
    To illustrate the query syntax, consider three unindexed bit tables
    on charts $v_1(a)=a_1$, $v_2(a)=a_2$, and $v_3(a)=a_1+a_2$.
    The queries $(1,0,0)$, $(2,0,0)$, $(3,0,0)$ at a common root $a$
    give the three bits
    \[
        f_{1,0}(a_1),\quad f_{2,0}(a_2),\quad f_{3,0}(a_1+a_2).
    \]
    A predicate could, for instance, check that the third bit is the
    Boolean product of the first two. Replacing the first query by
    $(1,0,e_1)$ instead reads $f_{1,0}(a_1+1)$.

    An external test could sample $u,v\in I_E$ uniformly and independently and read
    the same bit type $i$ at addresses $u$, $v$, $u+v\bmod N_E$, and $0$, all
    at the same internal chart coordinate $v_i(a)$. The first three
    addresses are individually uniform, but are not jointly independent.
    The fourth query reads the base table $f_{i,0}$.
    The tests of \cref{sec:input-binding} also use addresses that
    may have highly nonuniform marginals.
\end{example}

\subsection{Sampling groups and colored permutation models}
\label{subsec:prelim-chart-groups}

The table tests have two structural requirements besides the local
predicates. First, internal offsets must act as translations on a common
sampling space. Second, a table on chart $v_i$ must be invariant under
translations by $\ker v_i$. Indeed, for a bit table lifted to the full
sampling space by $\widetilde f(a)=f(v_i(a))$, we have
\begin{equation}
    \label{eq:prelim-ideal-chart-invariance}
    \widetilde f(a+b)=\widetilde f(a)
    \qquad (b\in\ker v_i).
\end{equation}
In the example of the sum chart, this means invariance under shifting
one coordinate forward and the other backward.

For an exact action, the translation group $\mathbb Z^r$ already
represents the internal offsets. In the soundness analysis, however,
we will only obtain permutations that approximately satisfy the
required relations. The construction of
\cite[Section~5.2]{arithmetic-tables} embeds the translation group
in a larger group $K$ with property (T),
which provides the rigidity needed for recovering a common period
from approximate actions. Its subgroups $K_i$ serve the same purpose
for chart invariance.

\begin{definition}[Sampling group and chart stabilizers]
    \label[definition]{def:prelim-chart-groups}
    For $r=8$, let
    \begin{equation}
        \label{eq:prelim-sampling-group}
        K:=\left\{
        \begin{pmatrix}
            1&A&Z\\
            0&S&B\\
            0&0&I_r
        \end{pmatrix}:
        \begin{array}{l}
            S\in\mathrm{SL}_3(\mathbb Z),\quad
            A\in\mathbb Z^{1\times3},\\
            B\in\mathbb Z^{3\times r},\quad
            Z\in\mathbb Z^{1\times r}
        \end{array}\right\},
    \end{equation}
    with matrix multiplication as the group operation.
    For $b\in\mathbb Z^r$, denote by $d(b)$ the element of $K$ with
    $S=I_3$, $A=B=0$, and $Z=b$ (viewed as a row vector). The central
    translation subgroup is $D:=\{d(b):b\in\mathbb Z^r\}$.

    For a chart map $v_i$, let
    \begin{equation}
        \label{eq:prelim-chart-stabilizer}
        K_i:=\{k\in K: Z(k),B_{1,:}(k),B_{2,:}(k),B_{3,:}(k)
                      \in\ker v_i\},
    \end{equation}
    where $Z(k)$ and $B_{j,:}(k)$ are the upper-right block and the
    $j$-th row of the middle-right block of $k$, respectively.
    We call $K_i$ the chart stabilizer of bit type $i$.
\end{definition}

By matrix multiplication, $D$ is a central subgroup isomorphic to
$\mathbb Z^r$ under $b\mapsto d(b)$. In particular,
$K_i\cap D=\{d(b):b\in\ker v_i\}$. We will use the following additional
properties of these groups.

\begin{fact}[Group properties of the sampling construction]
    \label[fact]{fact:prelim-chart-group-properties}
    The group $K$ is finitely presented, and $K$ and each $K_i$ are
    finitely generated groups with Kazhdan's property \textup{(T)}.
\end{fact}

Finite generation and property (T) follow from
\cite[Facts~5.4,~5.9 and Lemma~5.14]{arithmetic-tables}.
For the presentation of $K$, see
\cite[Lemma~6.5(i)]{arithmetic-tables}, where the sampling group is
denoted by $G$. The proofs in
\cite[Appendices~A.1.2 and~A.1.4]{arithmetic-tables} work for any
fixed $r$, using a basis of $\ker v_i$ for the rows of the $B$ block
in $K_i$.

Recall that a finitely generated group $\Gamma$ has property (T) if,
for a finite generating set $\mathcal S_\Gamma$, there exists $\kappa>0$
such that every unitary representation $\pi$ of $\Gamma$ on a Hilbert
space $\mathcal H$ satisfies
\begin{equation}
    \label{eq:prelim-property-T}
    \operatorname{dist}(\zeta,\mathcal H^\Gamma)
    \leq\kappa^{-1}\max_{s\in\mathcal S_\Gamma}
        \|\pi(s)\zeta-\zeta\|,
    \qquad \zeta\in\mathcal H,
\end{equation}
where $\mathcal H^\Gamma$ is the subspace of vectors fixed by every
$\pi(g)$, $g\in\Gamma$.

Take the generating set $\mathcal S=\mathcal S_K$ and the words
$\mathcal W_i$ representing generators of $K_i$ as in
\cite[Fact~5.4 and Definition~5.10]{arithmetic-tables}.
Fix a finite presentation $K=\langle\mathcal S\mid\mathcal R_K\rangle$.
Writing $g_j=d(e_j)\in\mathcal S$ for the unit translations, set
$w(b)=g_1^{b_1}\cdots g_r^{b_r}$ for every $b\in\Z^r$.
In particular, $w(u)\in\mathcal W_i$ for every vector $u$ in the
chosen basis of $\ker v_i$. These choices are independent of the input.

\paragraph{External addresses.}
Let $P:=\mathrm{SL}_3(\mathbb Z)$ and let $G:=K\times P$.
The group $P$ has property (T) and admits a finite presentation.
For an input code $E$, put
\begin{equation}
    \label{eq:prelim-external-group}
    F_E:=\mathrm{SL}_3(\mathbb Z/(2L_E)\mathbb Z).
\end{equation}
For $g\in P$ let $\bar g$ denote its reduction in $F_E$.
The verifier computes all arithmetic on addresses before specifying
the queries. Thus distinct addresses need only be assigned distinct
elements of $F_E$.

\begin{lemma}[External address group]
\label[lemma]{lem:address-group}
The reduction $P\to F_E$ is surjective and $|F_E|=168N_E$.
There is an injection $\phi_E:I_E\hookrightarrow F_E$ with
$\phi_E(0)=1_{F_E}$ computable in time polynomial in $m_E$.
\end{lemma}

\begin{proof}
Over $\mathbb Z/2^a\mathbb Z$, a column of an invertible matrix
contains a unit. Signed row interchanges and elementary row additions
therefore reduce a determinant-one matrix to a diagonal matrix.
Such a diagonal matrix is a product of two-coordinate blocks
$\diag(u,u^{-1})$. On these coordinates,
\[
    u_{12}(u)u_{21}(-u^{-1})u_{12}(u)
    =\begin{pmatrix}0&u\\-u^{-1}&0\end{pmatrix}.
\]
Taking $u=1$ gives a signed interchange, and multiplying the displayed
matrix by its counterpart at $u=-1$ gives $\diag(u,u^{-1})$.
Every elementary matrix lifts to $P$, proving surjectivity.

Over $\mathbb F_2$ the group has order $7\cdot6\cdot4=168$.
For $a\geq1$, the kernel of reduction from level $a+1$ to level $a$
consists of the matrices $I_3+2^aB$ with $\Tr B=0$ over $\mathbb F_2$,
since their determinants are $1+2^a\Tr B$ modulo $2^{a+1}$.
Each step contributes a factor of $2^8$, so
$|F_E|=168L_E^8=168N_E$. Enumerate the $(2L_E)^9$ matrices in a fixed
order with the identity first. Use the first $N_E$ matrices of
determinant one modulo $2L_E$ for the injection. By
\cref{eq:external-size} this takes polynomial time.
\end{proof}

In an honest right $G$-action factoring through $K\times F_E$,
we read a bit of type $i$ by a color function $c_i$.
The query $(i,\ell,b)$ uses the group element $(d(b),\phi_E(\ell))$.
We will start the queries at the identity external coordinate.
Only the internal coordinate of this starting point varies. This
distinction will determine the invariance required of the signal in
\cref{subsec:phase-word-tests}.

\begin{definition}[Indexed colored permutation model]
    \label[definition]{def:prelim-colored-model}
    An indexed colored permutation model for an input code $E$ is a
    tuple
    \begin{equation}
        \label{eq:prelim-colored-model}
        \mathsf P=\bigl(X,(\sigma_s)_{s\in\mathcal S},
                          (c_{i,\ell})_{i,\ell}\bigr),
    \end{equation}
    where $X$ is a finite nonempty set, $\sigma_s\in\operatorname{Sym}(X)$
    for each $s\in\mathcal S$, and $c_{i,\ell}:X\to\{0,1\}$ for
    every $i\in[q]$ and $\ell\in I_{i,E}$. Word evaluations are defined
    by \cref{eq:prelim-word-evaluation}.

    Given a local arithmetic test type $t$, sample $\xi\sim\nu_{E,t}$
    and $x\sim X$ independently. Its corresponding local color test
    uses the same predicate as the arithmetic test, but replaces every
    table query $(i,\ell,b)$ by the color query
    $c_{i,\ell}(\sigma_{w(b)}(x))$. We write
    $\operatorname{err}^{\mathrm{col}}_{E,t}(\mathsf P)$ for its
    rejection probability.
\end{definition}

The model does not yet have a period or any arithmetic coordinates.
For clarity, the following are the corresponding queries in the two
models:
\begin{equation*}
    \underbrace{f_{i,\ell}(v_i(a+b))}_{\text{arithmetic table}}
    \qquad\longleftrightarrow\qquad
    \underbrace{c_{i,\ell}(\sigma_{w(b)}(x))}_{\text{colored permutation model}}.
\end{equation*}
The same predicate is applied to the resulting bits. Both $a$ and $x$
are sampling points used in the analysis; neither is sampled by the
actual game verifier.

To see the connection with the honest model, suppose $X$ is a right
$K\times F_E$-set with colors $c_i$. Set $\sigma_s(x)=x\cdot(s,1)$ and
$c_{i,\ell}(x)=c_i(x\cdot(1,\phi_E(\ell)))$. Then the color query becomes
\[
    c_{i,\ell}(\sigma_{w(b)}(x))
    =c_i(x\cdot(d(b),\phi_E(\ell))).
\]
In the recovered model, however, the permutations need not define an
exact action of $K$, and the indexed colors need not arise from an
action of $F_E$ at all. It is this weaker model, with approximate
relations and low test failure, that we will recover in soundness.

\subsection{The arithmetic table testing theorem}
\label{subsec:arithmetic-interface}

We separate the construction of the tests from the recovery of the
coordinates on which they are evaluated. The first three parts of the
following theorem concern tables. The last part allows us to start
the soundness argument with permutations and colors.

\begin{theorem}[Arithmetic table testing]
    \label[theorem]{thm:arithmetic-interface}
    There exist fixed chart maps $(v_i)_{i\in[q]}$, a fixed set of
    externally indexed bit types $J_{\mathrm{ext}}$, and a finite
    collection $\mathcal T$ of local arithmetic test types as in
    \cref{def:arithmetic-table-system,def:arithmetic-test-type} with
    the following properties.
    \begin{enumerate}[label=(\roman*)]
        \item \textbf{Uniform test specification.}
        The number of test types, the number of bit types, the
        maximum query arity and the list of internal offsets are
        independent of $E$. Sampling the parameter, computing the
        query addresses and evaluating the predicate take time
        polynomial in $m_E$ on every random tape and use
        $O(\log N_E)$ fair bits.
        There are $O(N_E)$ distinct pairs consisting of a query
        list and its predicate. Each address marginal $\mu_{E,t,j}$
        is obtained by sampling a uniform entry from a list of length
        $N_E$, with repetitions allowed. These lists and the pairs
        above can be enumerated in time polynomial in $m_E$.

        \item \textbf{Completeness.}
        If $H(E)$ holds, there is an arithmetic table system
        $\mathsf A$ with one common positive period $M$ such that,
        for every $t\in\mathcal T$, every $\xi\in\supp(\nu_{E,t})$
        and every $a\in(\mathbb Z/M\mathbb Z)^r$,
        \begin{equation}
            \label{eq:arithmetic-interface-completeness}
            Q_{E,t,\xi}(\beta_1,\ldots,\beta_{k_t})=1,
            \qquad
            \beta_j=f_{i_j,\ell_j}(v_{i_j}(a+b_j)).
        \end{equation}

        \item \textbf{Table soundness.}
        Let $(E_n)_{n\geq1}$ be any sequence of input codes and
        $\mathsf A_n$ arithmetic table systems for $E_n$.
        If $\operatorname{err}_{E_n,t}(\mathsf A_n)=o(1)$ for every
        $t\in\mathcal T$, then $H(E_n)$ holds for all sufficiently
        large $n$.

        \item \textbf{Recovery of a common period.}
        Let $(E_n)_{n\geq1}$ be an arbitrary sequence of input codes
        and let $\mathsf P_n$ be indexed colored permutation models for
        $E_n$, with point sets $X_n$, permutations $\sigma_{s,n}$ and
        colors $c_{i,\ell,n}$. Suppose that the following conditions hold
        as $n\to\infty$.
        \begin{itemize}
            \item \emph{Group relations.} For every fixed word $w$
            representing the identity of $K$,
            \begin{equation}
                \label{eq:arithmetic-interface-relations}
                d_H(\sigma_{w,n},\operatorname{id}_{X_n})=o(1).
            \end{equation}

            \item \emph{Chart invariance.} For every $t\in\mathcal T$,
            $j\in[k_t]$, and $w\in\mathcal W_{i_{t,j}}$, writing
            $i=i_{t,j}$,
            \begin{equation}
                \label{eq:arithmetic-interface-invariance}
                \mathbb E_{\ell\sim\mu_{E_n,t,j}}
                \Pr_{x\sim X_n}\bigl[
                    c_{i,\ell,n}(\sigma_{w,n}(x))\neq c_{i,\ell,n}(x)
                \bigr]=o(1).
            \end{equation}

            \item \emph{Local tests.} For every $t\in\mathcal T$,
            \begin{equation}
                \label{eq:arithmetic-interface-local-soundness}
                \operatorname{err}^{\mathrm{col}}_{E_n,t}(\mathsf P_n)=o(1).
            \end{equation}
        \end{itemize}
        Then there is a strictly increasing subsequence $(n_j)_{j\geq1}$
        and arithmetic table systems $\mathsf A_{n_j}$ for $E_{n_j}$,
        each with one common positive period $M_{n_j}$, such that
        \begin{equation}
            \label{eq:arithmetic-interface-recovery}
            \operatorname{err}_{E_{n_j},t}(\mathsf A_{n_j})\to 0
            \qquad\text{for every }t\in\mathcal T.
        \end{equation}
    \end{enumerate}
\end{theorem}

\begin{proof}[Proof of part (iv)]
We apply the argument of \cite[Corollary~5.24]{arithmetic-tables}
with the sampling group of \cref{def:prelim-chart-groups}.
Here $r=8$ as in \cite[Section~4.3 and Definition~5.3]{arithmetic-tables}.
The recovery argument works for any fixed $r$. In
\cite[Proposition~5.19]{arithmetic-tables} one recovers $r$ commuting
elements and takes the least common multiple of their orders.
In \cite[Proposition~5.23]{arithmetic-tables} one uses a fixed basis of
each $\ker v_i$. Its reductions generate the kernel modulo every period
since $v_i$ has an integer right inverse.

The corollary fixes the predicate of each test type, whereas our
predicate may depend on $E_n$ and $\xi$. For each $t$ and each Boolean
predicate $Q$ of arity $k_t$, put
\[
    p_{n,t,Q}:=\Pr_{\xi\sim\nu_{E_n,t}}[Q_{E_n,t,\xi}=Q].
\]
There are only finitely many pairs $(t,Q)$. Pass to a subsequence
on which all these probabilities converge. For each pair with positive
limit, discard finitely many initial terms if needed, use $Q$ as
the fixed predicate and take the joint law of the
query addresses conditional on $Q_{E_n,t,\xi}=Q$. Each invariance
error under the corresponding conditional marginal and the conditional
test error are bounded by the respective errors in
\cref{eq:arithmetic-interface-invariance,eq:arithmetic-interface-local-soundness}
divided by $p_{n,t,Q}$, and hence are $o(1)$.

The group relations in \cref{eq:arithmetic-interface-relations} are
unchanged. Applying the corollary to all retained pairs at once gives,
along a further subsequence, one common period and tables with
conditional error $o(1)$ for every retained pair. For each $t$ the
remaining predicates have total probability $o(1)$. Averaging over
the predicates gives \cref{eq:arithmetic-interface-recovery} under
the original joint law.
\end{proof}

\begin{remark}[Finite relation tests]
    \label[remark]{rem:arithmetic-finite-relations}
    In \cref{thm:arithmetic-interface}(iv), it suffices to establish
    \cref{eq:arithmetic-interface-relations} for the relators in the
    fixed finite presentation of $K$. Indeed, each fixed word $w$
    representing the identity is a product of finitely many conjugates
    $u_j r_j^{\pm1}u_j^{-1}$ of relators $r_j\in\mathcal R_K$ in the
    free group on $\mathcal S$. By the triangle inequality and
    bi-invariance of the Hamming distance,
    \[
        d_H(\sigma_{w,n},\operatorname{id}_{X_n})
        \leq\sum_j d_H(\sigma_{r_j,n},\operatorname{id}_{X_n})=o(1).
    \]
    For this reason, the game tests every relator in $\mathcal R_K$
    (see \cref{def:arithmetic-word-tests}).
\end{remark}

\paragraph{Use of the interface.}
For completeness, we start from the tables in
\cref{thm:arithmetic-interface}(ii) and construct a quantum strategy
that passes every sampled parity row with probability one.
For soundness, we recover the three hypotheses of
\cref{thm:arithmetic-interface}(iv) from a sequence of quantum
strategies with vanishing rejection probabilities. Part (iv) then gives
tables with a common period, and part (iii) shows that $H(E_n)$ holds for
infinitely many $n$.

Since the input codes $E_n$ may vary along the sequence, this gives one gap
for the entire game family. If $H(E_n)$ fails for every $n$, parts (iii)
and (iv) rule out such a sequence of strategies. A soundness bound for
each false instance separately would not suffice.

Readers wishing to start with the reduction from arithmetic tests
to word equations may proceed directly to
\cref{sec:finite-field-encoding}.

\section{Binding the input to a single integer register}
\label{sec:input-binding}

We prove parts (i)--(iii) of \cref{thm:arithmetic-interface}.
The verifier can compute any symbol of an encoding of $E$. The tables
must certify that this symbol agrees with the corresponding symbol of
an integer $Y$ satisfying $H(Y)$. We use a single register for $Y$ in
all the certificates. If the certificates are valid at sufficiently
many positions, the distance of the encoding will imply $Y=E$.

There is a consistency requirement in this argument. A position and
a symbol are specified by addresses of tables. The verifier knows the
numerical value of each address, whereas the circuit sees only the
register stored there. We give two tests with carries that recover
the intended values of these registers. We will need this recovery
even when most of the symbols use the same few addresses.

\subsection{Encoding by polynomial evaluation}
\label{subsec:input-evaluation}

Throughout this section, abbreviate $m=m_E$, $L=L_E$, $N=N_E$ and
$k=k_E$ as in \cref{eq:external-size}. Thus $N=L^8$, $k=N/2$ and
$E<2^m\leq N^k$. For an integer $a$, write $[a]_L$ for its least
nonnegative residue modulo $L$. The eight base-$L$ digits of
$a\in[N]_0$ are
\[
    \ell_u(a):=\bigl[\lfloor a/L^u\rfloor\bigr]_L,
    \qquad 0\leq u<8.
\]

Use the polynomial basis of $\F_N$ given by the lexicographically first
monic irreducible polynomial over $\F_2$ of degree $\log_2 N$. Reading
the binary digits as coefficients in order of increasing degree gives
a bijection $\iota:[N]_0\to\F_N$. This choice is uniform. There are
$N$ candidate polynomials, and we may test each for divisibility by
all monic polynomials of degrees from $1$ to $\lfloor(\log_2 N)/2\rfloor$.
Since $N$ is polynomial in $m$, this takes polynomial time in $m$.

For $0\leq Y<N^k$, write $Y=\sum_{i=0}^{k-1}y_iN^i$ with
$y_i\in[N]_0$. Define the word $C_L(Y)$ of length $N$ by
\begin{equation}
    \label{eq:input-evaluation}
    C_L(Y)_j:=\iota^{-1}\!\left(
        \sum_{i=0}^{k-1}\iota(y_i)\iota(j)^i
    \right),\qquad j\in[N]_0.
\end{equation}
Distinct messages give distinct polynomials of degree less than $k$.
By the polynomial root bound, their words agree at at most $k-1$
positions. The same definition applies to any power of two $L\geq2$,
with $N=L^8$ and $k=N/2$.

\paragraph{The local certificate.}
Consider the relation on integer registers
\[
    \mathcal R(Y,\lambda,J_0,\ldots,J_7,S_0,\ldots,S_7).
\]
It holds if the following two conditions are satisfied.
\begin{enumerate}[label=(\roman*)]
    \item The integer $\lambda\geq2$ is a power of two. Writing
    $N'=\lambda^8$, we have $1\leq Y<(N')^{N'/2}$ and $H(Y)$ holds.
    \item All $J_u,S_u$ belong to $[\lambda]_0$, and
    \[
        \sum_{u=0}^7 S_u\lambda^u=C_\lambda(Y)_j,
        \qquad j=\sum_{u=0}^7 J_u\lambda^u.
    \]
\end{enumerate}
In particular, the radix $\lambda$ is itself a register of the
certificate. We will recover the equality $\lambda=L$ from the tests.

The relation $\mathcal R$ is recursively enumerable. As in
\cite[Section~4.1]{arithmetic-tables}, the
Davis--Putnam--Robinson--Matiyasevich theorem \cite{Matiyasevich}
gives an existential polynomial representation over the nonnegative
integers. By Lagrange's four-square theorem, a register can be required
to be nonnegative by equating it to a sum of four integer squares.
Moving the negative terms of the polynomial to the other side of
the equality gives a fixed circuit over the integers with constants
$0,1$, addition, multiplication, equality and existentially quantified
registers. The same circuit is used for every input and every position.

\subsection{Scaled registers and shared probes}
\label{subsec:input-probes}

We recall the parts of the arithmetic construction of
\cite[Sections~4.1--4.3]{arithmetic-tables} needed to use one register
in several circuit instances. An integer register $v$ is represented by a rational
register $x_v=dv$. Introduce a rational register $\alpha$ and impose
\[
    d+\alpha^2=1/32.
\]
Since $1/32$ is not a rational square, $d\ne0$. An honest assignment
can make $d$ arbitrarily small and positive by choosing $\alpha$ just below
$\sqrt{1/32}$. The unit of the integer circuit is represented by $d$.
Addition and equality retain their form. A product $vw=u$ becomes
$x_vx_w=dx_u$, with an auxiliary register for the common product.
We use the rational tests of \cite[Section~4.2]{arithmetic-tables}
for these equations, including the constraint on $d$, and the tests
of \cite[Section~4.2.3]{arithmetic-tables} to impose $x_v/d\in\Z$ for
each integer register $v$.

Write the common sampling point in $(\Z/M\Z)^8$ as
$(n,\ell,t,u,n',\ell',t',u')$. The rational tests use the first
four coordinates. The integrality tests reuse the outer position
tables and use the last four coordinates to check auxiliary rational
identities. Each table argument selects a coordinate or a sum of
two coordinates, up to a fixed shift. The coordinates used by
different arguments of the same table are disjoint, so the
corresponding chart maps are surjective.

The scalar probe $W_x$ of an outer rational register $x$ consists of three
tables $W_x^1,W_x^2,W_x^3$ on the charts $t,u,t+u$, respectively.
Put $\Delta=2^{-50}$ and $\mathrm e(z)=\exp(2\pi\mathrm i z)$.
The tables have alphabet $\Delta\Z/\Z$. An honest probe uses the
same function
\[
    W_x(t)=\operatorname{Round}_{\Delta}(tx\bmod 1)
\]
on all three charts, with a fixed rule for ties. The honest
period is chosen to clear the denominator of $x$.

To share a register, we use the same bit type and address for each
bit of each of its three tables in all the relevant instances of the
circuit. The auxiliary tables, including the constant real bin
used to select a representative of $x$ modulo one, may be chosen
separately in different instances. Within each instance we keep
all the identifications required by the rational and integrality
tests. The following consequence of the arithmetic decoding lemmas
explains why sharing the three tables suffices.

\begin{lemma}[Decoding shared probes]
    \label[lemma]{lem:input-shared}
    Suppose that every test of a circuit instance has rejection
    probability at most $\xi$. For $\xi$ sufficiently small, the
    decoded rational registers satisfy all the gates and integrality
    constraints exactly. For each scalar probe, the decoded value
    $x$ is determined by the probe alone. More precisely,
    $x\in M^{-1}\Z$, $|x|<1/4$, and for some complex number
    $\gamma_x$ of modulus one,
    \begin{equation}
        \label{eq:input-probe-estimate}
        \bigl\|\mathrm e(W_x^1(t))-\gamma_x\mathrm e(tx)
            \bigr\|_{L^2(t)}\leq2\eta,
        \qquad \eta:=10^{-8}.
    \end{equation}
    Here $t$ is uniform on $\Z/M\Z$, and the threshold on $\xi$
    depends only on the fixed tests.
\end{lemma}

\begin{proof}
Let $K_{\mathrm{in}}\geq1$ be the number of inner tests in one instance
and take $\xi\leq10^{-20}/(2000K_{\mathrm{in}})$.
By \cite[Lemma~4.3]{arithmetic-tables}, the outer tests give an
exact rational solution with $|x|<1/4$ for every outer register.
In the proof of that lemma, the frequency modulo one maximizes
the absolute Fourier coefficient of $\mathrm e(W_x^3)$, with ties
broken by the least index in $[M]_0$. The fitted character estimate
in \cite[Section~4.5.1, Eq.~(16)]{arithmetic-tables} gives
\cref{eq:input-probe-estimate}. Since $|x|<1/4$, the lift selected
by the real bin is necessarily the representative nearest to zero.
Thus two instances meeting the error bound and sharing a probe
decode it to the same rational number, even if the bins differ.

For all but a $1/2000$ fraction of the outer pairs $(n,\ell)$,
every inner test has conditional failure at most $10^{-20}$ by
Markov's inequality and a union bound. The soundness argument in
\cite[Section~4.5.3]{arithmetic-tables} therefore gives the sum and
step equations with their carry identities, each with failure less
than $10^{-3}$. The carries use the same outer position tables as
the rational tests. Hence \cite[Lemma~4.4]{arithmetic-tables} gives
$x_v/d\in\Z$ for these same decoded values.
\end{proof}

\subsection{The arithmetic tests}
\label{subsec:input-tests}

Use three unindexed probes $W_d,W_X,W_D$. The intended values of the
last two physical registers are $X=dE$ and $D=dL$. For each
$c\in[L]_0$, use a probe $W_{z_c}$ at address $c$, with intended
value $z_c=dc$. The same family of probes is used for the digits of
positions and of symbols. For $a,c\in[L]_0$ write
\[
    \kappa(a,c):=\left\lfloor\frac{a+c}{L}\right\rfloor,
    \qquad s_j:=C_L(E)_j\quad(j\in[N]_0).
\]
In the tests below, $\simeq$ denotes distance at most $10\Delta$ in
$\R/\Z$. Each fixed subtest is a separate test type in the sense of
\cref{def:arithmetic-test-type}. The external parameters are sampled
independently of the internal sampling point.

\begin{enumerate}[label=(\roman*)]
    \item \textbf{Local certificates.}
    Sample $j\sim[N]_0$ and compute $s_j$. For an instance of the
    circuit for $\mathcal R$, use the following scalar probes:
    \[
        x_Y=X,\qquad x_\lambda=D,\qquad
        x_{J_u}=z_{\ell_u(j)},\qquad
        x_{S_u}=z_{\ell_u(s_j)}\quad(0\leq u<8).
    \]
    These substitutions identify the three tables of each indicated
    probe. All instances also use $W_d$ for the scale. For every remaining
    table, the circuit position fixes the bit types and $j$ gives
    the external address. In particular, two occurrences
    of the same digit can have separate auxiliary tables.

    \item \textbf{Addition with carry.}
    Sample $a\sim[L]_0$ and choose $c$ independently of $a$. Use one
    test type for each of nine laws of $c$, namely the uniform law
    on $[L]_0$ and the eight laws of $\ell_u(s_j)$ for $j\sim[N]_0$.
    Test
    \begin{equation}
        \label{eq:input-carry-test}
        W_{z_a}^1(t)+W_{z_c}^1(t)
        \simeq W_{z_{[a+c]_L}}^1(t)+\kappa(a,c)W_D^1(t).
    \end{equation}

    \item \textbf{Unit increment.}
    Sample $a\sim[L]_0$ and test
    \begin{equation}
        \label{eq:input-increment-test}
        W_{z_a}^1(t)+W_d^1(t)
        \simeq W_{z_{[a+1]_L}}^1(t)+\kappa(a,1)W_D^1(t).
    \end{equation}
\end{enumerate}
Both carry tests always query $W_D^1$, ignoring its value in the
predicate when the carry is zero. Thus the bit types and offsets of
a test type are fixed even when the carry varies.

\begin{lemma}[Address distributions and support]
    \label[lemma]{lem:input-address-laws}
    The tests above satisfy \cref{thm:arithmetic-interface}(i).
    In particular, each query marginal is obtained by sampling a
    uniform entry of a list of length $N$, allowing repetitions.
    There are $O(N)$ distinct pairs consisting of a query list and
    its predicate.
\end{lemma}

\begin{proof}
The circuit and its test templates are fixed. Encoding their finite
alphabets as in \cref{subsec:prelim-tables} gives constant
bounds on the numbers of bit types, offsets and test types and on
the arity of each predicate. For uniform $j$, each $\ell_u(j)$ is
uniform on $[L]_0$. To sample $\ell_u(s_j)$, use the list of these
digits in order of $j$. In \cref{eq:input-carry-test}, the sum
$[a+c]_L$ is uniform because $a$ is uniform and independent of $c$.
The same holds for $[a+1]_L$ in \cref{eq:input-increment-test}.
Since $L$ divides $N$, uniform digits and constant addresses also
admit lists of length $N$ by repetition.

Each local subtest has at most $N$ choices of $j$. In
\cref{eq:input-carry-test}, once $c$ is computed, the query list
and predicate depend only on $(a,c)$, giving at most $L^2$ choices
even when $c$ was obtained from a symbol. There are at most $L$
choices in \cref{eq:input-increment-test}. This gives the support
bound. All parameters can be sampled exactly with $O(\log N)$ fair
bits since $L$ and $N$ are powers of two. Evaluating
\cref{eq:input-evaluation} and enumerating all the resulting lists
and predicates take polynomial time in $m$.
\end{proof}

\subsection{Recovering the input}
\label{subsec:input-recovery}

There are two steps in the recovery. First, we show that the rounded
comparisons give exact identities over $\Q$ for most sampled pairs.
We then use the sum identity to determine the digit values up to a
common scale, and the increment identity to identify that scale with
$d$.

\begin{lemma}[Exact carry identities]
    \label[lemma]{lem:input-carries}
    Suppose that, along a sequence of inputs and table systems, every
    test type has rejection probability $o(1)$. For all sufficiently
    late terms there are common decoded values $d,X,D$ such that
    $d\neq0$, both $Y=X/d$ and $\lambda=D/d$ are integers, and
    $H(Y)$ holds. There are rational values $(z_c)_{c\in[L]_0}$ such
    that a $1-o(1)$ fraction of the local instances decode to valid
    certificates for $\mathcal R$ using these values. Moreover,
    \begin{align}
        z_a+z_c&=z_{[a+c]_L}+\kappa(a,c)D,
            \label{eq:input-carry-identity}\\
        z_a+d&=z_{[a+1]_L}+\kappa(a,1)D
            \label{eq:input-increment-identity}
    \end{align}
    hold with probability $1-o(1)$ under each of the respective
    sampling laws.
\end{lemma}

\begin{proof}
\emph{Decoding the local certificates.}
For each $j$, sum the conditional rejection probabilities of the
fixed list of local subtests, taking probabilities over the internal
sampling point. The mean of this sum over $j$ is $o(1)$. By Markov's
inequality there is a threshold $\xi\to0$ such that a $1-o(1)$
fraction of positions have conditional rejection probability at most
$\xi$ for every subtest. Call these positions good. By
\cref{lem:input-shared}, all good positions give the same $d,X,D$.
Dividing the scaled registers by $d$ recovers an integer solution of
the circuit at each such position. In particular, each certifies
$H(Y)$ for the same $Y$.

Call a digit good if it occurs as a position digit or a symbol digit
at some good position. Its probe determines a unique decoded value
$z_c$ satisfying \cref{eq:input-probe-estimate}. Assign zero temporarily
to the remaining digits. A uniform digit is good with probability
$1-o(1)$, since it has the law of $\ell_0(j)$ for uniform $j$.
The same conclusion holds separately for each law of $\ell_u(s_j)$.

\emph{Decoding the comparisons.}
In \cref{eq:input-carry-test,eq:input-increment-test}, each queried
digit is good except with probability $o(1)$ under its marginal law.
By a union bound we may require all the queried digits to be good.
By Markov's inequality we may also require that, conditional on the
addresses, the test fails on at most $1/100$ of the roots. These
requirements exclude only $o(1)$ of the probability mass of address
tuples.

Fix a remaining tuple. For \cref{eq:input-carry-test} put
\[
    \omega=z_a+z_c-z_{[a+c]_L}-\kappa(a,c)D.
\]
For \cref{eq:input-increment-test} use $c=1$ in the sum and carry,
and replace $z_c$ by $d$. Exponentiating the difference of the
two sides of the comparison gives a function whose distance to $1$
is at most $20\pi\Delta$ on a passing root and at most $2$ everywhere.
Use \cref{eq:input-probe-estimate} to replace the at most four
unit-modulus factors one at a time. The triangle inequality gives,
for some $\gamma$ of modulus one,
\[
    \|\gamma\mathrm e(t\omega)-1\|_{L^2(t)}
    \leq 8\eta+20\pi\Delta+2\sqrt{1/100}<\sqrt{2}.
\]
A nontrivial character of $\Z/M\Z$ would make the left-hand side
exactly $\sqrt{2}$ by orthogonality. Hence $\omega=0$ modulo one.
Each of the at most four terms has magnitude strictly less than
$1/4$ by \cref{lem:input-shared}. Thus $|\omega|<1$, so $\omega=0$
in $\Q$ as required.
\end{proof}

\begin{lemma}[Recovery of the radix and digits]
    \label[lemma]{lem:input-radix}
    Under the hypotheses of \cref{lem:input-carries}, we have
    $\lambda=L$ eventually. Also $z_c=dc$ with probability $1-o(1)$
    under each of the nine laws of $c$.
\end{lemma}

\begin{proof}
\emph{Uniform digits.}
For $a\in\Z/L\Z$, use its least nonnegative representative to put
$b_a=z_a-aD/L$. For independent uniform $a,c$, the carry in
\cref{eq:input-carry-identity} cancels, giving
\[
    b_a+b_c=b_{a+c}
\]
with failure probability $\varepsilon=o(1)$, where the subscript on
the right is taken in $\Z/L\Z$.

We include the argument of \cite[Lemma~4.2]{arithmetic-tables} to
make the uniformity in $L$ explicit. Fix $h\in\Z/L\Z$. Comparing
the sum identity at $(a+h,c)$ and $(a,c+h)$ gives
\[
    b_{a+h}-b_a=b_{c+h}-b_c
\]
with probability at least $1-2\varepsilon$. The two increments are
independent with the same law. Consequently a most frequent value
$B(h)$ of the increment has mass at least $1-2\varepsilon$.
For any $h,h'$, the increments from $a$ to $a+h$, from $a+h$ to
$a+h+h'$, and from $a$ to $a+h+h'$ simultaneously take their most
frequent values for some $a$, since $6\varepsilon<1$ eventually.
It follows that $B(h+h')=B(h)+B(h')$. Every homomorphism from a
finite group to $(\Q,+)$ vanishes.

Taking independent uniform $a,h$, we see that the values of $b$ at
two independent uniform points agree with probability at least
$1-2\varepsilon$. A most frequent value of $b$ therefore has at
least this mass. A uniform pair $(a,c)$ satisfies the sum identity
and gives this value at all three points $a,c,a+c$ with probability
at least $1-7\varepsilon>0$ eventually. Substitution shows that the
value is zero. Hence $z_a=aD/L$ for a $1-o(1)$ fraction of $a$.

\emph{The scale.}
Choose a valid increment in \cref{eq:input-increment-identity}
with both endpoints in the preceding set. Such an increment exists
since both endpoints are marginally uniform. Then
\[
    d=\bigl([a+1]_L-a\bigr)D/L+\kappa(a,1)D=D/L,
\]
including when the step wraps around. Thus $\lambda=D/d=L$.

\emph{Symbol digits.}
The law of $c=\ell_u(s_j)$ may be concentrated on a small set of
digits. For this law, use \cref{eq:input-carry-identity} with $a$
independent and uniform. Both $a$ and $[a+c]_L$ are uniform, so with
probability $1-o(1)$ their values are correct and the identity holds.
Substituting $D=Ld$ gives $z_c=dc$. This conclusion depends only on
$c$, proving the assertion for its marginal law.
\end{proof}

\begin{proof}[Proof of \cref{thm:arithmetic-interface}(i)--(iii)]
Part (i) is \cref{lem:input-address-laws}.

\emph{Completeness.}
Suppose that $H(E)$ holds. Take $Y=E$, $\lambda=L$ and the true
digits of $j$ and $s_j$ at each position. Choose all integer witnesses
first. As in \cite[Section~4.4, proof of Theorem~4.1(i)]{arithmetic-tables},
choose a common $\alpha$ for the finitely many instances so that
$d=1/32-\alpha^2>0$ and $|x|<3/16$ for every outer register $x$,
including the auxiliary products. Use $X=dE$, $D=dL$ and $z_c=dc$.

Choose an outer period $M_0$ clearing the denominators of all outer
frequencies. Construct the inner witnesses at this outer period as
in the same proof, and pull the tables
back to a common multiple $M$ of $M_0$ and all inner periods.
Reduction modulo each period commutes with sums and shifts. Set
unused bits to zero. The honest scalar probes for a given value
agree in every instance, since they use the same rounding rule. The local
certificates pass pointwise. The two comparisons
\cref{eq:input-carry-test,eq:input-increment-test} are exact before
rounding, and the total rounding error is at most $2\Delta$. Hence
all tests pass for every root and every parameter in the support.

\emph{Soundness.}
Suppose that each test type has rejection probability $o(1)$. By
\cref{lem:input-carries,lem:input-radix}, for a uniform $j$ the local
certificate is valid, $\lambda=L$ and all sixteen digits are correct
with probability $1-o(1)$. Indeed, the eight position digits are
uniform and each symbol digit has its own tested law, so a union bound
applies. Dividing by $d$ in this
certificate gives $J_u=\ell_u(j)$ and $S_u=\ell_u(s_j)$, so that
\[
    \Pr_{j\sim[N]_0}\bigl[C_L(Y)_j=C_L(E)_j\bigr]=1-o(1).
\]
The integer $Y=X/d$ is common to all good positions, and both $Y$
and $E$ are in the encoding range. Eventually the agreement exceeds
$1/2$. By the polynomial root bound applied to \cref{eq:input-evaluation},
$Y=E$. The certificate gives $H(Y)$, proving (iii).
\end{proof}

\section{Finite-field encoding of arithmetic tests}
\label{sec:finite-field-encoding}

By \cref{thm:arithmetic-interface}, it suffices to encode the
local predicates and the group relations of the colored permutation
models. Since these predicates are general Boolean functions rather
than parity equations, we first implement them by word tests
(as defined in \cref{subsec:prelim-linear-games}).

The idea is to associate each forbidden bit assignment with a
projection over a field of odd characteristic and require it to
annihilate a common nonzero signal. We introduce a group in which
bit queries are involutions and whose finite panel subgroups will
provide the local geometry of a code. A second tag group encodes
field-valued functions as phases, and a marker forces the signal to
be nonzero.

\begin{theorem}[Finite-field word encoding]
\label[theorem]{thm:finite-field-word-encoding}
Fix the arithmetic testing system of
\cref{thm:arithmetic-interface}.
For each input code $E$, the construction in
\cref{subsec:phase-word-tests,subsec:nonzero-signal}
gives two word test systems, according to the choice of external
multiplication tests. For either choice, the system
$\mathsf W_E=(\mathcal V_E,J,\mathcal D_E)$
has the following properties.
\begin{enumerate}[label=(\roman*)]
    \item \textbf{Finite-image completeness.}
    Suppose there are arithmetic tables with a common period
    satisfying \cref{eq:arithmetic-interface-completeness} at every
    root and every parameter in the support of each test.
    Then $\mathsf W_E$ admits an exact solution
    consisting of signed permutation matrices
    in a common orthonormal basis.

    \item \textbf{Uniform specification.}
    There exists a constant $L_0$, independent of $E$,
    such that every word in
    $\operatorname{supp}(\mathcal D_E)$ has length
    at most $L_0$.
    Every variable name has encoding length $O(\log N_E)$.
    Sampling a word from $\mathcal D_E$ uses $O(\log N_E)$ fair
    random bits and takes time polynomial in $m_E$ on every tape.

    \item \textbf{Support size.}
    With the full multiplication table,
    $|\supp(\mathcal D_E)|=O(N_E^2)$. With the sparse multiplication
    tests, $|\supp(\mathcal D_E)|=O(N_E)$.
\end{enumerate}
\end{theorem}

Part (i) supplies the honest solution needed in \cref{sec:word-to-parity},
and part (ii) supplies the bounds for the verifier. Part (iii) controls
the number of different questions. The full multiplication table already
gives logarithmic question length. To attain the sharper bound in
\cref{eq:optimal-bit-cost}, we will reduce the number of multiplication
tests. The two versions differ only in \cref{def:arithmetic-word-tests}(iv).
After correcting the external letters in
\cref{subsec:external-representation-correction,subsec:sparse-multiplication},
we use the same argument to recover the hypotheses of
\cref{thm:arithmetic-interface}(iv) in both cases.

\subsection{Encoding Boolean predicates by projections}
\label{subsec:predicate-projections}

Fix an odd prime $p$, to be chosen sufficiently large for the code
construction in the later sections. Let $W$ be a finite-dimensional
$\mathbb F_p$-vector space and let $A_1,\ldots,A_k\in\GL(W)$ be
commuting involutions. A bit $\beta_j$ corresponds to eigenvalue
$(-1)^{\beta_j}$. For $\beta\in\{0,1\}^k$, define
\begin{equation}
    \label{eq:assignment-projection}
    P_\beta:=\prod_{j=1}^k\frac{I_W+(-1)^{\beta_j}A_j}{2}.
\end{equation}

\begin{lemma}[Forbidden-pattern projections]
\label[lemma]{lem:forbidden-pattern-projections}
Let $Q:\{0,1\}^k\to\{0,1\}$ be a Boolean predicate.
Then $P_\beta$ is the projection onto the joint eigenspace
corresponding to the assignment $\beta$.
In particular, a nonzero vector $v\in W$ satisfying
\begin{equation}
    \label{eq:forbidden-pattern-constraints}
    P_\beta v=0
    \qquad\text{for all }\beta\text{ with }Q(\beta)=0
\end{equation}
has a nonzero component in a joint eigenspace
corresponding to an accepted assignment.

More generally, if several predicates on subsets of a
common family of commuting involutions admit a common
nonzero vector satisfying their forbidden-pattern
constraints, then they admit a common satisfying assignment.
\end{lemma}

\begin{proof}
The involutions are simultaneously diagonalizable since $p$ is odd.
On the joint eigenspace indexed by $\gamma$, $P_\beta$ acts as
$\mathbf 1_{\{\gamma=\beta\}}I$. Thus every nonzero joint component
of a common signal satisfying \cref{eq:forbidden-pattern-constraints}
corresponds to an accepted assignment, also for several predicates.
\end{proof}

For soundness the signal will be a function $f:X\to\mathbb F_p$.
Small weight of $P_\beta f$ alone is insufficient: we will repair $f$
into a linear code $\mathcal C\subseteq\mathbb F_p^X$ of minimum
relative distance $\delta>0$, invariant under the relevant involutions.
For $f\in\mathcal C$, also $P_\beta f\in\mathcal C$, so
\begin{equation}
    \label{eq:projection-distance-principle}
    \operatorname{wt}(P_\beta f)<\delta\quad\Longrightarrow\quad P_\beta f=0.
\end{equation}
The panel groups below are chosen to enable this code construction.

\subsection{Algebraic realization of bit functions}
\label{subsec:bit-realization}

We construct a group whose commuting involutions represent all
translated bits $c_i(xg)$ on an honest right $G$-set, and whose
finite subgroups will later support the affine code.

\paragraph{Bit tag groups.}
We use the auxiliary group of
\cite[Definition~6.3]{arithmetic-tables} with $G=K\times P$ and
coefficients reduced modulo two. For $R_2:=\mathbb F_2[G]$, define
\begin{equation}
    \label{eq:bit-tag-group}
    J_2:=
    \left\{
        \begin{pmatrix}
            1&A&Z\\
            0&S&B\\
            0&0&1
        \end{pmatrix}
        :
        \begin{array}{l}
            S\in\EL_3(R_2),\\
            A\in R_2^{1\times 3},\\
            B\in R_2^{3\times 1},\\
            Z\in R_2
        \end{array}
    \right\}.
\end{equation}
Write $z(c)$ for the matrix in $J_2$ with upper-right entry $c$
and all other entries as in the identity. Then $z(c)$ is central,
$z(c)z(c')=z(c+c')$, and $z(c)^2=1$. The $G$-action on these tags is
implemented by the automorphisms
\begin{equation}
    \label{eq:bit-tag-automorphism}
    \alpha_g\begin{pmatrix}1&A&Z\\0&S&B\\0&0&1\end{pmatrix}
    :=\begin{pmatrix}1&A&Zg^{-1}\\0&S&Bg^{-1}\\0&0&1\end{pmatrix}.
\end{equation}
The affected product entries are $B_1+S_1B_2$ and $Z_1+Z_2+A_1B_2$,
so $\alpha_g$ preserves multiplication, and
$\alpha_g\alpha_h=\alpha_{gh}$. In particular,
\begin{equation}
    \label{eq:bit-mark-translation}
    \alpha_g(z(c))=z(cg^{-1}).
\end{equation}
For the $q$ bit types take $T:=J_2^q$, with the componentwise
$G$-action, and let $z_i$ be $z(1)$ in factor $i$ and the identity
elsewhere. The translates $\alpha_g(z_i)$ are commuting central
involutions in $T$.

\paragraph{Embedding into an elementary group.}
To obtain panel subgroups and property (T), embed the bit marks
in the elementary group over a matrix group ring:
\begin{equation}
    \label{eq:elementary-action-group}
    B_p:=\mathbb F_p[T],
    \qquad
    R:=\operatorname{Mat}_2(B_p),
    \qquad
    \Phi:=\EL_3(R).
\end{equation}
The action of $G$ on $T$ extends to $B_p$, $R$, and $\Phi$ by
linearity and entrywise application. Put $\Lambda:=\Phi\rtimes G$,
so $g\phi g^{-1}=\alpha_g(\phi)$.

\begin{lemma}[Embedding of bit marks]
\label[lemma]{lem:embedding-bit-marks}
Under the natural identification of $3\times 3$ block
matrices over $\operatorname{Mat}_2(B_p)$ with
$6\times 6$ matrices over $B_p$, we have
\begin{equation}
    \label{eq:elementary-block-identification}
    \EL_3(\operatorname{Mat}_2(B_p))
    =
    \EL_6(B_p).
\end{equation}
Furthermore, for each $i\in[q]$, the element
\begin{equation}
    \label{eq:embedded-bit-mark}
    \widehat z_i:=z_iI_6
\end{equation}
is a central involution in $\Phi$.
Consequently, the elements $g\widehat z_i g^{-1}$,
for all $g\in G$ and $i\in[q]$, are pairwise
commuting involutions.
\end{lemma}

\begin{proof}[Proof sketch]
The block identification follows by decomposing elementary blocks
into scalar entries and using elementary commutators for entries
within a block. The mark $z_iI_6$ lies in $\EL_6(B_p)$ by the
usual two-coordinate elementary factorization of
$\operatorname{diag}(z_i,z_i^{-1})$, and is central of order two.
See \cref{app:bit-mark-embedding} for the details.
\end{proof}

\paragraph{Realization of translated bits.}
We now record the honest realization, including the invariant vector
from which the phase signal will be constructed.

\begin{proposition}[Finite-field realization of translated bits]
\label[proposition]{prop:finite-field-bit-realization}
Let $X$ be a finite nonempty right $G$-set, and let
$c_i:X\to\{0,1\}$, $i\in[q]$, be bit functions.

There exist a finite-dimensional vector space $W$ over
$\mathbb F_p$ and a representation
$\rho:\Lambda\to\GL(W)$ satisfying the following properties.

\begin{enumerate}[label=(\roman*)]
    \item There is a decomposition
    \[
        W=\bigoplus_{x\in X}W_x,
    \]
    where all $W_x$ have the same nonzero dimension.

    \item For every $g\in G$ and $x\in X$,
    \begin{equation}
        \label{eq:field-sampling-action}
        \rho(g)W_x=W_{xg^{-1}}.
    \end{equation}

    \item For every $i\in[q]$, $g\in G$ and $x\in X$,
    \begin{equation}
        \label{eq:field-translated-bit}
        \left.
            \rho(g\widehat z_i g^{-1})
        \right|_{W_x}
        =
        (-1)^{c_i(xg)}I_{W_x}.
    \end{equation}

    \item The restriction $\rho|_G$ factors through the permutation
    image of $G$ on $X$, and some nonzero $v\in W$ satisfies
    $\rho(g)v=v$ for every $g\in G$.
\end{enumerate}
\end{proposition}

\begin{proof}
We adapt the regular representation in
\cite[Lemma~6.8 and Appendix~A.4]{arithmetic-tables} to
$\mathbb F_p$ and keep track of a fixed vector.
Let $F_X$ be the quotient of $G$ by the kernel of its action on $X$
and let $H$ be the image of $T$ under the entrywise map to
$\mathbb F_2[F_X]$. Write $\bar g$ and $\bar t$ for the images of
$g\in G$ and $t\in T$, respectively.
For $h\in F_X$, let $d_{i,h}$ denote $z(h)$ in factor $i$ of $H$,
obtained by lifting $h$ to $G$ before reduction.
These central involutions are independent since the elements of
$F_X$ form a basis of the group ring. Thus the subgroup $D_X$ they
generate has, for each $x\in X$, a character
\[
    \chi_x:D_X\to\mathbb F_p^\times,\qquad
    \chi_x(d_{i,h})=(-1)^{c_i(xh^{-1})}.
\]
In a separate copy of $\mathbb F_p[H]$ for each $x$, let $W_{0,x}$
be the span of the vectors
\[
    v_{x,a}:=\sum_{d\in D_X}\chi_x(d)\ket{x,da},
    \qquad a\in H.
\]
Representatives of the same coset give proportional vectors, and
distinct cosets have disjoint supports. Hence each block has
dimension $[H:D_X]>0$. Left multiplication by $\bar t$
sends $v_{x,a}$ to $v_{x,\bar t a}$ by centrality of $D_X$ and
defines an action $\pi(t)$ on $W_0:=\bigoplus_xW_{0,x}$.
In particular, $\pi(z_i)$ acts on $W_{0,x}$ by $\chi_x(d_{i,1})$.

The automorphism $\alpha_g$ descends to $H$ and sends $d_{i,h}$ to
$d_{i,h\bar g^{-1}}$, so $\chi_{xg^{-1}}(\alpha_g(d))=\chi_x(d)$.
Thus $U_g\ket{x,a}:=\ket{xg^{-1},\alpha_g(a)}$ sends $v_{x,a}$ to
$v_{xg^{-1},\alpha_g(a)}$. Restricting this action to $W_0$ gives
\begin{equation}
    \label{eq:field-tag-realization}
    U_gW_{0,x}=W_{0,xg^{-1}},\quad
    \pi(z_i)|_{W_{0,x}}=(-1)^{c_i(x)}I,\quad
    U_g\pi(t)U_g^{-1}=\pi(\alpha_g(t)).
\end{equation}
Extend $\pi$ linearly to a ring homomorphism
$\theta:B_p\to\operatorname{End}_{\mathbb F_p}(W_0)$.
Using \cref{eq:elementary-block-identification}, let $\rho_\Phi$
act on $W:=W_0^{\oplus6}$ by applying $\theta$ to every matrix entry,
and set $\rho_G(g):=U_g^{\oplus6}$. The covariance identity in
\cref{eq:field-tag-realization} extends linearly to $B_p$, whence
$\rho_G(g)\rho_\Phi(\phi)\rho_G(g)^{-1}=\rho_\Phi(\alpha_g(\phi))$.
This defines $\rho$ on $\Lambda$.

Set $W_x:=W_{0,x}^{\oplus6}$. Then $\rho(g)W_x=W_{xg^{-1}}$
and $\rho(\widehat z_i)|_{W_x}=(-1)^{c_i(x)}I$; conjugating this
last identity proves \cref{eq:field-translated-bit}. The action of
$G$ factors through $F_X$. The vector $v_0:=\sum_{x\in X}v_{x,1_H}$
is nonzero and fixed by every $U_g$, so $v:=(v_0,0,\ldots,0)$ is the
required invariant vector.
\end{proof}

In particular, a forbidden-pattern projection vanishes on each
block $W_x$ where the actual tuple is accepted. We will use this
observation on the blocks over the identity external address in
\cref{subsec:finite-field-completeness}.

\subsection{Panel groups and their local structure}
\label{subsec:panel-groups}

Three finite subgroups will provide the local affine constraints.
They generate $\Phi$, and the regular actions of their pair subgroups
supply the mixed Heisenberg stars used in the code construction.

\paragraph{Panel groups.}
Recall from \cref{eq:elementary-action-group} that
$R=\operatorname{Mat}_2(\mathbb F_p[T])$ and
$\Phi=\EL_3(R)$.

Fix a finite symmetric generating set
$\mathcal S_T\subseteq T\setminus\{1_T\}$ of $T$,
which exists by the argument of
\cite[Fact~6.4]{arithmetic-tables} applied to $G=K\times P$,
followed by reduction modulo two and taking $q$ copies.
Let $e_{ab}$, $a,b\in[2]$, denote the matrix units in $R$.
Define
\begin{equation}
    \label{eq:panel-coefficient-space}
    V:=
    \Span_{\mathbb F_p}
    \bigl(
        \{e_{ab}:a,b\in[2]\}
        \cup
        \{t e_{11}:t\in\mathcal S_T\}
    \bigr).
\end{equation}
The space $V$ contains $1_R$, and it generates $R$ as an algebra:
products of $te_{11}$ generate the $(1,1)$-entry and matrix units
move these entries to all positions. Its displayed generators are
linearly independent, so $m:=\dim_{\mathbb F_p}V=4+|\mathcal S_T|$
is independent of $p$.

\begin{definition}[Panel groups]
\label[definition]{def:panel-groups}
Define three subgroups of $\Phi$ by
\begin{equation}
    \label{eq:panel-groups}
    \begin{aligned}
        H_1&:=\{u_{12}(x):x\in V\},\\
        H_2&:=\{u_{23}(y):y\in\mathbb F_p\},\\
        H_3&:=\{u_{31}(y):y\in\mathbb F_p\},
    \end{aligned}
\end{equation}
where scalars in $\mathbb F_p$ are identified with
their multiples of $1_R$.

For $1\leq i<j\leq3$, define the pair subgroup
$L_{ij}:=\langle H_i,H_j\rangle$, and write
$L_{ji}:=L_{ij}$.
\end{definition}

By the additive identity
$u_{ab}(c)u_{ab}(c')=u_{ab}(c+c')$,
the groups $H_1,H_2,H_3$ are isomorphic to the
additive groups of $V,\mathbb F_p,\mathbb F_p$,
respectively.

\paragraph{Local group structure.}
The interaction between two panel groups is described
by the following class-two nilpotent group.

\begin{definition}[Mixed Heisenberg group]
\label[definition]{def:mixed-heisenberg-group}
For a finite-dimensional $\mathbb F_p$-vector space $U$,
define
\[
    \mathsf H(U):=U\times\mathbb F_p\times U
\]
with multiplication
\begin{equation}
    \label{eq:heisenberg-multiplication}
    (x,y,z)(x',y',z')
    :=
    (x+x',y+y',z+z'+y'x).
\end{equation}
Its two distinguished subgroups are
\[
    \mathsf A(U):=\{(x,0,0):x\in U\},
    \qquad
    \mathsf B(U):=\{(0,y,0):y\in\mathbb F_p\}.
\]
\end{definition}

\begin{proposition}[Structure of the panel groups]
\label[proposition]{prop:panel-group-structure}
Let $H_1,H_2,H_3$ and $L_{ij}$ be as in
\cref{def:panel-groups}.
Then the following statements hold.

\begin{enumerate}[label=(\roman*)]
    \item \textbf{Generation.}
    \begin{equation}
        \label{eq:panel-generation}
        \Phi=\langle H_1,H_2,H_3\rangle.
    \end{equation}

    \item \textbf{Local structure.}
    There are group isomorphisms
    \begin{equation}
        \label{eq:heisenberg-isomorphisms}
        \begin{aligned}
            \iota_{12}:\mathsf H(V)&\to L_{12},\\
            \iota_{13}:\mathsf H(V)&\to L_{13},\\
            \iota_{23}:\mathsf H(\mathbb F_p)&\to L_{23},
        \end{aligned}
    \end{equation}
    given by
    \begin{align}
        \iota_{12}(x,y,z)
        &:=I_3+xE_{12}+yE_{23}+zE_{13},
        \label{eq:heisenberg-12}\\
        \iota_{13}(x,y,z)
        &:=I_3+xE_{12}+yE_{31}+(yx-z)E_{32},
        \label{eq:heisenberg-13}\\
        \iota_{23}(x,y,z)
        &:=I_3+xE_{23}+yE_{31}+zE_{21}.
        \label{eq:heisenberg-23}
    \end{align}
    For each pair $(i,j)$, the isomorphism $\iota_{ij}$
    maps $\mathsf A$ and $\mathsf B$ onto $H_i$ and $H_j$,
    respectively.
    Moreover,
    \begin{equation}
        \label{eq:pair-subgroup-intersections}
        L_{ij}\cap L_{ik}=H_i
        \qquad
        \text{for distinct }i,j,k\in[3].
    \end{equation}

    \item \textbf{Property (T) and a finitely presented cover.}
    The group $\Phi$ has property (T).
    Let
    \[
        \mathcal S_\Phi:=
        \bigcup_{i=1}^3(H_i\setminus\{1_\Phi\}).
    \]
    There exists a finite set $\mathcal R_\Phi$ of word
    relations on $\mathcal S_\Phi$, valid in $\Phi$,
    such that
    \begin{equation}
        \label{eq:panel-kazhdan-cover}
        \widehat\Phi:=
        \langle\mathcal S_\Phi\mid\mathcal R_\Phi\rangle
    \end{equation}
    has property (T) and admits the canonical surjection
    $\widehat\Phi\twoheadrightarrow\Phi$.

    \item \textbf{Finite quotient.}
    There exists a finite group $Q$ and a surjective
    homomorphism
    \[
        \pi_Q:\Phi\to Q
    \]
    such that $\pi_Q|_{L_{ij}}$ is injective for every
    $1\leq i<j\leq3$.
\end{enumerate}
\end{proposition}

\begin{proof}[Proof sketch]
Scalar elementary matrices and their conjugates move the entries of
$V$ to every off-diagonal position, and the commutator identity in
\cref{eq:panel-root-commutator} generates the entire ring. The local
isomorphisms follow by matrix multiplication. Property (T) follows
from \cite[Theorem~1.1]{ershov2010property}. For the cover we use
the argument of \cite[Appendix~A.1.5]{arithmetic-tables}.
Finally, residual finiteness passes
from $G$ to the tag groups and then to $\Phi$ via finite group rings;
a finite quotient can therefore separate every nonidentity element
of the three finite pair groups. Details appear in
\cref{app:panel-group-structure}.
\end{proof}

\paragraph{Panel coordinates.}
By \cref{eq:heisenberg-multiplication}, right multiplication by
$(a,0,0)$ changes only $x$ by $a$, and multiplication by $(0,t,0)$
changes $(y,z)$ to $(y+t,z+tx)$. Thus the two systems of panels in
$\mathsf H(U)$ are
\begin{equation}
    \label{eq:heisenberg-panels}
    R_{y,z}:=\{(x,y,z):x\in U\},\qquad
    L_{x,u}:=\{(x,y,u+yx):y\in\mathbb F_p\},
\end{equation}
where $y\in\mathbb F_p$ and $x,z,u\in U$. These are the row and
skew-line panels of the mixed Heisenberg star. By inversion the same
coordinates apply to the left regular actions of the pair groups.

\paragraph{Finite structural relations.}
The concrete group $\Phi$ supplies the honest local structure, while
$\widehat\Phi$ supplies a finite relation set with property (T).
To retain the local multiplication tables in soundness, we augment
that relation set as follows.
For every element $a\in\bigcup_{i<j}L_{ij}$,
choose a word $w_a$ over $\mathcal S_\Phi$ and its
formal inverses representing $a$ in $\Phi$.
Choose the empty word for the identity and the
corresponding single-letter word for each panel
generator.
Enlarge $\mathcal R_\Phi$ by the relations
\begin{equation}
    \label{eq:pair-multiplication-relations}
    w_a w_b=w_{ab},
    \qquad
    a,b\in L_{ij},\quad 1\leq i<j\leq3.
\end{equation}
All these relations are valid in $\Phi$.
Adding them preserves both property (T) of the
cover and its surjection onto $\Phi$.

Fix also words for the marks $\widehat z_i$ and the elements
$\alpha_g(s)$, for $s\in\mathcal S_\Phi$ and the generators $g$ of $G$
and their inverses. All these data are independent of $E$ once $p$
is fixed.

\subsection{Phase words and the word test system}
\label{subsec:phase-word-tests}

To implement linear equations on the signal, we represent its values
by $p$-th roots of unity and encode translations by conjugation.

\paragraph{Encoding field-valued functions by phases.}
Let $X$ be a finite left $\Lambda$-set and let
$f:X\to\mathbb F_p$.
Write $\zeta_p:=\exp(2\pi\mathrm{i}/p)$ and define
\[
    Y_f\ket{x}:=\zeta_p^{f(x)}\ket{x},
    \qquad
    U_g\ket{x}:=\ket{gx},
\]
where exponents in $\mathbb F_p$ are interpreted
modulo $p$.
For $g\in\Lambda$, define the translation operator
$T_g$ on $\mathbb F_p^X$ by
$(T_gf)(x):=f(g^{-1}x)$.
Then $T_gT_h=T_{gh}$ and
\begin{equation}
    \label{eq:phase-translation}
    U_gY_fU_g^*=Y_{T_gf}.
\end{equation}
Since $Y_{f+f'}=Y_fY_{f'}$ and $Y_{cf}=Y_f^c$,
for any $A=\sum_{j=1}^m d_jg_j\in\mathbb F_p[\Lambda]$
we have
\begin{equation}
    \label{eq:phase-linear-constraint}
    \prod_{j=1}^m U_{g_j}Y_f^{d_j}U_{g_j}^*
    =Y_{Af},
    \qquad
    Af:=\sum_{j=1}^m d_jT_{g_j}f.
\end{equation}
Thus the linear constraint $Af=0$ is equivalent
to the word equation on the left-hand side of
\cref{eq:phase-linear-constraint} evaluating to
the identity.

\paragraph{The phase tag group.}
To recover such a diagonal phase operator from
an arbitrary unitary assignment, we use another
instance of the tag group construction.

Let $\mathcal S_G:=\mathcal S\sqcup\mathcal S_P$,
where $\mathcal S_P$ is a fixed finite generating
set of $P$, and let
$\mathcal S_\Lambda:=\mathcal S_\Phi\sqcup\mathcal S_G$.
Write $\mathcal F$ for the free group on
$\mathcal S_\Lambda$, with its canonical surjection
onto $\Lambda$.

Define $J_{\mathrm{ph}}$ by the block matrix construction
in \cref{eq:bit-tag-group}, with coefficient ring
$\mathbb Z[\mathcal F]$ instead of $\mathbb F_2[G]$.
Its distinguished central element is $y:=z(1)$.
The action $\alpha$ of $\mathcal F$ on $J_{\mathrm{ph}}$
is defined as in \cref{eq:bit-tag-automorphism}.

The proof of \cite[Lemma~6.5(ii)--(iii)]{arithmetic-tables}
applies to $J_{\mathrm{ph}}$. Indeed, $\mathbb Z[\mathcal F]$ is a
finitely generated unital ring with decidable equality by free
reduction. The property (T) argument in
\cite[Appendix~A.1.4]{arithmetic-tables} uses only finite generation
of the unital coefficient ring. For the row module one applies the
two-coordinate argument over the opposite ring. The construction
of the cover in
\cite[Appendix~A.1.5]{arithmetic-tables} uses the decidable word
problem for its matrix group. Thus we may fix a finite
generating set $\mathcal S_{\mathrm{ph}}$ and a finite
relation set $\mathcal R_{\mathrm{ph}}$, valid in
$J_{\mathrm{ph}}$, such that
\[
    \widehat J_{\mathrm{ph}}
    :=
    \langle\mathcal S_{\mathrm{ph}}
    \mid\mathcal R_{\mathrm{ph}}\rangle
\]
has property (T).
We fix word representatives for $y$ and for
$\alpha_g(t)$, where $g\in\mathcal S_\Lambda^{\pm1}$
and $t\in\mathcal S_{\mathrm{ph}}$.

\begin{proposition}[Realization of field-valued functions]
\label[proposition]{prop:phase-realization}
Let $X$ be a finite nonempty left $\Lambda$-set and
$f:X\to\mathbb F_p$.
There exists a finite-image unitary representation
$\pi$ of $J_{\mathrm{ph}}\rtimes\mathcal F$,
whose restriction to $\mathcal F$ factors through
the permutation image of $\Lambda$ on $X$, with an equal-dimensional
block decomposition
$\mathcal H=\bigoplus_{x\in X}\mathcal H_x$ satisfying
\begin{equation}
    \label{eq:phase-block-realization}
    \pi(g)\mathcal H_x=\mathcal H_{gx},
    \qquad
    \pi(y)|_{\mathcal H_x}
    =\zeta_p^{f(x)}I_{\mathcal H_x}.
\end{equation}
Consequently, for any
$A=\sum_{j=1}^m d_jg_j\in\mathbb F_p[\Lambda]$,
\begin{equation}
    \label{eq:phase-word-realization}
    \prod_{j=1}^m
    \pi(g_j)\pi(y)^{d_j}\pi(g_j)^*
    =I
    \quad\Longleftrightarrow\quad Af=0.
\end{equation}
Moreover, $\pi(y)$ has order $p$ whenever
$f\not\equiv0$.
\end{proposition}

\begin{proof}
Let $F_X$ be the permutation image of $\Lambda$ on $X$, and
$B_X:=\mathbb F_p[F_X]$. Reduce $\mathbb Z[\mathcal F]$ to $B_X$.
For $x\in X$ define $\lambda_x:B_X\to\mathbb F_p$ linearly by
$\lambda_x(h):=f(hx)$, so
$\lambda_{g^{-1}x}(c)=\lambda_x(cg^{-1})$.
On the basis indexed by $(x,u)\in X\times B_X^{1\times3}$,
assign to a reduced tag $j=(A,S,B,Z)$ the operator
\[
    R_j\ket{x,u}:=\zeta_p^{-\lambda_x(Z+uB)}\ket{x,A+uS}.
\]
Matrix multiplication gives $R_{jj'}=R_{j'}R_j$. Put
$\pi(j):=R_{j^{-1}}$ and $\pi(g)\ket{x,u}:=\ket{gx,u}$.
The identity for $\lambda_x$ gives
$\pi(g)R_j\pi(g)^*=R_{\alpha_g(j)}$, proving the semidirect product
relations. All matrices are monomial over the $p$-th roots of unity,
so their image is finite. For each $x$, the span of the $\ket{x,u}$
is the block $\mathcal H_x$, and $\pi(y)$ acts there by
$\zeta_p^{f(x)}$. This gives \cref{eq:phase-block-realization,eq:phase-word-realization}
by \cref{eq:phase-linear-constraint}, and $\pi(y)$ has order $p$
when $f\not\equiv0$.
\end{proof}

\begin{definition}[Phase word]
\label[definition]{def:phase-word}
For an ordered list
$\mathsf A=((d_1,w_1),\ldots,(d_m,w_m))$,
where $d_j\in\mathbb F_p$ and $w_j$ are words
in outer variables and their inverses, define
\begin{equation}
    \label{eq:phase-word}
    \mathsf W_y(\mathsf A)
    :=
    \prod_{j=1}^m w_jy^{[d_j]_p}w_j^{-1},
\end{equation}
where $[d_j]_p\in\{0,\ldots,p-1\}$ represents $d_j$.
For a polynomial expression $A$ in outer words,
write $\mathsf W_y(A)$ for the phase word obtained
by expanding $A$ in a fixed order.
\end{definition}

We do not simplify the expansion using group relations:
in an arbitrary unitary assignment, the conjugated
phase variables need not commute.

\paragraph{The word test system.}
Let $\mathcal R_G$ consist of the fixed presentation
relations of $K$ and $P$ and their mutual commutation
relations. In particular, we include every relator of
$\mathcal R_K$ as required by \cref{rem:arithmetic-finite-relations}.
Write $w_{g,s}$ for the chosen representative of
$\alpha_g(s)$ in the corresponding concrete group.

\begin{definition}[Arithmetic word tests]
\label[definition]{def:arithmetic-word-tests}
For an input code $E$, define the base set of unitary
variable names
\[
    \mathcal V_E^{(0)}:=
    \mathcal S_G\sqcup\mathcal S_\Phi
    \sqcup\mathcal S_{\mathrm{ph}}
    \sqcup\{u_h:h\in F_E\setminus\{1_{F_E}\}\},
\]
with $u_{1_{F_E}}$ denoting the empty word. The outer letters are
the generators in $\mathcal S_\Lambda$ and the letters $u_h$.
Each nonidentity external element has its own letter, which keeps
the tested words bounded in length.

The base word tests consist of the following families
of equations. An equation $w=w'$ is tested by the
word $w(w')^{-1}$, which is required to evaluate to
the identity.

\begin{enumerate}[label=(\roman*)]
    \item \textbf{Structural relations.}
    All relations in $\mathcal R_G$,
    $\mathcal R_\Phi$ and $\mathcal R_{\mathrm{ph}}$,
    together with
    \begin{equation}
        \label{eq:word-structural-relations}
        \begin{aligned}
            \widehat z_i^2&=1,
            &[\widehat z_i,s]&=1
                &&(i\in[q],\ s\in\mathcal S_\Phi),\\
            y^p&=1,
            &[y,t]&=1
                &&(t\in\mathcal S_{\mathrm{ph}}).
        \end{aligned}
    \end{equation}

    \item \textbf{Normalization relations.}
    \begin{equation}
        \label{eq:word-normalization-relations}
        \begin{aligned}
            gsg^{-1}&=w_{g,s},
            &&g\in\mathcal S_G^{\pm1},\
              s\in\mathcal S_\Phi,\\
            gtg^{-1}&=w_{g,t},
            &&g\in\mathcal S_\Lambda^{\pm1},\
              t\in\mathcal S_{\mathrm{ph}}.
        \end{aligned}
    \end{equation}

    \item \textbf{Chart invariance.}
    \begin{equation}
        \label{eq:word-chart-invariance}
        \begin{aligned}
            w\widehat z_iw^{-1}&=\widehat z_i,
            &&i\in[q],\ w\in\mathcal W_i,\\
            g\widehat z_ig^{-1}&=\widehat z_i,
            &&i\notin J_{\mathrm{ext}},\
              g\in\mathcal S_P.
        \end{aligned}
    \end{equation}

    \item \textbf{External multiplication and anchors.}
    Test
    \begin{equation}
        \label{eq:word-external-anchors}
        g=u_{\bar g},
        \qquad g\in\mathcal S_P,
    \end{equation}
    where $\bar g$ denotes reduction modulo $2L_E$.
    For each query position $j$ in each test type $t$, apply
    $\phi_E$ to the list of \cref{thm:arithmetic-interface}(i).
    Write $h_1,\ldots,h_{N_E}$ for the resulting address list in
    $F_E$. A uniform entry has the law of $\phi_E(\ell)$ for
    $\ell\sim\mu_{E,t,j}$. Repetitions retain their multiplicities.
    We use one of the following two families of products.

    \smallskip
    \noindent\emph{Full multiplication table.}
    Test
    \begin{equation}
        \label{eq:word-external-multiplication}
        u_hu_k=u_{hk},
    \end{equation}
    with $k$ uniform in $F_E$ and $h$ independent of $k$.
    Use a separate branch for the uniform law of $h$ on $F_E$,
    the law of a uniform entry of each address list, and the
    point mass at $\bar g$ for each $g\in\mathcal S_P$.

    \smallskip
    \noindent\emph{Sparse multiplication tests.}
    For each $g\in\mathcal S_P$, choose $k$ uniformly in $F_E$ and test
    \begin{equation}
        \label{eq:sparse-generator}
        u_{\bar g}u_k=u_{\bar g k}.
    \end{equation}
    For each address list, fix $k_1,\ldots,k_{N_E}\in F_E$ such
    that the $k_i$ are pairwise distinct and the $h_i k_i$ are
    pairwise distinct. Choose $i$ uniformly in $[N_E]$ and test
    \begin{equation}
        \label{eq:sparse-list}
        u_{h_i}u_{k_i}=u_{h_i k_i}.
    \end{equation}
    At step $i$ it suffices to avoid the set
    \[
        \{k_j:j<i\}\ \cup\ \{h_i^{-1}h_jk_j:j<i\}.
    \]
    Its size is at most $2(i-1)<|F_E|$ by \cref{lem:address-group}.
    We take the first available element in the fixed enumeration.

    \item \textbf{Signal invariance.}
    Require invariance under the internal generators:
    \begin{equation}
        \label{eq:word-signal-invariance}
        gyg^{-1}=y,
        \qquad g\in\mathcal S_K.
    \end{equation}
    We impose this only for the internal generators, since the external
    letters select the tables.

    \item \textbf{Panel affineness.}
    \begin{equation}
        \label{eq:panel-affine-word}
        \mathsf W_y(hh'-h-h'+1)=1,
        \qquad i\in[3],\ h,h'\in H_i.
    \end{equation}

    \item \textbf{Arithmetic predicates.}
    For each $t\in\mathcal T$, sample
    $\xi\sim\nu_{E,t}$ and, independently,
    $\beta\sim\operatorname{Unif}(\{0,1\}^{k_t})$.
    For the queries $(i_j,\ell_j,b_j)$ specified
    by $\xi$, define
    \begin{equation}
        \label{eq:queried-bit-words}
        a_j:=
        w(b_j)u_{\phi_E(\ell_j)}\widehat z_{i_j}
        u_{\phi_E(\ell_j)}^{-1}w(b_j)^{-1}.
    \end{equation}
    If $Q_{E,t,\xi}(\beta)=0$, test
    \begin{equation}
        \label{eq:forbidden-pattern-word}
        \mathsf W_y\left(
            \prod_{j=1}^{k_t}
            \frac{1+(-1)^{\beta_j}a_j}{2}
        \right)=1.
    \end{equation}
    Otherwise, test the empty word.
\end{enumerate}

To specify a distribution on these tests, form a fixed
list of branches: one for each equation in the fixed
finite lists, one for each external multiplication law,
and one for each arithmetic test type. Pad this list to
a power of two by repeating entries, and sample a branch
uniformly using fair random bits. All samples within a
branch are taken as specified above. For each uniform draw from
$F_E$, draw a $\lceil\log |F_E|\rceil$-bit index into its enumeration.
If a required index is out of range, use the empty word for the entire
test. Conditional on success, each such draw is uniform, and the
probability of success for each draw is at least $1/2$.
We denote the resulting distribution on words over
$\mathcal V_E^{(0)}$ and their inverses by
$\mathcal D_E^{(0)}$.
\end{definition}

\paragraph{Why one product per list entry suffices.}
The generators in \cref{eq:sparse-generator} will be used to obtain
a representation of $F_E$. To compare this representation with the
matrix at a particular address, the distribution of that address
matters. For example, a list may consist of $N_E$ copies of one
element. In \cref{eq:sparse-list}, the right factor and the product
each have point masses at most $1/N_E=168/|F_E|$, even for such a
list. This allows us to use uniform averages at these two positions
to control the error at the left factor. We prove the estimate in
\cref{subsec:sparse-multiplication}.

\paragraph{Interpretation of the phase word tests.}
By \cref{eq:phase-linear-constraint}, the panel equations impose
\begin{equation}
    \label{eq:panel-affine-constraint}
    (T_h-I)(T_{h'}-I)f=0.
\end{equation}
On a free panel orbit this is the vanishing of all second differences:
$f(x+a+b)-f(x+a)-f(x+b)+f(x)=0$. Taking $x=0$ shows that
$f-f(0)$ is additive, hence $\mathbb F_p$-linear. Similarly,
\cref{eq:forbidden-pattern-word} requires
$\bigl(\prod_{j=1}^{k_t}\frac{I+(-1)^{\beta_j}T_{a_j}}{2}\bigr)f=0$
for each forbidden assignment.

\subsection{Enforcing a nonzero signal}
\label{subsec:nonzero-signal}

The phase tests above all hold when $y=1$, which corresponds to $f=0$.
We attach a fixed marker group to force $y$ away from the identity
without sacrificing honest completeness.

\begin{definition}[Marker relations]
\label[definition]{def:marker-relations}
Let $\mathsf M:=\SL_2(\mathbb F_p)$ and distinguish
the elements
\[
    c:=\begin{pmatrix}1&1\\0&1\end{pmatrix},
    \qquad j:=-I_2.
\]
For each $a\in\mathsf M\setminus\{1_{\mathsf M},c,j\}$,
introduce a fresh variable name $m_a$, and introduce a
fresh reflection variable $J$. For the remaining elements,
use the word identifications
\[
    m_{1_{\mathsf M}}:=1,\qquad
    m_c:=y,\qquad m_j:=J.
\]
Here $1$ denotes the empty word and $y$ is the fixed
phase word.

The marker relations consist of the multiplication table
\begin{equation}
    \label{eq:marker-multiplication}
    m_am_b=m_{ab},
    \qquad a,b\in\mathsf M.
\end{equation}
In addition, we impose the pinning condition $U_J=-I$.
\end{definition}

\begin{proposition}[Nonzero signal enforcement]
\label[proposition]{prop:nonzero-signal}
The marker relations have the following properties.

\begin{enumerate}[label=(\roman*)]
    \item \textbf{Completeness.}
    Let $\Gamma$ be a finite group and let $y_0\in\Gamma$
    have order $p$.
    There exist unitary representations
    $\pi:\Gamma\to\mathcal U(\mathcal H)$ and
    $\rho:\mathsf M\to\mathcal U(\mathcal H)$
    on a common nonzero finite-dimensional Hilbert space
    $\mathcal H$, satisfying
    \begin{equation}
        \label{eq:marker-completeness}
        \pi(y_0)=\rho(c),
        \qquad
        \rho(j)=-I_{\mathcal H}.
    \end{equation}
    Moreover, both representations consist of signed
    permutation matrices in a common orthonormal basis.

    \item \textbf{Soundness.}
    Let $(\mathsf U_n)_{n\geq1}$ be a sequence of unitary
    assignments satisfying
    \[
        \|U_{m_a,n}U_{m_b,n}-U_{m_{ab},n}\|_2=o(1),
        \qquad a,b\in\mathsf M,
    \]
    and $\|U_{J,n}+I\|_2=o(1)$.
    Then
    \begin{equation}
        \label{eq:nonzero-phase-bound}
        \liminf_{n\to\infty}\|U_{y,n}-I\|_2
        \geq\frac13.
    \end{equation}
    In particular, if $f_n:X_n\to\mathbb F_p$ satisfies
    $\|U_{y,n}-Y_{f_n}\|_2=o(1)$, then
    \begin{equation}
        \label{eq:nonzero-signal-density}
        \liminf_{n\to\infty}\operatorname{wt}(f_n)
        \geq\frac1{36}.
    \end{equation}
\end{enumerate}
\end{proposition}

\begin{proof}
\noindent\textbf{(i) Completeness.}
Identify $\langle y_0,j'\rangle\leq\Gamma\times C_2$ with
$\langle c,j\rangle\leq\mathsf M$, both isomorphic to $C_p\times C_2$,
where $j'$ generates the second factor. Matching copies of their
regular actions yields a common finite group image with the identified
central involution $j=j'$. Its regular representation on the negative
central eigenspace is a signed permutation representation. This gives
\cref{eq:marker-completeness}; see \cref{app:marker-completeness}.

\medskip
\noindent\textbf{(ii) Soundness.}
In $\mathsf M$, define
\[
    d:=\begin{pmatrix}1&0\\-1&1\end{pmatrix},
    \qquad
    s:=cdc=\begin{pmatrix}0&1\\-1&0\end{pmatrix}.
\]
Direct multiplication gives $d=scs^{-1}$ and $j=s^2$.
Since the multiplication table is satisfied with
vanishing error, these identities imply
\[
    \|U_{m_d,n}-U_{m_s,n}U_{y,n}U_{m_s,n}^*\|_2=o(1),
    \qquad
    \|U_{J,n}-(U_{y,n}U_{m_d,n}U_{y,n})^2\|_2=o(1).
\]
By unitary invariance of the normalized Hilbert--Schmidt
norm,
$\|U_{m_d,n}-I\|_2\leq\|U_{y,n}-I\|_2+o(1)$.
Consequently, telescoping gives
\[
    2-o(1)
    \leq\|U_{J,n}-I\|_2
    \leq6\|U_{y,n}-I\|_2+o(1),
\]
which proves \cref{eq:nonzero-phase-bound}.

Finally, by the definition of the phase operator,
\[
    \|Y_{f_n}-I\|_2^2
    =
    \E_{x\sim X_n}|\zeta_p^{f_n(x)}-1|^2
    \leq4\operatorname{wt}(f_n).
\]
Combining this with \cref{eq:nonzero-phase-bound}
and $\|U_{y,n}-Y_{f_n}\|_2=o(1)$ proves
\cref{eq:nonzero-signal-density}.
\end{proof}

\paragraph{The complete word test system.}
Let $\mathcal D_{\mathrm{mark}}$ be the distribution
obtained by padding the fixed list of words
$m_am_bm_{ab}^{-1}$, $a,b\in\mathsf M$, to a power of two
by repeating entries and sampling uniformly from the list.
Define
\begin{equation}
    \label{eq:complete-word-test-system}
    \begin{aligned}
        \mathcal V_E
        &:=\mathcal V_E^{(0)}\sqcup\{J\}
        \sqcup\{m_a:a\in\mathsf M\setminus\{1_{\mathsf M},c,j\}\},\\
        \mathcal D_E
        &:=\tfrac12\mathcal D_E^{(0)}
        +\tfrac12\mathcal D_{\mathrm{mark}},\\
        \mathsf W_E&:=(\mathcal V_E,J,\mathcal D_E).
    \end{aligned}
\end{equation}
The pinning condition $U_J=-I$ is included through
\cref{eq:word-system-residual}, rather than through
$\mathcal D_E$.
Every fixed word relation and every input-dependent
sampling law thus receives positive weight independent
of $E$ (conditional on successful external draws).

\subsection{Completeness and uniform specification}
\label{subsec:finite-field-completeness}

\begin{proof}[Proof of \cref{thm:finite-field-word-encoding}]
\noindent\textbf{(i) Completeness.}
Let $M$ be the common period of the tables and let $K_M$ be the
image of $K$ modulo $M$. Give $X=K_M\times F_E$ the right $G$-action
by multiplication in the two quotients. For $x\in K_M$ and
$\ell\in I_{i,E}$, put
\[
    c_i(x,\phi_E(\ell)):=f_{i,\ell}(v_i(Z(x))).
\]
For an unindexed type use the same value at every external coordinate.
For an indexed type put zero at unused coordinates.
The identity $Z(xk)=Z(x)+Z(k)+A(x)B(k)$ shows that $K_i$ preserves
$c_i$. The element $d(b)$ adds $b$ to $Z(x)$. Consequently
\begin{equation}
    \label{eq:identity-address-query}
    c_i\bigl((x,1_{F_E})\cdot(d(b),\phi_E(\ell))\bigr)
    = f_{i,\ell}\bigl(v_i(Z(x)+b)\bigr).
\end{equation}
Thus each predicate accepts when the queries start at $(x,1_{F_E})$.
At a different external coordinate the same group elements may
select different tables.

Use the representation $\rho:\Lambda\to\GL(W)$ constructed in the
proof of \cref{prop:finite-field-bit-realization} and its nonzero
$G$-invariant vector
$v_{\mathrm{all}}$. Decompose it according to the external coordinate,
\[
    v_{\mathrm{all}}=\sum_{h\in F_E}v_h,\qquad
    v_h\in\bigoplus_{x\in K_M}W_{(x,h)}.
\]
Each $v_h$ is fixed by $K$, and $\rho(g)v_h=v_{h\bar g^{-1}}$ for
$g\in P$, since $\rho(g)$ permutes the blocks by right multiplication
by $g^{-1}$. The map $P\to F_E$ is surjective, so all $v_h$ are
nonzero. Take $v:=v_{1_{F_E}}$.

On the dual space
$W^*:=\operatorname{Hom}_{\mathbb F_p}(W,\mathbb F_p)$ use the left action
$(g\lambda)(w)=\lambda(\rho(g)^{-1}w)$ and the nonzero function
$f(\lambda):=\lambda(v)$. Then $(T_gf)(\lambda)=\lambda(\rho(g)v)$,
so for every $A\in\mathbb F_p[\Lambda]$,
\begin{equation}
    \label{eq:evaluation-signal-identity}
    (Af)(\lambda)=\lambda(\rho(A)v).
\end{equation}
Here $\rho$ is extended linearly to the group algebra.

The three field constraints follow directly. First, $\rho(g)v=v$
for $g\in K$, so $T_gf=f$. Second, for $h,h'\in H_i$,
$\rho(h)-I$ and $\rho(h')-I$ have their only potentially nonzero
blocks in the same off-diagonal position; therefore
\[
    (\rho(h)-I)(\rho(h')-I)=0,
    \qquad (T_h-I)(T_{h'}-I)f=0.
\]
Third, for any forbidden assignment $\beta$ of a sampled predicate,
let $A_\beta=\prod_j\frac{1+(-1)^{\beta_j}a_j}{2}$ with the words from
\cref{eq:queried-bit-words}. Since $\rho|_P$ factors through $F_E$,
interpret the external letters via this quotient. If $\gamma_j(x)$
is the actual bit in \cref{eq:identity-address-query} for query $j$,
then \cref{eq:field-translated-bit} gives
\[
    \rho(A_\beta)|_{W_{(x,1_{F_E})}}
    =\prod_j\frac{1+(-1)^{\beta_j+\gamma_j(x)}}2\,I_{W_{(x,1_{F_E})}}=0,
\]
since the actual tuple is accepted and differs from $\beta$.
Hence $\rho(A_\beta)v=0$, since $v$ is supported on these blocks.
By \cref{eq:evaluation-signal-identity}, $A_\beta f=0$.
Moreover, evaluation at a nonzero vector is a surjective linear map to
$\mathbb F_p$, so $\operatorname{wt}(f)=1-1/p$.

Apply \cref{prop:phase-realization} to $W^*$ and $f$, obtaining the
finite-image representation $\pi$. The structural and normalization
relations hold by construction, and the chart invariance relations
hold since the corresponding bit matrices agree on every block $W_{(x,h)}$.
The outer $P$-action factors through $F_E$: the action on $W$ does so
by \cref{prop:finite-field-bit-realization}, and this property is
preserved on $W^*$ and in the phase realization. Thus for $h\in F_E$
we can set $U_{u_h}=\pi(g)$ for any lift $g\in P$ of $h$. These
unitaries satisfy both external multiplication and anchor relations.
By \cref{eq:phase-word-realization}, the three field constraints
verified above imply all signal, panel and forbidden-pattern word tests.
Finally $\pi(y)$ has order $p$ since $f\ne0$. Applying
\cref{prop:nonzero-signal}(i) to the finite image preserves all
previous word relations, realizes the marker table, and pins
$U_J=-I$, in a common signed permutation basis.

\medskip
\noindent\textbf{(ii) Uniform specification.}
All fixed relation lists are independent of $E$, and a native
external variable has nine entries modulo $2L_E$, hence encoding length
$O(\log N_E)$. Each predicate has bounded arity $k$, its mask has at
most $2^k$ terms, and phase exponents are at most $p-1$. Thus the word
length is bounded by a fixed $L_0$. Group operations, arithmetic test
sampling and predicate evaluation, and word compilation take polynomial
time in $\log(E+1)$.

By \cref{lem:address-group}, enumerating $F_E$ and choosing the
right factors for \cref{eq:sparse-list} take polynomial time in $m_E$.
Each branch uses at most two independent uniform group draws, so its
conditional law on success is retained with probability at least $1/4$.
Each address list has length $N_E$, and sampling an arithmetic test uses
$O(\log N_E)$ fair bits by \cref{thm:arithmetic-interface}(i).
The fixed branch lists and the mixture in
\cref{eq:complete-word-test-system} use only constantly many
additional fair bits.

\medskip
\noindent\textbf{(iii) Support size.}
Outside the external multiplication tests the only input-dependent
words come from anchors and arithmetic predicates. There are a fixed
number of anchors. By \cref{thm:arithmetic-interface}(i) there are
$O(N_E)$ query lists with predicates, each giving at most $2^{k_t}$
words, including the possible empty word.
The full multiplication table contributes at most $|F_E|^2$ words.
In the sparse version, \cref{eq:sparse-generator} contributes at most
$|\mathcal S_P||F_E|$ words and \cref{eq:sparse-list} contributes at
most $N_E$ words per list. The number of lists is fixed and
$|F_E|=168N_E$, which gives both bounds.
\end{proof}

\section{From word tests to parity rows}
\label{sec:word-to-parity}

In \cref{sec:finite-field-encoding}, we encoded the arithmetic tests as
bounded-length word equations in unitary variables, together with a
pinning condition on a distinguished reflection.
We now convert these word tests into a binary linear
constraint--variable game.

The difficulty is that a word equation may involve noncommuting
unitaries, whereas an operator solution of a parity row requires its
variables to be commuting reflections. The auxiliary variables that
bridge this gap must preserve exact solutions and, conversely, allow us
to recover approximate solutions of the word tests from arbitrary
finite-dimensional quantum strategies for the resulting game.

\begin{theorem}[Reduction from word tests to parity games]
\label[theorem]{thm:word-to-parity}
Let $(\mathsf W_E)_{E\geq1}$ be a family of word test
systems satisfying the uniform specification conditions
of \cref{thm:finite-field-word-encoding}(ii), and let
$L_0$ be their common word length bound.

There exists a family of binary linear
constraint--variable games $(\mathcal G_E)_{E\geq1}$
with the following properties.

\begin{enumerate}[label=(\roman*)]
    \item \textbf{Completeness.}
    If $\mathsf W_E$ admits an exact solution consisting
    of signed permutation matrices, then $\mathcal G_E$
    admits a perfect finite-dimensional quantum strategy.

    \item \textbf{Soundness.}
    Suppose that $\mathcal G_E$ admits a finite-dimensional
    quantum strategy with rejection probability
    $\varepsilon$.
    Then there exists a unitary assignment $\mathsf U$
    for $\mathsf W_E$ satisfying
    \begin{equation}
        \label{eq:word-to-parity-soundness}
        \operatorname{err}_{\mathsf W_E}(\mathsf U)
        \leq C_{L_0}\sqrt{\varepsilon},
    \end{equation}
    where $C_{L_0}>0$ depends only on $L_0$.

    \item \textbf{Uniform specification.}
    Every row of $\mathcal G_E$ has arity either one
    or four.
    The verifier samples questions using fair random
    bits, computes the row data, and grades the answers
    in time polynomial in $\log(E+1)$, with a polynomial
    bound on every random tape. It uses only $O_{L_0}(1)$
    fair bits in addition to those of the word sampler.

    \item \textbf{Support and question names.}
    Write $R_E$ for the number of positive-probability rows and
    $V_E$ for the number of variables appearing in them. Then
    \[
        R_E=O_{L_0}\bigl(1+|\supp(\mathcal D_E)|\bigr),
        \qquad V_E\leq4R_E.
    \]
    The verifier can compute the row probabilities exactly and name
    the rows and variables with $\lceil\log R_E\rceil$ and
    $\lceil\log V_E\rceil$ bits, respectively, in time polynomial
    in $m_E$.
\end{enumerate}
\end{theorem}

The proof has three steps. In \cref{subsec:tracial-rounding} we relate
quantum strategies to approximate operator solutions of parity rows. In
\cref{subsec:reflection-words} we replace the unitary variables by
reflections. In
\cref{subsec:word-conjugacy-encoding,subsec:parity-implementation} we
express words in reflections by conjugacy constraints, and these by
parity rows. The steps are combined in \cref{subsec:word-to-parity-proof}.

\subsection{Operator solutions and tracial rounding}
\label{subsec:tracial-rounding}

The operator assignments of \cref{def:operator-assignment} describe
near-perfect strategies in the following sense.

\begin{proposition}[Operator solutions and tracial rounding]
\label[proposition]{prop:tracial-rounding}
Let $\mathcal G$ be a binary linear constraint--variable
game of arity at most $k$.
Then the following statements hold.
\begin{enumerate}[label=(\roman*)]
    \item \textbf{Completeness.}
    If $\mathcal G$ admits an exact operator solution,
    then it admits a perfect finite-dimensional quantum
    strategy.

    \item \textbf{Tracial rounding.}
    There exists a constant $C_k>0$, depending only on $k$,
    such that if $\mathcal G$ admits a finite-dimensional
    quantum strategy with rejection probability
    $\varepsilon$, then there exists an operator assignment
    $\mathsf A$ satisfying
    \begin{equation}
        \label{eq:tracial-rounding-bound}
        \operatorname{err}_{\mathcal G}(\mathsf A)
        \leq C_k\sqrt{\varepsilon}.
    \end{equation}
\end{enumerate}
\end{proposition}

\begin{proof}
\noindent\textbf{(i) Completeness.}
Let $(A_v)_{v\in\mathcal V}$ be an exact operator
solution of dimension $N$.
The provers share the maximally entangled state
$\ket{\Phi_N}:=N^{-1/2}\sum_{j=1}^N\ket{j}\ket{j}$.
On receiving a sampled row $R$, Alice jointly measures
the commuting reflections $(A_v)_{v\in\mathcal V_R}$,
and Bob measures $A_v^\top$ on receiving $v$.
The row product relation ensures that Alice's assignment
satisfies the parity equation, while the identity
\[
    (A_v\otimes I_N)\ket{\Phi_N}
    =
    (I_N\otimes A_v^\top)\ket{\Phi_N}
\]
ensures agreement on the queried variable.
Thus the strategy has acceptance probability one.

\medskip
\noindent\textbf{(ii) Tracial rounding.}
Write $\mu$ for the row distribution of $\mathcal G$,
and $\E_{R,v}$ for expectation over $R\sim\mu$ and
a uniformly sampled $v\in\mathcal V_R$.

\medskip
\noindent\emph{Step 1. State-dependent consistency.}
By purification and Naimark dilation, we may assume
that the strategy uses a pure state and projective
measurements.
For each row, reassign every answer violating the
parity equation to a legal answer.
This does not increase the rejection probability.

Padding the local spaces to a common dimension $N$
and choosing Schmidt bases, write the shared state as
$\ket{\psi}=\sum_{j=1}^N d_j\ket{j}\ket{j}$, where
$d_j\geq0$ and $\sum_j d_j^2=1$.
Set $D:=\diag(d_1,\ldots,d_N)$.

For each incidence $(R,v)$, let $A_{R,v}$ be Alice's
reflection corresponding to the bit assigned to $v$,
and let $B_v$ be the transpose of Bob's reflection.
For a fixed row $R$, the reflections $(A_{R,v})_v$
commute and have product $(-1)^{b_R}I_N$.

The consistency condition gives
\begin{equation}
    \label{eq:state-dependent-consistency}
    \E_{R,v}
    \|A_{R,v}D-DB_v\|_F^2
    \leq4\varepsilon.
\end{equation}
We first use this estimate to show that Bob's reflections
approximately commute with $D$.

Fix an incidence and abbreviate $A=A_{R,v}$ and
$B=B_v$.
Since $A$ and $B$ are Hermitian, the contributions
of the entries $(i,j)$ and $(j,i)$, for $i<j$, to
$\|AD-DB\|_F^2$ are
\[
    |d_jA_{ij}-d_iB_{ij}|^2
    +|d_iA_{ij}-d_jB_{ij}|^2.
\]
Minimizing over $A_{ij}$ bounds this expression below by
\[
    \frac{(d_i^2-d_j^2)^2}{d_i^2+d_j^2}|B_{ij}|^2
    \geq(d_i-d_j)^2|B_{ij}|^2,
\]
with the fraction interpreted as zero when
$d_i=d_j=0$.
Summing over pairs yields
\[
    \|DB-BD\|_F^2\leq2\|AD-DB\|_F^2.
\]
Together with
$(A-B)D=(AD-DB)+(DB-BD)$,
this gives
\begin{equation}
    \label{eq:state-dependent-defects}
    \begin{aligned}
        \E_{R,v}\|DB_v-B_vD\|_F^2
            &=O(\varepsilon),\\
        \E_{R,v}\|(A_{R,v}-B_v)D\|_F^2
            &=O(\varepsilon).
    \end{aligned}
\end{equation}

\medskip
\noindent\emph{Step 2. Selection of a spectral subspace.}
For $t>0$, let $P_t:=\mathbf 1_{[t,\infty)}(D^2)$
be the spectral projection of $D^2$ corresponding
to eigenvalues at least $t$.
Since $\int_0^\infty P_t\,dt=D^2$, we have
\begin{equation}
    \label{eq:spectral-consistency-integral}
    \int_0^\infty
        \|(A-B)P_t\|_F^2\,dt
    =
    \|(A-B)D\|_F^2.
\end{equation}
Moreover,
\begin{equation}
    \label{eq:spectral-commutator-integral}
    \begin{aligned}
        \int_0^\infty\|P_tB-BP_t\|_F^2\,dt
        &=
        \sum_{i,j}|B_{ij}|^2|d_i^2-d_j^2|\\
        &\leq
        \|DB-BD\|_F
        \left(
            \sum_{i,j}|B_{ij}|^2(d_i+d_j)^2
        \right)^{1/2}\\
        &\leq2\|DB-BD\|_F,
    \end{aligned}
\end{equation}
where the first inequality follows from Cauchy--Schwarz
and the last from the unitarity of $B$ and
$\Tr(D^2)=1$.

Combining \cref{eq:state-dependent-defects,eq:spectral-consistency-integral,eq:spectral-commutator-integral} gives
\[
    \int_0^\infty \E_{R,v}
    \left[
        \|(A_{R,v}-B_v)P_t\|_F^2
        +\|P_tB_v-B_vP_t\|_F^2
    \right]dt
    =O(\sqrt{\varepsilon}).
\]
Since $\int_0^\infty\rank(P_t)\,dt=1$,
we may sample $t$ according to the probability
density $\rank(P_t)$.
By averaging, there exists a nonzero spectral projection
$P=P_t$, with $r:=\rank(P)$, such that
\begin{equation}
    \label{eq:selected-spectral-subspace}
    \E_{R,v}
    \frac{
        \|(A_{R,v}-B_v)P\|_F^2
        +\|PB_v-B_vP\|_F^2
    }{r}
    =O(\sqrt{\varepsilon}).
\end{equation}

\medskip
\noindent\emph{Step 3. Rounding and transfer of row relations.}
Let $\iota:\operatorname{ran}(P)\hookrightarrow\mathbb C^N$
be the inclusion map.
For each $v\in\mathcal V$, define the Hermitian
contraction $C_v:=\iota^*B_v\iota$ and the reflection
$\widetilde B_v:=\operatorname{sign}(C_v)$,
taking $\operatorname{sign}(0)=1$.

By the scalar inequality $(1-|x|)^2\leq1-x^2$
for $x\in[-1,1]$, we have
\[
    \|C_v-\widetilde B_v\|_F^2
    \leq\Tr(I_r-C_v^2)
    =\|(I_N-P)B_v\iota\|_F^2.
\]
Consequently,
\begin{align*}
    \|B_v\iota-\iota\widetilde B_v\|_F^2
    &=
    \|(I_N-P)B_v\iota\|_F^2
    +\|C_v-\widetilde B_v\|_F^2\\
    &\leq\|PB_v-B_vP\|_F^2.
\end{align*}
Together with \cref{eq:selected-spectral-subspace},
this implies
\begin{equation}
    \label{eq:rounded-intertwining}
    \E_{R,v}
    \frac{
        \|A_{R,v}\iota-\iota\widetilde B_v\|_F^2
    }{r}
    =O(\sqrt{\varepsilon}).
\end{equation}

It remains to transfer Alice's exact row relations
to the rounded reflections.
Fix a row $R$ with variables $v_1,\ldots,v_\ell$ and
write
\[
    A_j:=A_{R,v_j},\qquad
    U_j:=\widetilde B_{v_j},\qquad
    e_j:=\|A_j\iota-\iota U_j\|_F.
\]
By telescoping,
\[
    \|A_1\cdots A_\ell\iota
        -\iota U_1\cdots U_\ell\|_F
    \leq\sum_{j=1}^{\ell}e_j.
\]
Since $A_1\cdots A_\ell=(-1)^{b_R}I_N$,
Cauchy--Schwarz gives
\[
    \|U_1\cdots U_\ell-(-1)^{b_R}I_r\|_2^2
    \leq\frac{\ell}{r}\sum_{j=1}^{\ell}e_j^2.
\]
Similarly, using $A_iA_j=A_jA_i$ and telescoping
the two products, we obtain
\[
    \|U_iU_j-U_jU_i\|_2^2
    \leq\frac{8}{r}(e_i^2+e_j^2).
\]
Summing these bounds over the row and using
$\ell\leq k$, we conclude that
\[
    \operatorname{err}_R((\widetilde B_v)_v)
    \leq O(k^2)
    \E_{v\sim\mathcal V_R}
    \frac{\|A_{R,v}\iota-\iota\widetilde B_v\|_F^2}{r}.
\]
Averaging over $R\sim\mu$ and applying
\cref{eq:rounded-intertwining} proves
\cref{eq:tracial-rounding-bound}.
\end{proof}

By \cref{prop:tracial-rounding}, it suffices to construct
parity rows whose approximate operator assignments yield
approximate solutions of the original word tests.

\subsection{Reduction to reflection words}
\label{subsec:reflection-words}

We formally replace each unitary symbol other than $J$ by a product of
two reflection symbols. Every exact signed permutation solution lifts
through this substitution. In the other direction, evaluating the
products gives a unitary assignment with the same residual.

\begin{lemma}[Reduction to reflection words]
\label[lemma]{lem:reduction-to-reflection-words}
Let $\mathsf W_E=(\mathcal V_E,J,\mathcal D_E)$ be a
word test system with word length at most $L_0$.
There exists a word test system
$\mathsf W_E^{\mathrm{ref}}$, in which every variable
is required to be a reflection, satisfying the following
properties.
\begin{enumerate}[label=(\roman*)]
    \item \textbf{Completeness.}
    Every exact signed permutation solution of
    $\mathsf W_E$ induces an exact solution of
    $\mathsf W_E^{\mathrm{ref}}$ consisting of signed
    permutation reflections.

    \item \textbf{Soundness.}
    Every reflection assignment $\mathsf A$ for
    $\mathsf W_E^{\mathrm{ref}}$ induces a unitary
    assignment $\mathsf U$ for $\mathsf W_E$ satisfying
    \begin{equation}
        \label{eq:reflection-residual-equality}
        \operatorname{err}_{\mathsf W_E}(\mathsf U)
        =
        \operatorname{err}_{\mathsf W_E^{\mathrm{ref}}}
        (\mathsf A).
    \end{equation}

    \item \textbf{Uniform specification.}
    The word length of $\mathsf W_E^{\mathrm{ref}}$
    is at most $2L_0$, and the uniform specification
    conditions of $\mathsf W_E$ are preserved.
\end{enumerate}
\end{lemma}

\begin{proof}
For each variable $v\neq J$, introduce two distinct
reflection variable names $a_v,b_v$, and retain $J$
as a single reflection variable.
The new variable set is
\[
    \mathcal V_E^{\mathrm{ref}}
    :=
    \{J\}\sqcup
    \bigsqcup_{v\in\mathcal V_E\setminus\{J\}}
    \{a_v,b_v\}.
\]
Define the substitution $\vartheta$ on individual letters by
\begin{equation}
    \label{eq:reflection-substitution}
    \begin{aligned}
        \vartheta(v)&=a_vb_v,
        &\vartheta(v^{-1})&=b_va_v
        &&(v\neq J),\\
        \vartheta(J)&=J,
        &\vartheta(J^{-1})&=J.
    \end{aligned}
\end{equation}
Extend $\vartheta$ to words by concatenation.
Let $\mathcal D_E^{\mathrm{ref}}$ be the distribution
of $\vartheta(w)$ for $w\sim\mathcal D_E$, and set
\[
    \mathsf W_E^{\mathrm{ref}}
    :=
    (\mathcal V_E^{\mathrm{ref}},
    J,\mathcal D_E^{\mathrm{ref}}).
\]
The residual is defined as for $\mathsf W_E$, with
the additional requirement that all assigned matrices
are reflections.

\medskip
\noindent\textbf{(i) Completeness.}
We claim that every signed permutation matrix $U$
is a product of two signed permutation reflections.

Decompose the underlying permutation of $U$ into cycles.
On a cycle of length $m$, choose a standard basis vector
$e$ and write $U^me=\eta e$, where $\eta\in\{-1,1\}$.
Define $A$ on the span of this cycle by
\[
    A(U^je):=U^{-j}e,
    \qquad j\in\mathbb Z.
\]
This definition is consistent since
$U^{j+m}e=\eta U^je$ and
$U^{-(j+m)}e=\eta U^{-j}e$.
Applying this construction on every cycle gives a signed
permutation matrix $A$ satisfying
$A^2=I$ and $AUA=U^{-1}$.
Setting $B:=AU$, we have
$B^2=AUAU=I$ and $AB=U$.
Thus both $A$ and $B$ are signed permutation reflections.

Now let $\mathsf U$ be an exact signed permutation
solution of $\mathsf W_E$.
For each $v\neq J$, choose such a factorization
$U_v=A_{a_v}A_{b_v}$, and set $A_J=U_J$.
By \cref{eq:reflection-substitution},
$A_{\vartheta(w)}=U_w$ for every word $w$.
Since the pinning condition on $J$ is unchanged,
$\mathsf A$ is an exact solution of
$\mathsf W_E^{\mathrm{ref}}$.

\medskip
\noindent\textbf{(ii) Soundness.}
Given a reflection assignment $\mathsf A$ for
$\mathsf W_E^{\mathrm{ref}}$, define
$U_v:=A_{a_v}A_{b_v}$ for $v\neq J$ and $U_J:=A_J$.
Again, \cref{eq:reflection-substitution} gives
$U_w=A_{\vartheta(w)}$ for every word $w$.
Consequently,
\[
    \E_{w\sim\mathcal D_E}\|U_w-I\|_2^2
    =
    \E_{w'\sim\mathcal D_E^{\mathrm{ref}}}
    \|A_{w'}-I\|_2^2.
\]
Together with $U_J=A_J$, this proves
\cref{eq:reflection-residual-equality}.

\medskip
\noindent\textbf{(iii) Uniform specification.}
Each letter is replaced by at most two letters, so
$|\vartheta(w)|\leq2|w|\leq2L_0$.
The new variable names can be encoded by the original
names with a constant-length tag.
Sampling from $\mathcal D_E^{\mathrm{ref}}$ requires only
sampling from $\mathcal D_E$ and applying $\vartheta$.
Hence the original uniform specification bounds
are preserved.
\end{proof}

In the completeness case, the reflections obtained in this way are signed
permutation matrices of a common dimension, and hence generate a finite
group. The next construction uses this property.
\subsection{Encoding reflection words by conjugacy constraints}
\label{subsec:word-conjugacy-encoding}

We express word equations in reflection variables by two types of
elementary constraints.

\begin{definition}[Elementary constraints]
\label[definition]{def:elementary-constraints}
An elementary constraint $\gamma$ on reflection variables
is of one of the following two types.
\begin{enumerate}[label=(\roman*)]
    \item \textbf{Commuting triple.}
    For three distinct variables $a,b,c$, require
    that their assigned reflections commute pairwise
    and satisfy $A_aA_bA_c=I$.
    Its residual is the zero-parity row residual
    defined in \cref{eq:operator-row-residual},
    with variables ordered as $(a,b,c)$.

    \item \textbf{Involutory conjugacy.}
    For variables $a,b,c$ with $a\notin\{b,c\}$,
    require $A_aA_bA_a=A_c$.
    Its residual is
    $\operatorname{err}_\gamma(\mathsf A)
    :=\|A_aA_bA_a-A_c\|_2^2$.
    The operand and output variables $b,c$
    are allowed to coincide.
\end{enumerate}
For a list $\mathcal C$ of elementary constraints,
its residual is the sum of the residuals of its
entries, counted with multiplicity.
\end{definition}

\begin{proposition}[Encoding reflection words]
\label[proposition]{prop:word-conjugacy-encoding}
Let $\mathsf W=(\mathcal V,J,\mathcal D)$ be a
reflection word test system with word length at most
$L\geq1$.
There exist an extended variable set
$\widehat{\mathcal V}\supseteq\mathcal V$
and a list $\mathcal C(w)$ of elementary constraints
for each word $w$ in the support of $\mathcal D$,
satisfying the following properties.
\begin{enumerate}[label=(\roman*)]
    \item \textbf{Completeness.}
    Every finite-image exact solution of $\mathsf W$
    extends, after tensoring the original reflections
    with an auxiliary identity operator, to an exact
    solution of all the elementary constraints
    simultaneously.

    \item \textbf{Soundness.}
    For every reflection assignment $\mathsf A$
    to $\widehat{\mathcal V}$ and every word $w$
    in the support of $\mathcal D$, we have
    \begin{equation}
        \label{eq:word-conjugacy-soundness}
        \|A_w-I\|_2^2
        \leq C_L\Delta_w(\mathsf A),
        \qquad
        \Delta_w(\mathsf A):=
        \sum_{\gamma\in\mathcal C(w)}
        \operatorname{err}_\gamma(\mathsf A),
    \end{equation}
    where $C_L>0$ depends only on $L$.

    \item \textbf{Uniform specification.}
    Each list $\mathcal C(w)$ contains $O(L^2)$
    elementary constraints and can be constructed
    in time polynomial in the encoding length of $w$.
    For fixed $L$, the variable names retain the
    original asymptotic encoding-length bound.
\end{enumerate}
The distinguished variable $J$ is retained among
the original variables, with its pinning condition
unchanged.
\end{proposition}

\begin{proof}
\noindent\textbf{Construction.}
Write $Y_v$ for the original reflection variable
indexed by $v\in\mathcal V$.
For each $v$, introduce three shared auxiliary
variables $X_v,Z_v,T_v$, together with two global
reflection variables $P,Q$.
We use the same symbols for variables and their
assigned reflections, and set $H:=PQ$.

Fix a nonempty word $w=v_1\cdots v_\ell$ and write
$w(Y):=Y_{v_1}\cdots Y_{v_\ell}$, with analogous
notation for $w(X)$ and $w(Z)$.
The idea is to enforce $X_v=Y_vZ_v=HZ_vH^*$,
together with suitable commutation relations, so that
\begin{equation}
    \label{eq:word-conjugacy-idea}
    w(Y)w(Z)=w(X)=Hw(Z)H^*=w(Z).
\end{equation}
Cancelling $w(Z)$ then gives $w(Y)=I$.
We define $\mathcal C(w)$ by the following three
families of constraints.

\medskip
\noindent\emph{Port relations.}
For each occurrence of a variable $v$ in $w$,
include the commuting triple $(X_v,Y_v,Z_v)$
and the two conjugacy constraints
\begin{equation}
    \label{eq:word-port-relations}
    QZ_vQ=T_v,\qquad PT_vP=X_v.
\end{equation}
Since $X_v^2=I$, the commuting triple gives
$X_v=Y_vZ_v$, while the conjugacy constraints give
$X_v=PT_vP=PQZ_vQP=HZ_vH^*$.

\medskip
\noindent\emph{Cross-commutations.}
For every $1\leq i<j\leq\ell$, introduce a private
reflection variable $S_{w,i,j}$ and include the
commuting triple $(Z_{v_i},Y_{v_j},S_{w,i,j})$.
These triples enforce
$Z_{v_i}Y_{v_j}=Y_{v_j}Z_{v_i}$ for every $i<j$.
Consequently,
\[
    w(X)
    =\prod_{i=1}^{\ell}(Y_{v_i}Z_{v_i})
    =\left(\prod_{i=1}^{\ell}Y_{v_i}\right)
     \left(\prod_{i=1}^{\ell}Z_{v_i}\right)
    =w(Y)w(Z).
\]

\medskip
\noindent\emph{Endpoint conjugacy chains.}
For each $C\in\{P,Q\}$, introduce private reflection
variables $C_1,\ldots,C_{\ell-1}$, set $C_0=C_\ell=C$,
and include the conjugacy constraints
\begin{equation}
    \label{eq:word-endpoint-chains}
    Z_{v_{\ell-j+1}}C_{j-1}Z_{v_{\ell-j+1}}
    =C_j,
    \qquad j=1,\ldots,\ell.
\end{equation}
The two chains have disjoint sets of interior variables.
Set $W_0=I$ and
$W_j:=Z_{v_{\ell-j+1}}\cdots Z_{v_\ell}$
for $1\leq j\leq\ell$.
The chain relations give
$C_j=W_jCW_j^*$ for every $j$.
In particular,
\[
    w(Z)Cw(Z)^*=W_\ell CW_\ell^*=C_\ell=C.
\]
Thus $w(Z)$ commutes with both $P$ and $Q$, and hence
with $H=PQ$.
This establishes \cref{eq:word-conjugacy-idea}
when all constraints hold exactly.

For the empty word, set $\mathcal C(w)=\varnothing$.

\medskip
\noindent\textbf{(i) Completeness.}
Let $(Y_v)_{v\in\mathcal V}$ be a finite-image
exact solution acting on a finite-dimensional
Hilbert space $\mathcal H$.
Let $F$ be the finite matrix group generated by
these reflections, write $g_v\in F$ for the
element corresponding to $Y_v$, and let
$\pi:F\to\mathrm U(\mathcal H)$ be the inclusion
representation.

On the enlarged space
$\widehat{\mathcal H}:=\mathcal H\otimes\ell^2(F)$,
assign
\begin{equation}
    \label{eq:word-conjugacy-honest-ports}
    Y_v=\pi(g_v)\otimes I,\qquad
    Z_v=I\otimes\lambda(g_v),
\end{equation}
where $\lambda$ is the left regular representation
of $F$, defined by $\lambda(g)\ket t=\ket{gt}$.
Since $g_v^2=1_F$, both $Y_v$ and $Z_v$ are reflections.

Define unitaries $H,P$ on $\widehat{\mathcal H}$ by
\begin{equation}
    \label{eq:word-controlled-representation}
    \begin{aligned}
        H(\xi\otimes\ket t)
            &:=\pi(t)\xi\otimes\ket t,\\
        P(\xi\otimes\ket t)
            &:=\xi\otimes\ket{t^{-1}},
    \end{aligned}
    \qquad \xi\in\mathcal H,\ t\in F,
\end{equation}
and set $Q:=PH$.
We have $P^2=I$ and
\[
    PHP(\xi\otimes\ket t)
    =\pi(t^{-1})\xi\otimes\ket t
    =H^*(\xi\otimes\ket t).
\]
Consequently, $Q^2=PHPH=H^*H=I$, so $P,Q$
are reflections with $PQ=H$.

Moreover,
\[
    \begin{aligned}
        HZ_vH^*(\xi\otimes\ket t)
        &=H(\pi(t^{-1})\xi\otimes\ket{g_vt})\\
        &=\pi(g_v)\xi\otimes\ket{g_vt}\\
        &=Y_vZ_v(\xi\otimes\ket t).
    \end{aligned}
\]
Hence $HZ_vH^*=Y_vZ_v$.
Assign $X_v:=Y_vZ_v$ and $T_v:=QZ_vQ$.
Since $Y_v$ and $Z_v$ commute, $X_v$ is a reflection,
and all port relations hold exactly.

More generally, every $Y$-variable commutes with
every $Z$-variable, since they act on different
tensor factors.
Thus every cross-commutation triple is satisfied
by assigning $S_{w,i,j}:=Z_{v_i}Y_{v_j}$.

For each tested word $w=v_1\cdots v_\ell$, the
original exact solution and faithfulness of $\pi$
give $g_{v_1}\cdots g_{v_\ell}=1_F$.
Consequently,
\[
    w(Z)=I\otimes\lambda(g_{v_1}\cdots g_{v_\ell})=I.
\]
For each endpoint $C\in\{P,Q\}$, assign the interior
variables by $C_j:=W_jCW_j^*$ for $1\leq j<\ell$.
These are reflections satisfying the chain relations,
including the final relation since
$W_\ell CW_\ell^*=C$.

All assignments act on the same space
$\widehat{\mathcal H}$.
The shared variables have assignments independent
of the tested word, while the private variables
are assigned separately for each word.
Thus all elementary constraints hold simultaneously,
and the pinning condition on $J$ is preserved
under tensoring with the identity.

\medskip
\noindent\textbf{(ii) Soundness.}
Fix a nonempty word $w=v_1\cdots v_\ell$
and an arbitrary reflection assignment $\mathsf A$.
Write $\Delta:=\Delta_w(\mathsf A)$.
We establish approximate versions of the three
equalities in \cref{eq:word-conjugacy-idea}.

First, the port triples give
$\|X_v-Y_vZ_v\|_2=\|X_vY_vZ_v-I\|_2$.
Telescoping the product gives
\[
    \left\|w(X)-\prod_{i=1}^{\ell}(Y_{v_i}Z_{v_i})
    \right\|_2
    \leq\sum_{i=1}^{\ell}\|X_{v_i}-Y_{v_i}Z_{v_i}\|_2.
\]
Moving each $Y_{v_j}$ past the preceding $Z$-factors
then gives
\[
    \left\|\prod_{i=1}^{\ell}(Y_{v_i}Z_{v_i})
    -w(Y)w(Z)\right\|_2
    \leq\sum_{i<j}
    \|Z_{v_i}Y_{v_j}-Y_{v_j}Z_{v_i}\|_2.
\]
Each squared summand is controlled by the residual
of the corresponding commuting triple.
By Cauchy--Schwarz and $\ell\leq L$,
\begin{equation}
    \label{eq:word-cross-commutation-error}
    \|w(X)-w(Y)w(Z)\|_2=O_L(\sqrt{\Delta}).
\end{equation}

Second, the port conjugacies give
\[
    \|X_v-HZ_vH^*\|_2
    \leq\|X_v-PT_vP\|_2+\|T_v-QZ_vQ\|_2.
\]
Telescoping over the letters of $w$ and applying
Cauchy--Schwarz yields
\begin{equation}
    \label{eq:word-port-conjugacy-error}
    \|w(X)-Hw(Z)H^*\|_2
    \leq\sum_{i=1}^{\ell}\|X_{v_i}-HZ_{v_i}H^*\|_2
    =O_L(\sqrt{\Delta}).
\end{equation}

Third, for each $C=P,Q$, the definition of $W_j$
and unitary invariance give
\[
    \begin{aligned}
        \|C_j-W_jCW_j^*\|_2
        &\leq
        \|C_j-Z_{v_{\ell-j+1}}C_{j-1}
                   Z_{v_{\ell-j+1}}\|_2\\
        &\quad+\|C_{j-1}-W_{j-1}CW_{j-1}^*\|_2.
    \end{aligned}
\]
Iterating this inequality, using $C_0=C_\ell=C$
and $W_\ell=w(Z)$, we obtain
\[
    \|w(Z)Cw(Z)^*-C\|_2
    \leq\sum_{j=1}^{\ell}
    \|C_j-Z_{v_{\ell-j+1}}C_{j-1}
              Z_{v_{\ell-j+1}}\|_2
    =O_L(\sqrt{\Delta}).
\]
Since $H=PQ$, it follows that
\begin{equation}
    \label{eq:word-endpoint-conjugacy-error}
    \begin{aligned}
        \|Hw(Z)H^*-w(Z)\|_2
        &\leq\|Qw(Z)Q-w(Z)\|_2
             +\|Pw(Z)P-w(Z)\|_2\\
        &=O_L(\sqrt{\Delta}).
    \end{aligned}
\end{equation}

Combining
\cref{eq:word-cross-commutation-error,eq:word-port-conjugacy-error,eq:word-endpoint-conjugacy-error},
we conclude that
\[
    \|w(Y)-I\|_2
    =\|w(Y)w(Z)-w(Z)\|_2
    =O_L(\sqrt{\Delta}).
\]
Squaring proves \cref{eq:word-conjugacy-soundness}.
For the empty word, the bound holds trivially.

\medskip
\noindent\textbf{(iii) Uniform specification.}
For a word of length $\ell$, the construction uses
$3\ell$ port constraints, $\binom{\ell}{2}$
cross-commutation constraints, and $2\ell$
endpoint conjugacy constraints.
Thus $|\mathcal C(w)|=5\ell+\binom{\ell}{2}=O(L^2)$.

The original variables and their companions
$X_v,Z_v,T_v$ have globally shared names, as do $P,Q$.
The private variables are identified by the word $w$,
their constraint type, and their positions within
the corresponding triple or chain.
All new types of variables use disjoint namespaces.

These names and the associated constraint lists
can be generated in time polynomial in the
encoding length of $w$.
Since $L$ is fixed, the encoding lengths of the
new variables retain the original asymptotic bound.
\end{proof}

\subsection{Parity implementation of elementary constraints}
\label{subsec:parity-implementation}

Commuting triples are parity rows by definition, so only involutory
conjugacies need an implementation. We first treat conjugacies whose
operand and output commute, and then reduce the general case to this one.

\begin{proposition}[Parity implementation of elementary constraints]
\label[proposition]{prop:parity-implementation}
Let $\mathcal V$ be the variable set of an elementary
constraint system.
There exist an extended variable set
$\widehat{\mathcal V}\supseteq\mathcal V$
and, for each elementary constraint $\gamma$,
a list $\mathcal R(\gamma)$ of ternary zero-parity rows
satisfying the following properties.
\begin{enumerate}[label=(\roman*)]
    \item \textbf{Completeness.}
    Every exact solution $(A_v)_{v\in\mathcal V}$
    of the elementary constraint system extends to
    an exact operator solution of all the parity rows
    simultaneously, with each original reflection
    replaced by $A_v\otimes I_4$.

    \item \textbf{Soundness.}
    For every reflection assignment $\mathsf A$
    to $\widehat{\mathcal V}$ and every elementary
    constraint $\gamma$, we have
    \begin{equation}
        \label{eq:parity-implementation-soundness}
        \operatorname{err}_\gamma(\mathsf A_{\mathrm{el}})
        \leq
        C\sum_{R\in\mathcal R(\gamma)}
        \operatorname{err}_R(\mathsf A),
    \end{equation}
    where $\mathsf A_{\mathrm{el}}$ is the restriction
    of $\mathsf A$ to $\mathcal V$ and $C>0$ is an
    absolute constant.

    \item \textbf{Uniform specification.}
    Each list $\mathcal R(\gamma)$ contains at most
    $31$ rows, each involving three distinct variables.
    The list can be constructed in time polynomial
    in the encoding length of $\gamma$, and the
    new variable names retain the original asymptotic
    encoding-length bound.
\end{enumerate}
\end{proposition}

\begin{proof}
\noindent\textbf{Step 1. Conjugacies with commuting
operand and output.}
Consider the conjugacy $ABA=C$ between reflections
$A,B,C$, with the additional condition $BC=CB$.
Following \cite[Section~4]{slofstra2019set},
introduce seven fresh variables $r_1,\ldots,r_7$
and impose the following six commuting triples:
\begin{equation}
    \label{eq:six-row-gadget}
    \begin{array}{ccc}
        (a,r_1,r_2) &
        (b,r_2,r_3) &
        (r_3,r_4,r_5)\\
        (a,r_5,r_6) &
        (c,r_6,r_7) &
        (r_1,r_4,r_7).
    \end{array}
\end{equation}
Here $a,b,c$ are the variable names corresponding
to $A,B,C$, and we write $R_i$ for the reflection
assigned to $r_i$.

\smallskip
\noindent\emph{Soundness.}
Let $\delta$ be the sum of the residuals of the six
rows.
Throughout the local soundness arguments, write
$X\simeq Y$ if $\|X-Y\|_2=O(\sqrt{\delta})$,
with an absolute implicit constant, where $\delta$
is the sum of the relevant row residuals.
Since all factors are unitary, such approximate
equalities are preserved under multiplication
of a constant number of factors.

The product relations in \cref{eq:six-row-gadget}
give
\[
    \begin{aligned}
        ABA
        &\simeq(R_1R_2)(R_2R_3)(R_5R_6)\\
        &=R_1R_3R_5R_6
        \simeq R_1R_4R_6
        \simeq R_7R_6
        \simeq C.
    \end{aligned}
\]
More precisely, each substitution incurs an error
bounded by the square root of the corresponding
row residual. By Cauchy--Schwarz,
\begin{equation}
    \label{eq:six-row-soundness}
    \|ABA-C\|_2^2
    \leq 6\sum_{R\in\mathcal R_6}
        \operatorname{err}_R(\mathsf A),
\end{equation}
where $\mathcal R_6$ denotes the six-row list in
\cref{eq:six-row-gadget}.
This implication holds for arbitrary reflections $A,B,C$.

\smallskip
\noindent\emph{Completeness.}
Suppose $ABA=C$ and $BC=CB$ hold exactly.
For matrices $U,V$ of the original dimension,
write
\[
    D(U,V):=
    \begin{pmatrix}U&0\\0&V\end{pmatrix},
    \qquad
    S(U):=
    \begin{pmatrix}0&U\\U^*&0\end{pmatrix}.
\]
Replace the original reflections by their diagonal
doubles $D(A,A),D(B,B),D(C,C)$, and assign
\begin{equation}
    \label{eq:six-row-honest-assignment}
    \begin{aligned}
        (R_1,\ldots,R_7)=\bigl(
        &S(A),S(I),S(B),S(BA),\\
        &D(BAB,A),D(BC,I),D(B,C)
        \bigr).
    \end{aligned}
\end{equation}
All these matrices are reflections: $S(U)$ is a
reflection whenever $U$ is unitary, and $BC$ is
a reflection since $B$ and $C$ commute.

Using $S(U)S(V)=D(UV^*,U^*V)$, we obtain
\[
    \begin{aligned}
        R_1R_2&=D(A,A),
        &R_2R_3&=D(B,B),\\
        R_3R_4&=D(BAB,A)=R_5,
        &R_1R_4&=D(B,ABA)=R_7.
    \end{aligned}
\]
The remaining two relations follow from
\[
    \begin{aligned}
        D(A,A)R_5&=D(CB,I)=R_6,\\
        D(C,C)R_6&=D(CBC,C)=R_7.
    \end{aligned}
\]
Thus every triple in \cref{eq:six-row-gadget}
has product $I$.
Since three reflections with product $I$ commute
pairwise, all six rows hold exactly.

\medskip
\noindent\textbf{Step 2. General conjugacies.}
Now consider an arbitrary conjugacy $A_aA_bA_a=A_c$.

For every original variable $x$, introduce shared
variables $y_x,z_x,w_x$, together with a single
global variable $f$.
Write $Y_x,Z_x,W_x,F$ for their assigned reflections.
For each variable $x$ involved in the conjugacy,
include the commuting triples
\begin{equation}
    \label{eq:splitting-port-rows}
    (x,y_x,z_x),\qquad (x,f,w_x),
\end{equation}
and the conjugacy
\begin{equation}
    \label{eq:splitting-port-conjugacy}
    FY_xF=Z_x.
\end{equation}
The first triple ensures that $Y_x$ and $Z_x$
commute, so \cref{eq:splitting-port-conjugacy}
can be implemented by the six-row gadget.

To implement the original conjugacy
$A_aA_bA_a=A_c$, impose
\begin{equation}
    \label{eq:split-target-conjugacy}
    W_aY_bW_a=Z_c,
    \qquad Y_bZ_c=Z_cY_b.
\end{equation}
The commutation relation is implemented by a
commuting triple $(y_b,z_c,s_\gamma)$ with a fresh
private variable $s_\gamma$, and the conjugacy
is implemented by another six-row gadget.
This completes the construction of $\mathcal R(\gamma)$
for an involutory conjugacy.

\smallskip
\noindent\emph{Soundness.}
Let $\delta$ be the sum of the residuals of all
rows in $\mathcal R(\gamma)$, and use $\simeq$
with respect to this value of $\delta$.
The port triples give
\[
    A_x\simeq Y_xZ_x,\qquad
    W_x\simeq A_xF\simeq FA_x,\qquad
    W_xF\simeq FW_x.
\]
By \cref{eq:six-row-soundness}, the conjugacy gadgets
give $FY_xF\simeq Z_x$ and $W_aY_bW_a\simeq Z_c$.
Consequently,
\[
    \begin{aligned}
        W_aZ_bW_a
        &\simeq W_aFY_bFW_a\\
        &\simeq FW_aY_bW_aF
        \simeq FZ_cF
        \simeq Y_c.
    \end{aligned}
\]
Moreover,
$W_aA_bW_a\simeq A_aFA_bFA_a\simeq A_aA_bA_a$,
since $A_bF\simeq FA_b$.
Combining these relations yields
\[
    \begin{aligned}
        A_aA_bA_a
        &\simeq W_aA_bW_a\\
        &\simeq(W_aY_bW_a)(W_aZ_bW_a)\\
        &\simeq Z_cY_c
        \simeq A_c,
    \end{aligned}
\]
where the last approximation uses the commuting
triple $(c,y_c,z_c)$.
Thus $\|A_aA_bA_a-A_c\|_2^2=O(\delta)$,
which proves \cref{eq:parity-implementation-soundness}
for an involutory conjugacy.

\smallskip
\noindent\emph{Completeness.}
Suppose the original conjugacy $A_aA_bA_a=A_c$
holds exactly.
Double the original space and assign
\begin{equation}
    \label{eq:splitting-honest-assignment}
    \begin{aligned}
        A_x'&=D(A_x,A_x),
        &F&=S(I),\\
        Y_x&=D(A_x,I),
        &Z_x&=D(I,A_x),\\
        W_x&=A_x'F.
    \end{aligned}
\end{equation}
These assignments satisfy the port relations
exactly: $A_x'=Y_xZ_x$, $A_x'$ commutes with $F$,
and $FY_xF=Z_x$.
Moreover, $Y_b$ commutes with $Z_c$, since they
act nontrivially on different diagonal blocks.
Assign the slack variable $s_\gamma$ the reflection
$Y_bZ_c$.

The target conjugacy follows from
\[
    \begin{aligned}
        W_aY_bW_a
        &=D(A_a,A_a)D(I,A_b)D(A_a,A_a)\\
        &=D(I,A_aA_bA_a)=Z_c.
    \end{aligned}
\]
Hence all the relations introduced in this step
hold exactly.
Applying the construction in Step 1 to each
of the resulting conjugacies, on one common
doubled space, gives an exact operator solution
of all their parity rows.

\medskip
\noindent\textbf{Step 3. Completion of the construction.}
For an elementary constraint $\gamma$ that is
already a commuting triple, let $\mathcal R(\gamma)$
consist of that triple alone.
Its residual is unchanged, so
\cref{eq:parity-implementation-soundness} holds
for both types of elementary constraints.

For completeness, the assignments in
\cref{eq:splitting-honest-assignment}
are shared across the entire constraint system.
The first doubling implements all splitting
relations simultaneously, and the second doubling
implements all six-row gadgets simultaneously
using their private auxiliary variables.
All original commuting triples remain satisfied
under both doublings.
Thus every original reflection $A_x$ is replaced
by $A_x\otimes I_4$, up to a common identification
of the doubled spaces with the corresponding
tensor product.

Finally, each involutory conjugacy involves at
most three distinct original variables.
Each such variable contributes two port triples
and one six-row gadget, while the target relation
contributes one slack row and one six-row gadget.
Hence
\[
    |\mathcal R(\gamma)|
    \leq 3(2+6)+(1+6)=31.
\]

The variables $y_x,z_x,w_x$ have globally shared
names determined by $x$, and $f$ has a single
global name.
The auxiliary variables of each six-row gadget
are private to that gadget, identified by its
port variable or its target constraint, together
with their positions.
The slack variable $s_\gamma$ is private to
$\gamma$.
All variable types use disjoint namespaces.

Every resulting row contains three distinct
variable names.
In particular, even if $b=c$ in the original
conjugacy, the names $y_b$ and $z_c$ remain
distinct.
The construction therefore satisfies the stated
uniform specification bounds.
\end{proof}

\subsection{Proof of the word-to-parity reduction theorem}
\label{subsec:word-to-parity-proof}

\begin{proof}[Proof of \cref{thm:word-to-parity}]
\noindent\textbf{Construction.}
Apply \cref{lem:reduction-to-reflection-words} to
$\mathsf W_E$ to obtain the reflection word test
system $\mathsf W_E^{\mathrm{ref}}$ with word
length at most $L:=2L_0$.
For each word $w$ in this system,
\cref{prop:word-conjugacy-encoding} constructs a list
$\mathcal C(w)$ of elementary constraints.
Applying \cref{prop:parity-implementation} to each
constraint gives a list $\mathcal R(w)$ of ternary
zero-parity rows.
The list includes the rows implementing every
occurrence of a constraint in $\mathcal C(w)$,
counted with multiplicity.
Since $|\mathcal C(w)|=O(L^2)$ and each elementary
constraint requires only a constant number of rows,
there exists an integer $B_L\geq1$, depending only
on $L$, such that $|\mathcal R(w)|\leq B_L$.

Introduce a fresh shared variable $z$ and replace
each ternary row $R=(a,b,c;0)$ by the padded row
$\widehat R:=(a,b,c,z;0)$.
We also introduce the singleton rows $(z;0)$ and
$(J;1)$, which pin the corresponding reflections
to $I$ and $-I$, respectively.

The row sampler of $\mathcal G_E$ operates as follows.
\begin{enumerate}[label=(\alph*)]
    \item With probability $1/2$, sample
    $w\sim\mathcal D_E^{\mathrm{ref}}$ and generate
    its padded row list.
    If the list is nonempty, extend it to a list of
    power-of-two length by repeating existing entries,
    and sample an entry uniformly.
    If the list is empty, output $(z;0)$.

    \item With probability $1/4$, output $(z;0)$.

    \item With probability $1/4$, output $(J;1)$.
\end{enumerate}
In branch (a), each original list entry is selected
with conditional probability at least $1/(2B_L)$
given $w$.
The verifier then samples a uniformly random variable
from the selected row and performs the parity and
consistency checks of \cref{def:linear-game}.

\medskip
\noindent\textbf{(i) Completeness.}
Suppose $\mathsf W_E$ admits an exact signed
permutation solution.
By \cref{lem:reduction-to-reflection-words},
$\mathsf W_E^{\mathrm{ref}}$ admits a finite-image
exact solution.
Applying
\cref{prop:word-conjugacy-encoding,prop:parity-implementation}
successively extends this solution to an exact
operator solution of all ternary rows simultaneously.

Both extensions preserve the original reflections
up to tensoring with identity operators.
In particular, the distinguished reflection remains
$A_J=-I$.
Setting $A_z=I$ satisfies all padded rows and both
singleton pins.
Thus $\mathcal G_E$ admits an exact operator solution,
and \cref{prop:tracial-rounding}(i) gives a perfect
finite-dimensional quantum strategy.

\medskip
\noindent\textbf{(ii) Soundness.}
Suppose $\mathcal G_E$ admits a finite-dimensional
quantum strategy with rejection probability
$\varepsilon$.
By \cref{prop:tracial-rounding}(ii), there exists
an operator assignment $\mathsf A$ with residual
\[
    \eta:=\operatorname{err}_{\mathcal G_E}(\mathsf A)
    \leq C_4\sqrt{\varepsilon}.
\]
Since each singleton pin is sampled with probability
at least $1/4$, we have
$\|A_z-I\|_2^2\leq4\eta$ and
$\|A_J+I\|_2^2\leq4\eta$.

We first recover the residuals of the unpadded rows.
For each ternary row $R=(a,b,c;0)$, unitary
invariance and the triangle inequality give
\[
    \|A_aA_bA_c-I\|_2
    \leq
    \|A_aA_bA_cA_z-I\|_2+\|A_z-I\|_2.
\]
All commutation terms in the residual of $R$
also occur in the residual of $\widehat R$.
Consequently,
\begin{equation}
    \label{eq:remove-parity-padding}
    \operatorname{err}_R(\mathsf A)
    \leq
    2\operatorname{err}_{\widehat R}(\mathsf A)
    +2\|A_z-I\|_2^2.
\end{equation}

Hereafter, expectations over $w$ are taken with
respect to $\mathcal D_E^{\mathrm{ref}}$.
Since branch (a) has probability $1/2$ and
each original list entry is sampled with conditional
probability at least $1/(2B_L)$, we have
\[
    \E_w\sum_{R\in\mathcal R(w)}
    \operatorname{err}_{\widehat R}(\mathsf A)
    \leq4B_L\eta.
\]
Combining this estimate with
\cref{eq:remove-parity-padding} and
$|\mathcal R(w)|\leq B_L$ gives
\begin{equation}
    \label{eq:averaged-gadget-residual}
    \begin{aligned}
        \E_w\sum_{R\in\mathcal R(w)}
        \operatorname{err}_R(\mathsf A)
        &\leq8B_L\eta+2B_L\|A_z-I\|_2^2\\
        &\leq16B_L\eta.
    \end{aligned}
\end{equation}

Let $\mathsf A_{\mathrm{el}}$ be the restriction
of $\mathsf A$ to the variables of the elementary
constraint system.
By the local soundness guarantee of
\cref{prop:parity-implementation}, for every
sampled word $w$,
\[
    \sum_{\gamma\in\mathcal C(w)}
    \operatorname{err}_\gamma(\mathsf A_{\mathrm{el}})
    \leq
    C\sum_{R\in\mathcal R(w)}
    \operatorname{err}_R(\mathsf A),
\]
where $C>0$ is an absolute constant.

Applying \cref{eq:word-conjugacy-soundness}
and averaging over $w$, we obtain
\[
    \begin{aligned}
        \E_w\|A_w-I\|_2^2
        &\leq C_L
        \E_w\sum_{\gamma\in\mathcal C(w)}
        \operatorname{err}_\gamma(\mathsf A_{\mathrm{el}})\\
        &\leq CC_L
        \E_w\sum_{R\in\mathcal R(w)}
        \operatorname{err}_R(\mathsf A)\\
        &=O_L(\eta),
    \end{aligned}
\]
where the last estimate follows from
\cref{eq:averaged-gadget-residual}.

Writing $\mathsf A_{\mathrm{ref}}$ for the
restriction of $\mathsf A$ to the variables of
$\mathsf W_E^{\mathrm{ref}}$, and including the
negative pin residual, we conclude that
\[
    \operatorname{err}_{\mathsf W_E^{\mathrm{ref}}}
        (\mathsf A_{\mathrm{ref}})
    =
    \E_w\|A_w-I\|_2^2+\|A_J+I\|_2^2
    =O_L(\eta).
\]
Finally, \cref{lem:reduction-to-reflection-words}(ii)
gives a unitary assignment $\mathsf U$ for
$\mathsf W_E$ satisfying
\[
    \operatorname{err}_{\mathsf W_E}(\mathsf U)
    =
    \operatorname{err}_{\mathsf W_E^{\mathrm{ref}}}
        (\mathsf A_{\mathrm{ref}})
    =O_{L_0}(\sqrt{\varepsilon}).
\]
This proves \cref{eq:word-to-parity-soundness}.

\medskip
\noindent\textbf{(iii) Uniform specification.}
By construction, every row is either a singleton
or a four-variable parity row.
The variables in each ternary row are distinct,
and the padding variable $z$ is fresh.
Thus sampling an incident variable requires exactly
two fair random bits for a four-variable row and
none for a singleton.

The original word sampler runs in time polynomial
in $\log(E+1)$ on every random tape.
By the uniform specification guarantees of
\cref{lem:reduction-to-reflection-words,prop:word-conjugacy-encoding,prop:parity-implementation},
the associated parity row list can be generated
within the same asymptotic time bound.
Since its length is bounded by $B_L$, sampling
from the padded list requires only a constant
number of additional fair random bits.

A gadget row name consists of the sampled word
and its position in the row list, while the
singleton rows have fixed names.
Shared variables retain their identifiers across
all row lists, and private variables use the
disjoint namespaces specified in the preceding
constructions.
All row and variable names therefore have encoding
length $O(\log(E+1))$.
The verifier reconstructs the sampled row and
checks its parity equation and the consistency
of the two answers in polynomial time.

\medskip
\noindent\textbf{(iv) Support and question names.}
The substitution of \cref{lem:reduction-to-reflection-words} maps
each original word to a single reflection word. For a given reflection
word $w$, use the same names and the same padded list whenever $w$
is sampled. Repetitions in the sampler then affect only the row
probabilities. Each original word contributes at most $2B_L$ row
names, and there are two singleton names. Thus
\[
    R_E\leq 2+2B_L|\supp(\mathcal D_E)|,\qquad V_E\leq4R_E.
\]
The second inequality uses the arity bound.

The word sampler uses $O(\log N_E)$ fair bits by assumption.
Including the additional bits in (iii) and padding shorter tapes by
unused bits gives only polynomially many tapes in $m_E$.
Enumerate them and count the occurrences of each row name to obtain
its exact probability. Sort the distinct row and variable names
separately and give them consecutive indices starting at zero.
These two bijections preserve the incidences, including all occurrences
of each shared variable. The verifier can reconstruct the row data
from the resulting lists and use the asserted question lengths.
\end{proof}

\section{Recovery of finite point models}
\label{sec:point-model-recovery}

By \cref{thm:word-to-parity}, a sequence of quantum
strategies with vanishing rejection probabilities gives
a sequence of approximate solutions of the word tests
constructed in \cref{sec:finite-field-encoding}.
Unlike the honest solutions, these approximate solutions
consist of arbitrary unitary matrices and need not admit
a permutation realization.

In this section, we recover finite sets equipped with
approximate permutation actions and field-valued functions
from these unitary assignments.
The recovered actions preserve the tested structural
relations, while the phase word equations become
constraints on the field-valued functions.
A particular difficulty is that the external groups
$F_E$ may have unbounded order, so the recovery must
also preserve the tests involving randomly sampled
external group elements.

The roles of the two groups $K$ and $P$ in this recovery are
different. We need a permutation for every external address in
$F_E$, even when only a sparse family of products is tested.
The signal, on the other hand, need only be approximately invariant
under the internal generators of $K$.

\begin{theorem}[Recovery of finite point models]
\label[theorem]{thm:point-model-recovery}
Fix either version of \cref{def:arithmetic-word-tests}.
Let $(E_n)_{n\geq1}$ be a sequence of input codes,
and let $\mathsf U_n$ be unitary assignments for
$\mathsf W_{E_n}$ satisfying
\[
    \operatorname{err}_{\mathsf W_{E_n}}(\mathsf U_n)
    =o(1).
\]
Write $F_n:=F_{E_n}$.
After passing to a subsequence, there exist nonempty
finite sets $X_n$, permutations
\[
    \sigma_{n,s}\in\operatorname{Sym}(X_n)
    \quad(s\in\mathcal S_\Lambda),
    \qquad
    V_{n,h}\in\operatorname{Sym}(X_n)
    \quad(h\in F_n),
\]
and functions $f_n:X_n\to\mathbb F_p$ satisfying
the following properties.

For an outer word $w$, write $\sigma_{n,w}$ for
its evaluation in these permutations using the left-action
convention, where an external letter $u_h$ is evaluated as $V_{n,h}$ and inverse
letters are evaluated as inverse permutations.
Let $T_{n,w}$ be the induced linear operator on
$\mathbb F_p^{X_n}$, defined by
$T_{n,w}f(x):=f(\sigma_{n,w}^{-1}x)$.

\begin{enumerate}[label=(\roman*)]
    \item \textbf{Structural relations.}
    Every tested fixed relation $w=1$ involving only
    outer variables satisfies
    \begin{equation}
        \label{eq:point-structural-relations}
        d_{\mathrm H}(\sigma_{n,w},\mathrm{id}_{X_n})
        =o(1).
    \end{equation}
    In particular, this holds for the relations in
    $\mathcal R_G$ and $\mathcal R_\Phi$, the structural
    relations of the bit marks, the normalization
    relations between $G$ and $\Phi$, and the chart
    invariance relations.

    \item \textbf{External multiplication and anchors.}
    The external permutations satisfy
    $V_{n,1_{F_n}}=\mathrm{id}_{X_n}$ and
    \begin{equation}
        \label{eq:point-external-multiplication}
        \sup_{h,k\in F_n}
        d_{\mathrm H}(V_{n,h}V_{n,k},V_{n,hk})
        =o(1).
    \end{equation}
    For every $g\in\mathcal S_P$,
    \begin{equation}
        \label{eq:point-external-anchors}
        d_{\mathrm H}(\sigma_{n,g},V_{n,\bar g})
        =o(1),
    \end{equation}
    where $\bar g$ is the image of $g$ in $F_n$.
    Moreover, for every $s\in\mathcal S_K$,
    \begin{equation}
        \label{eq:point-external-commutation}
        \sup_{h\in F_n}
        d_{\mathrm H}(\sigma_{n,s}V_{n,h},
                      V_{n,h}\sigma_{n,s})
        =o(1).
    \end{equation}

    \item \textbf{Nonzero signal and invariance.}
    The functions $f_n$ satisfy
    \begin{equation}
        \label{eq:point-signal-density}
        \liminf_{n\to\infty}\operatorname{wt}(f_n)
        \geq\frac1{36}.
    \end{equation}
    Furthermore, for every $g\in\mathcal S_K$,
    \begin{equation}
        \label{eq:point-signal-invariance}
        d_{\mathrm H}(T_{n,g}f_n,f_n)=o(1).
    \end{equation}

    \item \textbf{Panel affineness.}
    For every $i\in[3]$ and $h,h'\in H_i$, evaluated
    using their fixed word representatives,
    \begin{equation}
        \label{eq:point-panel-affineness}
        \operatorname{wt}\bigl(
            (T_{n,h}-I)(T_{n,h'}-I)f_n
        \bigr)=o(1).
    \end{equation}

    \item \textbf{Forbidden-pattern tests.}
    For each arithmetic test type $t\in\mathcal T$,
    sample $\xi\sim\nu_{E_n,t}$ and
    $\beta\sim\operatorname{Unif}(\{0,1\}^{k_t})$,
    and let $a_1,\ldots,a_{k_t}$ be the queried bit
    words specified in \cref{eq:queried-bit-words}.
    Define the linear operator
    \[
        M_{n,t,\xi,\beta}
        :=
        \prod_{j=1}^{k_t}
        \frac{I+(-1)^{\beta_j}T_{n,a_j}}{2}
    \]
    on $\mathbb F_p^{X_n}$, with the factors ordered
    as in the corresponding phase word.
    Then
    \begin{equation}
        \label{eq:point-forbidden-pattern}
        \E_{\xi,\beta}
        \left[
            \mathbf 1_{\{Q_{E_n,t,\xi}(\beta)=0\}}
            \operatorname{wt}(M_{n,t,\xi,\beta}f_n)
        \right]
        =o(1).
    \end{equation}
\end{enumerate}
Here all Hamming distances and relative weights are
normalized by $|X_n|$.
\end{theorem}

We first develop two tools for recovering a point model. The
first produces a finite-dimensional abelian algebra from the
phase-tag representation. The second realizes approximate
normalizers of this algebra by permutations. We then prove the
correction estimates for the external letters and use property
\textup{(T)} to obtain uniform control of their action.

In the proof of \cref{thm:point-model-recovery} we correct the
external letters before recovering the abelian algebra. This
order allows us to realize the internal generators and all the
corrected external letters by permutations of the same finite
set. We finish by transferring the phase word equations to this
set.

\subsection{Finite centers of relative commutants}
\label{subsec:finite-coordinate-centers}

The first step in recovering a point model is to
find finite-dimensional abelian algebras containing
approximate representatives of the phase operator.
For this purpose, we use the internality theorem
of Alekseev--Liu--Thom
\cite[Theorem~B]{alekseev2026spectral}.

Specifically, let $u_1,\ldots,u_k$ be unitaries in a
tracial matrix ultraproduct
$\mathcal M=\prod_{n\to\omega}M_{d_n}(\mathbb C)$,
and put $\mathcal C:=\{u_1,\ldots,u_k\}'\cap\mathcal M$.
If there exists $\delta>0$ such that
\begin{equation}
    \label{eq:internality-spectral-gap}
    \frac{1}{4k}\sum_{j=1}^k\|u_jx-xu_j\|_2^2
    \geq\delta\|x-E_{\mathcal C}(x)\|_2^2,
    \qquad x\in\mathcal M,
\end{equation}
then $\mathcal C$ is internal.
That is, there exist unital $*$-subalgebras
$\mathcal C_n\subseteq M_{d_n}(\mathbb C)$
such that $\mathcal C=[\mathcal C_n]_\omega$.

We apply this result to the phase-tag group constructed
in \cref{subsec:phase-word-tests}.
For an abelian matrix algebra $\mathcal Z$, write
$\operatorname{Sign}(\mathcal Z)$ for its set of
self-adjoint unitaries.

\begin{proposition}[Finite-coordinate center recovery]
\label[proposition]{prop:finite-coordinate-centers}
Let $(\mathsf U_n)_n$ be a sequence of unitary
assignments for $\mathsf W_{E_n}$, of respective
dimensions $d_n$, satisfying
$\operatorname{err}_{\mathsf W_{E_n}}(\mathsf U_n)=o(1)$.
Fix a nonprincipal ultrafilter $\omega$.

There exist unital abelian $*$-subalgebras
$\mathcal Z_n\subseteq M_{d_n}(\mathbb C)$
with the following properties.
\begin{enumerate}[label=(\roman*)]
    \item \textbf{Phase recovery.}
    There exist unitaries $\widehat y_n\in\mathcal Z_n$
    satisfying
    \begin{equation}
        \label{eq:finite-center-phase-recovery}
        \widehat y_n^p=I,
        \qquad
        \|U_{y,n}-\widehat y_n\|_2\to_\omega0.
    \end{equation}

    \item \textbf{Approximate normalization.}
    For every $s\in\mathcal S_\Lambda^{\pm1}$,
    \begin{equation}
        \label{eq:finite-center-normalization}
        \sup_{\substack{a\in\mathcal Z_n\\
                        \|a\|_{\mathrm{op}}\leq1}}
        \inf_{\substack{b\in\mathcal Z_n\\
                        \|b\|_{\mathrm{op}}\leq1}}
        \|U_{s,n}aU_{s,n}^*-b\|_2
        \to_\omega0.
    \end{equation}
    Moreover,
    \begin{equation}
        \label{eq:finite-center-sign-normalization}
        \sup_{a\in\operatorname{Sign}(\mathcal Z_n)}
        \inf_{b\in\operatorname{Sign}(\mathcal Z_n)}
        \|U_{s,n}aU_{s,n}^*-b\|_2
        \to_\omega0.
    \end{equation}
\end{enumerate}
\end{proposition}

\begin{proof}
\noindent\emph{The limiting phase-tag representation.}
Put $\mathcal M:=\prod_{n\to\omega}M_{d_n}(\mathbb C)$
and write $u_w:=[U_{w,n}]_\omega$ for the image of
a fixed word $w$.
Since every fixed structural relation is sampled
with probability bounded below independently of $n$,
the relations in $\mathcal R_{\mathrm{ph}}$
hold exactly in $\mathcal M$.

Consequently, the assignments $t\mapsto u_t$ for
$t\in\mathcal S_{\mathrm{ph}}$ define a representation
\[
    \pi:\widehat J_{\mathrm{ph}}\to
    \mathcal U(\mathcal M).
\]
Let $\Gamma:=\pi(\widehat J_{\mathrm{ph}})$ and set
$\mathcal C:=\Gamma'\cap\mathcal M$.
The tested centrality and torsion relations in
\cref{eq:word-structural-relations} give
\begin{equation}
    \label{eq:limiting-central-phase}
    u_y\in Z(\Gamma),\qquad u_y^p=I.
\end{equation}

\medskip
\noindent\emph{Internality of the relative commutant.}
Enumerate the images of the phase-tag generators
as $u_1,\ldots,u_k$.
Since $\widehat J_{\mathrm{ph}}$ has property (T),
so does its quotient $\Gamma$.

Consider the conjugation representation of $\Gamma$
on $L^2(\mathcal M)$, given by
$\operatorname{Ad}(u)\xi=u\xi u^*$.
Its invariant subspace is $L^2(\mathcal C)$:
bounded spectral truncations of invariant
$L^2$-operators belong to $\mathcal C$ and
approximate them in $L^2$.

Let $\kappa>0$ be a Kazhdan constant for the
generating tuple $(u_j)_{j=1}^k$.
Applying \cref{eq:prelim-property-T} to the
conjugation representation gives, for $x\in\mathcal M$,
\[
    \begin{aligned}
        \frac{1}{4k}\sum_{j=1}^k\|u_jx-xu_j\|_2^2
        &\geq\frac{1}{4k}
        \max_{j\in[k]}\|u_jxu_j^*-x\|_2^2\\
        &\geq\frac{\kappa^2}{4k}
        \|x-E_{\mathcal C}(x)\|_2^2.
    \end{aligned}
\]
Thus \cref{eq:internality-spectral-gap} holds.
The internality theorem supplies unital
$*$-subalgebras $\mathcal C_n\subseteq M_{d_n}(\mathbb C)$
such that $\mathcal C=[\mathcal C_n]_\omega$.

\medskip
\noindent\emph{Recovery of finite-coordinate centers.}
Set $\mathcal Z_n:=Z(\mathcal C_n)$.
We claim that
\begin{equation}
    \label{eq:internal-center-identity}
    Z(\mathcal C)=[\mathcal Z_n]_\omega.
\end{equation}
The inclusion $[\mathcal Z_n]_\omega\subseteq
Z(\mathcal C)$ follows from coordinatewise commutation.

Conversely, let $z\in Z(\mathcal C)$ and choose
uniformly bounded representatives $z_n\in\mathcal C_n$.
For each $n$, choose $v_n\in\mathcal U(\mathcal C_n)$
maximizing $\|v_nz_n-z_nv_n\|_2$.
Since $[v_n]_\omega\in\mathcal U(\mathcal C)$,
centrality of $z$ implies
\[
    \sup_{v\in\mathcal U(\mathcal C_n)}
    \|vz_n-z_nv\|_2
    =\|v_nz_n-z_nv_n\|_2\to_\omega0.
\]
Averaging over the unitary group of $\mathcal C_n$
with its normalized Haar measure $\mu_n$, define
\[
    z_n^0:=
    \int_{\mathcal U(\mathcal C_n)}
    vz_nv^*\,d\mu_n(v)\in\mathcal Z_n.
\]
By unitary invariance,
$\|z_n-z_n^0\|_2
\leq\sup_{v\in\mathcal U(\mathcal C_n)}
\|vz_n-z_nv\|_2\to_\omega0$.
Hence $z=[z_n^0]_\omega\in[\mathcal Z_n]_\omega$,
proving \cref{eq:internal-center-identity}.

\medskip
\noindent\emph{Phase recovery.}
By \cref{eq:limiting-central-phase},
$u_y\in\Gamma\cap\mathcal C$.
Since every element of $\mathcal C$ commutes with
$\Gamma$, we have $u_y\in Z(\mathcal C)$.

By \cref{eq:internal-center-identity}, the contractions
$b_n:=E_{\mathcal Z_n}(U_{y,n})$ satisfy
$\|U_{y,n}-b_n\|_2\to_\omega0$.
Since $u_y^p=I$, telescoping gives
\[
    \|b_n^p-I\|_2
    \leq p\|b_n-U_{y,n}\|_2
         +\|U_{y,n}^p-I\|_2
    \to_\omega0.
\]
On each minimal projection of $\mathcal Z_n$,
round the scalar value of $b_n$ to the nearest
$p$-th root of unity, obtaining a unitary
$\widehat y_n\in\mathcal Z_n$.

Since the roots of $z^p-1$ are simple, there exists
a constant $C_p>0$ such that
$\min_{\zeta^p=1}|z-\zeta|\leq C_p|z^p-1|$
for every $|z|\leq1$.
Applying this estimate on each minimal projection gives
$\|b_n-\widehat y_n\|_2
\leq C_p\|b_n^p-I\|_2\to_\omega0$.
Thus $\widehat y_n^p=I$ and
\cref{eq:finite-center-phase-recovery} holds.

\medskip
\noindent\emph{Approximate normalization.}
Fix $s\in\mathcal S_\Lambda^{\pm1}$.
The normalization relations in
\cref{eq:word-normalization-relations}, imposed for
both $s$ and $s^{-1}$, imply
\[
    u_s\Gamma u_s^*=\Gamma,
    \qquad
    u_s\mathcal C u_s^*=\mathcal C,
    \qquad
    u_sZ(\mathcal C)u_s^*=Z(\mathcal C).
\]

For any sequence of contractions $a_n\in\mathcal Z_n$,
\cref{eq:internal-center-identity} therefore gives
$[U_{s,n}a_nU_{s,n}^*]_\omega\in[\mathcal Z_n]_\omega$.
Since conditional expectation is the orthogonal
projection in $L^2$,
\[
    \|U_{s,n}a_nU_{s,n}^*
      -E_{\mathcal Z_n}(U_{s,n}a_nU_{s,n}^*)\|_2
    \to_\omega0.
\]
Choosing a maximizing contraction in each coordinate
shows that this convergence is uniform over the
unit ball of $\mathcal Z_n$.
As conditional expectation preserves the unit ball,
this proves \cref{eq:finite-center-normalization}.

Finally, let $a\in\operatorname{Sign}(\mathcal Z_n)$,
put $A:=U_{s,n}aU_{s,n}^*$, and set
$B:=E_{\mathcal Z_n}(A)$.
Then $A$ is a reflection and $B$ is a Hermitian
contraction.
Define $b:=\operatorname{sign}(B)\in
\operatorname{Sign}(\mathcal Z_n)$, taking
$\operatorname{sign}(0)=1$.
The scalar inequality
$|x-\operatorname{sign}(x)|\leq|1-x^2|$
for $x\in[-1,1]$ gives
\[
    \|B-b\|_2
    \leq\|I-B^2\|_2
    =\|A^2-B^2\|_2
    \leq2\|A-B\|_2.
\]
Consequently, $\|A-b\|_2\leq3\|A-B\|_2$.
The uniform convergence established above proves
\cref{eq:finite-center-sign-normalization}.
\end{proof}

\subsection{Permutation realization of approximate normalizers}
\label{subsec:permutation-realization}

We realize approximate conjugation actions on the recovered abelian
algebras by permutations. The construction must preserve not only the
action on the algebra but also approximate word relations on the points.

Let $\mathcal Z\subseteq M_d(\mathbb C)$ be a unital abelian $*$-subalgebra
with minimal projections $p_1,\ldots,p_m$, so that
$\mathcal Z=\bigoplus_a\mathbb Cp_a$ and $\sum_a p_a=I_d$.
Write $d_a:=\rank(p_a)$ and $w_a:=\tau(p_a)=d_a/d$, and define
\begin{equation}
    \label{eq:atom-point-space}
    X:=\bigsqcup_{a=1}^m X_a,\qquad X_a:=\{(a,j):j\in[d_a]\}.
\end{equation}
Choose an orthonormal basis of each $\operatorname{ran}(p_a)$ indexed by
$X_a$. For $f:X\to\mathbb C$, let $D_f$ be the diagonal matrix in this
basis with entries $f(x)$, so $\|D_f\|_2=\|f\|_{L^2(X)}$, where
$\|f\|_{L^2(X)}^2:=\E_{x\sim X}|f(x)|^2$. We call $f$ \emph{atom-constant}
if it takes a constant value $f_a$ on each $X_a$; equivalently,
$D_f=\sum_a f_ap_a\in\mathcal Z$. Write $T_\sigma f:=f\circ\sigma^{-1}$
for $\sigma\in\Sym(X)$.

For independent uniform signs $\epsilon_a\in\{-1,1\}$, set
$S_\epsilon:=\sum_a\epsilon_ap_a$. Define the normalization defect of
$U\in\mathrm U(d)$ by
\begin{equation}
    \label{eq:abelian-normalization-defect}
    \delta_{\mathcal Z}(U):=
    \E_\epsilon\sum_{e\in\{-1,1\}}
    \|U^e S_\epsilon U^{-e}-E_{\mathcal Z}(U^e S_\epsilon U^{-e})\|_2^2.
\end{equation}
In particular, $\delta_{\mathcal Z}(U^*)=\delta_{\mathcal Z}(U)$.

\begin{proposition}[Permutation realization of approximate normalizers]
\label[proposition]{prop:permutation-realization}
Let $(U_s)_{s\in\mathcal I}$ be a finite family of unitaries in
$M_d(\mathbb C)$, and set $\delta_s:=\delta_{\mathcal Z}(U_s)$.
There exist permutations $(\sigma_s)_{s\in\mathcal I}$ of $X$ such that
for every word $w=s_1\cdots s_\ell$ in these variables and their formal
inverses, the following hold under the left-action word convention.
\begin{enumerate}[label=(\roman*)]
    \item \textbf{Conjugation preservation.} For every atom-constant
    $f:X\to\mathbb C$ with $\|f\|_\infty\leq1$,
    \begin{equation}
        \label{eq:permutation-conjugation-preservation}
        \|U_wD_fU_w^*-D_{T_{\sigma_w}f}\|_2
        \leq C\sum_{j=1}^{\ell}\sqrt{\delta_{s_j}}.
    \end{equation}
    \item \textbf{Relation preservation.}
    \begin{equation}
        \label{eq:permutation-relation-preservation}
        d_H(\sigma_w,\id_X)\leq C_\ell
        \left(\|U_w-I_d\|_2^2+\sum_{j=1}^{\ell}\delta_{s_j}\right).
    \end{equation}
\end{enumerate}
Here $\delta_{s^{-1}}=\delta_s$, $C$ is an absolute constant, and $C_\ell$
depends only on $\ell$.
\end{proposition}

\begin{proof}
\noindent\emph{Atom coupling.}
For a unitary $U$, define
\begin{equation}
    \label{eq:atom-coupling}
    m_{ab}(U):=\tau(p_bUp_aU^*).
\end{equation}
Suppressing the dependence on $U$, we have $m_{ab}\geq0$,
$\sum_bm_{ab}=w_a$, and $\sum_am_{ab}=w_b$.
The conditional expectation is the orthogonal projection onto
$\mathcal Z$ in $L^2$. Thus, by independence of the signs,
\[
    E_{\mathcal Z}(US_\epsilon U^*)=
    \sum_b\frac{\sum_a\epsilon_am_{ab}}{w_b}p_b,
    \qquad
    \E_\epsilon\|E_{\mathcal Z}(US_\epsilon U^*)\|_2^2
    =\sum_{a,b}\frac{m_{ab}^2}{w_b}.
\]
Since $\|US_\epsilon U^*\|_2=1$ and the coupling of $U^*$ is the transpose
of that of $U$, the Pythagorean identity gives
\begin{equation}
    \label{eq:atom-coupling-defect}
    \delta_{\mathcal Z}(U)=2-\sum_{a,b}m_{ab}^2
    \left(\frac1{w_a}+\frac1{w_b}\right).
\end{equation}

\medskip
\noindent\emph{Matching atoms.}
Call $(a,b)$ good if $m_{ab}>w_a/2$ and $m_{ab}>w_b/2$.
The marginal identities imply that good pairs form a partial matching.
Let $\eta_U$ denote the coupling mass of all other pairs. By
\cref{eq:atom-coupling-defect},
\begin{equation}
    \label{eq:unmatched-atom-mass}
    \eta_U\leq2\sum_{a,b}m_{ab}
    \left(2-\frac{m_{ab}}{w_a}-\frac{m_{ab}}{w_b}\right)
    =2\delta_{\mathcal Z}(U),
\end{equation}
since the expression in parentheses is nonnegative and is at least
$1/2$ on every pair that is not good. For each good pair, match
$(a,j)$ to $(b,j)$ for $j\leq\min(d_a,d_b)$. This partial bijection
covers a fraction $\sum_{(a,b)\text{ good}}\min(w_a,w_b)\geq1-\eta_U$
of $X$, since $m_{ab}\leq\min(w_a,w_b)$. Complete it arbitrarily to a
permutation $\sigma_U$.

Apply this construction to each $U_s$ and use the inverse permutation
for each formal inverse. Transposition of the coupling ensures that the
inverse agrees with the reverse numbered-point matching. Thus every
letter preserves the within-atom index $j$ except on a fraction at most
$\eta_{U_s}$ of the points, with $\eta_{U_s^*}=\eta_{U_s}$.

\medskip
\noindent\emph{Preservation of conjugation actions.}
For an atom-constant $f$ with $\|f\|_\infty\leq1$, define an atom-constant
function $g$ by $g_b=f_a$ if $(a,b)$ is good, and $g_b=0$ if $b$ is
unmatched. Expanding the matrix norm using the coupling and noting that
$T_{\sigma_U}f$ agrees with $g$ on the range of the numbered-point matching,
we obtain
\begin{align}
    \|UD_fU^*-D_g\|_2^2
    &=\sum_{a,b}m_{ab}|f_a-g_b|^2\leq4\eta_U,
    \label{eq:atom-matrix-comparison}\\
    \|T_{\sigma_U}f-g\|_{L^2(X)}^2&\leq4\eta_U.
    \label{eq:atom-function-comparison}
\end{align}
In particular, both actions have a common atom-constant approximation.
For $w=s_1\cdots s_\ell$, set $g_{\ell+1}=f$ and construct $g_j$ from
$g_{j+1}$ using the preceding rule for $U_{s_j}$, in decreasing order of
$j$. Each $g_j$ has sup norm at most one. By telescoping the two estimates
above and using isometric invariance,
\[
    \max\{\|U_wD_fU_w^*-D_{g_1}\|_2,
          \|T_{\sigma_w}f-g_1\|_{L^2(X)}\}
    \leq2\sum_{j=1}^\ell\sqrt{\eta_{U_{s_j}}}.
\]
The triangle inequality and \cref{eq:unmatched-atom-mass} now give
\cref{eq:permutation-conjugation-preservation} with $C=4\sqrt2$.

\medskip
\noindent\emph{Preservation of word relations.}
Let $a(x)$ be the atom index of $x\in X$, and set
$f_\epsilon(x):=\epsilon_{a(x)}$, so $D_{f_\epsilon}=S_\epsilon$.
By \cref{eq:permutation-conjugation-preservation} and
$\|U_wS_\epsilon U_w^*-S_\epsilon\|_2\leq2\|U_w-I_d\|_2$,
\[
    \|T_{\sigma_w}f_\epsilon-f_\epsilon\|_{L^2(X)}
    \leq C\sum_{j=1}^\ell\sqrt{\delta_{s_j}}+2\|U_w-I_d\|_2.
\]
Distinct atoms have independent signs with expected squared difference
$2$. Averaging the squared bound and applying Cauchy--Schwarz gives
\begin{equation}
    \label{eq:random-sign-atom-detection}
    \begin{aligned}
        2\Pr_x[a(\sigma_wx)\neq a(x)]
        &=\E_\epsilon\|T_{\sigma_w}f_\epsilon-f_\epsilon\|_{L^2(X)}^2\\
        &\leq O_\ell\left(\|U_w-I_d\|_2^2+
                    \sum_{j=1}^\ell\delta_{s_j}\right).
    \end{aligned}
\end{equation}
On a path using only numbered-point matchings, the within-atom index
never changes. Such a path that returns to its original atom therefore
returns to its original point. Since every intermediate permutation
preserves the uniform measure, a union bound gives
\[
    d_H(\sigma_w,\id_X)\leq
    \Pr_x[a(\sigma_wx)\neq a(x)]+\sum_{j=1}^\ell\eta_{U_{s_j}}.
\]
Combining \cref{eq:unmatched-atom-mass,eq:random-sign-atom-detection}
proves \cref{eq:permutation-relation-preservation}. Both assertions are
trivial for the empty word.
\end{proof}

The uniform normalization estimates of the preceding subsection make
the defects of the fixed outer generators vanish along the ultrafilter.
The proposition thus recovers their approximate permutation relations.
To handle the growing family of external labels, we next replace their
unitary matrices by an exact representation of the external group.

\subsection{Correction of external representations}
\label{subsec:external-representation-correction}

The same external letter may occur in several arithmetic tests, with
quite different probabilities. For example, a digit of the output
symbol may be constant on most evaluation points. An error estimate
averaged over the uniform law on $F_E$ would give little information
at such a digit.

We describe the correction needed for both versions of the word tests.
Suppress the sequence index and set $F:=F_E$, $N:=N_E$. Write $U(h)$
for the matrix assigned to $u_h$, with $U(1_F)=I_d$. For each query
position $j$ of each test type $t$, let $h_1,\ldots,h_N$ be the
corresponding address list in \cref{def:arithmetic-word-tests}(iv).
Thus, for uniform $i\in[N]$, the law of $h_i$ is the law of
$\phi_E(\ell)$ for $\ell\sim\mu_{E,t,j}$.

We seek an integer $d'\geq d$ with $d'/d=1+o(1)$ and a representation
$\rho:F\to\mathrm U(d')$ such that, writing $U^+(h):=U(h)\oplus I_{d'-d}$,
\begin{equation}
    \label{eq:external-common-correction}
    \max_{s\in\mathcal S_P}\|U^+(\bar s)-\rho(\bar s)\|_2=o(1),
    \qquad
    \frac1N\sum_{i=1}^N\|U^+(h_i)-\rho(h_i)\|_2^2=o(1).
\end{equation}
The same $\rho$ must work for all lists. The first estimate preserves
the anchor relations. The second will allow us to replace the external
letters in the arithmetic tests under their original joint laws.

\paragraph{The full multiplication table.}
In this case we use the following correction result for arbitrary
finite groups. We will also use it after passage to permutations,
where \cref{eq:point-external-multiplication} gives control of all
products in both versions.

\begin{lemma}[Correction of finite-group representations]
\label[lemma]{lem:external-representation-correction}
Let $F$ be a finite group and $U:F\to\mathrm U(d)$ be a map. For a
probability distribution $\nu$ on $F$, set
\begin{equation}
    \label{eq:external-representation-defects}
    \eta_\nu:=\E_{h\sim\nu,\,k\sim F}
    \|U(h)U(k)-U(hk)\|_2^2,
    \qquad \eta:=\eta_{\operatorname{Unif}(F)},
\end{equation}
where $h$ and $k$ are sampled independently.
There exist an integer $d\leq d'\leq(1+16\eta)d$ and a unitary
representation $\rho:F\to\mathrm U(d')$ such that, for every $\nu$,
\begin{equation}
    \label{eq:external-representation-correction}
    \E_{h\sim\nu}\|U(h)\oplus I_{d'-d}-\rho(h)\|_2^2
    \leq C(\eta+\eta_\nu),
\end{equation}
where the norm on the left is normalized in dimension $d'$ and $C$
is an absolute constant. The same representation and embedding of
$\mathbb C^d$ into $\mathbb C^{d'}$ serve all distributions $\nu$.
\end{lemma}

The proof, given in \cref{app:external-representation-correction},
uses the regular representation to convert the multiplication defect
into the defect of an almost invariant subspace, which is then rounded
to an invariant subspace.

For the full multiplication table, \cref{eq:word-external-multiplication}
controls $\eta$ and $\eta_\nu$ for the law of each address list and
each point mass at a generator reduction. If the word residual tends
to zero, all these defects tend to zero, since each branch, including
the event of successful external draws, has probability bounded below.
Thus \cref{lem:external-representation-correction} gives
\cref{eq:external-common-correction}. For this version one may proceed
directly to \cref{subsec:uniform-external-normalization}.

\subsection{Sparse multiplication tests}
\label{subsec:sparse-multiplication}

The full table uses a separate product for every pair in $F\times F$.
We now prove \cref{eq:external-common-correction} using only the
$O(N)$ products in \cref{eq:sparse-generator,eq:sparse-list}.
The products with a generator on the left will determine the
representation. For each occurrence of an address $h_i$, the one
additional product $h_i k_i$ will suffice to compare $U^+(h_i)$
with $\rho(h_i)$.

\begin{lemma}[Correction of sparse multiplication tests]
\label[lemma]{lem:sparse-multiplication-correction}
Let $E$ and $d$ vary along a sequence. With the notation above, suppose
that $U:F\to\mathrm U(d)$ satisfies $U(1_F)=I_d$ and
\begin{align}
    \E_{t\sim F}\|U(\bar s)U(t)-U(\bar s t)\|_2^2&=o(1)
    \qquad(s\in\mathcal S_P),\label{eq:sparse-generator-defect}\\
    \E_{i\sim[N]}\|U(h_i)U(k_i)-U(h_i k_i)\|_2^2&=o(1)
    \qquad\text{for each list},\label{eq:sparse-list-defect}
\end{align}
where the $k_i$ are chosen as in \cref{eq:sparse-list}. Then there
exist $d'\geq d$ with $d'/d=1+o(1)$ and an exact unitary
representation $\rho:F\to\mathrm U(d')$ satisfying
\cref{eq:external-common-correction} simultaneously for all lists.
\end{lemma}

\begin{proof}
\noindent\emph{Correction on the generators.}
Let $\lambda$ be the left regular action of $F$ on the first factor
of $\ell^2(F)\otimes\mathbb C^d$. Define the isometry
$V:\mathbb C^d\to\ell^2(F)\otimes\mathbb C^d$ by
\[
    V\xi:=|F|^{-1/2}\sum_{t\in F}\ket t\otimes U(t)^*\xi.
\]
The coordinates at $\ket{\bar s t}$ of $\lambda(\bar s)V$ and
$VU(\bar s)$ are $|F|^{-1/2}U(t)^*$ and
$|F|^{-1/2}U(\bar s t)^*U(\bar s)$, respectively. Hence
\begin{equation}
    \label{eq:sparse-intertwining}
    \frac1d\|\lambda(\bar s)V-VU(\bar s)\|_F^2
    =\E_{t\sim F}\|U(\bar s)U(t)-U(\bar s t)\|_2^2=o(1).
\end{equation}
In particular, the projection $P_0:=VV^*$ satisfies
\[
    \|\lambda(\bar s)P_0\lambda(\bar s)^*-P_0\|_F
    \leq 2\|\lambda(\bar s)V-VU(\bar s)\|_F=o(\sqrt d).
\]

Consider the conjugation representation of $F$ on matrices with the
Frobenius inner product. The orthogonal projection of $P_0$ onto its
invariant subspace is
\[
    B:=\E_{t\sim F}\lambda(t)P_0\lambda(t)^*.
\]
Pulling this representation back to $P$ preserves the invariant
subspace since $P\to F$ is surjective. Thus \cref{eq:prelim-property-T},
with a constant independent of $E$, gives $\|B-P_0\|_F=o(\sqrt d)$.
The spectral projection $P_1:=\mathbf 1_{[1/2,1]}(B)$ commutes with
$\lambda$ and satisfies
\[
    \|P_1-P_0\|_F\leq 2\|B-P_0\|_F=o(\sqrt d),
    \qquad
    |\rank(P_1)-d|\leq\|P_1-P_0\|_F^2=o(d).
\]
Indeed, in an eigenbasis of $B$ the projection $P_1$ minimizes
$\|B-R\|_F^2=\Tr(B^2)+\Tr((I-2B)R)$ over projections $R$.
The rank estimate follows by expanding the squared distance between
the two projections.

If $\rank(P_1)<d$, adjoin $d-\rank(P_1)$ trivial summands to the
ambient representation and include them in the invariant subspace,
extending $V$ by zero. Write $P'$ for the resulting projection and
$d':=\rank(P')=\max\{d,\rank(P_1)\}$. Then
$\|(I-P')V\|_F\leq\|P_1-P_0\|_F=o(\sqrt d)$.
Extend the polar partial isometry of $P'V$ to an isometry
$T:\mathbb C^d\to\operatorname{ran}(P')$. If $\sigma_j$ are the
singular values of $P'V$, then
\[
    \|T-P'V\|_F^2=\sum_j(1-\sigma_j)^2
    \leq\sum_j(1-\sigma_j^2)=\|(I-P')V\|_F^2.
\]
In particular $\|T-V\|_F=o(\sqrt d)$. Identify
$\operatorname{ran}(P')$ with $\mathbb C^{d'}$ so that $T$ is the
inclusion into the first $d$ coordinates, and let $\rho$ be the
restriction of $\lambda$ to this subspace. On the first $d$ columns,
\cref{eq:sparse-intertwining} gives
\[
    \|\lambda(\bar s)T-TU(\bar s)\|_F
    \leq 2\|T-V\|_F+\|\lambda(\bar s)V-VU(\bar s)\|_F=o(\sqrt d).
\]
The remaining columns contribute at most $4(d'-d)=o(d)$ to the
squared Frobenius error. This proves the first estimate in
\cref{eq:external-common-correction}.

\medskip
\noindent\emph{Correction on the address lists.}
Set $A(t):=\rho(t)^*U^+(t)$ for $t\in F$. The generator estimate
and \cref{eq:sparse-generator-defect} give
\[
    \E_{t\sim F}\|A(\bar s t)-A(t)\|_2^2
    =\E_{t\sim F}\|U^+(\bar s t)-\rho(\bar s)U^+(t)\|_2^2=o(1).
\]
Apply \cref{eq:prelim-property-T} a second time, now to the action
$(R(h)A)(t):=A(h^{-1}t)$ on matrix-valued functions with squared norm
$\E_{t\sim F}\|A(t)\|_2^2$. By a change of variable, the left-hand
side above is the squared displacement of $A$ under $R(\bar s)$.
The invariant functions are the constants, so, writing
$B_0:=\E_{t\sim F}A(t)$, we have
\[
    \E_{t\sim F}\|A(t)-B_0\|_2^2=o(1).
\]
It remains to remove the common right factor $B_0$ in the approximation
of $U^+(t)$ by $\rho(t)B_0$.

Fix a list $h_1,\ldots,h_N$. The $k_i$ are pairwise distinct, as are
the $h_i k_i$. Thus for uniform $i$ both distributions have point
masses at most $1/N=168/|F|$. In particular,
\[
    \E_i\bigl(\|A(k_i)-B_0\|_2^2+\|A(h_i k_i)-B_0\|_2^2\bigr)
    \leq 336\,\E_{t\sim F}\|A(t)-B_0\|_2^2=o(1).
\]
Subtracting cancels $B_0$ and gives
\[
    \E_i\|U^+(h_i k_i)-\rho(h_i)U^+(k_i)\|_2^2
    =\E_i\|A(h_i k_i)-A(k_i)\|_2^2=o(1).
\]
By \cref{eq:sparse-list-defect}, we can replace $U^+(h_i k_i)$ by
$U^+(h_i)U^+(k_i)$ with vanishing mean squared error. Cancelling the
unitary $U^+(k_i)$ on the right proves the second estimate in
\cref{eq:external-common-correction}. The representation and embedding
were chosen using only the generator tests, so the same choices serve
all lists.
\end{proof}

\subsection{Uniform control of external actions}
\label{subsec:uniform-external-normalization}

The corrected external representation is close to the original
assignments under the query marginals. To realize its action by
permutations, however, we need uniform control of its normalization
defect over the entire external group. Property (T) supplies this
control through a tensor-square representation.

\begin{proposition}[Uniform normalization of external actions]
\label[proposition]{prop:uniform-external-normalization}
Let $P$ be a finitely generated group with property (T), with generating
set $\mathcal S_P$ and Kazhdan constant $\kappa>0$ as in
\cref{eq:prelim-property-T}. Let $F$ be a finite quotient of $P$,
write $\bar s$ for the image of $s\in P$ in $F$, and let
$\rho:F\to\mathrm U(d)$ be a unitary representation. For a unital
abelian $*$-subalgebra $\mathcal Z\subseteq M_d(\mathbb C)$, set
$\Delta:=\max_{s\in\mathcal S_P}\delta_{\mathcal Z}(\rho(\bar s))$,
where $\delta_{\mathcal Z}$ is defined in
\cref{eq:abelian-normalization-defect}. Then the following hold.
\begin{enumerate}[label=(\roman*)]
    \item \textbf{Uniform normalization.}
    \begin{equation}
        \label{eq:external-uniform-defect}
        \sup_{h\in F}\delta_{\mathcal Z}(\rho(h))
        \leq 8\kappa^{-2}\Delta.
    \end{equation}
    \item \textbf{Uniform sign approximation.}
    \begin{equation}
        \label{eq:external-uniform-signs}
        \sup_{h\in F}\sup_{a\in\operatorname{Sign}(\mathcal Z)}
        \inf_{b\in\operatorname{Sign}(\mathcal Z)}
        \|\rho(h)a\rho(h)^*-b\|_2^2
        \leq64\kappa^{-2}\Delta.
    \end{equation}
    \item \textbf{Uniform commutation.} For every $A\in M_d(\mathbb C)$,
    \begin{equation}
        \label{eq:external-uniform-commutation}
        \sup_{h\in F}\|A\rho(h)-\rho(h)A\|_2
        \leq\frac{2}{\kappa}\max_{s\in\mathcal S_P}
        \|A\rho(\bar s)-\rho(\bar s)A\|_2.
    \end{equation}
\end{enumerate}
\end{proposition}

\begin{proof}
\noindent\emph{The tensor-square witness.}
Let $p_1,\ldots,p_m$ be the minimal projections of $\mathcal Z$,
with weights $w_a:=\tau(p_a)$. Write $\mathcal L:=L^2(M_d(\mathbb C))$
for the matrix Hilbert space with inner product
$\langle A,B\rangle=\tau(A^*B)$, and $\overline{\mathcal L}$ for its
conjugate Hilbert space. On $\mathcal L\otimes\overline{\mathcal L}$,
define the unitary representation and the vector
\[
    \Pi(h):=\Ad\rho(h)\otimes\overline{\Ad\rho(h)},
    \qquad
    \Omega:=\sum_{a=1}^m\frac{p_a\otimes\overline{p_a}}{\sqrt{w_a}},
\]
where $\Ad\rho(h)A=\rho(h)A\rho(h)^*$ and the overline denotes the
corresponding vector or operator on the conjugate space. Orthogonality
of the projections gives $\|\Omega\|^2=\sum_a w_a=1$.
For $h\in F$, let $m_{ab}(h)=\tau(p_b\rho(h)p_a\rho(h)^*)$ be the
atom coupling of \cref{eq:atom-coupling}. Expanding the inner product
of the two tensor-square vectors gives
\begin{equation}
    \label{eq:external-tensor-overlap}
    S(h):=\langle\Omega,\Pi(h)\Omega\rangle
    =\sum_{a,b}\frac{m_{ab}(h)^2}{\sqrt{w_aw_b}}.
\end{equation}

For a fixed $h$, abbreviate $m_{ab}=m_{ab}(h)$ and put
$x_{ab}=m_{ab}/w_a$, $y_{ab}=m_{ab}/w_b$. Both ratios lie in $[0,1]$.
By \cref{eq:atom-coupling-defect,eq:external-tensor-overlap},
\[
    \delta_{\mathcal Z}(\rho(h))=\sum_{a,b}m_{ab}(2-x_{ab}-y_{ab}),
    \qquad S(h)=\sum_{a,b}m_{ab}\sqrt{x_{ab}y_{ab}}.
\]
For $x,y\in[0,1]$, the inequalities
$\sqrt{xy}\leq(x+y)/2$ and $\sqrt{xy}\geq xy\geq x+y-1$ yield
$2-x-y\leq2(1-\sqrt{xy})\leq2(2-x-y)$.
Since $\sum_{a,b}m_{ab}=1$ and $S(h)$ is real, we obtain
\begin{equation}
    \label{eq:external-overlap-defect}
    \delta_{\mathcal Z}(\rho(h))
    \leq\|\Pi(h)\Omega-\Omega\|^2
    =2(1-S(h))\leq2\delta_{\mathcal Z}(\rho(h)).
\end{equation}

\medskip
\noindent\emph{Uniform normalization.}
For any unitary representation $R$ of $F$ on a Hilbert space
$\mathcal K$, regard $R$ as a representation of $P$ through the quotient.
By \cref{eq:prelim-property-T}, for $v\in\mathcal K$,
\begin{equation}
    \label{eq:finite-quotient-displacement}
    \sup_{h\in F}\|R(h)v-v\|
    \leq2\operatorname{dist}(v,\mathcal K^F)
    \leq\frac2\kappa\max_{s\in\mathcal S_P}\|R(\bar s)v-v\|,
\end{equation}
where $\mathcal K^F$ is the invariant subspace. The first inequality
follows by subtracting the orthogonal projection onto $\mathcal K^F$.
Applying this estimate to $\Pi$ and $\Omega$, and using
\cref{eq:external-overlap-defect} at both the generators and $h$, gives
\[
    \delta_{\mathcal Z}(\rho(h))
    \leq\|\Pi(h)\Omega-\Omega\|^2
    \leq4\kappa^{-2}\max_{s\in\mathcal S_P}
    \|\Pi(\bar s)\Omega-\Omega\|^2
    \leq8\kappa^{-2}\Delta.
\]
This proves \cref{eq:external-uniform-defect}.

\medskip
\noindent\emph{Sign approximation and commutation.}
Fix $h\in F$ and an atom sign $a=\sum_i\epsilon_i p_i$ in $\mathcal Z$.
Use the atom matching of \cref{prop:permutation-realization} for
$U=\rho(h)$, assigning the source sign to each matched target atom
and $+1$ to every unmatched target atom. The resulting sign
$b=\sum_j\epsilon'_j p_j$ satisfies, by the coupling comparison in
\cref{eq:atom-matrix-comparison,eq:unmatched-atom-mass},
\[
    \|\rho(h)a\rho(h)^*-b\|_2^2
    =\sum_{i,j}m_{ij}(h)|\epsilon_i-\epsilon'_j|^2
    \leq4\eta_U\leq8\delta_{\mathcal Z}(\rho(h)),
\]
where $\eta_U$ is the unmatched coupling mass. Together with (i),
this proves \cref{eq:external-uniform-signs}.
Finally, apply \cref{eq:finite-quotient-displacement} to the adjoint
representation $R(h)=\Ad\rho(h)$ on $\mathcal L$, with $v=A$.
Since $\|\rho(h)A\rho(h)^*-A\|_2=\|\rho(h)A-A\rho(h)\|_2$,
we obtain \cref{eq:external-uniform-commutation}.
\end{proof}

The uniform control concerns the corrected representation. The original
assignments are close to it at the generators and under the query
marginals, as in \cref{eq:external-common-correction}.
\subsection{Proof of the point-model recovery theorem}
\label{subsec:point-model-recovery-proof}

\begin{proof}[Proof of \cref{thm:point-model-recovery}]
\noindent\emph{Correction of the unitary assignment.}
Let $d_n$ be the dimension of $\mathsf U_n$, and write
$U_n(h):=U_{u_h,n}$ for $h\in F_n$, with $U_n(1)=I$.
The external multiplication tests in \cref{def:arithmetic-word-tests}(iv)
have vanishing conditional residuals, since their successful branches
have weights bounded below independently of $n$.
For the full table, apply \cref{lem:external-representation-correction}
as in \cref{subsec:external-representation-correction}. For the sparse
tests, apply \cref{lem:sparse-multiplication-correction}. In either
case \cref{eq:external-common-correction} gives exact representations
$\rho_n:F_n\to\mathrm U(d_n')$ with $d_n'/d_n=1+o(1)$ and
\begin{equation}
    \label{eq:point-corrected-external-approximation}
    \E_{h\sim\nu_n}\|U_n(h)\oplus I-\rho_n(h)\|_2^2=o(1)
\end{equation}
for each law $\nu_n$ of $\phi_{E_n}(\ell)$ with
$\ell\sim\mu_{E_n,t,j}$ and for each point mass at a generator
reduction.
Extend every matrix in $\mathsf U_n$ by the identity on the additional
$d_n'-d_n$ coordinates, writing $U_{v,n}^+$ for this extension. Replace
$U_{u_h,n}^+$ by $\rho_n(h)$ and denote the resulting assignment by
$\widetilde{\mathsf U}_n$.

Identity extension does not increase word residuals, and adds at most
$4(d_n'-d_n)/d_n'=o(1)$ to the negative pin residual.
The corrected multiplication tests hold exactly, and the anchor
residuals remain $o(1)$ by \cref{eq:point-corrected-external-approximation}.
For any other sampled word $w$, telescoping and Cauchy--Schwarz give
\[
    \|\widetilde U_{w,n}-U_{w,n}^+\|_2^2
    \leq L_0\sum_{u_h^{\pm1}\text{ occurring in }w}
        \|\rho_n(h)-(U_n(h)\oplus I)\|_2^2.
\]
Only arithmetic words among these tests involve external letters.
Each query contributes at most a constant number of occurrences of
its address or inverse. Dropping the indicator of a forbidden pattern
can only increase the expectation of the nonnegative bound above.
We can therefore estimate each contribution under its own address
marginal.
Thus \cref{eq:point-corrected-external-approximation}
implies $\operatorname{err}_{\mathsf W_{E_n}}(\widetilde{\mathsf U}_n)=o(1)$.
Hereafter write $\mathsf U_n$ for the corrected assignment, in dimension
$d_n'$, so $U_{u_h,n}=\rho_n(h)$.

\medskip
\noindent\emph{Recovery of permutations.}
Fix a nonprincipal ultrafilter $\omega$. By
\cref{prop:finite-coordinate-centers}, obtain abelian algebras
$\mathcal Z_n$ and unitaries $\widehat y_n\in\mathcal Z_n$ with
$\widehat y_n^p=I$ and $\|U_{y,n}-\widehat y_n\|_2\to_\omega0$.
The normalization defects $\delta_{\mathcal Z_n}(U_{s,n})$ tend to zero
along $\omega$ for all $s\in\mathcal S_\Lambda$.
For unitaries $A,B$, the definition of the defect and contractivity
of the orthogonal projection $I-E_{\mathcal Z}$ give
\[
    \sqrt{\delta_{\mathcal Z}(B)}
    \leq\sqrt{\delta_{\mathcal Z}(A)}+2\sqrt2\|A-B\|_2.
\]
The anchor relations therefore imply
$\max_{g\in\mathcal S_P}\delta_{\mathcal Z_n}(\rho_n(\bar g))\to_\omega0$.
By \cref{eq:external-uniform-defect}, we have
\begin{equation}
    \label{eq:point-all-normalization-defects}
    \Delta_n:=\max\left\{\max_{s\in\mathcal S_\Lambda}
    \delta_{\mathcal Z_n}(U_{s,n}),\
    \sup_{h\in F_n}\delta_{\mathcal Z_n}(\rho_n(h))\right\}
    \to_\omega0.
\end{equation}
Apply \cref{prop:permutation-realization} to all these unitaries jointly
on the point set $X_n$ of \cref{eq:atom-point-space}. Denote the resulting
permutations by $\sigma_{n,s}$ and $V_{n,h}$, with $V_{n,1}=\id_{X_n}$
(the empty word).
By \cref{eq:permutation-relation-preservation}, every tested fixed outer
relation has Hamming defect tending to zero along $\omega$.
Applying the same estimate to the external product and anchor words gives
\[
    \begin{aligned}
        \sup_{h,k\in F_n}d_H(V_{n,h}V_{n,k},V_{n,hk})&=O(\Delta_n),\\
        d_H(\sigma_{n,g},V_{n,\bar g})
        &\leq O(\Delta_n+\|U_{g,n}-\rho_n(\bar g)\|_2^2),
        \qquad g\in\mathcal S_P.
    \end{aligned}
\]
For $s\in\mathcal S_K$, the tested commutations between $K$ and $P$,
together with the anchors and \cref{eq:external-uniform-commutation}, give
$\sup_{h\in F_n}\|U_{s,n}\rho_n(h)-\rho_n(h)U_{s,n}\|_2\to_\omega0$.
Applying \cref{eq:permutation-relation-preservation} to the commutator
word of length four yields
$\sup_{h\in F_n}d_H(\sigma_{n,s}V_{n,h},V_{n,h}\sigma_{n,s})\to_\omega0$.
This proves (i) and (ii) along $\omega$.

\medskip
\noindent\emph{Recovery of the scalar signal.}
Write $\widehat y_n=\sum_a\zeta_p^{c_{n,a}}p_{n,a}$, where $p_{n,a}$ are
the minimal projections of $\mathcal Z_n$ and $c_{n,a}\in\mathbb F_p$.
Define $f_n(a,j):=c_{n,a}$ on $X_n$, so $\widehat y_n=D_{\zeta_p^{f_n}}$.
The marker bound \cref{eq:nonzero-phase-bound} and phase recovery imply
$\lim_\omega\|\widehat y_n-I\|_2\geq1/3$. Since
$\|\widehat y_n-I\|_2^2\leq4\operatorname{wt}(f_n)$, we obtain
$\lim_\omega\operatorname{wt}(f_n)\geq1/36$.

\medskip
\noindent\emph{Transfer of phase constraints.}
For an ordered expansion $\mathsf A=((c_j,w_j))_{j=1}^r$ as in
\cref{def:phase-word}, write $A_nf_n:=\sum_j c_jT_{n,w_j}f_n$.
If $r$ and all $|w_j|$ are bounded by a fixed $B$, put
$e_n:=C_{p,B}(\|U_{y,n}-\widehat y_n\|_2+\sqrt{\Delta_n})$
for a sufficiently large constant $C_{p,B}$. Then telescoping,
\cref{eq:permutation-conjugation-preservation,eq:point-all-normalization-defects}
and $\widehat y_n=D_{\zeta_p^{f_n}}$ give
\begin{equation}
    \label{eq:point-phase-comparison}
    \begin{aligned}
        \|U_{\mathsf W_y(\mathsf A),n}-D_{\zeta_p^{A_nf_n}}\|_2
        &\leq\sum_{j=1}^r
        \|U_{w_j,n}U_{y,n}^{[c_j]_p}U_{w_j,n}^*
            -D_{\zeta_p^{c_jT_{n,w_j}f_n}}\|_2\\
        &\leq e_n\to_\omega0.
    \end{aligned}
\end{equation}
Here the bound is uniform in the outer letters, including the external
labels: each phase power costs at most $p-1$ times the phase approximation
error, and each conjugation costs at most $CB\sqrt{\Delta_n}$.
For every $q:X_n\to\mathbb F_p$, the separation of the $p$-th roots of
unity gives $\|D_{\zeta_p^q}-I\|_2^2\geq4\sin^2(\pi/p)\operatorname{wt}(q)$.
Hence
\begin{equation}
    \label{eq:point-phase-weight-bound}
    \operatorname{wt}(A_nf_n)\leq
    O_p(\|U_{\mathsf W_y(\mathsf A),n}-I\|_2^2+e_n^2).
\end{equation}
For signal invariance, use $A=g-1$ with $g\in\mathcal S_K$ and note
that replacing the tested $y^{-1}$ by $y^{p-1}$ costs
$\|U_{y,n}^p-I\|_2=o(1)$.
For panel affineness, take $A=hh'-h-h'+1$. These yield the invariance
in (iii) and the tests in (iv). For each arithmetic type $t$, use the
ordered expansion of $A=\prod_j\frac{1+(-1)^{\beta_j}a_j}{2}$.
Its evaluation is $M_{n,t,\xi,\beta}f_n$. The bounds
on arity and word length allow a common $B$ for all these tests.
Multiplying \cref{eq:point-phase-weight-bound} by
$\mathbf 1_{\{Q_{E_n,t,\xi}(\beta)=0\}}$ and averaging under the original
joint law of $(\xi,\beta)$ proves (v) along $\omega$, since the mean
squared residual of this branch tends to zero and $e_n\to_\omega0$.

Finally, sum the finitely many nonnegative defects above (including
the uniform suprema and $\max(0,1/36-\operatorname{wt}(f_n))$). Their sum
converges to zero along $\omega$. Choose strictly increasing indices
at which it is less than $1/j$ at the $j$-th index. On this ordinary
subsequence, all assertions of \cref{thm:point-model-recovery} hold.
\end{proof}

\section{Affine chamber codes: repair and distance}
\label{sec:affine-chamber-codes}

The point-model recovery theorem gives a field-valued signal whose
panel-affineness constraints hold with vanishing error. To use the
projection-distance principle of \cref{eq:projection-distance-principle},
we need to repair such a signal into a linear code of positive relative
minimum distance. The code must also be invariant under the commuting
symmetries that will implement the translated bit queries.

In this section we establish the required coding theorem for an abstract
chamber geometry. Its hypotheses will be verified on expanding
permutation components in the next section. The main issue is to retain
both distance and local agreement after removing the errors in the
geometry itself.

\paragraph{Relation to earlier work.}
In the regular action of a finite quotient of $\Phi$ in which the pair
groups embed, the orbits of the panel and pair groups are cosets.
This connects our construction to the coset complexes of Kaufman and
Oppenheim~\cite{KO23} for groups of elementary matrices. On a variant of
these complexes, Dinur, Liu and Zhang~\cite{DLZ25} assign values to
triangles so that the restriction at every edge is a Reed--Solomon word.
On each full star we require affine functions on panels, including
multivariate affine functions on panels modeled on $\mathbb F_p^m$.
We adapt the greedy procedure of~\cite[Section~5.2]{DLZ25}.
Approximate actions may produce malformed corners, so we prune the
complex and restrict the full star codes to the surviving positions.
We prove distance and repair on each retained component.

\begin{definition}[Glued chamber complex]
\label[definition]{def:glued-chamber-complex}
Recall the panel groups $H_i$ and pair groups $L_{ij}$ from
\cref{def:panel-groups,prop:panel-group-structure}, with
$m=\dim_{\mathbb F_p}V$. For a finite group $A$ and a positive integer
$N$, take three disjoint sets $P_{12},P_{13},P_{23}$ of size $N$,
with a free $A\times L_{ij}$-action on $P_{ij}$.
For each $i\in[3]$, fix an $A\times H_i$-equivariant bijection
between the two sets whose indices contain $i$.
These bijections, and their inverses in the reverse direction,
are called the panel gluings.

The resulting incidence structure consists of the following objects.
A \emph{vertex} of type $ij$ is an $L_{ij}$-orbit in $P_{ij}$.
A \emph{panel} of type $i$ is an $H_i$-orbit in one of the two
relevant sets. An \emph{edge} of type $i$ is a pair of panels
identified by the gluing; its endpoints are their respective vertices.
A \emph{corner} is a point of $P_{ij}$ together with its two incident
edges. A \emph{triangle} is a triple of corners, one in each of the
three sets, matched to one another by all three gluings.
Each corner belongs to at most one triangle. Parallel edges are allowed,
and triangles are counted with their corner incidences.

On a vertex of type $ij$, the free transitive $L_{ij}$-action identifies
its corners with the mixed Heisenberg star of
\cref{eq:heisenberg-panels}, of parameter $m$ for $ij=12,13$
and parameter $1$ for $ij=23$.
A word on a panel is \emph{affine} if, in the additive coordinates
of that panel, it is a constant plus an $\mathbb F_p$-linear form.
A word on the full star of a vertex is panel-affine if its restriction
to every incident panel is affine. These conditions are independent of
the choice of the torsor origin.
\end{definition}

\paragraph{Incidence measures.}
In the original complex, sample a uniform corner among the $3N$ corners.
Its vertex, and a uniform one of its two incident edges, induce the
vertex and edge measures, respectively. Thus a vertex of type $ij$
has mass $|L_{ij}|/(3N)$, and an edge of type $i$ has mass $|H_i|/(3N)$.
The panel measure is obtained by choosing a uniform corner and then
one of its two incident panels uniformly. On a nonempty set of surviving
triangles, we instead sample a uniform surviving triangle and a uniform
face of the specified dimension. All these measures count incidences
with multiplicity.

\paragraph{Limiting geometry.}
Consider a sequence of such complexes with parameters $A_n,N_n$.
For a nonprincipal ultrafilter $\omega$, the measured ultraproduct of
a corner space consists of sequences of subsets $(B_n)_n$, identified
when $\lim_\omega |B_n\triangle B_n'|/N_n=0$, with measure
$\lim_\omega |B_n|/N_n$; we take the completion for the symmetric-difference
metric. When all but $o(N_n)$ corners close to triangles, the gluings
identify the three limiting probability spaces. The $H_i$-actions on
these spaces then induce measure-preserving panel moves on their common
measured ultraproduct. A measurable set is \emph{panel-invariant} if it
is invariant, modulo null sets, under every such move.

\begin{theorem}[Repair and distance of affine chamber codes]
\label[theorem]{thm:affine-chamber-code}
For each fixed $m\geq1$ there is a threshold $p_0(m)$ such that the
following holds for every fixed odd prime $p\geq p_0(m)$ and integer
$q_0\geq1$. Let a sequence of glued chamber complexes as in
\cref{def:glued-chamber-complex} satisfy:
\begin{enumerate}[label=(\alph*)]
    \item All but $o(N_n)$ corners belong to triangles. An
    $A_n$-invariant set of $o(N_n)$ corners is initially erased,
    including all malformed corners; erasing a triangle erases all
    three of its corners.
    \item In every nonprincipal measured ultraproduct of these
    complexes, each panel-invariant measurable set of positive
    measure has measure at least $1/q_0$.
\end{enumerate}
Then, for all sufficiently large $n$, there is an $A_n$-invariant set
$\mathcal X_n$ of surviving, nonerased triangles with
$|\mathcal X_n|/N_n=1-o(1)$, and an $A_n$-invariant linear code
$\mathcal C_n\subseteq\mathbb F_p^{\mathcal X_n}$, such that:
\begin{enumerate}[label=(\roman*)]
    \item \textbf{Distance.} There exists $c=c(q_0,m,p)>0$, independent
    of $n$, such that $\operatorname{wt}(v)\geq c$ for every nonzero
    $v\in\mathcal C_n$, with weight normalized on $\mathcal X_n$.
    \item \textbf{Repair.} Suppose scalar words on the three original
    corner spaces fail panel affineness on $o(1)$ of the panels
    (in the original panel measure) and disagree on only $o(N_n)$
    positions matched by the gluings. Then there exists
    $v_n\in\mathcal C_n$ whose value, pulled back to the three corners
    of each surviving triangle, differs from these input words on
    only $o(1)$ of the surviving corners.
\end{enumerate}
The surviving set and the code depend only on the geometry and initial
erasures.
\end{theorem}

In our application $q_0$ is the order of a finite group that depends on
$p$, so it is important that the threshold $p_0(m)$ depends only on $m$.

The proof first establishes local agreement and spectral estimates on
mixed Heisenberg stars. We then prune the complex, preserving almost all
of its mass and enough expansion to prove global distance and repair.
Finally, we give a realization of the required geometry from approximate
permutation actions.

\subsection{Local affine codes on Heisenberg stars}
\label{subsec:local-affine-codes}

We first study the full star of a vertex, before any corners are
removed. Write $V=\mathbb F_p^m$, $m\geq1$, and recall the two panel
families in $\mathsf H(V)=V\times\mathbb F_p\times V$ from
\cref{eq:heisenberg-panels}:
$R_{y,z}=\{(x,y,z):x\in V\}$ and
$L_{x,u}=\{(x,y,u+yx):y\in\mathbb F_p\}$.

\begin{definition}[Mixed affine code]
\label[definition]{def:mixed-affine-code}
Let $\mathcal C_{\mathrm{row}},\mathcal C_{\mathrm{line}}\subseteq
\mathbb F_p^{\mathsf H(V)}$ be the spaces of functions affine on every
row and every skew line, respectively. The \emph{mixed affine code} is
$\mathcal H_m:=\mathcal C_{\mathrm{row}}\cap\mathcal C_{\mathrm{line}}$.
On a row, affineness means a constant plus a linear form on $V$.
\end{definition}

Two distinct affine functions on a panel differ on at least a
$1-1/p$ fraction of it, since a nonzero affine function has either
no zeros or a hyperplane of zeros.

\begin{lemma}[Expansion of mixed Heisenberg links]
\label[lemma]{lem:mixed-star-expansion}
The bipartite incidence graph of rows and skew lines, with one edge
per chamber, has nonconstant singular norm at most $\gamma:=p^{-1/2}$
for its normalized averaging operator.
\end{lemma}

\begin{proof}
Equip each panel family with its uniform probability measure. The
operator from line functions to row functions is
$(Kg)(y,z)=\E_{x\sim V}g(x,z-yx)$.
Decompose the intercept and row coordinates $u,z$ into additive
characters $\chi:V\to\mathbb C$ of modulus one. On functions of the
form $g(x,u)=g_0(x)\chi(u)$ the corresponding block is
$(K_\chi g_0)(y)=\E_x\chi(-yx)g_0(x)$.
The trivial character gives averaging. For nontrivial $\chi$, the
$p$ characters $x\mapsto\chi(yx)$, $y\in\mathbb F_p$, are orthonormal
in $L^2(V)$. Bessel's inequality gives
\[
    \|K_\chi g_0\|_2^2
    =\frac1p\sum_y|\E_x\chi(-yx)g_0(x)|^2
    \leq\frac1p\|g_0\|_2^2,
\]
with probability-normalized norms. Orthogonality of the Fourier blocks
proves the claim. In particular, the normalized link walk has second
largest eigenvalue at most $\gamma$.
\end{proof}

\begin{lemma}[Agreement on a mixed Heisenberg star]
\label[lemma]{lem:mixed-star-agreement}
For each $m\geq1$ there are constants $B_m\geq1$ and $t_m>0$,
independent of $p\geq37$, with the following properties.
\begin{enumerate}[label=(\roman*)]
    \item Let $X\in\mathcal C_{\mathrm{row}}$ and
    $Y\in\mathcal C_{\mathrm{line}}$ have chamber disagreement
    $t:=\Pr_{(x,y,z)\sim\mathsf H(V)}[X(x,y,z)\ne Y(x,y,z)]<t_m$.
    There exists $Q\in\mathcal H_m$ satisfying
    \begin{equation}
        \label{eq:mixed-star-agreement}
        \max\{\Pr_R[Q|_R\ne X|_R],\Pr_L[Q|_L\ne Y|_L]\}
        \leq B_m t,
    \end{equation}
    where $R,L$ are uniform panels in their respective families.
    \item Every nonzero $Q\in\mathcal H_m$ has
    $\operatorname{wt}(Q)\geq1-(5m+1)/p$.
\end{enumerate}
\end{lemma}

The proof is given in \cref{app:mixed-star-agreement}. For $m=1$,
$\mathcal H_1$ is the degree-one case of the vertex code of Dinur, Liu
and Zhang. Their agreement bound for more general degrees is of order
$t^{1/3}$~\cite[Theorem~38 and Corollary~39]{DLZ25}. For affine
functions, finite differences give the linear bound in
\cref{eq:mixed-star-agreement}. The bound counts whole panels on which
the two views differ. Both lemmas
apply to every full vertex star, with parameter
$m$ or $1$ according to its type.

\subsection{Spectral estimates for chamber complexes}
\label{subsec:chamber-spectral-estimates}

Sample a uniform triangle of a genuine complex and order its vertices
$(u,v,w)$ uniformly. Write $\nu$ for the vertex measure. The vertex walk
$(Mf)(v):=\E[f(u)\mid v]$ is self-adjoint on $L^2(\nu)$ by symmetry.
The link at $w$ has incident edges as nodes and corners as link edges,
with measures induced by the conditional triangle law.

The next lemma adapts Oppenheim's spectral descent argument
\cite[Section~4, Lemma~4.1]{Oppenheim18} to a one-sided bound on
possibly disconnected incidence complexes. We give the proof since
we also use the estimate in the measure-preserving setting.

\begin{lemma}[Local-to-global spectral estimate]
\label[lemma]{lem:chamber-spectral-estimate}
Suppose every link has upper spectral bound $\gamma\in[0,1/2)$
on the orthogonal complement of the constants. Put
$\lambda:=\gamma/(1-\gamma)$, and let $P_{\mathcal I}$ be the orthogonal
projection onto $\mathcal I:=\ker(I-M)$. Then for real $f\in L^2(\nu)$,
\begin{equation}
    \label{eq:chamber-spectral-descent}
    \langle f,Mf\rangle\leq\|P_{\mathcal I}f\|_2^2
        +\lambda\|f-P_{\mathcal I}f\|_2^2.
\end{equation}
If every invariant set ($M\mathbf1_B=\mathbf1_B$) of positive mass has
mass at least $1/q_0$, then for $f\in L^2(\nu)$ nonnegative,
\begin{equation}
    \label{eq:chamber-invariant-mass-bound}
    \langle f,Mf\rangle\leq q_0(\E f)^2+\lambda\|f\|_2^2.
\end{equation}
Both assertions hold also for measure-preserving incidence complexes.
\end{lemma}

\begin{proof}
At $w$, lift $f$ to the link by its values at the opposite endpoints
of incident edges. Applying the link bound and averaging over $w$ gives
\begin{align}
    \E[f(u)f(v)\mid w]&\leq\gamma\E[f(u)^2\mid w]
        +(1-\gamma)(Mf)(w)^2,\notag\\
    \langle f,Mf\rangle&\leq\gamma\|f\|_2^2+(1-\gamma)\|Mf\|_2^2.
    \label{eq:chamber-local-to-global}
\end{align}
By the spectral theorem, $(1-t)(\gamma-(1-\gamma)t)\geq0$ for each
$t\in\operatorname{spec}(M)\subseteq[-1,1]$, so the spectrum lies in
$[-1,\lambda]\cup\{1\}$, giving \cref{eq:chamber-spectral-descent}.
The identity $\langle f,(I-M)f\rangle=\tfrac12\E(f(u)-f(v))^2$ shows
that invariants are exactly the functions constant along incidences
a.e. The mass hypothesis forces their $\sigma$-algebra to have at most
$q_0$ atoms $B_i$ of mass at least $1/q_0$. For $f\geq0$,
\[
    \|P_{\mathcal I}f\|_2^2=\sum_i\frac{(\int_{B_i}f\,d\nu)^2}{\nu(B_i)}
        \leq q_0(\E f)^2,
\]
which gives \cref{eq:chamber-invariant-mass-bound}.
\end{proof}

\paragraph{Link mixing.}
For a bipartite link of nonconstant singular norm at most $\gamma$,
nonnegative node functions $a,b$, and a uniform oriented link edge
$(i,j)$ (counting incidences),
\begin{equation}
    \label{eq:chamber-link-mixing}
    \E[a(i)b(j)]\leq2(\E a)(\E b)+\gamma\sqrt{\E a^2\,\E b^2}.
\end{equation}
Apply the singular norm bound on centered functions in both orientations.
The mean term is $(a_Lb_R+a_Rb_L)/2\leq2(\E a)(\E b)$, with subscripts
indicating side means; Cauchy--Schwarz bounds the centered term.

Before pruning, define $M$ by crossing a random incident edge with
original incidence weights; it is self-adjoint by the gluings. In the
measured ultraproduct malformed corners are null. Invariant vertex sets
correspond to panel-invariant chamber sets since the two panel groups
generate each $L_{ij}$. By \cref{thm:affine-chamber-code}(b) and
\cref{lem:mixed-star-expansion}, \cref{eq:chamber-invariant-mass-bound}
holds there with $\gamma=p^{-1/2}$. By simple-function approximation,
limiting integrals of bounded incidence observables equal their
ultralimits, including those for sets chosen during pruning.

\subsection{Pruning malformed chamber complexes}
\label{subsec:chamber-pruning}

\begin{proposition}[Pruning chamber complexes]
\label[proposition]{prop:chamber-pruning}
Under the hypotheses of \cref{thm:affine-chamber-code}, put
$\gamma=p^{-1/2}$ and $\lambda=\gamma/(1-\gamma)$.
Fix $0<\eta_V,\eta_E<1/4$ satisfying
\begin{equation}
    \label{eq:pruning-parameter-conditions}
    \begin{gathered}
        4\eta_V+4/p+2\gamma<\eta_E/4,\qquad \lambda<\eta_V/4,\\
        4\lambda+\gamma<\eta_E\sqrt{\eta_V}/20.
    \end{gathered}
\end{equation}
Suppose further that
\begin{equation}
    \label{eq:pruned-link-expansion}
    \beta:=\frac{\gamma+\eta_E+\eta_E^2}{1-\eta_E}<\frac12.
\end{equation}
There exists an $A_n$-invariant restriction to nonerased triangles of
original mass $1-o(1)$, depending only on the geometry and initial erasures.
Every retained edge keeps at least a $1-\eta_E$ fraction of its original
positions, and every retained vertex keeps at least a $1-\eta_V-\eta_E$
fraction of its corners. Each retained link has nonconstant singular norm
at most $\beta$. Each connected component of the restriction has original
triangle mass at least $1/(2q_0)$, and its vertex walk has second largest
eigenvalue at most
\begin{equation}
    \label{eq:pruned-component-expansion}
    \ell:=\beta/(1-\beta).
\end{equation}
\end{proposition}

\begin{proof}
\noindent\emph{Iterative deletion.}
Suppress $n$ and use original incidence measures throughout the deletion
process. Let $B$ be the set of deleted vertices and $R$ the set of directly
deleted edges, both initially empty. An edge is gone if it is in $R$ or
has an endpoint in $B$; a triangle is gone if initially erased or incident
to a gone edge. Give priority to deleting the entire $A$-orbit of a live
vertex with at least $\eta_V$ of its incident edge mass gone. If none exists,
delete into $R$ the orbit of a live edge with at least $\eta_E$ of its original
positions missing (including malformed positions). Stop when neither move
is possible. All sets remain $A$-invariant.

At any prefix write $b=\Pr[v\in B]$, $r=\Pr[e\in R]$, and let $r_v$ be the
original incident edge fraction in $R$ at $v$. Since $A$ acts freely on
vertices and preserves types, a single edge orbit meets a given vertex
in at most one edge, of incident mass at most $1/p$. Vertex priority and
the fact that no later direct deletion touches a dead vertex imply
$r_v\leq\eta_V+1/p$ throughout. If $N/|A|$ stays bounded on a subsequence,
the invariant initial erasures are eventually empty and no deletion occurs.
Otherwise, pass to a subsequence with $N/|A|\to\infty$, so each orbit of
vertices or edges has mass $o(1)$.

\medskip
\noindent\emph{Prefix mass inequalities.}
Consider any sequence of prefixes and take ultralimits, retaining the
notation $b,r,B,R,r_v$ for the limiting masses, sets and functions.
The estimates of \cref{subsec:chamber-spectral-estimates} apply in this
limiting geometry. When a vertex is deleted, its missing incident edges
are either in $R$ or have a deleted opposite endpoint. Counting these
witnesses at the final prefix gives, by \cref{eq:chamber-invariant-mass-bound},
\begin{equation}
    \label{eq:pruning-vertex-bound}
    \eta_V b\leq r+\langle\mathbf1_B,M\mathbf1_B\rangle
    \leq r+q_0b^2+\lambda b.
\end{equation}
For a directly deleted edge both endpoints are live at deletion. Each
missing position is initially erased or has a deleted opposite vertex
or another directly deleted edge. The first case has vanishing total
mass. For a uniform ordered triangle $(u,v,w)$, counting the remaining
witnesses at the final prefix and using symmetry yields
\[
    \eta_Er\leq\Pr[uv\in R,\ w\in B]+2\Pr[uv\in R,\ uw\in R],
\]
where $uv,uw$ denote the corresponding edge incidences. Conditional on
$u$, apply \cref{eq:chamber-link-mixing} to the two node functions on its
link indicating the relevant edge and opposite-vertex events. Since
$\E r_u=r$ and $\Pr[w\in B\mid u]=(M\mathbf1_B)(u)$, Cauchy--Schwarz gives
\[
    \begin{aligned}
        \Pr[uv\in R,\ w\in B]&\leq2\langle r_\bullet,M\mathbf1_B\rangle+\gamma\sqrt{rb},\\
        \Pr[uv\in R,\ uw\in R]&\leq2\E r_u^2+\gamma r,
    \end{aligned}
\]
where $r_\bullet$ is the function $u\mapsto r_u$. For $b,r>0$, put
$s=(b/r)^{1/4}$ and $h=sr_\bullet+s^{-1}\mathbf1_B$. Nonnegativity of the
walk kernel and \cref{eq:chamber-invariant-mass-bound} give
\[
    2\langle r_\bullet,M\mathbf1_B\rangle\leq\langle h,Mh\rangle
    \leq[2q_0(b+r)+4\lambda]\sqrt{br},
\]
since $(\E h)^2=(sr+s^{-1}b)^2\leq2(b+r)\sqrt{br}$ and
$\|h\|_2^2\leq2(s^2r+s^{-2}b)=4\sqrt{br}$. The zero-mass cases are
immediate. Using $\E r_u^2\leq(\eta_V+1/p)r$, we obtain
\begin{equation}
    \label{eq:pruning-edge-bound}
    \eta_Er\leq[2q_0(b+r)+4\lambda+\gamma]\sqrt{br}
             +[4\eta_V+4/p+2\gamma]r.
\end{equation}

\medskip
\noindent\emph{Bounding the total deleted mass.}
If the final $b+r$ is bounded below on a subsequence, choose $a>0$
smaller than this bound with $q_0a<\eta_V/4$ and
$2q_0a<\eta_E\sqrt{\eta_V}/20$. Stop at the first prefix of mass at least
$a$; its limiting mass is exactly $a$ by the vanishing orbit sizes.
By \cref{eq:pruning-parameter-conditions,eq:pruning-vertex-bound},
$r\geq\eta_V b/2$, while \cref{eq:pruning-edge-bound} gives
\[
    (3\eta_E/4)r\leq(\eta_E\sqrt{\eta_V}/10)\sqrt{br}
        \leq(\sqrt2\eta_E/10)r.
\]
Hence $r=b=0$, contradicting $b+r=a$. Thus the final deleted mass
$b+r=o(1)$, and the lost triangle mass is $o(1)$ by a union bound.

\medskip
\noindent\emph{Spectral estimates after pruning.}
At termination each live edge retains more than $1-\eta_E$ of its
positions and each live vertex more than $1-\eta_V$ of its incident
panel mass. Sampling an original corner and one of its panels shows
that at least $1-\eta_V-\eta_E$ of the corners survive at each live vertex.
In its link, each surviving node loses less than an $\eta_E$ fraction
of its incident link edges.

Write $L,L'$ for the old and new link walks. Use old probability
weights $\mu_i$ and unnormalized new weights $\mu'_i=t_i\mu_i$, where
$t_i$ is the retained degree fraction (zero on removed nodes).
For $f$ of new mean zero, extended by zero to removed nodes,
$|\E_\mu f|=|\sum_i(1-t_i)\mu_i f(i)|\leq\eta_E\|f\|_{2,\mu}$.
The new quadratic form in old units differs from the old by at most
$\eta_E\|f\|_{2,\mu}^2$: sum $2|f(i)f(j)|\leq f(i)^2+f(j)^2$ over
lost oriented link edges with both endpoints retained. Also
$\|f\|_{2,\mu'}^2\geq(1-\eta_E)\|f\|_{2,\mu}^2$. Hence
\[
    \langle f,L'f\rangle_{\mu'}
    \leq(\gamma+\eta_E+\eta_E^2)\|f\|_{2,\mu}^2
    \leq\beta\|f\|_{2,\mu'}^2,
\]
using the original link bound of \cref{lem:mixed-star-expansion}.
Thus the link is connected, and bipartiteness gives nonconstant singular
norm at most $\beta$. Applying \cref{lem:chamber-spectral-estimate} on each
connected component gives the claimed bound $\ell$.

\medskip
\noindent\emph{Removing small components.}
Discard all components of original triangle mass below $1/(2q_0)$.
If their total mass does not vanish, choose a union of them on a
subsequence whose mass lies between a positive constant and $3/(4q_0)$
(by adding components until first crossing a sufficiently small positive
threshold below $1/(4q_0)$). Its limiting set is panel-invariant: a panel
move between different components must encounter an erased corner,
and the panel sizes are fixed, so the boundary has vanishing mass.
This contradicts \cref{thm:affine-chamber-code}(b). The discarded mass
is therefore $o(1)$. Removing whole components leaves the local bounds
unchanged and is $A_n$-invariant because the action permutes components
preserving their masses. This proves the proposition.
\end{proof}

\subsection{Minimum distance of the global code}
\label{subsec:chamber-code-distance}

Let $\mathcal X_n$ be the surviving triangle set from
\cref{prop:chamber-pruning}. For each retained vertex $v$, let $S'_v$
be its retained corners and $\mathcal C_v:=\mathcal H_{m_v}|_{S'_v}$,
where $m_v=m$ for types $12,13$ and $m_v=1$ for type $23$. For each retained
edge $e$, let $\mathcal C_e$ be its affine panel code restricted to retained
positions. The endpoint panel codes agree because equivariant gluings
are translations in additive $H_i$-torsor coordinates. Define
\begin{equation}
    \label{eq:global-chamber-code}
    \mathcal C_n:=\{f\in\mathbb F_p^{\mathcal X_n}:
        f|_{S'_v}\in\mathcal C_v\text{ for every retained }v\},
\end{equation}
where triangle values are pulled back to their corners.

\begin{proposition}[Distance of punctured chamber codes]
\label[proposition]{prop:chamber-code-distance}
Assume $\ell<1/2$ and
\begin{equation}
    \label{eq:punctured-local-distances}
    \delta_E:=1-\frac{1}{p(1-\eta_E)}>\frac12,\qquad
    \delta_V:=1-\frac{5m+1}{p(1-\eta_V-\eta_E)}>\frac12.
\end{equation}
The edge and vertex codes have relative distances at least $\delta_E$ and
$\delta_V$, respectively, with unique full extensions of their words. The
global code $\mathcal C_n$ is $A_n$-invariant and linear, with every nonzero
$f\in\mathcal C_n$ satisfying
\begin{equation}
    \label{eq:global-chamber-distance}
    \operatorname{wt}(f)\geq\frac{1}{4q_0}\left(\frac12-\ell\right).
\end{equation}
\end{proposition}

\begin{proof}
The linear constraints and equivariant $A_n$-action on the retained
geometry give linearity and invariance, since equivariant maps of full
stars preserve panel affineness. By \cref{lem:mixed-star-agreement} and
the affine panel distance, nonzero full vertex and edge words have zero
fractions at most $(5m+1)/p$ and $1/p$. Dividing by the respective retention
fractions gives the stated local distances; positivity makes both
restriction maps injective.

For a component $C$ on which $f$ is nonzero, let $\nu_C$ be its vertex
probability measure, $M_C$ its vertex walk, and $Z:=\{v\in C:f|_{S'_v}\ne0\}$.
At least half the triangles at each $v\in Z$ have nonzero value and
thus all three vertices in $Z$. By
\cref{eq:chamber-spectral-descent,eq:pruned-component-expansion},
\[
    \tfrac12\nu_C(Z)\leq\langle\mathbf1_Z,M_C\mathbf1_Z\rangle_{\nu_C}
    \leq\nu_C(Z)^2+\ell\nu_C(Z).
\]
Thus $\nu_C(Z)\geq1/2-\ell$, and sampling a triangle and a uniform vertex
of it gives relative weight in $C$ at least $\nu_C(Z)/2$. Since $C$ has
mass at least $1/(2q_0)$ even in original units,
\cref{eq:global-chamber-distance} follows.
\end{proof}

\subsection{Repair by local agreement}
\label{subsec:chamber-code-repair}

\begin{proposition}[Repair by local agreement]
\label[proposition]{prop:chamber-code-repair}
Let $\mathcal X_n,\mathcal C_n$ be as in
\cref{prop:chamber-pruning,prop:chamber-code-distance}, with the parameter
conditions of both propositions. Set $B_*:=\max(B_m,B_1)$,
$t_*:=\min(t_m,t_1)$, using the constants of \cref{lem:mixed-star-agreement}.
Suppose that for some $\xi>0$ and $\tau_0:=1/16$,
\begin{equation}
    \label{eq:chamber-repair-parameters}
    \begin{gathered}
        3\xi<t_*,\qquad 6B_*\xi<\tau_0,\qquad
        \eta_V,\eta_E<\xi,\qquad \eta_V+\eta_E<1/4,\\
        \beta<1/16,\qquad 2\ell+\beta<\xi/256.
    \end{gathered}
\end{equation}
For any input words as in \cref{thm:affine-chamber-code}(ii), there exists
$\widetilde f_n\in\mathcal C_n$ whose pullback to the surviving corners
differs from the input words on an $o(1)$ fraction of these corners.
\end{proposition}

\begin{proof}
\noindent\emph{Initialization of local views.}
At each surviving vertex $v$, let $z_v\in\mathcal C_v$ be the restriction
of its input view if the full view is in $\mathcal H_{m_v}$, and zero
otherwise. The replaced vertices have total mass $o(1)$: every such
vertex contains a failing panel, whose original conditional panel mass
is bounded below by a positive constant since all full stars have
bounded size. For an edge $e$ with endpoints $u,v$, call it inconsistent
if $z_u|_e\ne z_v|_e$ on its retained positions. Initially the mass of
inconsistent edges is $o(1)$, by the input agreement on glued positions
and the replaced vertex mass (a position disagreement costs at most
$\max_i|H_i|$ times its mass when counted as a whole-edge disagreement).
These bounds hold uniformly in the normalized measures of each retained
component, since every component has original mass at least $1/(2q_0)$.

\medskip
\noindent\emph{Local improvement.}
We adapt the greedy procedure of~\cite[Section~5.2]{DLZ25} to our incidence weights.
Fix a retained component $C$ with $N_C$ triangles, and use its incidence
probability measures throughout. Let $D$ be the inconsistent edge set
and $d:=\Pr[e\in D]$. Replace any single view $z_v$ by another word in
$\mathcal C_v$ whenever this strictly decreases $d$. Each decrease is
at least $1/(3N_C)$, since an edge incident to $k$ triangles has mass
$k/(3N_C)$. A move changes a vertex view of mass at most
$L_{\max}/(3N_C)$, where $L_{\max}:=\max_{i<j}|L_{ij}|$. Thus the process
terminates, and the total vertex mass changed, counted with multiplicity,
is at most $L_{\max}d_{\mathrm{init}}=o(1)$, where $d_{\mathrm{init}}$ is
the initial disagreement mass in $C$.

\medskip
\noindent\emph{Structure of terminal disagreements.}
At termination, sample a uniform triangle of $C$ and order its vertices
$(u,v,w)$ uniformly. Write $uv$ for the corresponding edge incidence and
set $d_v:=\Pr[uv\in D\mid v]$, $e_v:=\Pr[uw\in D\mid v]$. Both have mean $d$.
If $uv\in D$, the endpoint views disagree on at least half of its
triangles by \cref{eq:punctured-local-distances}; on each such triangle
$uw$ or $vw$ is in $D$. Symmetry therefore gives
$\Pr[uv\in D,uw\in D]\geq d/4$. Conditional on $u$, the one-sided link
spectral bound applied to the incident-edge indicator gives
$\Pr[uv\in D,uw\in D]\leq\E d_v^2+\beta d$. Hence
\begin{equation}
    \label{eq:repair-heavy-vertices}
    \E d_v^2\geq(1/4-\beta)d,\qquad
    \Pr[d_v\geq\tau_0]\geq(1/4-\beta-\tau_0)d,
\end{equation}
where the latter inequality uses $d_v^2\leq\tau_0d_v$ below threshold
and $d_v^2\leq1$ elsewhere.

Suppose $e_v<\xi$. On each retained panel of the full star at $v$, take
the unique full affine extension of the neighboring vertex's view,
using \cref{prop:chamber-code-distance}; put zero on deleted panels.
This gives a row-affine word and a line-affine word. At a retained
corner they can differ only if the opposite edge belongs to $D$.
Their disagreement on the full star is thus at most
$e_v+\eta_V+\eta_E<3\xi$. By \cref{lem:mixed-star-agreement} there is a
full mixed affine word differing from these prescribed views on at
most $3B_*\xi$ of the original panel mass. Its restriction is
an admissible replacement at $v$. The surviving conditional panel
measure is at most $(1-\eta_V-\eta_E)^{-1}$ times the original one, by
corner retention. The replacement therefore has inconsistent incident
edge fraction $d_v^{\mathrm{new}}\leq6B_*\xi<\tau_0$.
Let $\nu_C$ be the vertex measure of $C$. Only edges incident to $v$
change their disagreement status, and their total mass is $2\nu_C(v)$.
Thus the change in the potential is
$2\nu_C(v)(d_v^{\mathrm{new}}-d_v)$. Terminal optimality implies
\begin{equation}
    \label{eq:repair-local-optimality}
    d_v\geq\tau_0\quad\Longrightarrow\quad e_v\geq\xi.
\end{equation}

\medskip
\noindent\emph{Vanishing of terminal disagreement.}
By \cref{eq:repair-heavy-vertices,eq:repair-local-optimality} and
$\beta<1/16$,
\begin{equation}
    \label{eq:repair-disagreement-lower-bound}
    \E d_ve_v\geq\tau_0\xi\Pr[d_v\geq\tau_0]
    \geq\tau_0\xi(1/4-\beta-\tau_0)d\geq\xi d/128.
\end{equation}
For an upper bound, condition on $u$ in
$\E d_ve_v=\E[d_v\mathbf1_{\{uw\in D\}}]$. On its link apply
\cref{eq:chamber-link-mixing} to the node observables $d_v$ and
$\mathbf1_{\{uw\in D\}}$. Their conditional means are $(M_Cd_\bullet)(u)$
and $d_u$, where $d_\bullet:v\mapsto d_v$. By Cauchy--Schwarz and
$\E d_v^2\leq d$, the averaged error term is at most $\beta d$.
Using \cref{eq:chamber-spectral-descent,eq:pruned-component-expansion},
\begin{equation}
    \label{eq:repair-disagreement-upper-bound}
    \E d_ve_v\leq2\langle d_\bullet,M_Cd_\bullet\rangle+\beta d
    \leq2d^2+(2\ell+\beta)d.
\end{equation}
Combining \cref{eq:repair-disagreement-lower-bound,eq:repair-disagreement-upper-bound,eq:chamber-repair-parameters}
gives
$\xi d/256\leq2d^2$, so either $d=0$ or $d\geq\xi/512$. The latter is
impossible for sufficiently large $n$, since $d\leq d_{\mathrm{init}}=o(1)$
uniformly in $C$. Thus all final views agree on each shared panel and
hence give one common value on every surviving triangle. These values
define a word in $\mathcal C_n$ by \cref{eq:global-chamber-code}.
The initialization and cumulative modification bounds show that the
word differs from the input on $o(1)$ of the surviving corners.
\end{proof}

\paragraph{Parameter choices and completion of the proof.}
By \cref{lem:mixed-star-agreement}, the constants $B_*,t_*$ can be fixed
independently of $p\geq37$. First choose $0<\xi<1/4$ satisfying
$3\xi<t_*$ and $6B_*\xi<1/16$. Next fix
$0<\eta_E<\xi/10^5$ and $0<\eta_V<\eta_E/100$. As $p\to\infty$,
$\gamma,\lambda\to0$ and $\beta\to(\eta_E+\eta_E^2)/(1-\eta_E)<2\eta_E$.
In this limit $2\ell+\beta<10\eta_E<\xi/256$. Also
$4\eta_V<\eta_E/4$. Consequently $\ell<1/2$ and all conditions in
\cref{eq:pruning-parameter-conditions,eq:punctured-local-distances,eq:chamber-repair-parameters}
hold for sufficiently large $p$. These choices depend only on $m$. The
first-crossing threshold in the pruning proof is
chosen after $q_0$ is fixed. The geometry-dependent restriction of
\cref{prop:chamber-pruning}, the invariant code and distance bound of
\cref{prop:chamber-code-distance}, and the repair just proved establish
\cref{thm:affine-chamber-code}.

\subsection{Realization from approximate permutation actions}
\label{subsec:chamber-complex-realization}

\begin{proposition}[Realization of chamber codes from approximate actions]
\label[proposition]{prop:chamber-complex-realization}
Fix $p\geq p_0(m)$ as in \cref{thm:affine-chamber-code} and the finite
quotient $\pi_Q:\Phi\to Q$ of \cref{prop:panel-group-structure}(iv).
Let $C_n$ be nonempty finite sets with permutations $\sigma_{n,s}$
for $s\in\mathcal S_\Phi$, satisfying a uniform expansion bound:
for some $\kappa>0$ and all $B\subseteq C_n$,
\[
    \sum_{s\in\mathcal S_\Phi}|\sigma_{n,s}(B)\triangle B|
    \geq\kappa\min\{|B|,|C_n\setminus B|\}.
\]
Suppose the pair-group tables in \cref{eq:pair-multiplication-relations}
have vanishing Hamming defects, and a finite elementary abelian
$2$-group $A_n$ acts freely on $C_n$, commuting with every $\sigma_{n,s}$.

Set $Y_n:=C_n\times Q$, with $A_n$ acting on the first coordinate only.
There exist an $A_n$-invariant set $Y'_n\subseteq Y_n$ of relative size
$1-o(1)$ and an $A_n$-invariant linear code $\mathcal D_n\subseteq
\mathbb F_p^{Y_n}$ supported on $Y'_n$, of relative minimum distance
at least a constant $c_*=c_*(p,m,Q)>0$. These choices are independent
of the scalar input. For any sequence $f_n:C_n\to\mathbb F_p$ satisfying
\cref{eq:point-panel-affineness} on $C_n$, there are $g_n\in\mathcal D_n$
with
\begin{equation}
    \label{eq:chamber-code-pullback-repair}
    d_H(g_n,f_n^\uparrow)=o(1),\qquad f_n^\uparrow(x,t):=f_n(x),
\end{equation}
where distance and weight are normalized on $Y_n$.
\end{proposition}

\begin{proof}
\noindent\emph{Auxiliary finite fiber.}
Suppress $n$ where possible. On $Y=C\times Q$ use the diagonal
permutations $\widetilde\sigma_s(x,t)=(\sigma_s(x),\pi_Q(s)t)$.
They commute with $A=A_n$ and preserve the pair-group table defects.
For any nonprincipal measured ultraproduct, the expansion inequality
passes to internal subsets of the base and then to all measurable sets
by approximation in the symmetric-difference metric. Thus the limiting
base action is ergodic: an invariant set has measure zero or one.
If $S$ in the limiting product is panel-invariant, its fiber cardinality
$x\mapsto|S_x|$, where $S_x=\{t\in Q:(x,t)\in S\}$, is invariant under
all base generators, because the diagonal moves biject the fibers.
It is therefore almost everywhere a constant $k\in\{0,\ldots,|Q|\}$.
Consequently $\mu(S)=k/|Q|$, giving the mass bound $q_0=|Q|$.

\medskip
\noindent\emph{Repair of pair-group actions.}
Take three copies $P_{ij}$ of $Y$. For $L=L_{ij}$ write $\widetilde\sigma_g$
for the evaluation of its fixed word representative $w_g$.
Let $G_L$ be the set of points where $\widetilde\sigma_g\widetilde\sigma_hx
=\widetilde\sigma_{gh}x$ for every $g,h\in L$. Since $L$ is fixed,
$|G_L|/|Y|=1-o(1)$. It is $A$-invariant and is invariant under all
$\widetilde\sigma_k$, $k\in L$: at a point $x\in G_L$,
\[
    \widetilde\sigma_g\widetilde\sigma_h\widetilde\sigma_kx
    =\widetilde\sigma_g\widetilde\sigma_{hk}x
    =\widetilde\sigma_{ghk}x
    =\widetilde\sigma_{gh}\widetilde\sigma_kx.
\]
Hence $G_L$ carries an exact $L$-action (the identity has the empty word),
free by injectivity of $\pi_Q|_L$ and the regular action on $Q$.
The product action of $A\times L$ is also free: a point stabilizer
projects injectively to the $p$-group $L$ by freeness of $A$, so its
projection to the $2$-group $A$ is trivial. Freeness of $L$ then makes
the stabilizer trivial.

There are $|Y|/|A|=(|C|/|A|)|Q|$ free $A$-orbits in $Y$;
this number is divisible by $|L|$, since $L$ embeds in $Q$.
The good set is a union of free $A\times L$-orbits, each consisting
of $|L|$ free $A$-orbits. Partition the remaining $A$-orbits into
blocks of size $|L|$ and identify each block $A$-equivariantly with
$A\times L$, giving it the regular product action. This completes
the action on $P_{ij}$ and changes each evaluated
$L$-permutation on only $o(1)$ of its points.

\medskip
\noindent\emph{Equivariant panel gluing.}
On the two copies sharing $H_i$, the repaired $H_i$-actions agree
pointwise on their full tables at all but $o(1)$ of the points, since
the original representatives are common. The agreement set is invariant
under $A\times H_i$ on both copies: equality at one point propagates
along its orbit by the exact action laws. Identify this set by the
identity and match the remaining free $A\times H_i$-orbits equivariantly.
The three gluings are thus identity identifications except on $o(1)$
of the points. Their cyclic composition fixes $1-o(1)$ of the points,
so all but $o(|Y|)$ corners close to triangles. Erase the malformed
corners, an $A$-invariant set. In the measured ultraproduct the edits and
gluings identify the corner spaces with the original diagonal model,
with the same panel moves modulo null sets. The invariant mass bound
above consequently remains valid.

\medskip
\noindent\emph{Recovery of the chamber code.}
For every outer word $w$ in the panel generators, the diagonal transport
satisfies $T_{\widetilde\sigma_w}f^\uparrow=(T_{\sigma_w}f)^\uparrow$.
Thus the assumed second differences have vanishing weight also on $Y$.
After repair the same holds on each copy: replacing a permutation on an
$o(1)$ fraction changes the transport of any function on at most that
fraction. The groups $H_i$ have bounded size, so a union bound over
directions and points in a panel makes all second differences vanish on
all but $o(1)$ of the panels. On such panels the word is affine by the
additive coordinates of the free action. The three copies of the input
agree except on $o(1)$ of the glued positions.

Apply \cref{thm:affine-chamber-code} with $q_0=|Q|$ and identify its
surviving triangles with their type-$12$ corners, forming an $A$-invariant
subset $Y'\subseteq Y$. Zero-extend the resulting code to $Y$ to obtain
$\mathcal D_n$; this preserves linearity and $A$-invariance. Its relative
distance is at least $c(|Q|,m,p)|Y'|/|Y|\geq c(|Q|,m,p)/2$ for all
sufficiently large $n$. The repair guarantee on the surviving corners
and $|Y\setminus Y'|=o(|Y|)$ give \cref{eq:chamber-code-pullback-repair}.
The geometry, erasures and code are independent of the input words.
\end{proof}

\section{Transport and extraction of chart characters}
\label{sec:character-extraction}

The finite point models of \cref{thm:point-model-recovery} encode the
arithmetic predicates by constraints on field-valued functions. They
do not yet provide the Boolean colors required by
\cref{thm:arithmetic-interface}. Although the translated bit marks
are commuting involutions in the honest model, their recovered
permutations satisfy the prescribed relations only approximately.
Moreover, the forbidden-pattern tests constrain a common scalar signal
rather than specifying a Boolean assignment at each point.

\begin{theorem}[Recovery of indexed colored models]
\label[theorem]{thm:colored-model-recovery}
Fix the data of \cref{sec:finite-field-encoding}, with the odd prime
$p\geq p_0(m)$ as in \cref{thm:affine-chamber-code}. Let $(E_n)_n$ be a
sequence of input codes and suppose that the finite point models
$(X_n,(\sigma_{n,s})_s,(V_{n,h})_h,f_n)$ satisfy all the conclusions of
\cref{thm:point-model-recovery} for these codes.
After passing to a further subsequence, there exist indexed colored
permutation models for $E_n$ as in \cref{def:prelim-colored-model},
\[
    \mathsf P_n=\bigl(\widetilde X_n,
        (\widetilde\sigma_{n,s})_{s\in\mathcal S_K},
        (c_{i,\ell,n})_{i\in[q],\,\ell\in I_{i,E_n}}\bigr),
\]
with the following properties. Word evaluations in the output model
use the right-action convention of \cref{eq:prelim-word-evaluation}.
\begin{enumerate}[label=(\roman*)]
    \item \textbf{Internal relations.} For every fixed word $w$
    representing the identity of $K$,
    \begin{equation}
        \label{eq:colored-model-relations}
        d_H(\widetilde\sigma_{n,w},\id_{\widetilde X_n})=o(1).
    \end{equation}
    \item \textbf{Chart invariance.} For every test type $t\in\mathcal T$,
    query $j\in[k_t]$ and $w\in\mathcal W_i$, where $i=i_{t,j}$,
    \begin{equation}
        \label{eq:colored-model-invariance}
        \E_{\ell\sim\mu_{E_n,t,j}}
        d_H(c_{i,\ell,n}\circ\widetilde\sigma_{n,w},c_{i,\ell,n})=o(1).
    \end{equation}
    \item \textbf{Arithmetic tests.} For every $t\in\mathcal T$,
    \begin{equation}
        \label{eq:colored-model-tests}
        \operatorname{err}^{\mathrm{col}}_{E_n,t}(\mathsf P_n)=o(1),
    \end{equation}
    under the original joint sampling law of that test type.
\end{enumerate}
\end{theorem}

These are the hypotheses of \cref{thm:arithmetic-interface}(iv), which
then recovers tables with a common period.

The proof decomposes the point models into expanding components and
transports finite centralizer labels between them.
We repair the central subgroups of exponent two to free commuting
actions and recover the translated bit labels with an error bound
uniform in the external address. The uniformity matters because a query
may concentrate on a small set of addresses. The marker bound and
chamber-code repair ensure that components with nonzero repaired signals
carry a positive fraction of the point mass. Positive code distance makes
their zero-mask profiles agree exactly along good internal paths. The
internal shifts may move one component to another, so the characters that
determine the bits must be chosen compatibly. For this we introduce
frames for the finite abelian groups. The indexed colors can then be read
off from the characters.

The distinction between labels and signals will be useful throughout.
To recover a bit at an arbitrary address we use the action of the
external generators on the groups of shifts. To compare two repaired
signals we follow only internal generators, which is why
\cref{eq:point-signal-invariance} concerns only $\mathcal S_K$.

\subsection{Sofic approximations and expanding components}
\label{subsec:expanding-components}

The tested panel relations need not make the point models sofic
approximations of $\Phi$: a nonidentity element may fix many points.
We first pass to the quotient detected by the models and amplify
its nontrivial displacements.

\begin{proposition}[Recovery of expanding components]
\label[proposition]{prop:expanding-components}
Starting with the point models of \cref{thm:point-model-recovery},
we may pass to a subsequence, take diagonal Cartesian powers, and
edit a vanishing fraction of panel arrows so that the following hold.
\begin{enumerate}[label=(\roman*)]
    \item The panel permutations form a sofic approximation of a
    fixed property (T) quotient $\Gamma_0$ of $\widehat\Phi$. The tested normalizer
    substitutions induce automorphisms of $\Gamma_0$.
    \item The new point spaces, again denoted by $X_n$, decompose as
    $X_n=X_n^{\mathrm{exc}}\sqcup\bigsqcup_{C\in\mathfrak C_n}C$,
    with $|X_n^{\mathrm{exc}}|/|X_n|=o(1)$. The panel permutations
    preserve these parts, and each component $C\in\mathfrak C_n$
    has edge expansion at least a common constant $h_0>0$.
    \item All conclusions of \cref{thm:point-model-recovery}
    remain valid. In size-weighted mean over the components,
    the incorrect rooted-ball fractions at every fixed radius
    and the panel-affineness errors tend to zero.
\end{enumerate}
\end{proposition}

\begin{proof}
\noindent\emph{The limiting quotient.}
Let $\mathcal F_\Phi$ be the free group on $\mathcal S_\Phi$.
Pass to a subsequence on which
$\Delta(w):=\lim_n d_H(\sigma_{n,w},\id_{X_n})$ exists for every
$w\in\mathcal F_\Phi$. The bi-invariance of $d_H$ gives
$\Delta(w^{-1})=\Delta(w)$, $\Delta(ww')\leq\Delta(w)+\Delta(w')$
 and $\Delta(vwv^{-1})=\Delta(w)$. Hence
\begin{equation}
    \label{eq:limiting-panel-quotient}
    N:=\{w:\Delta(w)=0\}\lhd\mathcal F_\Phi,
    \qquad \Gamma_0:=\mathcal F_\Phi/N.
\end{equation}
The relators $\mathcal R_\Phi$ lie in $N$, so $\Gamma_0$ is a quotient
of the Kazhdan cover $\widehat\Phi$ and has property (T).
For $u\in\mathcal S_G^{\pm1}$, let $\alpha_u$ denote the word substitution
specified by \cref{eq:word-normalization-relations}. Telescoping gives,
for every fixed panel word $w$,
\[
    d_H(\sigma_{n,\alpha_u(w)},
         \sigma_{n,u}\sigma_{n,w}\sigma_{n,u}^{-1})=o(1).
\]
Thus $\Delta(\alpha_u(w))=\Delta(w)$, so $\alpha_u$ preserves $N$.
Applying the same comparison twice shows that $\alpha_{u^{-1}}$ and
$\alpha_u$ induce inverse maps on $\Gamma_0$.

\medskip
\noindent\emph{Diagonal Cartesian amplification.}
On $X_n^r$ use the coordinatewise action $\sigma^{\times r}$ of every
permutation, including the external labels, and pull back the signal as
$f_n^\uparrow(x_1,\ldots,x_r):=f_n(x_1)$. For permutations $\sigma,\pi$,
\begin{equation}
    \label{eq:diagonal-hamming-amplification}
    d_H(\sigma^{\times r},\pi^{\times r})
    =1-(1-d_H(\sigma,\pi))^r\leq r d_H(\sigma,\pi).
\end{equation}
Choose $r=r_n\to\infty$ slowly enough that multiplication by $r_n$
preserves convergence to zero for all fixed vanishing word defects
and the uniform external Hamming defects in
\cref{thm:point-model-recovery}. A diagonal choice handles the
countably many words in $N$. For $w\notin N$, the fixed-point fraction
$(1-d_H(\sigma_{n,w},\id))^{r_n}$ tends to zero since $\Delta(w)>0$.
Hence each fixed word evaluates asymptotically to the identity if
it represents $1$ in $\Gamma_0$, and has vanishing fixed-point fraction
otherwise; this is the sofic approximation property. All scalar
observations are unchanged, since
$T_{\sigma^{\times r}}f_n^\uparrow=(T_\sigma f_n)^\uparrow$.

\medskip
\noindent\emph{Expander decomposition.}
Use the symmetric generating set $R$ of distinct nonidentity images
of $\mathcal S_\Phi$ in $\Gamma_0$. Symmetry follows from the pair-group
tables. Equal images agree up to $o(1)$ in Hamming distance, so we
may use one representative per image and identity loops for the
trivial image. If $\Gamma_0$ is trivial, take singleton components.
Otherwise apply Kun's labelled expander decomposition
\cite[Theorem~2.5]{alekseev-thom} to the sofic approximation of
$\Gamma_0$ on $R$, as in the proof of
\cite[Proposition~5.16, equations~(28)--(30)]{arithmetic-tables}.
We retain all the expanding components. The decomposition changes each
generator on $o(|X_n|)$ points and gives (ii), where $\partial_C S$
counts labelled arrows from $S$ to $C\setminus S$ and
$|\partial_C S|\geq h_0|S|$ whenever $|S|\leq|C|/2$.
Restoring repeated labels using their repaired representatives
can only increase the boundary. For each fixed radius, the sofic
property gives the correct rooted Cayley ball at almost every point
by a union bound over the word comparisons in that ball.
At each fixed radius the edits affect only $o(1)$ of the rooted balls.
Bounded word products and masks change by $o(1)$ under these edits,
uniformly in external labels because their permutations are unchanged.
This preserves the observations in (iii). The local errors average
with component weights $\mu_n(C):=|C|/|X_n|$, giving the last assertion.
\end{proof}

\paragraph{Size-typical components.}
A subfamily of $\mathfrak C_n$ is called size-typical if its total
$\mu_n$-mass is $1-o(1)$. For nonnegative component errors with
$\sum_C\mu_n(C)e_n(C)=o(1)$, Markov's inequality gives a size-typical
subfamily on which $\sup_C e_n(C)=o(1)$. By a slow diagonal choice,
this applies also to the rooted-ball errors at radii tending to
infinity. We always impose these local requirements when choosing typical
subfamilies, so any sequence from them consists of expanding sofic
components for $\Gamma_0$. We retain the entire typical family, since the
generators of $G$ may move one component to another.

\subsection{Finite centralizers and component transport}
\label{subsec:centralizer-transport}

Choose a size-typical family as above and list its components in
order of increasing $n$, in any order within each finite family.
If $\Gamma_0$ is nontrivial, the rooted-ball condition excludes
singletons for large $n$. After omitting finitely many terms,
the list gives a sofic approximation of $\Gamma_0$ on $R$ with
uniformly positive edge expansion. Apply
\cite[Lemma~5.18]{arithmetic-tables} to this sequence, with constant
colors. Passing to inverse generator permutations for the right-action
convention of that lemma preserves both edge expansion and commutation
defects. Repeated labels change the sum of defects by at most a fixed
factor. Suppress the sequence index $n$. For each such component $C$
we obtain a finite group $H_C$ and representatives $u_C:H_C\to\Sym(C)$,
with $u_C(1)=\id_C$. For $\Gamma_0=1$ each component is a
singleton and we take $H_C$ trivial. Writing
$\Delta_C(v):=\sum_{s\in\mathcal S_\Phi}d_H(v\sigma_s,\sigma_sv)$ for
$v\in\Sym(C)$, we have
\begin{equation}
    \label{eq:finite-centralizer-estimates}
    \begin{aligned}
        \sup_{a,b\in H_C}d_H(u_C(ab),u_C(a)u_C(b))&=o(1),\\
        \sup_{a\in H_C}\Delta_C(u_C(a))&=o(1),\\
        d_H(u_C(a),u_C(b))&\geq1-o(1)\quad(a\neq b).
    \end{aligned}
\end{equation}
Moreover, if $v\in\Sym(C)$ has $\Delta_C(v)=o(1)$ along any sequence of
these components, then $\min_{a\in H_C}d_H(v,u_C(a))=o(1)$.
These estimates are uniform over the chosen family at each $n$,
since the entire list satisfies the lemma. For the capture
assertion along a subsequence of the list,
extend the given permutations by the identity at all other indices
and apply part~(iv) of the lemma.

For a partial bijection $j:C^0\to D^0$ between subsets of $C,D$, write
$\operatorname{om}(j):=1-|C^0|/|C|+1-|D^0|/|D|$. For permutations
$v\in\Sym(C)$ and $v'\in\Sym(D)$, write $d_C(jv,v'j)$ for the fraction
of points of $C$ where either map is undefined or their values differ.

\begin{proposition}[Transport of finite centralizer labels]
\label[proposition]{prop:centralizer-transport}
For each $u\in\mathcal S_G^{\pm1}$ there is a partial matching of typical
components, covering $1-o(1)$ of the point mass on each side, with
matched bijections $j:C^0\to D^0$ given by restrictions of $\sigma_u$.
The reverse matching uses $j^{-1}$. Uniformly on matched pairs,
$\operatorname{om}(j)=o(1)$, and there are group isomorphisms
$\theta_j:H_C\to H_D$ satisfying
\begin{equation}
    \label{eq:centralizer-transport-intertwining}
    \sup_{a\in H_C}d_C(j u_C(a),u_D(\theta_j(a))j)=o(1).
\end{equation}
Transport composes along good fixed word paths. For each fixed tested
relator in the generators of $G$, its path returns to the initial
component with identity transport outside $o(1)$ of the source
component mass.
Furthermore, the bit marks admit labels $a_i(C)$ in the characteristic
subgroup
\begin{equation}
    \label{eq:central-abelian-shift-group}
    A_C:=Z(H_C)[2]=\{a\in Z(H_C):a^2=1\},
\end{equation}
with $d_H(\sigma_{\widehat z_i}|_C,u_C(a_i(C)))=o(1)$ uniformly on typical
components. In particular, $\theta_j(A_C)=A_D$.
\end{proposition}

\begin{proof}
\noindent\emph{Matching components.}
For a fixed $u$, label each $x\in C$ by the part containing $\sigma_u x$,
including the exceptional part. Since panel words preserve parts,
\cref{eq:word-normalization-relations} implies that the size-weighted
fraction of generator arrows crossing these label classes is $o(1)$.
On typical $C$ the fraction is uniformly $o(1)$. Summing expansion over
the classes shows that if all have size at most $|C|/2$, their total
boundary is at least $h_0|C|$. Thus one class is a majority, and the
boundary sum for the other classes shows that their total size is
$o(|C|)$. The majority targets are typical except on $o(1)$ of the source
mass, since $\sigma_u$ is a bijection and atypical targets have mass $o(1)$.
Apply the same argument to $u^{-1}$. Nonmutual majority matches carry
$o(1)$ mass: their points in the forward majority class lie outside the
reverse majority class, and the sum of all reverse minority masses is
$o(|X_n|)$. Retaining mutual pairs gives $j=\sigma_u|_{C\cap\sigma_u^{-1}D}$
with $\operatorname{om}(j)=o(1)$ and hence $|C|/|D|=1+o(1)$.
We also impose typicality for the finitely many forward and reverse
normalization errors on the matched components.

\medskip
\noindent\emph{Transport of labels.}
For $a\in H_C$, complete $j u_C(a)j^{-1}$, on the part where it is
defined, to a permutation $v_{j,a}$ of $D$. The undefined fraction
is $O(\operatorname{om}(j))$ uniformly in $a$, by bijectivity.
For each panel generator $s$, the reverse normalization relation
compares $\sigma_s j$ with $j\sigma_{\alpha_{u^{-1}}(s)}$ outside
$o(|C|)$ points. The bounded length of $\alpha_{u^{-1}}(s)$ and
\cref{eq:finite-centralizer-estimates} thus give
$\sup_a\Delta_D(v_{j,a})=o(1)$: the commutator comparison omits only
$o(|D|)$ points from the partial maps and the errors of commuting
$u_C(a)$ through that word. Capture and separation select unique
labels $\theta_j(a)$ with
$\sup_a d_H(v_{j,a},u_D(\theta_j(a)))=o(1)$, independently of the
completions for all sufficiently large $n$. This gives
\cref{eq:centralizer-transport-intertwining}.
By comparing on the common part,
\[
    d_H(v_{j,ab},v_{j,a}v_{j,b})=o(1)
    \qquad(a,b\in H_C),
\]
uniformly, using the multiplication estimate in
\cref{eq:finite-centralizer-estimates}. Separation of target labels
then gives $\theta_j(ab)=\theta_j(a)\theta_j(b)$. The reverse
comparison gives $\theta_{j^{-1}}\theta_j=\id_{H_C}$ and
$\theta_j\theta_{j^{-1}}=\id_{H_D}$ in the same way.

\medskip
\noindent\emph{Consistency along fixed paths.}
For a fixed word path $\mathsf j=(j_1,\ldots,j_k)$ from $C$ to $D$,
compose the partial maps and their label isomorphisms in the same
order, writing $j_{\mathsf j}$ and $\theta_{\mathsf j}$, respectively.
A union bound on the omitted domains and telescoping
\cref{eq:centralizer-transport-intertwining} give the same estimate for
$j_{\mathsf j},\theta_{\mathsf j}$, since all intermediate size ratios
are $1+o(1)$. Such paths cover $1-o(1)$ mass for every fixed word:
missed matchings and omissions cost $o(1)$ under each preceding
permutation. For a tested relation $w=1$, its permutation returns to
the original point except on $o(1)$ mass. By typicality the path
returns to $C$ and $j_{\mathsf j}$ agrees with the identity on
$1-o(1)$ of $C$. The composed intertwining estimate and separation
force $\theta_{\mathsf j}=\id_{H_C}$.

\medskip
\noindent\emph{Central involutions.}
The tested centrality relations for $\widehat z_i$ give
$\Delta_C(\sigma_{\widehat z_i}|_C)=o(1)$ on typical components.
Capture supplies $a_i(C)$; the tested square relation and the
multiplication and separation estimates imply $a_i(C)^2=1$.
Every $u_C(b)$ commutes approximately with the bounded panel word
$\widehat z_i$, uniformly in $b\in H_C$. Substitution and separation
therefore give $a_i(C)b=ba_i(C)$ for all $b$. This proves membership in
$A_C$, an elementary abelian $2$-group preserved by every isomorphism.
\end{proof}

\subsection{Repair to free commuting actions}
\label{subsec:free-commuting-actions}

The representatives of $A_C$ are still only approximate actions. We
repair them to free actions that commute exactly with the panel
permutations, while retaining expansion and the transport maps of the
preceding subsection. We use the following finite-group stability
estimate.

\begin{lemma}[Flexible stability of finite-group actions]
\label[lemma]{lem:finite-permutation-stability}
Let $F$ be a finite group and $V:F\to\Sym(X)$ an assignment on a
finite nonempty set $X$. For a probability law $\nu$ on $F$, put
$\varepsilon_\nu:=\E_{h\sim\nu,\,g\sim F}d_H(V_{gh},V_gV_h)$,
with independent draws, and $\varepsilon:=\varepsilon_{\operatorname{Unif}(F)}$.
For $0<t<1/8$, there is a genuine action $W:F\to\Sym(X')$ on an
extension $X'\supseteq X$ such that
\begin{equation}
    \label{eq:flexible-permutation-stability}
    \frac{|X'|}{|X|}\leq\frac1{1-t}+\frac{\varepsilon}{t^2},
    \qquad
    \E_{h\sim\nu}\Pr_{x\sim X}[W_hx\ne V_hx]
    \leq\frac{2\varepsilon}{t^2}+\frac{\varepsilon_\nu}{t}.
\end{equation}
The same action and extension work for all $\nu$.
\end{lemma}
\begin{proof}
See \cref{app:finite-permutation-stability}.
\end{proof}

\begin{proposition}[Free commuting actions on expanding cores]
\label[proposition]{prop:free-commuting-actions}
On the typical components of \cref{prop:centralizer-transport}, one can
add and remove $o(|C|)$ points, obtaining cores $C'$ with free actions
$\pi_C:A_C\to\Sym(C')$. Their panel permutations commute exactly with
$\pi_C(A_C)$ and have a common positive expansion lower bound.
Uniformly in the components, the changes of the panel permutations and
of the representatives $u_C(a)$, $a\in A_C$, have relative size $o(1)$,
counting disagreements on the common points and omitted points.
The original label isomorphisms on $A_C$ and their transport and
fixed-path consistency properties remain valid on the repaired cores.
\end{proposition}

\begin{proof}
\noindent\emph{Exact actions.}
Suppress the index $n$. Apply \cref{lem:finite-permutation-stability} to
$u_C|_{A_C}$, using point masses as the laws $\nu$ and choosing $t\to0$
slowly compared with the uniform multiplication defect. This gives an
exact action $\pi$ on $\widehat C\supseteq C$ with
$|\widehat C\setminus C|=o(|C|)$ and
$\sup_a\Pr_{x\sim C}[\pi(a)x\ne u_C(a)x]=o(1)$.
Extend the old panel permutations by identity. The centralization and
separation in \cref{eq:finite-centralizer-estimates} imply
\begin{equation}
    \label{eq:exact-shift-approximate-commutation}
    \sup_{a,s}d_H(\pi(a)\sigma_s,\sigma_s\pi(a))=o(1),
    \qquad
    \sup_{a\ne1}\Pr_{x\sim\widehat C}[\pi(a)x=x]=o(1),
\end{equation}
where $a\in A_C$, $s\in\mathcal S_\Phi$, and the second bound is vacuous
for the trivial group.

\medskip
\noindent\emph{Equivariant matching and freeness.}
Write $A=A_C$, and fix a panel permutation $s$ (suppressing its label).
For $x\in\widehat C$ consider the law of $\pi(a)^{-1}s\pi(a)x$ for
uniform $a\in A$. At $\pi(b)x$ this law is the translate by $\pi(b)$
of the law at $x$, by replacing $a$ by $ab$. Where there is an atom of
mass greater than $1/2$, its unique value defines an equivariant map
$m_s$ on the entire source orbit. By
\cref{eq:exact-shift-approximate-commutation}, the mean probability of
failure to equal $sx$ is $o(1)$. Wherever $m_s$ is undefined or differs
from $sx$, this failure probability is at least $1/2$. Hence $m_s$
agrees with $s$ on $1-o(1)$ of the points. On each orbit where it is
defined, equivariance identifies its majority mass with the fraction
of that orbit on which $m_s=s$, so this fraction exceeds $1/2$.

An equivariant map from one orbit onto another has fibers of equal
size. If the target orbit is smaller, it has at most half the source
size, contradicting majority agreement with the injective $s$.
Two source orbits cannot map to the same target, since each would
occupy more than half its points under $s$. Thus these maps form a
partial equivariant orbit matching. In particular, the label
$x\mapsto\operatorname{Stab}_A(x)$ is preserved by $s$ except on $o(1)$
of the points, since equivariant orbit bijections preserve stabilizers.
Applying the expansion-majority argument of
\cref{prop:centralizer-transport} on the old $C$ shows that one
stabilizer occurs on $1-o(1)$ of $\widehat C$. It must be trivial by the
uniform fixed-point bound in
\cref{eq:exact-shift-approximate-commutation}.
On the free locus $Y$, all orbits have size $|A|$. Complete the
surviving orbit matchings equivariantly by pairing the unused
source and target orbits. Complete each generator separately and
use the inverse permutation for its formal inverse. Distinct symbols
representing inverse group elements still satisfy the corresponding
pair-group relation up to $o(1)$ in Hamming distance. The edits cost
$o(|C|)$ points and arrows, and all generators now commute with $A$.

\medskip
\noindent\emph{An invariant expanding core.}
Let $G'$ be the repaired labelled graph on $Y$. Since its vertex and
arrow edits have size $o(|C|)$ and the degree is bounded, the original
expansion implies, uniformly for $|S|\leq|Y|/2$,
$|\partial_{G'}S|\geq h_0|S|-o(|Y|)$. Maximize
\[
    \Psi(S):=\tfrac{h_0}{2}|S|-|\partial_{G'}S|,
    \qquad |S|\leq|Y|/2.
\]
Every maximizer has size $o(|Y|)$ since $\Psi(\varnothing)=0$.
The objective is supermodular by submodularity of the cut function.
Unions and intersections of two maximizers are feasible and hence
are also maximizers. There is therefore a largest maximizer $S_*$,
which is $A$-invariant since the action preserves the graph.
For $T\subseteq Y\setminus S_*$ with $|S_*|+|T|\leq|Y|/2$,
maximality gives
\[
    |\partial_{G'[Y\setminus S_*]}T|
    \geq |\partial_{G'}(S_*\cup T)|-|\partial_{G'}S_*|
    \geq\tfrac{h_0}{2}|T|.
\]
Otherwise, if $|T|\leq|Y\setminus S_*|/2$, then
$|T|=(1/2-o(1))|Y|$; the additive expansion bound minus the
$O(|S_*|)$ arrows incident to $S_*$ gives boundary at least
$h_0|T|/3$ for large $n$. Complete the cut arrows on
$C':=Y\setminus S_*$ equivariantly, keeping internal arrows and using
inverse completions for formal inverses. This retains expansion
and the free commuting action $\pi_C:=\pi|_{C'}$.

\medskip
\noindent\emph{Preservation of transport.}
Restrict each matched map $j$ to the common surviving points of the two
cores, retaining its label isomorphism $\theta_j$. Both omitted
fractions are $o(1)$. Substituting the repaired actions into
\cref{eq:centralizer-transport-intertwining} gives
\begin{equation}
    \label{eq:free-shift-transport}
    \sup_{a\in A_C}d_{C'}(j\pi_C(a),\pi_D(\theta_j(a))j)=o(1).
\end{equation}
Each substitution or restriction costs only the relative edit or
omission mass, uniformly in $a$. Fixed paths retain their consistency
by the same bounded-length comparison. All estimates are uniform on
the typical family. Relabel the repaired cores as $C$; retain all old
points, putting unused points in an exceptional part, and include the
new points in the global space for the external queries below. On new
points extend the other permutations by the identity and the signal
by zero. The repaired panel permutations on the cores may be completed
by identity loops on the exceptional part. Since the total relative
edit mass is $o(1)$, the bounded-length observations of
\cref{thm:point-model-recovery} are preserved, including the estimates
uniform in the external letters.
\end{proof}

\subsection{Recovery of external shift labels}
\label{subsec:external-shift-labels}

We represent the translate of each bit mark by an external address
$h\in F_n$ by a label in $A_C$. Suppress $n$ and retain the global space of
\cref{prop:free-commuting-actions}, including its exceptional part.
Allow a further $o(1)$ relative enlargement, extending permutations by
identity and the signal arbitrarily. Write $X$ for the resulting space
and $\mu(C):=|C|/|X|$. These extensions preserve all vanishing errors.

\begin{proposition}[Recovery of transported bit labels]
\label[proposition]{prop:external-shift-labels}
There are labels $a_{i,h}(C)\in A_C$ for $i\in[q]$, $h\in F_n$ and
retained $C$, with $a_{i,1}(C)=a_i(C)$. Let $S_{i,h}$ act as
$\pi_C(a_{i,h}(C))$ on $C$ and as identity on the exceptional part.
Then
\begin{equation}
    \label{eq:external-shift-approximation}
    \sup_{h\in F_n}d_H(V_h\sigma_{\widehat z_i}V_h^{-1},S_{i,h})=o(1).
\end{equation}
For each $w\in\mathcal W_i$, along the matched $w$-path $j_w:C\dashrightarrow D$,
\begin{equation}
    \label{eq:external-label-chart-invariance}
    \theta_{j_w}(a_{i,h}(C))=a_{i,h}(D)
\end{equation}
except on component mass $o(1)$, uniformly in $h\in F_n$, counting
missing paths as failures. If $i\notin J_{\mathrm{ext}}$, then
$a_{i,h}(C)=a_i(C)$ except on component mass $o(1)$, uniformly in $h$.
In each assertion the exceptional components may depend on $h$.
\end{proposition}

\begin{proof}
\noindent\emph{Componentwise abelian algebras.}
Write $U_w,U_h$ for the matrices on $\mathbb C^X$ of $\sigma_w,V_h$,
respectively. Form the unital abelian $*$-subalgebra
\begin{equation}
    \label{eq:componentwise-abelian-algebra}
    \mathcal B_n:=\bigoplus_C\mathcal B_C\oplus\mathbb CI_{\mathrm{exc}},
    \qquad \mathcal B_C:=\Span_{\mathbb C}\{\pi_C(a):a\in A_C\}.
\end{equation}
Omit the scalar summand if the exceptional part is empty. For the normalized
trace $\tau_C$ on $\mathbb C^C$, freeness gives
$\tau_C(\pi_C(a)^*\pi_C(b))=\mathbf1_{\{a=b\}}$.

\medskip
\noindent\emph{Normalization by fixed generators.}
For $u\in\mathcal S_G^{\pm1}$, let $J_{DC}$ be the partial permutation
matrix of a good matching $j:C\dashrightarrow D$. By
\cref{eq:free-shift-transport},
$\sup_a\|J_{DC}\pi_C(a)-\pi_D(\theta_j(a))J_{DC}\|_F^2=o(|C|)$,
since a disagreeing or undefined column costs at most two. Set
\[
    \widetilde J_{DC}:=\E_{a\sim A_C}
    \pi_D(\theta_j(a))^*J_{DC}\pi_C(a).
\]
The triangle inequality gives $\|\widetilde J_{DC}-J_{DC}\|_F=o(\sqrt{|C|})$.
Reindexing the average gives
\[
    \widetilde J_{DC}\pi_C(b)=\pi_D(\theta_j(b))\widetilde J_{DC}.
\]
Since the two free representations are sums of regular representations,
$\theta_j$ induces an isometric $*$-isomorphism $\Theta_j:\mathcal B_C\to\mathcal B_D$.
Consequently $\widetilde J_{DC}B_C=\Theta_j(B_C)\widetilde J_{DC}$ for $B_C\in\mathcal B_C$.

Assemble the averaged blocks into $\widetilde J_u$, zero elsewhere.
Block orthogonality and vanishing omissions give $\|U_u-\widetilde J_u\|_2=o(1)$.
For any contraction $B\in\mathcal B_n$, take $B'\in\mathcal B_n$ with
blocks $\Theta_j(B_C)$ on matched targets and zero elsewhere. Since
$\|B'\|_{\mathrm{op}}\leq1$ and $\widetilde J_uB=B'\widetilde J_u$,
\begin{equation}
    \label{eq:component-algebra-normalization}
    \|U_uBU_u^*-B'\|_2\leq2\|U_u-\widetilde J_u\|_2=o(1)
\end{equation}
uniformly over $B$, in both directions of each generator.

\medskip
\noindent\emph{Uniform control of external actions.}
At this stage \cref{eq:point-external-multiplication} controls all
external products. The bound survives the edits of
\cref{prop:expanding-components,prop:free-commuting-actions}. Since
$\|U-V\|_2^2=2d_H(U,V)$ for permutation matrices identified with their
permutations, both defects in \cref{lem:external-representation-correction}
are $o(1)$ uniformly over the point-mass laws. Applying that lemma
simultaneously to these laws gives an exact representation $\rho_n$ with
$\sup_h\|U_h-\rho_n(h)\|_2=o(1)$ after identity extension. Include
its $o(1)$ additional relative dimension in the scalar exceptional block;
\cref{eq:component-algebra-normalization} is unchanged up to $o(1)$.
The anchors give $\|U_s-\rho_n(\bar s)\|_2=o(1)$ for $s\in\mathcal S_P$,
so these corrected generators have vanishing normalization defects.
By \cref{prop:uniform-external-normalization}, sign approximation holds
uniformly in $h$ and, writing $[A,B]=AB-BA$,
\begin{equation}
    \label{eq:external-shift-uniform-commutation}
    \sup_{h\in F_n}\|[A,\rho_n(h)]\|_2=o(1)
    \quad\text{if }\max_{s\in\mathcal S_P}\|[A,U_s]\|_2=o(1),
\end{equation}
for any sequence of contractions $A$.

\medskip
\noindent\emph{Rounding to shift labels.}
Let $B_i\in\operatorname{Sign}(\mathcal B_n)$ be the permutation with
blocks $\pi_C(a_i(C))$ and identity on the exceptional part.
By \cref{prop:centralizer-transport,prop:free-commuting-actions},
$\|B_i-U_{\widehat z_i}\|_2=o(1)$. Set $W_{i,h}:=U_hB_iU_h^*$.
Uniform sign approximation and substitution of $U_h$ for $\rho_n(h)$
give
\[
    \sup_{h\in F_n}
    \|W_{i,h}-E_{\mathcal B_n}(W_{i,h})\|_2^2=o(1).
\]
For a permutation $W$ with compression $W_C$ to $C$, the projection
coefficients are
\begin{equation}
    \label{eq:shift-projection-coefficients}
    c_{C,a}:=\tau_C(\pi_C(a)^*W_C)
    =\Pr_{x\sim C}[Wx=\pi_C(a)x].
\end{equation}
Freeness gives $c_{C,a}\geq0$, $\sum_a c_{C,a}\leq1$ and thus
$\sum_a c_{C,a}^2\leq\max_a c_{C,a}$. The exceptional projection norm
squared is at most its relative mass, so Pythagoras gives
\begin{equation}
    \label{eq:external-shift-rounding}
    \sum_C\mu(C)(1-\max_a c_{C,a})
    \leq\|W-E_{\mathcal B_n}(W)\|_2^2.
\end{equation}
Maximize $c_{C,a}$ for $W=W_{i,h}$ to select $a_{i,h}(C)$.
By \cref{eq:external-shift-rounding} and the small exceptional mass,
$\sup_{h\in F_n}d_H(W_{i,h},S_{i,h})=o(1)$. Replacing $B_i$ by
$U_{\widehat z_i}$ proves \cref{eq:external-shift-approximation}.
For $h=1$, the maximizer is $a_i(C)$.

\medskip
\noindent\emph{Compatibility with internal transport.}
For $w\in\mathcal W_i$, the chart and $K$--$P$ commutation relations imply
$\|[U_w,B_i]\|_2=o(1)$ and $\max_{s\in\mathcal S_P}\|[U_w,U_s]\|_2=o(1)$.
By \cref{eq:external-shift-uniform-commutation},
\[
    \|[U_w,\rho_n(h)B_i\rho_n(h)^*]\|_2
    \leq 2\|[U_w,\rho_n(h)]\|_2+\|[U_w,B_i]\|_2=o(1)
\]
uniformly in $h$. The approximations above thus give
$\sup_{h\in F_n}d_H(\sigma_w S_{i,h},S_{i,h}\sigma_w)=o(1)$.
Along a good $w$-path, \cref{eq:free-shift-transport} compares the
shifts with labels $\theta_{j_w}(a_{i,h}(C))$ and $a_{i,h}(D)$.
By freeness, unequal labels incur relative error $1-o(1)$ on $C$,
so the mass on which the labels disagree is $o(1)$ uniformly in
$h$. Missing paths have mass $o(1)$ for the fixed word $w$. This
proves \cref{eq:external-label-chart-invariance}.
For $i\notin J_{\mathrm{ext}}$, $B_i$ approximately commutes with the
fixed $P$-generators by the chart relations.
\Cref{eq:external-shift-uniform-commutation} with $A=B_i$ and rounding
then give $\sup_{h\in F_n}d_H(B_i,S_{i,h})=o(1)$, as required.
\end{proof}

For a query $(i,\ell,b)$, put $h=\phi_{E_n}(\ell)$ and $k=w(b)$.
Consider the matched path $j_k:D\dashrightarrow C$ of $k$ ending at
$C$. Define
\begin{equation}
    \label{eq:transported-query-label}
    \widetilde a_{i,\ell,b}(C):=\theta_{j_k}(a_{i,h}(D)),
\end{equation}
using the identity of $A_C$ when the path is missing. Conjugating
\cref{eq:external-shift-approximation} by $\sigma_k$ and applying
\cref{eq:free-shift-transport} along $j_k$ shows that
$\sigma_k V_h\sigma_{\widehat z_i}V_h^{-1}\sigma_k^{-1}$ agrees with
the componentwise translations by these labels up to global Hamming
distance $o(1)$. Here the exceptional part and the missing paths have
mass $o(1)$. Since the offsets come from a fixed finite set, the bound
is uniform in $\ell$ and hence holds in expectation under every query
marginal.

\subsection{Chamber codes and zero-mask profiles}
\label{subsec:zero-mask-profiles}

The bounded word lengths and the edits of \cref{prop:free-commuting-actions}
preserve vanishing pair-group and panel-affineness defects on a
size-typical family. Apply \cref{prop:chamber-complex-realization}
to the sequence obtained by listing these components in order of
increasing $n$, as in \cref{subsec:centralizer-transport}.
Writing $f_C:=f_n|_C$ and $Y_C:=C\times Q$, we obtain an $A_C$-invariant
linear code $\mathcal D_C\subseteq\mathbb F_p^{Y_C}$ of relative minimum
distance at least $\delta:=c_*(p,m,Q)>0$, and $g_C\in\mathcal D_C$ with
\begin{equation}
    \label{eq:component-code-repair}
    \varepsilon_C:=d_H(g_C,f_C^\uparrow)=o(1),
    \qquad f_C^\uparrow(x,t):=f_C(x).
\end{equation}
The error is uniform over the components at each $n$ since it tends
to zero along the entire list. Suppress $n$ and use the weights
$\mu(C)$ of \cref{subsec:external-shift-labels}.
By \cref{eq:point-signal-density,eq:component-code-repair} and the
vanishing edit mass,
\begin{equation}
    \label{eq:positive-signal-mass}
    \liminf_n\sum_{C:g_C\ne0}\mu(C)
    \geq\liminf_n\sum_C\mu(C)\operatorname{wt}(g_C)\geq1/36.
\end{equation}
All weights on $Y_C$ use uniform measure. Put $b:=\max_{t\in\mathcal T} k_t$.
The action $(a\cdot g)(x,t)=g(\pi_C(a)^{-1}x,t)$ on functions on $Y_C$
extends linearly to $\mathbb F_p[A_C]$.

\begin{definition}[Zero-mask profile]
\label[definition]{def:zero-mask-profile}
For a finite elementary abelian $2$-group $A$, a mask of arity at most
$b$ is an element $e=\prod_{j=1}^k{((1+\epsilon_j a_j)/2)}$ of
$\mathbb F_p[A]$, with $0\leq k\leq b$, $a_j\in A$ and
$\epsilon_j\in\{-1,1\}$. The empty product is $1$.
The zero-mask profile of $C$ is $\mathsf P_C(e):=\mathbf1_{\{eg_C=0\}}$
on all such masks over $A_C$.
\end{definition}

\begin{proposition}[Transport of zero-mask profiles]
\label[proposition]{prop:zero-mask-transport}
For each fixed internal generator, outside $o(1)$ of the component
mass its matched path $j:C\dashrightarrow D$ satisfies
$\mathsf P_C(e)=\mathsf P_D(\theta_j(e))$ simultaneously for all masks
of arity at most $b$, where $\theta_j$ is extended linearly to the group
algebras. The same holds along good fixed internal paths. In particular, the
components with $g_C\ne0$ are preserved on these matchings.
\end{proposition}

\begin{proof}
Lift $j$ to $j^\uparrow=j\times\id_Q$. For a matching $j:C^0\to D^0$, let
$m_j:=|\{x\in C^0:f_C(x)\ne f_D(jx)\}|/|C|$ and put
\[
    \Delta_j:=\varepsilon_C+\varepsilon_D+m_j+\operatorname{om}(j)
        +\sup_{a\in A_C}d_C(j\pi_C(a),\pi_D(\theta_j(a))j).
\]
For a fixed signed generator of $K$, the size-weighted mean of $m_j$
is $o(1)$ by \cref{eq:point-signal-invariance}, since each matching is
a restriction of the corresponding permutation. By Markov's inequality,
\cref{eq:free-shift-transport}, typicality and the edit bounds,
$\Delta_j=o(1)$ on all but $o(1)$ of the component mass. For each $a\in A_C$, compare $(a\cdot g_C)(x,t)$ with
$(\theta_j(a)\cdot g_D)(jx,t)$ on the common domain. Outside the
intertwining failures, the two arguments are matched by $j$, since
$a^{-1}=a$. Replacing $g_C,g_D$ by their pullbacks costs at most
$\varepsilon_C+(|D|/|C|)\varepsilon_D$ of source mass by injectivity;
comparison of the pullbacks costs at most $m_j$ by bijectivity of the
shifts. Thus the fraction of source points omitted or disagreeing is
$O(\Delta_j)$, uniformly in $a$, since $|D|/|C|=1+o(1)$.
A mask has at most $2^b$ expanded terms. A union bound over those terms,
accounting also for the omitted target mass when comparing normalized
weights, gives
\begin{equation}
    \label{eq:zero-mask-weight-comparison}
    |\operatorname{wt}(eg_C)-\operatorname{wt}(\theta_j(e)g_D)|
    \leq O(2^b)\Delta_j.
\end{equation}
Both words belong to their respective invariant linear codes, so their
weights are either zero or at least $\delta$. Once the bound above is
less than $\delta$, all profile entries agree, since the bound is uniform
over the masks. The empty mask gives the assertion about nonzero signals;
composition gives the fixed-path conclusion.
\end{proof}

\paragraph{Tested-mask errors.}
For a fixed $t\in\mathcal T$, sample $(\xi,\beta)$ as in
\cref{eq:point-forbidden-pattern}. For the $j$-th query put
$\widetilde a_j(C):=\widetilde a_{i_j,\ell_j,b_j}(C)$ as in
\cref{eq:transported-query-label}, and set
\[
    e_{C,t,\xi,\beta}:=
    \prod_{j=1}^{k_t}\frac{1+(-1)^{\beta_j}\widetilde a_j(C)}2.
\]
By \cref{prop:external-shift-labels} and the transport rule, each
queried permutation has $o(1)$ mean Hamming error from its componentwise
shift, extended by the identity on the exceptional part. Expanding the
ordered mask, the change in weight is at most $2^b$ times the sum of
these errors, by bi-invariance of the Hamming distance. Each summand
is averaged under its own query marginal, with the joint law of the
queries unchanged. The new mask preserves components. Lifting preserves
weights and replacing $f_C^\uparrow$ by $g_C$ costs at most
$2^b\varepsilon_C$ in weight. Thus \cref{eq:point-forbidden-pattern}
gives
\[
    \sum_C\mu(C)\E_{\xi,\beta}\bigl[
    \mathbf1_{\{Q_{E_n,t,\xi}(\beta)=0\}}
    \operatorname{wt}(e_{C,t,\xi,\beta}g_C)\bigr]=o(1).
\]
Each nonzero word in this sum has weight at least $\delta$. Dividing
by $\delta$ gives
\begin{equation}
    \label{eq:tested-zero-mask-errors}
    \sum_C\mu(C)\Pr_{\xi,\beta}\bigl[
    Q_{E_n,t,\xi}(\beta)=0,\ \mathsf P_C(e_{C,t,\xi,\beta})=0\bigr]=o(1)
    \qquad(t\in\mathcal T).
\end{equation}
\subsection{Finite framed charts and character selection}
\label{subsec:framed-character-selection}

\paragraph{Selection of a common rank.}
Restrict to the components with $g_C\ne0$, whose total mass is bounded
below by \cref{eq:positive-signal-mass}. Retain only those internal
matchings on which \cref{prop:zero-mask-transport} holds. Take the
matchings in both directions consistently, removing the reverse of each
removed pair as well; the lost mass is $o(1)$ since matched sizes have
ratio $1+o(1)$. Every retained matching preserves both nonzero signals
(by the empty mask) and $r(C):=\dim_{\mathbb F_2}A_C$.

Let $e_n(C)$ be the sum of the following nonnegative component errors,
computed using the retained internal matchings.
\begin{enumerate}[label=(\roman*)]
    \item For each signed internal generator include its omission
    $\operatorname{om}(j)$, charging one for a missing matching.
    For each fixed tested internal relator include the indicator of a
    missing path, a wrong endpoint or nonidentity composed transport.
    \item Include missing-path indicators for all chart stabilizer
    and query-offset words and their inverses. For each query position
    $j$ of type $t$ and each $w\in\mathcal W_{i_{t,j}}$, include the
    failure probability in \cref{eq:external-label-chart-invariance}
    at $h=\phi_{E_n}(\ell)$ for $\ell\sim\mu_{E_n,t,j}$. Include
    the same errors at $h=1$, counting missing paths as failures.
    \item For each test type include the probability in
    \cref{eq:tested-zero-mask-errors} conditional on $C$, with the
    labels used in that equation.
\end{enumerate}
There are only a fixed number of words and probability laws in this
list. The averages over the query marginals in (ii) are controlled by
\cref{prop:external-shift-labels}, whose bound is uniform in the
address. A fixed path meets a discarded
matching on mass $o(1)$, since each preceding permutation preserves
uniform measure and the omitted fractions tend to zero. Hence
\cref{prop:centralizer-transport,prop:free-commuting-actions,prop:external-shift-labels,prop:zero-mask-transport}
and \cref{eq:tested-zero-mask-errors} give
$\sum_{C:g_C\ne0}\mu(C)e_n(C)=o(1)$.
For $M_{n,r}:=\sum_{C:g_C\ne0,\,r(C)=r}\mu(C)$, weighted averaging
therefore gives a rank $r_n$ with $M_{n,r_n}>0$ and
\begin{equation}
    \label{eq:framed-rank-selection}
    \frac{1}{M_{n,r_n}}
    \sum_{C:g_C\ne0,\,r(C)=r_n}\mu(C)e_n(C)=o(1).
\end{equation}
Write $\mathfrak C_n^*$ for this selected family and
$\mu_*(C)=\mu(C)/M_{n,r_n}$ for its normalized weights. Retained
matchings starting in this family stay in it.

\begin{definition}[Framed point space]
\label[definition]{def:framed-point-space}
Put $A_0:=\mathbb F_2^{r_n}$ and let
$\operatorname{Fr}(C):=\operatorname{Iso}(A_C,A_0)$ be the set of group
isomorphisms. The framed point space is
\begin{equation}
    \label{eq:framed-point-space}
    \widetilde X_n:=\bigsqcup_{C\in\mathfrak C_n^*}
        \{C\}\times\operatorname{Fr}(C)\times[|C|].
\end{equation}
Its points are denoted by $x=(C,\alpha,j)$.
\end{definition}
All frame sets have cardinality $|\operatorname{Aut}(A_0)|$, including
when $r_n=0$. Thus uniform sampling on $\widetilde X_n$ induces the
component weights $\mu_*$. Transport maps and frames are extended
linearly to the corresponding group algebras. The framed profile is
$\mathsf P_x^{\mathrm{fr}}(e):=\mathsf P_C(\alpha^{-1}(e))$ on masks over $A_0$.

\begin{proposition}[Framed character selection]
\label[proposition]{prop:framed-character-selection}
There are permutations $\tau_s$ of $\widetilde X_n$, $s\in\mathcal S_K$,
and characters $\chi_x:A_0\to\{-1,1\}$ such that all tested fixed
internal relators have vanishing Hamming defect in the left-action
convention. Each $\chi_x$, extended linearly over $\mathbb F_p$, satisfies
\begin{equation}
    \label{eq:framed-character-annihilation}
    \chi_x(e)=0\quad\text{whenever }\mathsf P_x^{\mathrm{fr}}(e)=1.
\end{equation}
On all but $o(1)$ of the framed points, each fixed internal word follows
its retained matched path, with the transported frame and unchanged
copy number; the chosen character is unchanged along that path.
\end{proposition}

\begin{proof}
\noindent\emph{Framed permutations.}
For a retained $s$-matching $j_s:C\dashrightarrow D$, set
\begin{equation}
    \label{eq:framed-transport}
    (C,\alpha,j)\longmapsto(D,\alpha\circ\theta_{j_s}^{-1},j),
    \qquad j\leq\min(|C|,|D|).
\end{equation}
This is a partial bijection because the component matching and the
induced frame map are bijective on the matched parts. Complete it
arbitrarily to $\tau_s$, using inverse permutations for inverse letters.
The unused source fraction in a matched $C$ is at most
$\operatorname{om}(j_s)$; missing matchings cost their full mass.
By \cref{eq:framed-rank-selection}, the completion changes only $o(1)$
of the framed mass. For a fixed word $w$, evaluate its letters in
left-action order (the rightmost first). By a union bound, the fraction
of points encountering a completion on the path is $o(1)$, since each
preceding permutation preserves uniform measure. On the remaining
points the endpoint is $(D,\alpha\circ\theta_{j_w}^{-1},j)$, where $\theta_{j_w}$
is the composite isomorphism along that path. For a tested internal
relator the bad return mass is $o(1)$ by \cref{eq:framed-rank-selection};
all other paths return to $C$ with identity transport by
\cref{prop:centralizer-transport,prop:free-commuting-actions}.
The copy number is unchanged, so $d_H(\tau_w,\id_{\widetilde X_n})=o(1)$.

\medskip
\noindent\emph{Framed profiles.}
For matched points $x=(C,\alpha,j)$ and
$x'=(D,\alpha\theta^{-1},j)$, where $\theta=\theta_{j_s}$,
\cref{prop:zero-mask-transport} gives, for every mask $e$ over $A_0$,
\[
    \mathsf P_{x'}^{\mathrm{fr}}(e)
    =\mathsf P_D(\theta(\alpha^{-1}(e)))
    =\mathsf P_C(\alpha^{-1}(e))=\mathsf P_x^{\mathrm{fr}}(e).
\]
Thus the framed profiles are identical along retained paths.

\medskip
\noindent\emph{Canonical character selection.}
Via $\alpha^{-1}$, regard $\mathcal D_C$ as an $\mathbb F_p[A_0]$-module.
For each character $\chi:A_0\to\{-1,1\}$ put
$P_\chi:=|A_0|^{-1}\sum_{a\in A_0}\chi(a)a$ in $\mathbb F_p[A_0]$;
this is well-defined since $p$ is odd. Character orthogonality gives
$\sum_\chi P_\chi=1$ and $eP_\chi=\chi(e)P_\chi$ for every
$e\in\mathbb F_p[A_0]$. As $g_C\ne0$, some $P_\chi g_C\ne0$.
Whenever $\mathsf P_x^{\mathrm{fr}}(e)=1$, the module action gives
$eg_C=0$, hence $0=P_\chi eg_C=\chi(e)P_\chi g_C$ and $\chi(e)=0$.
Thus at least one character satisfies all constraints in
\cref{eq:framed-character-annihilation} simultaneously. Fix an ordering
of the characters of $A_0$ and choose the first such character for each
framed profile. Identical profiles yield identical choices, so
$\chi_{\tau_s x}=\chi_x$ on every retained framed matching. The path
assertion follows from the same union bound used for the permutations.
\end{proof}

\subsection{Recovery of indexed colored models}
\label{subsec:indexed-colored-models}

We complete the proof of \cref{thm:colored-model-recovery}. Use the
framed point space, permutations and characters of
\cref{def:framed-point-space,prop:framed-character-selection}, and the
labels of \cref{prop:external-shift-labels}. For $x=(C,\alpha,j)\in
\widetilde X_n$, $i\in[q]$ and $\ell\in I_{i,E_n}$, define the unique
bit $c_{i,\ell,n}(x)$ by
\begin{equation}
    \label{eq:decoded-indexed-colors}
    (-1)^{c_{i,\ell,n}(x)}
    :=\chi_x\bigl(\alpha(a_{i,\phi_{E_n}(\ell)}(C))\bigr).
\end{equation}
For an unindexed bit type only address $\ell=0$ is needed. Since
$\phi_{E_n}(0)=1$, its label is $a_{i,1}(C)=a_i(C)$. Set $\widetilde\sigma_{n,s}:=\tau_s^{-1}$
for $s\in\mathcal S_K$. Then for $w=s_1\cdots s_k$, the right-action
convention of \cref{eq:prelim-word-evaluation} gives
\[
    \widetilde\sigma_{n,w}=\tau_{s_k}^{-1}\circ\cdots\circ\tau_{s_1}^{-1}
    =\tau_w^{-1}.
\]
These permutations and colors define an indexed colored model
$\mathsf P_n$ as in \cref{def:prelim-colored-model}. All probabilities
below on $\widetilde X_n$ use uniform measure, inducing $\mu_*$ on the
selected components. The component and query errors tracked in
\cref{eq:framed-rank-selection} are therefore still $o(1)$.

\paragraph{Internal relations.}
Each relator $r\in\mathcal R_K$ is included in the fixed structural
tests of \cref{def:arithmetic-word-tests}. By
\cref{prop:framed-character-selection},
$d_H(\widetilde\sigma_{n,r},\id)=d_H(\tau_r,\id)=o(1)$.
\Cref{rem:arithmetic-finite-relations} now gives
\cref{eq:colored-model-relations} for every fixed identity word of $K$.

\paragraph{Chart invariance.}
Fix $t\in\mathcal T$, a query occurrence $v\in[k_t]$ of type
$i=i_{t,v}$, and $w\in\mathcal W_i$. Write $h=\phi_{E_n}(\ell)$,
where $\ell\sim\mu_{E_n,t,v}$. On a retained framed path from
$x=(C,\alpha,j)$ to $x'=\tau_w x=(D,\alpha\circ\theta_{j_w}^{-1},j)$,
\cref{eq:external-label-chart-invariance} gives
$a_{i,h}(D)=\theta_{j_w}(a_{i,h}(C))$ except on the tracked error mass.
Using $\chi_{x'}=\chi_x$, we obtain
\[
    (-1)^{c_{i,\ell,n}(x')}
    =\chi_x\bigl(\alpha(\theta_{j_w}^{-1}(a_{i,h}(D)))\bigr)
    =(-1)^{c_{i,\ell,n}(x)}.
\]
The exceptional probability is $o(1)$ by
\cref{eq:framed-rank-selection,prop:framed-character-selection}; the
rank selection also includes compatibility at the base address.
Consequently $\E_{\ell\sim\mu_{E_n,t,v}}
 d_H(c_{i,\ell,n}\circ\tau_w,c_{i,\ell,n})=o(1)$.
Since $d_H(c\circ\tau_w^{-1},c)=d_H(c,c\circ\tau_w)$ for every color
$c$ by bijectivity, this proves \cref{eq:colored-model-invariance}.

\paragraph{Recovery of shifted queries.}
For a query $(i,\ell,b)$, put $k=w(b)$ and $h=\phi_{E_n}(\ell)$.
On a retained inverse path from $x=(C,\alpha,j)$, write
$x'=\tau_k^{-1}x=(D,\alpha\circ\theta_{j_k},j)$, where
$j_k:D\dashrightarrow C$ is the forward matched path of $k$. The
rounded label of $ku_h\widehat z_i u_h^{-1}k^{-1}$ is precisely
$\widetilde a_{i,\ell,b}(C)=\theta_{j_k}(a_{i,h}(D))$ by
\cref{eq:transported-query-label}. As the character is
unchanged along this path, \cref{eq:decoded-indexed-colors} gives
\begin{equation}
    \label{eq:decoded-query-identity}
    \chi_x(\alpha(\widetilde a_{i,\ell,b}(C)))
    =(-1)^{c_{i,\ell,n}(x')}
    =(-1)^{c_{i,\ell,n}(\widetilde\sigma_{n,k}(x))}.
\end{equation}
For any test type $t$, the event $\mathcal E_t$ that some query path
fails to follow its retained matching has probability $o(1)$ by
\cref{prop:framed-character-selection} and the fixed finite list of
query offsets.

\paragraph{Arithmetic tests.}
Fix $t\in\mathcal T$ and independently sample $\xi\sim\nu_{E_n,t}$
and $x\sim\widetilde X_n$. Write $\gamma=(\gamma_v)_{v\in[k_t]}$ for the
decoded pattern, where $\gamma_v:=c_{i_v,\ell_v,n}(\widetilde\sigma_{n,w(b_v)}(x))$.
Let $\beta$ be an independent uniform pattern
in $\{0,1\}^{k_t}$. Off $\mathcal E_t$, the mask $e_{C,t,\xi,\beta}$ of
\cref{subsec:zero-mask-profiles} satisfies, by
\cref{eq:decoded-query-identity} and multiplicativity of the character,
\[
    \chi_x(\alpha(e_{C,t,\xi,\beta}))
    =\prod_{v=1}^{k_t}\frac{1+(-1)^{\beta_v+\gamma_v}}{2}
    =\mathbf1_{\{\beta=\gamma\}}.
\]
By \cref{eq:framed-character-annihilation}, this evaluation is zero
whenever $\mathsf P_C(e_{C,t,\xi,\beta})=1$. Thus if the color test rejects
outside $\mathcal E_t$, there exists a forbidden pattern (namely
$\gamma$) not declared zero by the profile. Conditional on $x,\xi$,
the independent uniform pattern $\beta$ equals $\gamma$ with probability
$2^{-k_t}$. Thus \cref{eq:tested-zero-mask-errors,eq:framed-rank-selection}
give
\begin{align*}
    \operatorname{err}^{\mathrm{col}}_{E_n,t}(\mathsf P_n)
    &\leq\Pr[\mathcal E_t]+2^{k_t}\sum_{C\in\mathfrak C_n^*}\mu_*(C)
        \Pr_{\xi,\beta}\bigl[Q_{E_n,t,\xi}(\beta)=0,\ 
                \mathsf P_C(e_{C,t,\xi,\beta})=0\bigr]\\
    &=o(1).
\end{align*}
Here $k_t\leq b$ is bounded independently of the input. This proves
\cref{eq:colored-model-tests} and completes the proof of
\cref{thm:colored-model-recovery}. \hfill$\square$

\section{The verifier, uniform soundness, and class equality}
\label{sec:class-equality}

We now combine the preceding results into a reduction from the universal
predicate $H$ to binary linear constraint--variable games. Fix the
arithmetic testing data of \cref{thm:arithmetic-interface} and an odd
prime $p\geq p_0(m)$ as in \cref{thm:affine-chamber-code}. Recall that
the panel dimension $m$ is independent of $p$. The field, panel groups,
finite presentations, structural test lists, and parity gadgets are all
fixed independently of the input.

\begin{theorem}[Class equality and question length]
\label[theorem]{thm:lin-upper-bound}
There exists an absolute constant $s\in(0,1)$ such that
\begin{equation}
    \label{eq:lin-mip-class-equality}
    \mathrm{RE}
    =\mathrm{LIN\text{-}MIP}^{*}_{1,s}[4,q=O(\log(n+2))]
    =\mathrm{LIN\text{-}MIP}^{*}_{1,s}[4]
    =\mathrm{LIN\text{-}MIP}^{*}_{1,s}.
\end{equation}
More precisely, for every $L\in\mathrm{RE}$ there is a uniform
two-prover, one-round verifier with rows of arity one or four.
On inputs in $L$ there is a perfect finite-dimensional strategy, and
on inputs outside $L$ the entangled value is at most $s$. For $n\geq2$
the same verifier satisfies
\begin{equation}
    \label{eq:optimal-bit-cost}
    \max\{q_A(n),q_B(n),r(n)\}
    \leq\log_2 n-\log_2\log_2 n+O_L(1).
\end{equation}
The number of positive-probability rows and the number of variables
appearing in them are both $O_L(n/\log n)$.
\end{theorem}

The full multiplication table already suffices for
\cref{eq:lin-mip-class-equality}. We prove uniform soundness for the
full and sparse versions together. To obtain \cref{eq:optimal-bit-cost}
we use the smaller support of the sparse tests and change the
probabilities with which the verifier samples the rows.

\subsection{Uniform verifier construction}
\label{subsec:uniform-verifier}

Fix either version of the external multiplication tests. For a positive
integer $E$, let $\mathcal G_E$ be the game constructed in
\cref{thm:word-to-parity} from $\mathsf W_E$.
By \cref{thm:finite-field-word-encoding,thm:word-to-parity}, a single
polynomial-time verifier implements this two-prover, one-round family.
It samples a word, constructs the associated bounded list of gadget
rows, and samples a row, with the singleton pins included as specified in
\cref{subsec:word-to-parity-proof}. Alice receives the row name and Bob
a uniform incident variable, selected using two fair bits for a
four-variable row and no additional randomness for a singleton.
Their answers consist of one or four bits and one bit, respectively.
The grader reconstructs the ordered variables and the right-hand side
from the row name and checks parity and consistency. Shared variables
have common identifiers across rows.

Let $R_E$ be the number of rows of positive probability and $V_E$ the
number of variables appearing in these rows. By
\cref{thm:finite-field-word-encoding}(iii) and
\cref{thm:word-to-parity}(iv),
\begin{equation}
    \label{eq:linear-game-support}
    R_E=
    \begin{cases}
        O(N_E^2) & \text{for the full multiplication table},\\
        O(N_E)   & \text{for the sparse multiplication tests},
    \end{cases}
    \qquad V_E\leq4R_E.
\end{equation}
The verifier can compute the row probabilities and rename the rows
and variables using $\lceil\log_2 R_E\rceil$ and
$\lceil\log_2 V_E\rceil$ bits, respectively. The original sampler uses
$O(\log N_E)$ fair bits, and sampling and grading take polynomial time
in $m_E$ on every random tape.

\subsection{Completeness and uniform soundness}
\label{subsec:uniform-soundness}

\begin{proposition}[Uniform soundness gap]
\label[proposition]{prop:uniform-halting-reduction}
There exists an absolute constant $\delta_0\in(0,1)$ such that, for
either version of the tests, if $H(E)$ holds then $\mathcal G_E$ admits
a perfect finite-dimensional quantum strategy, and otherwise
$\omega^*(\mathcal G_E)\leq1-\delta_0$.
\end{proposition}

\begin{proof}
\noindent\emph{Perfect completeness.}
Suppose $H(E)$ holds. By \cref{thm:arithmetic-interface}(ii), there
are arithmetic tables with a common finite period satisfying every
predicate at every root and every parameter in its support. By
\cref{thm:finite-field-word-encoding}(i), these give an exact signed
permutation solution of $\mathsf W_E$. Applying
\cref{thm:word-to-parity}(i) yields a finite-dimensional strategy for
$\mathcal G_E$ attaining score one.

\medskip
\noindent\emph{Sequential extraction.}
Fix the version of the tests. Let $(E_n)_{n\geq1}$ be any sequence of
input codes, and suppose that finite-dimensional strategies for
$\mathcal G_{E_n}$ have rejection probabilities $\varepsilon_n\to0$.
By \cref{thm:word-to-parity}(ii), there are unitary assignments
$\mathsf U_n$ for $\mathsf W_{E_n}$ satisfying
\[
    \operatorname{err}_{\mathsf W_{E_n}}(\mathsf U_n)
    \leq C_{L_0}\sqrt{\varepsilon_n}=o(1),
\]
where the word length bound $L_0$ is fixed. Apply
\cref{thm:point-model-recovery} to recover finite point models along
an ordinary subsequence, and then \cref{thm:colored-model-recovery}
to recover indexed colored permutation models along a further
subsequence. These satisfy all three hypotheses of
\cref{thm:arithmetic-interface}(iv), namely the fixed internal
relations, chart invariance under every tested marginal, and vanishing
local-test errors under the prescribed joint laws.
That theorem supplies, along a further subsequence, arithmetic table
systems $\mathsf A_n$ for $E_n$, each with one common positive period.
Since $\mathcal T$ is fixed and finite,
\[
    \max_{t\in\mathcal T}\operatorname{err}_{E_n,t}(\mathsf A_n)
    \longrightarrow0
\]
along the retained indices. By \cref{thm:arithmetic-interface}(iii),
$H(E_n)$ holds for all sufficiently large retained indices.

\medskip
\noindent\emph{Uniform soundness.}
If there were no uniform gap, then for each $n\geq1$ there would be
an $E_n$ for which $H(E_n)$ fails and
$\omega^*(\mathcal G_{E_n})>1-1/(n+1)$. By the definition of the
supremum, a finite-dimensional strategy attains a score strictly above
this threshold. The resulting sequence has rejection probabilities
tending to zero, contradicting sequential extraction. Choosing
$\delta_0\in(0,1)$ below both gaps gives the assertion for both versions.
\end{proof}

\subsection{Sampling rows with fair bits}
\label{subsec:fair-bit-sampling}

Several random tapes may produce the same row. To bound the number
of fair bits in terms of the number of distinct rows, we use the
following observation.

\begin{lemma}[Sampling from the row support]
\label[lemma]{lem:fair-bit-sampling}
Let $\mathcal G$ be a game supported on $R\geq1$ rows of arity one or
four. There is a row distribution with the same support for which the
verifier uses at most $\lceil\log_2 R\rceil+3$ fair bits in total.
Every perfect strategy remains perfect, and the rejection probability
of every strategy is at least half its original rejection probability.
\end{lemma}

\begin{proof}
Write $p_i>0$ for the original probability of row $i$ and put
$T=2^{\lceil\log_2 R\rceil}$. Among $2T$ equally likely slots, assign
$\lceil Tp_i\rceil$ slots to row $i$. This is possible since
\[
    \sum_{i=1}^R\lceil Tp_i\rceil\leq T+R\leq2T.
\]
Assign any remaining slots to the first row. The new probabilities
satisfy $p'_i\geq p_i/2$. Conditional on the row, the incident variable
is still uniform. Thus, if $\varepsilon_i$ is the conditional rejection
probability of a fixed strategy on row $i$, its new rejection probability
is at least $\sum_i p_i\varepsilon_i/2$. Perfect strategies have
$\varepsilon_i=0$ for all $i$. Selecting a slot takes $\log_2 T+1$ bits,
and selecting the incident variable takes at most two more.
\end{proof}

\subsection{Proof of the class equality and the upper bound}
\label{subsec:proof-class-equality}

\begin{proof}[Proof of \cref{thm:lin-upper-bound}]
Set $s=1-\delta_0/2$, with $\delta_0$ as in
\cref{prop:uniform-halting-reduction}.

\medskip
\noindent\emph{Lower inclusion.}
Let $L\in\mathrm{RE}$ and fix a recognizer $e$ for $L$. Given an input
$x$ of length $n$, form the code $E$ of $(e,x)$ as in
\cref{subsec:prelim-tables}. Then $H(E)$ holds exactly when $x\in L$,
and $m_E=n+2|e|+2$. The verifier for $\mathcal G_E$ is uniform and
polynomial-time by \cref{subsec:uniform-verifier}, has arity at most
four, and has the completeness and soundness guarantees of
\cref{prop:uniform-halting-reduction}. Already with the full
multiplication table the two question lengths and the number of random
bits are $O(\log N_E)=O_L(\log(n+2))$. This proves the lower inclusion
in \cref{eq:lin-mip-class-equality}.

\medskip
\noindent\emph{The sharper bit bound.}
Use the sparse multiplication tests and apply
\cref{lem:fair-bit-sampling} to $\mathcal G_E$. The new game still
admits a perfect finite-dimensional strategy if $x\in L$. Otherwise
every strategy has rejection probability at least $\delta_0/2$.
By \cref{eq:linear-game-support}, the number of rows and the number
of variables are both $O(N_E)$. The renaming in
\cref{subsec:uniform-verifier} and the new sampler therefore give
\[
    \max\{q_A(n),q_B(n),r(n)\}\leq\log_2 N_E+O(1).
\]
Here $N_E$ depends only on $m_E$, which is the same for all inputs of
length $n$. By the choice of parameters in \cref{eq:external-size},
$N_E=\Theta_L(n/\log n)$ for $n\geq2$, proving
\cref{eq:optimal-bit-cost}. The row probabilities are computed exactly
in polynomial time, so the slot allocation also takes polynomial time.

\medskip
\noindent\emph{Upper inclusion.}
Let $L\in\mathrm{LIN\text{-}MIP}^{*}_{1,s}$ and choose a fixed rational
threshold $q_*\in(s,1)$. On input $x$, enumerate the finitely many coin
tapes of its polynomial-time verifier (padding unused coin bits to a
common bound) and identify equal public question names. This yields a
finite game table with rational weights and a finite answer alphabet
for each question. Enumerate positive local dimension pairs
$(d_A,d_B)$. At each pair, decide whether a strategy of these dimensions
has score strictly greater than $q_*$.

For fixed dimensions this is an existential feasibility problem over
the real numbers. Introduce the real and imaginary entries of the
density matrix and of the POVM effects of the two players, impose
Hermiticity, positive semidefiniteness, unit trace of the state and the
POVM normalizations, and require the rationally weighted acceptance sum
of \cref{def:linear-game} to exceed $q_*$. All these conditions are
polynomial equalities or inequalities with rational coefficients
(positive semidefiniteness can be expressed by principal minors).
Decidability of the first-order theory of real closed fields thus
provides an effective test at each dimension pair.
Accept as soon as one test succeeds. On members of $L$ a perfect
finite-dimensional strategy exists, so the search accepts. On
nonmembers every score is at most $s<q_*$, so it never accepts.
This proves $\mathrm{LIN\text{-}MIP}^{*}_{1,s}\subseteq\mathrm{RE}$,
without an arity restriction. The intermediate inclusions are immediate,
and \cref{eq:lin-mip-class-equality} follows.
\end{proof}

\subsection{Explicit games and classical provers}
\label{subsec:explicit-games}

\begin{corollary}[Explicit linear system games]
\label[corollary]{cor:explicit-games}
Let $s$ be the constant of \cref{thm:lin-upper-bound}. Consider binary linear
constraint--variable games of arity at most four, given by an explicit list of
their rows with rational probabilities.
\begin{enumerate}[label=(\roman*)]
    \item Deciding whether such a game has a perfect finite-dimensional
    strategy is $\mathrm{RE}$-complete under polynomial-time many-one
    reductions.
    \item It is $\mathrm{RE}$-hard under the same reductions to distinguish
    games with a perfect finite-dimensional strategy from games with
    $\omega^*(\mathcal G)\leq s$.
\end{enumerate}
\end{corollary}

\begin{proof}
Let $L\in\mathrm{RE}$ and take the verifier of \cref{thm:lin-upper-bound} for
$L$. By \cref{eq:optimal-bit-cost} it has only polynomially many random tapes
on inputs of length $n$. Running it on each tape gives the list of rows and
their probabilities in polynomial time. The resulting game has a perfect
finite-dimensional strategy if $x\in L$, and otherwise its value is at most
$s$. This proves (ii) and the hardness in (i).

For membership in $\mathrm{RE}$, enumerate the pairs $(d_A,d_B)$ of local
dimensions. For each pair, the existence of a strategy of these dimensions with
acceptance probability $1$ is a statement in the first-order theory of real
closed fields, as in the proof of the upper inclusion in
\cref{thm:lin-upper-bound}. Accept as soon as one of these statements is true.
\end{proof}

\begin{remark}[Classical provers]
\label[remark]{rem:classical-provers}
Restrict the verifier to $O(\log n)$ random bits and to rows of bounded arity,
and suppose that the provers are classical. For simplicity, we allow uniform
sampling from sets whose size is not a power of two. With perfect completeness and any
constant soundness $s\in[1/2,1)$, exactly the languages in $\mathrm{P}$ can be
verified. Indeed, the rows of positive probability can be listed in polynomial
time, and a perfect classical strategy exists if and only if they have a common
solution, which Gaussian elimination decides. Conversely, a verifier for a
language in $\mathrm{P}$ decides the input itself. It then uses the single row
$x=0$ if the input belongs to the language, and otherwise chooses uniformly
between the rows $x=0$ and $x=1$, which gives value $1/2$.

With completeness $1-\varepsilon$, for a sufficiently small constant
$\varepsilon>0$, and soundness $s=5/6+\varepsilon$, exactly the languages in
$\mathrm{NP}$ can be verified. For the upper bound, guess a deterministic
strategy and compute its acceptance probability. For the lower bound, use the
systems with three variables in each equation given by H{\aa}stad's
theorem~\cite{Hastad01}. An assignment that satisfies a $1-\varepsilon$ fraction
of the equations gives a strategy with at least this acceptance probability. If
no assignment satisfies more than a $1/2+\varepsilon$ fraction, then Bob's
answers violate at least a $1/2-\varepsilon$ fraction of the equations. On each
of these, Alice's answer either violates the equation or differs from Bob's
assignment on one of the three variables, so the provers lose with probability
at least $(1/2-\varepsilon)/3\geq1/6-\varepsilon$.
\end{remark}

\section{Perfect zero knowledge for linear games}
\label{sec:perfect-zero-knowledge}

A perfect strategy for a linear game specifies a distribution of
answers for every pair of questions. The game tests this distribution
only when Bob's variable occurs in Alice's row. For zero knowledge
we must also simulate the answers when the variable lies outside
the row. Even a perfect strategy may have complicated correlations
on these pairs.

We will replace each row by a bounded number of parity checks.
In the resulting game, Alice's answer in the strategy we construct
is uniform subject to the checked parity and a fixed padding bit.
Bob's answer for a variable outside her row is an independent fair
bit, except for the padding bit. This gives the following
strengthening of \cref{thm:lin-upper-bound}.

\begin{theorem}[Perfect zero knowledge and question length]
\label[theorem]{thm:pzk-lin-upper-bound}
There exists an absolute constant $s'\in(0,1)$ such that
\begin{equation}
    \label{eq:pzk-class-equality}
    \mathrm{PZK\text{-}LIN\text{-}MIP}^{*}_{1,s'}
        [4,q=O(\log(n+2))]=\mathrm{RE}.
\end{equation}
More precisely, every $L\in\mathrm{RE}$ admits a uniform two-prover,
one-round verifier with rows of arity one or four. For each $x\in L$,
one perfect finite-dimensional strategy admits exact classical
simulation on all question pairs. For $x\notin L$, the entangled
value is at most $s'$. For $n\geq2$ the verifier satisfies
\begin{equation}
    \label{eq:pzk-bit-cost}
    \max\{q_A(n),q_B(n),r(n)\}
    \leq\log_2 n-\log_2\log_2 n+O_L(1).
\end{equation}
The number of positive-probability rows and the number of variables
appearing in them are both $O_L(n/\log n)$. Alice returns at most
four bits and Bob returns one bit.
\end{theorem}

Mastel and Slofstra~\cite{mastel-slofstra} proved two-prover,
one-round perfect zero knowledge for $\mathrm{MIP}^*$.
Fu, Mastel and Zhang~\cite[Theorem~1.1]{fu-mastel-zhang} obtained
polylogarithmic questions and constant-size answers for
$\mathrm{RE}$. Our transformation uses only the final linear games
of \cref{sec:class-equality} and their efficient row enumeration
and sampling algorithms.

\subsection{Replacing a parity row}
\label{subsec:pzk-rows}

We first give the transformation for a single game. As in
\cref{def:linear-game}, distinct row names are retained even if
they specify the same equation. We keep only rows of positive
probability and variables occurring in these rows.

\begin{theorem}[Perfect zero knowledge for a linear game]
\label[theorem]{thm:pzk-transformation}
Let $\mathcal G$ be a binary linear constraint--variable game with
$m$ rows of arity at most four. From its row list and row sampler
one can construct in polynomial time the row list and sampler
of a game $\mathcal G'$ with the following properties.
\begin{enumerate}[label=(\roman*)]
    \item \textbf{Completeness and simulation.}
    If $\mathcal G$ has a perfect finite-dimensional strategy,
    then $\mathcal G'$ has one whose answers on every row--variable
    pair are sampled by the rule in \cref{subsec:pzk-masks}.
    Given the row data and the variable name, this rule uses at
    most three fair bits.

    \item \textbf{Soundness.}
    There is an absolute constant $C\geq1$ such that
    \begin{equation}
        \label{eq:pzk-gap}
        1-\omega^*(\mathcal G)
        \leq C\bigl(1-\omega^*(\mathcal G')\bigr).
    \end{equation}

    \item \textbf{Size and sampling.}
    Every row of $\mathcal G'$ has arity one or four. There are
    at most $210m+1$ rows and $230m+1$ variables. Given a sampler
    for an original row, sampling both questions of $\mathcal G'$
    uses at most ten additional fair bits.
\end{enumerate}
\end{theorem}

We split each bit into five shares so that the provers can
randomize their answers while preserving all the equations.
We use two kinds of rows. A cycle of rows checks the original parity
in a prescribed order. A second family places every pair of shares
from that cycle in a common row. These latter checks will allow us
to recover a strategy for $\mathcal G$ even when the measurements
for different rows of $\mathcal G'$ do not commute.

\paragraph{Shares and cycles.}
Introduce five variables $s_{v,1},\ldots,s_{v,5}$ for each original
variable $v$. The same five variables occur in every block containing
$v$. Their sum in $\mathbb F_2$ represents its bit. Introduce one
global variable $z$ and a singleton row $T_*$ imposing $z=0$.

Fix a row $R$ with ordered variables $v_1,\ldots,v_k$ and
right-hand side $b_R$. Put $N=5k$ and list its shares
$s_0,\ldots,s_{N-1}$ in the order
\[
    s_{v_1,1},\ldots,s_{v_k,1},\quad
    s_{v_1,2},\ldots,s_{v_k,2},\quad\ldots,\quad
    s_{v_1,5},\ldots,s_{v_k,5}.
\]
The order of the original variables thus repeats five times. Use
$N$ new variables $w_{R,0},\ldots,w_{R,N-1}$ private to this row,
and put $w_{R,N}=w_{R,0}$. The block $\mathcal T_R$ consists of
the following rows over $\mathbb F_2$.
\begin{align}
    w_{R,i}+s_i+w_{R,i+1}+z
      &=b_R\mathbf 1_{\{i=N-1\}}
      &&(0\leq i<N),\label{eq:pzk-cycle}\\
    s_i+s_j+d_{\{s_i,s_j\}}+z
      &=0 &&(0\leq i<j<N).\label{eq:pzk-pair}
\end{align}
There is a single variable $d_{\{s,t\}}$ for each unordered pair
of shares that occurs, shared by all blocks containing the pair.
Write $T_{R,i}$ for row $i$ of \cref{eq:pzk-cycle}.
Adding the cycle rows with $z=0$ cancels the $w_{R,i}$ and gives
$\sum_{i=0}^{N-1}s_i=b_R$. We will need an operator version of this
cancellation in \cref{subsec:pzk-soundness}.

\paragraph{Size and sampling.}
Each block has $N+\binom{N}{2}\leq210$ rows. The original support
contains at most $4m$ variables. Thus there are at most $20m$
shares, $20m$ cycle variables and $190m$ pair variables. Including
$z$ and $T_*$ gives the two bounds in
\cref{thm:pzk-transformation}(iii).

Sample $R$ from the original distribution $\mu$. Assign one of
$256$ slots to each row of $\mathcal T_R$ and all remaining slots
to $T_*$. Select a slot uniformly and then a uniform variable of the
selected row. These choices use eight and at most two fair bits,
respectively. Conditional on $R$, every row in its block has
probability $1/256$, and $T_*$ has probability at least $46/256$.

\subsection{Simulating every question pair}
\label{subsec:pzk-masks}

\paragraph{Simulation rule.}
Given a row $T$ and a variable $u$ of $\mathcal G'$, set $z=0$.
If $T=T_*$, Alice's answer is zero. Otherwise choose two of the
three remaining bits of $T$ independently and uniformly, and
determine the third by parity. For Bob, return zero if $u=z$ and
copy Alice's corresponding bit if $u\in\mathcal V_T\setminus\{z\}$.
If $u\notin\mathcal V_T$, return an independent uniform bit.

We first construct a perfect strategy. We then randomize it by
adding a shared solution of the homogeneous equations. The choice
of this solution will give precisely the rule above.

\begin{lemma}[Extension of an operator solution]
\label[lemma]{lem:pzk-perfect}
If $\mathcal G$ admits a perfect finite-dimensional strategy,
then $\mathcal G'$ admits an exact operator solution.
\end{lemma}

\begin{proof}
Apply \cref{prop:tracial-rounding}(ii) with $\varepsilon=0$.
Every original row has positive probability, so the resulting
reflections $X_v$ commute within each row $R$ and satisfy
$\prod_{v\in\mathcal V_R}X_v=(-1)^{b_R}I$.

Assign $X_v$ to $s_{v,1}$ and the identity to the other four
shares. Write $S_i$ for the reflection assigned to $s_i$ in a
fixed block. Assign the identity to $z$ and set
\[
    X_{d_{\{s_i,s_j\}}}=S_iS_j,\qquad
    X_{w_{R,i}}=\prod_{j<i}S_j\quad(0\leq i<N).
\]
The first assignment depends only on the pair of shares. All the
$S_i$ in a block commute, so the displayed products are reflections.
The pair rows and the first $N-1$ cycle rows hold by cancellation.
The last cycle row holds since $\prod_{i=0}^{N-1}S_i=(-1)^{b_R}I$
and $X_{w_{R,0}}=I$.
\end{proof}

\begin{lemma}[Distinct labels for the masks]
\label[lemma]{lem:pzk-labels}
There is a finite-dimensional vector space $H$ over $\mathbb F_2$
and a label $\ell(u)\in H$ for each variable $u$ of $\mathcal G'$
such that $\ell(z)=0$, all other labels are nonzero and pairwise
distinct, and the labels in every row sum to zero.
\end{lemma}

\begin{proof}
Take a basis symbol $e_{v,t}$ for each share $s_{v,t}$ and a basis
symbol $f_R$ for each original row. Let $H$ be the quotient of
their span by the relations
\[
    \sum_{t=1}^5e_{v,t}=0\qquad(v\in\mathcal V).
\]
Write $e_s$ for the class of the symbol of a share $s$, and keep
the notation $f_R$ for its class. Set
\begin{equation}
    \label{eq:pzk-labels}
    \ell(z)=0,\qquad
    \ell(s)=e_s,\qquad
    \ell(d_{\{s,t\}})=e_s+e_t,\qquad
    \ell(w_{R,i})=f_R+\sum_{j<i}e_{s_j}.
\end{equation}
The labels sum to zero on every row. For the closing cycle row
this uses the fact that the block contains all five shares of each
of its original variables.

A subset of the share symbols sums to zero exactly when it is a
union of entire five-share sets. The symmetric difference of two
distinct subsets of size at most two has size between one and four.
This proves the assertion for $z$, the shares and the pair variables.
The independent symbols $f_R$ separate the cycle labels from all
these labels and from those of other blocks.

It remains to distinguish two cycle labels in the same block.
Their sum is the sum of the symbols in a nonempty proper interval
of the list of $5k$ shares. In any interval the occurrence counts of
the original variables differ by at most one, since their order
repeats with period $k$. If every count belonged to $\{0,5\}$,
the interval would be empty or full. This also holds for $k=1$.
Thus the two labels are distinct.
\end{proof}

\paragraph{Why five shares?}
With four shares, two complementary pairs of the same variable
would have the same label. The verifier could ask Alice a row
containing one pair variable and ask Bob for the other. The two
masks would then agree even though Bob's variable is outside the
row. The same issue explains why each pair variable is shared
across blocks. Private copies of one pair would have identical
labels. For cycle variables the independent symbols $f_R$ keep
the labels distinct even when two original rows specify the same
equation.

\begin{lemma}[Exact simulation]
\label[lemma]{lem:pzk-simulation}
If $\mathcal G$ has a perfect finite-dimensional strategy, then
the simulation rule gives the joint answer distribution of one
perfect finite-dimensional strategy for $\mathcal G'$ on every
question pair.
\end{lemma}

\begin{proof}
Apply \cref{prop:tracial-rounding}(i) to the solution of
\cref{lem:pzk-perfect} to obtain a perfect strategy for $\mathcal G'$. Independently of its
measurements, the provers share a uniform linear functional
$\lambda:H\to\mathbb F_2$. They can obtain it by measuring a
separate maximally entangled state of finite dimension in a common
basis. Both provers add $\lambda(\ell(u))$ to each answer bit for
$u$. By \cref{lem:pzk-labels}, the masks preserve every parity
and every agreement. The bit for $z$ remains zero.

Fix a nonsingleton row $T$. Its three nonzero labels are distinct
and sum to zero, so they are exactly the nonzero vectors of a
two-dimensional subspace $H_T$ of $H$. The restriction of $\lambda$
to $H_T$ is uniform. Hence the three masks are uniform on the four
even-parity triples. Conditional on any unmasked answers of positive
probability, Alice's masked triple is therefore uniform subject to
the prescribed parity.

If $u\notin\mathcal V_T$, then $\ell(u)\notin H_T$ by distinctness.
Consequently $\lambda(\ell(u))$ is uniform and independent of
$\lambda|_{H_T}$. Bob's masked answer is an independent uniform
bit, even after averaging over the unmasked answers. For an
incidence, perfect consistency makes his bit a copy of Alice's.
For $T=T_*$ the assertion follows from the nonvanishing of all
labels other than $\ell(z)$. The same state and measurements work
for every pair.
\end{proof}

The rule also permits either order of classical questioning, with
at most one question to each prover. If Bob is asked first, sample
his marginal, which is uniform except at $z$. Then sample Alice's
answer conditional on this bit if her row contains his variable.
For each fixed pair the first marginal is independent of the
choice of the other question by no-signalling. Sampling that
marginal and then the appropriate conditional law therefore also
simulates a second question chosen as a function of the first
answer.

\subsection{Recovering a strategy for the original game}
\label{subsec:pzk-soundness}

We now prove \cref{eq:pzk-gap}. For completeness it sufficed to
apply tracial rounding at zero error. For soundness we want a
bound linear in the rejection probability. We obtain it by
constructing a strategy for $\mathcal G$ on the state used for
$\mathcal G'$.

Fix a finite-dimensional strategy for $\mathcal G'$ with rejection
probability $\varepsilon$. As in the proof of
\cref{prop:tracial-rounding}, we may purify the state, use a common
local projective dilation for all questions on each side, and
reassign Alice's parity-violating outcomes to valid answers. This
does not increase the rejection probability. Write $\ket{\psi}$
for the state, $A_{T,u}$ for Alice's reflection for variable $u$
in row $T$, and $B_u$ for Bob's reflection. Here $B_u$ acts
on Bob's space itself, whereas the proof of \cref{prop:tracial-rounding}
used its transpose. We suppress
tensor identities. For each $T$ the $A_{T,u}$ commute and their
product is $(-1)^{b_T}I$.

Let $\varepsilon_T$ be the conditional rejection probability on
row $T$ after reassignment. For an original row $R$, put
\begin{equation}
    \label{eq:pzk-block-error}
    \delta_R:=\varepsilon_{T_*}
              +\sum_{T\in\mathcal T_R}\varepsilon_T,\qquad
    \E_{R\sim\mu}\delta_R\leq256\varepsilon.
\end{equation}
The inequality follows since every block row and the singleton
each receive at least one slot conditional on $R$.

Fix $R$ for the next two lemmas. For every incidence $(T,u)$ in
its block or the singleton,
\begin{equation}
    \label{eq:pzk-consistency}
    \|(B_u-A_{T,u})\ket{\psi}\|^2
    =4\Pr[\text{disagreement}\mid T,u]\leq16\delta_R.
\end{equation}
Indeed, the variable is uniform in a row of arity at most four.
The corresponding spectral projections $(I\pm B_u)/2$ and
$(I\pm A_{T,u})/2$ satisfy the same bound. In this subsection
all implicit constants are absolute, since $N\leq20$.

\begin{lemma}[Using state-dependent estimates inside products]
\label[lemma]{lem:pzk-products}
Let $F_1,\ldots,F_t$ be Bob's reflections from this block or their
spectral projections. For each factor choose a corresponding
Alice operator $\widehat F_j$ from an incident row of the block
or the singleton. Put $W=F_1\cdots F_t$ and
$\widehat W=\widehat F_t\cdots\widehat F_1$. Then
\begin{equation}
    \label{eq:pzk-transfer}
    \|(W-\widehat W)\ket{\psi}\|\leq4t\sqrt{\delta_R}.
\end{equation}
In particular, for any operator $D$ on Bob's space,
\begin{equation}
    \label{eq:pzk-suffix}
    \|DW\ket{\psi}\|
    \leq\|D\ket{\psi}\|+4t\|D\|_{\mathrm{op}}\sqrt{\delta_R}.
\end{equation}
\end{lemma}

\begin{proof}
Replace the rightmost factor on the state by its Alice operator
using \cref{eq:pzk-consistency} and commute it to the left past
all the remaining Bob operators. Repeat with the new rightmost
Bob factor. Since all the factors are contractions, the errors
add, giving \cref{eq:pzk-transfer}. The second estimate follows
by writing $DW=D(W-\widehat W)+\widehat W D$.
\end{proof}

\begin{lemma}[Commutation and parity of the shares]
\label[lemma]{lem:pzk-shares}
Put $B_i=B_{s_i}$, $W_i=B_{w_{R,i}}$, $W_N=W_0$ and
$\sigma_R=(-1)^{b_R}$. Then
\begin{align}
    \|(B_iB_j-B_jB_i)\ket{\psi}\|
       &=O(\sqrt{\delta_R})\qquad(0\leq i<j<N),
         \label{eq:pzk-commutation}\\
    \|(B_0\cdots B_{N-1}-\sigma_R I)\ket{\psi}\|
       &=O(\sqrt{\delta_R}).\label{eq:pzk-parity}
\end{align}
\end{lemma}

\begin{proof}
Transfer $B_iB_j$ and $B_jB_i$ to Alice using their common row
in \cref{eq:pzk-pair}. The two Alice products agree, proving
\cref{eq:pzk-commutation}.

For the parity identity, put
$\sigma_i=(-1)^{b_R\mathbf 1_{\{i=N-1\}}}$. Transfer the product
$W_iB_iW_{i+1}B_z$ to Alice using $T_{R,i}$. The resulting
product is $\sigma_i I$. Also, $\|(B_z-I)\ket{\psi}\|$ is
$O(\sqrt{\delta_R})$ by the singleton. Since $B_z$ is the
rightmost factor, we obtain
\[
    \|(W_iB_iW_{i+1}-\sigma_i I)\ket{\psi}\|
    =O(\sqrt{\delta_R}).
\]
Form the product of the triples $W_iB_iW_{i+1}$ in increasing
order of $i$. Replacing the rightmost triple by its sign and
continuing to the left incurs total error $O(N\sqrt{\delta_R})$.
Consecutive copies of $W_i$ cancel exactly in the original
product. Thus
\[
    \|(W_0B_0\cdots B_{N-1}W_0-\sigma_R I)\ket{\psi}\|
    =O(\sqrt{\delta_R}).
\]
Apply \cref{eq:pzk-suffix} to the operator in parentheses with
$W=W_0$, then multiply on the left by $W_0$. This proves
\cref{eq:pzk-parity}.
\end{proof}

\begin{proof}[Proof of \cref{thm:pzk-transformation}]
Part (i) follows from \cref{lem:pzk-simulation} and part (iii)
from the construction in \cref{subsec:pzk-rows}. It remains to
prove part (ii).

\medskip
\noindent\emph{The recovered strategy.}
On receiving $R$, Alice measures, in order, the $N$ reflections
$A_i:=A_{T_{R,i},s_i}$ for $i=0,\ldots,N-1$. For each original
variable she returns the product of its five observed signs.
On receiving $v$, Bob measures the five reflections $B_{s_{v,t}}$
in increasing order of $t$ and returns their product. His rule
depends only on $v$. Both provers use the state $\ket{\psi}$.

\medskip
\noindent\emph{Alice's measurement branches.}
For a sign $c\in\{\pm1\}$ and an outcome string
$a\in\{\pm1\}^N$, put
\[
    P_i^c=\frac{I+cB_i}{2},\qquad Q_i^c=\frac{I+cA_i}{2},\qquad
    K_a=Q_{N-1}^{a_{N-1}}\cdots Q_0^{a_0},\qquad
    \xi_a=K_a\ket{\psi}.
\]
The squared norm of $\xi_a$ is the probability of this branch.
We keep the vector unnormalized throughout the proof. By
\cref{eq:pzk-transfer}, with $P_i=P_i^{a_i}$,
\[
    \|\xi_a-P_0\cdots P_{N-1}\ket{\psi}\|=O(\sqrt{\delta_R}).
\]
We claim that
\begin{equation}
    \label{eq:pzk-branch}
    \|(B_i-a_i I)\xi_a\|=O(\sqrt{\delta_R})\qquad(0\leq i<N).
\end{equation}
Indeed, $B_iP_i=a_iP_i$, so
\[
    (B_i-a_i I)P_0\cdots P_{N-1}
    =\sum_{j<i}P_0\cdots P_{j-1}(B_iP_j-P_jB_i)P_{j+1}\cdots P_{N-1}.
\]
Here $B_iP_j-P_jB_i=(a_j/2)(B_iB_j-B_jB_i)$.
By \cref{eq:pzk-commutation} each commutator is small on the
state. Applying \cref{eq:pzk-suffix} to the projections on its
right bounds each summand on the state by $O(\sqrt{\delta_R})$.
The claim follows since $\|B_i-a_i I\|_{\mathrm{op}}\leq2$.

\medskip
\noindent\emph{Parity and agreement.}
By \cref{eq:pzk-branch}, replacing one factor at a time from
the right gives
\[
    \left\|B_0\cdots B_{N-1}\xi_a
    -\left(\prod_{i=0}^{N-1}a_i\right)\xi_a\right\|
    =O(\sqrt{\delta_R}).
\]
The Bob product commutes with $K_a$, so \cref{eq:pzk-parity}
gives the same estimate with scalar $\sigma_R$. Consequently
\[
    \left|\prod_{i=0}^{N-1}a_i-\sigma_R\right|\|\xi_a\|
    =O(\sqrt{\delta_R}).
\]
On a branch of incorrect parity the absolute value is two, so
the branch has probability $O(\delta_R)$.

For a fixed queried variable $v$, let $i_1,\ldots,i_5$ be the
indices of its shares in the order measured by Bob. Write
$a|_v=(a_{i_1},\ldots,a_{i_5})$. For $b\in\{\pm1\}^5$, put
$L_b=P_{i_5}^{b_5}\cdots P_{i_1}^{b_1}$. By
\cref{eq:pzk-branch}, $P_{i_t}^{b_t}$ acts on $\xi_a$ within
$O(\sqrt{\delta_R})$ of multiplication by
$\mathbf 1_{\{b_t=a_{i_t}\}}$.
Replacing the factors from the right gives
\[
    \|L_b\xi_a-\mathbf 1_{\{b=a|_v\}}\xi_a\|
    =O(\sqrt{\delta_R}).
\]
If the reported signs disagree then $b\ne a|_v$, so the joint
branch has probability $\|L_b\xi_a\|^2=O(\delta_R)$.

For each fixed incidence $(R,v)$ there are at most $2^{20+5}$
joint branches. Summing the bounds gives rejection probability at
most $C_0\delta_R$ for an absolute $C_0$. Averaging and applying
\cref{eq:pzk-block-error} bounds the loss in $\mathcal G$ by
$256C_0\varepsilon$. Taking the infimum over finite-dimensional
strategies for $\mathcal G'$ proves \cref{eq:pzk-gap}.
\end{proof}

\subsection{The zero-knowledge verifier}
\label{subsec:pzk-verifier}

\begin{proof}[Proof of \cref{thm:pzk-lin-upper-bound}]
Let $s$ be the soundness constant in \cref{thm:lin-upper-bound}
and $C\geq1$ the constant in \cref{eq:pzk-gap}. Set
\[
    s':=1-\frac{1-s}{C}.
\]
Fix $L\in\mathrm{RE}$. On input $x$ use the sparse multiplication
tests and the row distribution from \cref{lem:fair-bit-sampling},
as in the proof of \cref{thm:lin-upper-bound}. Apply
\cref{thm:pzk-transformation} to the resulting game $\mathcal G$.
If $x\in L$, part (i) gives a perfect strategy for $\mathcal G'$
with the required simulation property. If $x\notin L$, then
\cref{eq:pzk-gap} gives
\[
    1-\omega^*(\mathcal G')\geq
    \frac{1-\omega^*(\mathcal G)}{C}\geq1-s'.
\]

\medskip
\noindent\emph{Uniformity and communication.}
Write $n=|x|$ and let $m$ be the number of positive-probability
rows of $\mathcal G$. By \cref{thm:word-to-parity}(iv) and
\cref{lem:fair-bit-sampling}, the verifier can enumerate these
rows and compute their probabilities in polynomial time. Generate
their blocks, identify variables with the same name, and index
the new rows and variables separately, starting at zero. The
two lists have lengths at most $210m+1$ and $230m+1$, respectively,
both at most $256m$. Thus the new question lengths on this input
are at most $\lceil\log_2 m\rceil+8$ bits each. If $r(n)$ is the
randomness bound for the original verifier, the new one uses at
most $r(n)+10$ fair bits. Since $m=O_L(n/\log n)$ for $n\geq2$,
these estimates and \cref{eq:optimal-bit-cost} give
\cref{eq:pzk-bit-cost}.

\medskip
\noindent\emph{Uniform simulation.}
On input $x$ and the two question names, the simulator reconstructs
the same lists and applies the rule of \cref{subsec:pzk-masks}.
This takes polynomial time and at most three fair bits. The simulator
does not need the original strategy or the shared linear functional.
If the question alphabets include unused binary strings, both the
strategy and the simulator interpret them as $T_*$ on Alice's side
and $z$ on Bob's side. By \cref{lem:pzk-simulation}, for each
$x\in L$ this one algorithm samples the required correlation for
all pairs of questions.

Finally, forgetting the simulation requirement gives a binary
linear constraint--variable verifier with soundness at most $s'$.
The upper inclusion argument of \cref{subsec:proof-class-equality},
with a rational threshold in $(s',1)$, places its language in
$\mathrm{RE}$. This proves \cref{eq:pzk-class-equality}.
\end{proof}

\section{Counting lower bounds}
\label{sec:counting-lower-bounds}

Both \cref{thm:lin-upper-bound,thm:pzk-lin-upper-bound} use
$O_L(n/\log n)$ rows on inputs of length $n$. We show that this
many rows are necessary in the worst case. The
argument uses only the support of the game and is independent of the
arithmetic and group-theoretic results used in the construction.

\begin{theorem}[Counting lower bounds]
\label[theorem]{thm:lin-lower-bound}
There is a decidable language $D_0$ such that every uniform binary
linear constraint--variable verifier of arity at most four recognizing
$D_0$ with perfect finite-dimensional completeness and soundness
strictly below one satisfies, for all sufficiently large $n$,
\begin{equation}
    \label{eq:lower-bit-cost}
    \begin{aligned}
        q_A(n)&\geq\log_2 n-\log_2\log_2 n-O(1),\\
        r(n)&\geq\log_2 n-\log_2\log_2 n-O(1),\\
        q_B(n)&\geq\tfrac14\log_2 n-O(1).
    \end{aligned}
\end{equation}
Moreover, on some input of length $n$ its game has $\Omega(n/\log n)$
rows of positive probability.
\end{theorem}

\subsection{Descriptions of the support}
\label{subsec:support-descriptions}

A row probability can have a long binary expansion even when the
verifier uses very few different rows. For perfect completeness we
can discard these probabilities once we know which rows have positive
probability.

\begin{lemma}[Support descriptions]
\label[lemma]{lem:support-descriptions}
Every binary linear constraint--variable game of arity at most four
has a finite description computable from its positive-probability rows
such that games with equal descriptions agree on the existence of a
perfect finite-dimensional strategy. They also agree on whether the
entangled value is one. The numbers of possible descriptions for
games with at most $R$ rows and for games with at most $B$ variables
are bounded, respectively, by
\[
    2^{CR\log_2(R+1)}
    \qquad\text{and}\qquad
    2^{O(B^4)},
\]
where $R,B\geq1$ and $C$ is an absolute constant.
\end{lemma}

\begin{proof}
Sort the positive-probability rows by name and rename the variables
consecutively in order of first occurrence. For each row retain its
ordered list of renamed variables and its right-hand side. Discard the
row names and probabilities, remove duplicate rows, and sort the
resulting list lexicographically.

A strategy wins perfectly exactly when it wins with certainty at every
row--variable incidence of positive probability. Merging identical rows
preserves this property by keeping Alice's measurement for any one
copy. Conversely, use the same measurement for each copy. After merging,
equal descriptions permit strategies to be transported by renaming
questions. For a fixed finite game, a sequence of strategies with
vanishing rejection probability also has vanishing conditional
rejection probability at each incidence of positive probability. The
same argument thus applies to the condition $\omega^*=1$.

With at most $R$ rows, at most $4R$ variables occur. Allowing blank
padding at the end of a list, we obtain the upper bound
\[
    \left(1+2\sum_{j=1}^4(4R)^j\right)^R
    \leq 2^{CR\log_2(R+1)}.
\]
This count may include repeated or illegal rows. With at most $B$
variables, the sorted list without repetitions is a subset of a
universe of at most $2\sum_{j=1}^4 B^j$ rows, giving the second bound.
\end{proof}

\subsection{A decidable language with many distinct descriptions}
\label{subsec:distinct-descriptions}

We construct one language for which every correct verifier must
produce different descriptions on almost all inputs of each sufficiently
large length. The construction only compares finite lists of rows and
never computes an entangled value, so the language is decidable.

\begin{lemma}[Distinct descriptions]
\label[lemma]{lem:distinct-descriptions}
There is a decidable language $D_0$ such that every verifier as in
\cref{thm:lin-lower-bound} recognizing $D_0$ produces at least $2^{n-1}$
different support descriptions on inputs of length $n$, for all
sufficiently large $n$.
\end{lemma}

\begin{proof}
Effectively enumerate the classical row samplers $M_1,M_2,\ldots$ with
explicit polynomial clocks. Each output specifies a row name, an
ordered list of variable names and a right-hand side. On each input,
enumerate the finite random tapes to obtain the row list. In case of a
timeout, a malformed row, or inconsistent specifications of the same
row name, use one fixed legal description for that input. Every
verifier under consideration occurs in this enumeration with its
correct row data.

For each $n$, initially mark all $n$-bit strings unused. Process
$i=1,\ldots,n$ in order. Compute the descriptions produced by $M_i$
on all unused strings. If two distinct unused strings have the same
description, choose the lexicographically first pair $x<y$ with this
property, put $x$ in $D_0$, exclude $y$, and mark both used. If no
pair exists, proceed to the next program. Exclude all strings still
unused at the end. This finite deterministic procedure at each length
defines a decidable language.

Suppose $M_i$ is the row sampler of a verifier recognizing $D_0$ with
the stated guarantees. At its turn for every $n\geq i$, it must give
distinct descriptions on all unused strings. Otherwise the construction
puts exactly one member of a colliding pair in $D_0$. By
\cref{lem:support-descriptions}, the two games would then both admit
perfect strategies, contradicting soundness on the excluded string.
At least $2^n-2(i-1)$ strings remain at that turn, which is at least
$2^{n-1}$ for all sufficiently large $n$.
\end{proof}

\begin{proof}[Proof of \cref{thm:lin-lower-bound}]
Fix a verifier recognizing the language of
\cref{lem:distinct-descriptions}. Let $R(n)$ be its maximum number
of positive-probability rows on an input of length $n$. The first
count in \cref{lem:support-descriptions} gives
\[
    n-1\leq CR(n)\log_2(R(n)+1)
\]
for all sufficiently large $n$. If $R(n)<n$, use
$\log_2(R(n)+1)\leq\log_2 n$. If $R(n)\geq n$, the desired estimate is
immediate. In both cases $R(n)\geq cn/\log_2 n$ for some absolute
$c>0$, which proves the bound on the number of rows. There are fewer than $2^{q_A(n)+1}$ possible binary row names
and at most $2^{r(n)}$ random tapes after padding. Each of these
bounds $R(n)$ from above. Taking logarithms proves the bounds on
$q_A(n)$ and $r(n)$.

Finally, Bob can receive fewer than $B=2^{q_B(n)+1}$ variable names.
The second count in \cref{lem:support-descriptions}, applied to the
same language, gives $n-1\leq O(B^4)$, whence
$q_B(n)\geq\tfrac14\log_2 n-O(1)$.
\end{proof}

\begin{remark}[Scope of the bounds]
\label[remark]{rem:scope-counting}
For Alice's question, the maximum of the two question lengths, and
the random tape, \cref{eq:lower-bit-cost} matches
\cref{eq:optimal-bit-cost} up to additive constants. For $q_B$ and
$q_A+q_B$ the bounds determine the order of growth $\Theta(\log n)$
in the worst case. These estimates do not determine the optimal
leading coefficients for the latter two quantities.

The same lower bounds apply to verifiers with perfect zero
knowledge, since \cref{thm:lin-lower-bound} imposes no simulation
requirement. Thus the bounds on $q_A$, $q$ and $r$ remain sharp up
to additive constants for the zero-knowledge protocols of
\cref{thm:pzk-lin-upper-bound}.

The counting argument also applies if completeness is defined by
$\omega^*=1$ without attainment, by the second assertion of
\cref{lem:support-descriptions}.
\end{remark}

\appendix
\section{Auxiliary proofs for the finite-field encoding}
\label{app:finite-field-encoding}

This appendix supplies the group-theoretic and representation-theoretic
verifications used in \cref{sec:finite-field-encoding}. All groups and
notation refer to the constructions in that section.

\subsection{Embedding the bit marks}
\label{app:bit-mark-embedding}
\begin{proof}[Proof of \cref{lem:embedding-bit-marks}]
Every elementary block matrix in
$\EL_3(\operatorname{Mat}_2(B_p))$ is a product of
four elementary matrices over $B_p$, one for each
entry of its off-diagonal block.
Conversely, an elementary matrix $I_6+cE_{ab}$ whose
indices $a,b$ belong to different blocks is itself an
elementary block matrix.
If $a,b$ belong to the same block, choose an index
$t$ in a different block. The elementary commutator
identity
\[
    [I_6+cE_{at},I_6+E_{tb}]
    =
    I_6+cE_{ab}
\]
shows that it also belongs to
$\EL_3(\operatorname{Mat}_2(B_p))$.
This proves \cref{eq:elementary-block-identification}.

To show that $\widehat z_i$ belongs to $\EL_6(B_p)$,
recall that for any unit $u$ in a unital ring,
\[
    w(u):=
    \begin{pmatrix}1&u\\0&1\end{pmatrix}
    \begin{pmatrix}1&0\\-u^{-1}&1\end{pmatrix}
    \begin{pmatrix}1&u\\0&1\end{pmatrix}
\]
satisfies
\[
    w(u)w(1)^{-1}
    =
    \begin{pmatrix}
        u&0\\
        0&u^{-1}
    \end{pmatrix}.
\]
Taking $u=z_i$, we have $u^{-1}=u$.
Applying the above identity on each of the three
disjoint coordinate pairs $(1,2)$, $(3,4)$ and $(5,6)$
gives $z_iI_6\in\EL_6(B_p)$.

Since $z_i$ is central in $T$, it is central in the
group ring $B_p$. Thus $\widehat z_i$ is central in
$\Phi$ and satisfies $\widehat z_i^2=I_6$.
The action of $G$ on $\Phi$ preserves its center and
element orders, proving the last assertion.
\end{proof}

\subsection{Panel groups and the finite quotient}
\label{app:panel-group-structure}
\begin{proof}[Proof of \cref{prop:panel-group-structure}]
\noindent\textbf{(i) Generation.}
Write $\Phi_0:=\langle H_1,H_2,H_3\rangle$.
Since $1_R\in V$, the group $\Phi_0$ contains
$u_{12}(t)$, $u_{23}(t)$ and $u_{31}(t)$ for every
$t\in\mathbb F_p$.

For distinct $a,b,c\in[3]$, the elementary
commutator identity
\cref{eq:panel-root-commutator}
gives the scalar elementary matrices in the remaining
three off-diagonal positions.
In particular, $\Phi_0$ contains the signed permutation
matrices
\[
    u_{ab}(1)u_{ba}(-1)u_{ab}(1),
    \qquad a\neq b.
\]
Conjugation by products of these matrices moves any
off-diagonal position to any other, up to a sign.
Since $u_{12}(x)\in\Phi_0$ for every $x\in V$,
we obtain $u_{ab}(x)\in\Phi_0$ for all $a\neq b$
and $x\in V$.

Now define
\[
    R_0:=
    \{r\in R:u_{ab}(r)\in\Phi_0
                  \text{ for all }a\neq b\}.
\]
The additive identity for elementary matrices and
\cref{eq:panel-root-commutator} show that $R_0$ is
a unital subring of $R$.
Since $V\subseteq R_0$ and $V$ generates $R$ as an
$\mathbb F_p$-algebra, we have $R_0=R$.
Thus $\Phi_0$ contains every elementary matrix
over $R$, proving \cref{eq:panel-generation}.

\medskip
\noindent\textbf{(ii) Local structure.}
For $L_{12}$, matrix multiplication gives
\[
    \iota_{12}(x,y,z)\iota_{12}(x',y',z')
    =
    \iota_{12}(x+x',y+y',z+z'+y'x).
\]
The map $\iota_{12}$ is therefore an injective
homomorphism. Its image contains $H_1,H_2$ and is
generated by them, since
\[
    [(x,0,0),(0,1,0)]=(0,0,x)
\]
in $\mathsf H(V)$.
Hence its image is precisely $L_{12}$.

For $L_{13}$, the corresponding matrix coordinates
\[
    I_3+xE_{12}+yE_{31}+z'E_{32}
\]
have multiplication law
\[
    (x,y,z')(x',y',z'')
    =
    (x+x',y+y',z'+z''+yx').
\]
The change of coordinates $z=yx-z'$ transforms this
law into \cref{eq:heisenberg-multiplication}.
It also preserves the two distinguished subgroups.
The same generation argument proves that
$\iota_{13}$ is an isomorphism onto $L_{13}$.

For $L_{23}$, the calculation is identical to that
for $L_{12}$, with cyclically permuted matrix indices
and with $V$ replaced by $\mathbb F_p$.

Finally, the off-diagonal positions appearing in
$L_{12},L_{13},L_{23}$ are, respectively,
\[
    \{12,23,13\},\qquad
    \{12,31,32\},\qquad
    \{23,31,21\}.
\]
Comparing the allowed entries proves
\cref{eq:pair-subgroup-intersections}.

\medskip
\noindent\textbf{(iii) Property (T) and a finitely presented cover.}
Since $R$ is a finitely generated associative unital
ring, the property (T) theorem for elementary groups
over such rings \cite[Theorem~1.1]{ershov2010property}
implies that $\Phi=\EL_3(R)$ has property (T).

By (i), $\mathcal S_\Phi$ is a finite generating set of $\Phi$.
Apply the argument of \cite[Appendix~A.1.5]{arithmetic-tables} to
this generating set. In a sum-of-squares certificate for the
spectral gap of the group Laplacian, impose all equalities in
$\Phi$ between words appearing in the expanded identity.
This gives a finite set $\mathcal R_\Phi$ of valid relations.
The same certificate holds in the resulting presentation, so
$\widehat\Phi$ has property (T). We can decide equality in $G$ by
integer matrix multiplication, then in $T$ and $\Phi$ by successive
group ring and matrix operations. Thus the certificate search in the
cited proof also applies here.

\medskip
\noindent\textbf{(iv) Finite quotient.}
We first establish residual finiteness of $\Phi$.
The group $G=K\times P$ is residually finite by
reduction of its integral matrices modulo positive
integers.

We use the following observation.
For a residually finite group $\Gamma$ and a finite
field $\mathbb F$, every nonzero element
\[
    a=\sum_{g\in S}a_g g\in\mathbb F[\Gamma]
\]
has a nonzero image in the group algebra of some
finite quotient of $\Gamma$.
Indeed, since the support $S$ is finite, one can
choose a finite quotient that is injective on $S$.

Applying this observation to $\mathbb F_2[G]$,
the induced entrywise matrix maps separate the
nonidentity elements of $J_2$ by finite group images.
Thus $J_2$, and hence $T=J_2^q$, are residually finite.

Applying the same observation to $\mathbb F_p[T]$
and using
$\Phi=\EL_6(\mathbb F_p[T])$
from \cref{lem:embedding-bit-marks}, we conclude
that $\Phi$ is residually finite.

By (ii), the groups $L_{ij}$ are finite.
For every nonidentity element in
$\bigcup_{i<j}L_{ij}$, choose a finite quotient of
$\Phi$ in which its image is nonidentity.
The image of $\Phi$ in the product of these finitely
many quotients gives the required group $Q$.
\end{proof}

\subsection{Exact realization of the marker}
\label{app:marker-completeness}
\begin{proof}[Proof of \cref{prop:nonzero-signal}(i)]
Write $\Gamma':=\Gamma\times C_2$, where $C_2$ is the
cyclic group of order two, and let $j'$ be the nonidentity
element of the second factor.
Since $p$ is odd, we have an isomorphism
\[
    \langle y_0,j'\rangle
    \cong \langle c,j\rangle
    \cong C_p\times C_2,
\]
identifying $y_0$ with $c$ and $j'$ with $j$.

Take sufficiently many copies of the left regular actions
of $\Gamma'$ and $\mathsf M$ so that their underlying sets
have the same cardinality.
Both actions restrict to free actions of the common
subgroup $C_p\times C_2$.
They therefore admit an equivariant bijection with respect
to this subgroup.

Using this bijection, regard $\Gamma'$ and $\mathsf M$
as permutation groups on the same finite set.
Let $L$ be the finite group generated by their images.
The identified element $j=j'$ is a nonidentity central
involution in $L$, since it commutes with both generating
subgroups.

Let $\lambda$ denote the left regular representation of $L$
on $\mathbb C^L$ and define
\[
    \mathcal H_-:=
    \{\xi\in\mathbb C^L:\lambda(j)\xi=-\xi\}.
\]
By centrality of $j$, the subspace $\mathcal H_-$ is
invariant under $\lambda(L)$.
An orthonormal basis of $\mathcal H_-$ is given by
\[
    \frac{\ket{x}-\ket{jx}}{\sqrt2},
\]
where $x$ ranges over one representative from each
$j$-orbit in $L$.
In this basis, every element of $L$ acts by a signed
permutation matrix.

Restricting this representation to $\Gamma$ and
$\mathsf M$ gives the required representations
$\pi$ and $\rho$, satisfying
\cref{eq:marker-completeness}.
\end{proof}
\section{Auxiliary proofs for point-model recovery}
\label{app:point-model-recovery}

\subsection{Correction of finite-group representations}
\label{app:external-representation-correction}

\begin{proof}[Proof of \cref{lem:external-representation-correction}]
Let $\mathcal H=\mathbb C^d$ and let $\lambda$ be the left regular
action of $F$ on the first factor of $\ell^2(F)\otimes\mathcal H$.
Define the isometry
$V:\mathcal H\to\ell^2(F)\otimes\mathcal H$ by
\[
    V\xi:=|F|^{-1/2}\sum_{t\in F}\ket t\otimes U(t^{-1})\xi.
\]
Since the $t$-coordinate of $\lambda(h)V$ is
$|F|^{-1/2}U(t^{-1}h)$, we have
\begin{equation}
    \label{eq:regular-intertwining-defect}
    \E_{h\sim F}\|\lambda(h)V-VU(h)\|_F^2
    =\E_{h,t\sim F}\|U(t^{-1}h)-U(t^{-1})U(h)\|_F^2=d\eta.
\end{equation}

Set $q:=VV^*$ and $Q:=\E_{h\sim F}\lambda(h)q\lambda(h)^*$.
Then $Q$ is an invariant positive contraction. Using
$\|AA^*-BB^*\|_F\leq2\|A-B\|_F$ for isometries $A,B$, Jensen's
inequality and \cref{eq:regular-intertwining-defect} give
$\|Q-q\|_F^2\leq4d\eta$. The spectral projection
$p:=\mathbf 1_{[1/2,1]}(Q)$ is invariant and minimizes the Frobenius
distance to $Q$ among projections (by diagonalizing $Q$ and minimizing
$\Tr(r(I-2Q))$ over projections $r$). Thus
\[
    |\rank(p)-d|\leq\|p-q\|_F^2\leq4\|Q-q\|_F^2\leq16d\eta.
\]
If $\rank(p)<d$, add $d-\rank(p)$ trivial summands to the ambient
representation and to $p$, extending $V$ by zero. Denote the resulting
invariant projection by $p'$ (or $p'=p$ if no addition is needed).
Then $d':=\rank(p')$ lies between $d$ and $(1+16\eta)d$.

Extend the polar partial isometry of $p'V$ to an isometry
$T:\mathcal H\to\operatorname{ran}(p')$. If $c_i\in[0,1]$ are the
singular values of $p'V$, then $\Tr(T^*V)=\sum_i c_i$, and
\[
    \|T-V\|_F^2=2\sum_i(1-c_i)\leq2\sum_i(1-c_i^2)
    =2\|(I-p')V\|_F^2\leq2\|p-q\|_F^2\leq32d\eta.
\]
Here $\lambda$ denotes the ambient representation also after the
possible addition. Identify $\operatorname{ran}(p')$ with $\mathbb C^{d'}$
so that $T$ is the inclusion into the first $d$ coordinates, and let
$\rho$ be the restriction of $\lambda$ to this invariant subspace.
The triangle inequality gives
\[
    \|\rho(h)T-TU(h)\|_F
    \leq2\|T-V\|_F+\|\lambda(h)V-VU(h)\|_F,
\]
where the norms are evaluated in the common ambient space.
Write $\widetilde U(h):=U(h)\oplus I_{d'-d}$.
On the complementary $d'-d$ coordinates the squared Frobenius error
is at most $4(d'-d)$. Therefore
\[
    \E_{h\sim F}\|\widetilde U(h)-\rho(h)\|_2^2
    \leq\frac{\E_h\|\rho(h)T-TU(h)\|_F^2+4(d'-d)}{d'}=O(\eta).
\]

For any law $\nu$, the same representation satisfies
\[
    \begin{aligned}
        \|\widetilde U(h)-\rho(h)\|_2
        &\leq\|\widetilde U(h)\widetilde U(k)-\widetilde U(hk)\|_2\\
        &\quad+\|\widetilde U(hk)-\rho(hk)\|_2
               +\|\rho(k)-\widetilde U(k)\|_2,
    \end{aligned}
\]
using unitarity and $\rho(hk)=\rho(h)\rho(k)$. For independent
$h\sim\nu$ and $k\sim F$, both $k$ and $hk$ are uniform on $F$.
Squaring and averaging, the first term contributes $O(\eta_\nu)$
(the identity extension does not increase the normalized defect),
and the remaining terms contribute $O(\eta)$. This proves
\cref{eq:external-representation-correction} for every $\nu$.
\end{proof}
\section{Auxiliary proofs for affine chamber codes}
\label{app:affine-chamber-codes}

\subsection{Polynomial correction by finite differences}
\label{app:finite-difference-correction}

\begin{lemma}[Polynomial correction by finite differences]
\label[lemma]{lem:finite-difference-correction}
Let $V,W$ be finite-dimensional $\mathbb F_p$-vector spaces, $k\geq1$,
and $F:V\to W$. For $h\in V$ put $(T_h F)(u)=F(u+h)$, and for
$\mathbf h=(h_1,\ldots,h_k)\in V^k$ put
$D_{\mathbf h}:=\prod_{i=1}^k(I-T_{h_i})$.
Suppose that for every $\mathbf h\in V^k$,
$\Pr_{u\sim V}[D_{\mathbf h}F(u)\ne0]\leq\varepsilon$, where
$(k2^k+2^k-1)\varepsilon<1$.
Then there is a polynomial map $G:V\to W$ of total degree at most
$k-1$ with $d_H(F,G)\leq2\varepsilon$ (degree is measured in linear
coordinates).
\end{lemma}

\begin{proof}
For independent uniform directions $\mathbf h$, define the prediction
$P_{\mathbf h}F(u):=(I-D_{\mathbf h})F(u)$.
At a fixed $u$, compare two independent predictions by replacing one
direction at a time. Replacing direction $a$ by $b$ changes the prediction,
up to sign, by
\[
    T_b(I-T_{a-b})\prod_{j\ne i}(I-T_{h_j})F(u).
\]
Here $a,b$ are independent uniform elements of $V$, and $u+b$ is uniform
independently of $a-b$ and all the other directions. The hypothesis bounds
the probability of a change by $\varepsilon$. Thus two predictions agree
with probability at least $1-k\varepsilon$. Since collision probability
is the sum of squared value probabilities, a most frequent prediction
$G(u)$ has probability at least $1-k\varepsilon$. Averaging over $u$,
\[
    (1-k\varepsilon)d_H(F,G)
    \leq\Pr_{u,\mathbf h}[P_{\mathbf h}F(u)\ne F(u)]
    \leq\varepsilon.
\]
As $k\varepsilon<1/2$, this gives the desired distance bound.

Fix now any $u$ and any tuple $\mathbf a\in V^k$. Use the same random
$\mathbf h$ to predict $G$ at all $2^k$ positions of the difference
$D_{\mathbf a}G(u)$. The probability of any incorrect prediction is at
most $2^kk\varepsilon$. Expanding $I-D_{\mathbf h}$ and commuting
translations with differences gives
\[
    D_{\mathbf a}P_{\mathbf h}F(u)=
    \sum_{\varnothing\ne J\subseteq[k]}(-1)^{|J|+1}
    D_{\mathbf a}F\Bigl(u+\sum_{j\in J}h_j\Bigr).
\]
Each nonempty subsum is uniform in $V$, so all terms vanish except with
probability at most $(2^k-1)\varepsilon$. By the numerical hypothesis
there is a choice avoiding both bad events. Hence
$D_{\mathbf a}G(u)=0$ for all $u,\mathbf a$.

Represent each coordinate of $G$ by its unique reduced polynomial (all
individual degrees below $p$). If a monomial of maximal total degree
has degree at least $k$, take $k$ coordinate differences in basis
directions, with multiplicities bounded by its exponents. The resulting
leading coefficient is, up to sign, the original coefficient times
nonzero falling factorials in $\mathbb F_p$. Other top-degree monomials
cannot contribute to this same monomial, and lower-degree terms cannot
reach its degree. The resulting reduced polynomial is nonzero, contrary
to the vanishing of all $k$-fold differences. This proves the degree bound.
\end{proof}

\subsection{Agreement on mixed Heisenberg stars}
\label{app:mixed-star-agreement}

\begin{proof}[Proof of \cref{lem:mixed-star-agreement}]
We prove the result with $t_m=10^{-7}$ and $B_m=150000$ for $p\geq37$.
It suffices to consider $t\leq t_m$.

\noindent\emph{Three-row identity.}
Choose $a\in\mathbb F_p$ and $b\in\mathbb F_p^\times$ so that the
conditional disagreement rates at $y=a,a+b,a+2b$ sum to at most $3t$;
such a choice exists by averaging. Pull back the two words by
$(x,y,z)\mapsto(x,a+by,bz)$, which preserves rows and skew lines
(the old line intercept is $bu-ax$). In the new coordinates write
$X(x,j,z)=A_j(z)+B_j(z)(x)$ for $j=0,1,2$, where
$A_j:V\to\mathbb F_p$ and $B_j:V\to V^*$, the linear dual of $V$.
Since $Y$ is affine on each skew line, the expression
\begin{equation}
    \label{eq:three-row-identity}
    R(x,u):=\sum_{j=0}^2 c_j
    \bigl(A_j(u+jx)+B_j(u+jx)(x)\bigr),
    \qquad (c_0,c_1,c_2)=(1,-2,1),
\end{equation}
vanishes on all but a $3t$ fraction of uniform pairs $(x,u)\in V^2$.

\medskip
\noindent\emph{Recovery of polynomial coefficients.}
Fix $j$. Apply four differences to $R$, two in directions of the form
$(d,-rd)$ for each $r\in\{0,1,2\}\setminus\{j\}$. Such a shift fixes
$u+rx$, so the two differences kill the $r$th summand, which is affine
in $x$ at fixed $u+rx$. Write $w=u+jx$. The four increments of $w$ can
be prescribed arbitrarily, as each is $(j-r)d$ and $j-r\ne0$. At fixed
$w$, the remaining expression is affine in $x$ with linear coefficient
$c_j D_{\mathbf h} B_j(w)$ for the prescribed four increments
$\mathbf h$. Its nonzero fraction is at most $2^4\cdot3t$ by expanding
the differences. A nonzero linear coefficient forces a nonzero value
on at least a $1-1/p$ fraction of $x\in V$. As $(x,w)$ is uniform,
\[
    \Pr_w[D_{\mathbf h}B_j(w)\ne0]\leq96t
    \qquad(\mathbf h\in V^4).
\]
By \cref{lem:finite-difference-correction}, there is a polynomial map
$\widehat B_j:V\to V^*$ of degree at most three with
$d_H(B_j,\widehat B_j)\leq192t$.

Replace all three $B_j$ in \cref{eq:three-row-identity} by these maps.
The new failure rate is at most $(3+3\cdot192)t=579t$. The corrected
terms $\widehat B_r(u+rx)(x)$ have total degree at most four in $(x,u)$.
Apply five differences in directions $(d,-rd)$, using each $r\ne j$
at least once. These kill all corrected linear-coefficient terms and
the two terms $A_r(u+rx)$ with $r\ne j$. The remaining term is
$c_jD_{\mathbf h}A_j(w)$, again with arbitrary increments of $w$.
Its nonzero fraction is at most $2^5\cdot579t=18528t$. A second application
of \cref{lem:finite-difference-correction} gives a polynomial
$\widehat A_j$ of degree at most four with
$d_H(A_j,\widehat A_j)\leq37056t$.
Both applications satisfy the lemma's numerical hypothesis for
$t\leq10^{-7}$.

\medskip
\noindent\emph{Reconstruction and distance.}
Put $S_j(x,w):=\widehat A_j(w)+\widehat B_j(w)(x)$ and interpolate the
corrected values on rows $0,1$ along each skew line:
\begin{equation}
    \label{eq:mixed-star-reconstruction}
    Q(x,y,z):=(1-y)S_0(x,z-yx)+yS_1(x,z-yx+x).
\end{equation}
At fixed $(x,u)$ with $z=u+yx$, this is affine in $y$. A line on which
both interpolated endpoint values agree with $Y$ agrees throughout.
The fraction of lines failing this condition is at most
$(3+2(192+37056))t=74499t$. Consequently
$d_H(Q,Y)\leq74499t$ and $d_H(Q,X)\leq74500t$.

The displayed polynomial for $Q$ has total degree at most nine. If
some coefficient of an $x$-monomial of degree at least two were nonzero
as a polynomial in $(y,z)$, Schwartz--Zippel would make it nonzero on
at least a $1-9/p$ fraction of those coordinates. On every corresponding
row, $Q-X$ has that nonzero coefficient and degree at most nine in $x$,
so its nonzero fraction is also at least $1-9/p$. This forces
$d_H(Q,X)\geq(1-9/p)^2>74500t$ for $p\geq37$, a contradiction.
Thus $Q$ is jointly affine in $x$. The formula
\cref{eq:mixed-star-reconstruction} has degree at most five in $(y,z)$,
so its total degree is now at most six. Undoing the coordinate change
preserves both panel conditions and this degree bound.

Since unequal affine panel words differ on at least a $1-1/p$ fraction
of their panel, the two whole-panel disagreement rates are at most
$74500t/(1-1/p)\leq150000t=B_mt$.
Finally, applying the reconstruction with $X=Y$ and $t=0$ represents
any word in $\mathcal H_m$ by a polynomial of degree at most six.
Schwartz--Zippel gives the nonzero weight bound
$1-6/p\geq1-(5m+1)/p$.
\end{proof}
\section{Auxiliary proofs for character extraction}
\label{app:character-extraction}

\subsection{Flexible stability of finite-group actions}
\label{app:finite-permutation-stability}

\begin{proof}[Proof of \cref{lem:finite-permutation-stability}]
For $x\in X$ define $v_x\in X^F$ by $v_x(g):=V_gx$. Equip $X^F$
with normalized Hamming distance $d$, and let $B:=\{v_x:x\in X\}$.
Distinct centers have distance one since each $V_g$ is a permutation.
The operators $(R_hv)(g):=v(gh)$ form a genuine isometric left
$F$-action on $X^F$. For each $h\in F$,
\begin{equation}
    \label{eq:flexible-orbit-defect}
    \E_{x\sim X}d(R_hv_x,v_{V_hx})
    =\E_{g\sim F}d_H(V_{gh},V_gV_h).
\end{equation}
Call $x$ good if $\Pr_{h\sim F}[d(R_hv_x,B)>t]\leq t$,
where $d(v,B):=\min_{z\in B}d(v,z)$. By Markov's inequality and
\cref{eq:flexible-orbit-defect}, the mean over $x$ of this probability
is at most $\varepsilon/t$. A second application of Markov's inequality
bounds the bad fraction by $\varepsilon/t^2$.

Let $S$ be the union of the $F$-orbits of the good centers.
Every $v\in S$ satisfies $\Pr_h[d(R_hv,B)\leq t]\geq1-t$ by
invariance of the uniform law. Given $u,v\in S$, there is a common
$h$ for which both $R_hu$ and $R_hv$ lie within $t$ of original centers.
The separation of centers and isometry of $R_h$ yield the dichotomy
$d(u,v)\leq2t$ or $d(u,v)\geq1-2t$, depending on whether the two
centers coincide. Thus the relation $d(u,v)<1/2$ is an equivalence
relation on $S$: transitivity follows from $4t<1/2$. It is
$F$-invariant. Write $Y$ for the quotient finite $F$-set, and note
that the classes of good centers are distinct.

Choose one representative of each class. For a fixed $h$, at most
$|X|$ of their $h$-translates lie within $t$ of a center, because
representatives of different classes have distance at least $1-2t>2t$.
Averaging over $h$ gives $(1-t)|Y|\leq|X|$. Adjoin one new fixed
point for each bad $x$, identifying the distinguished good classes
and these additional fixed points with their corresponding points of
$X$. The resulting $F$-set $X'\supseteq X$ has size at most
$|X|/(1-t)+\varepsilon|X|/t^2$. Denote its action by $W$.

If both $x$ and $V_hx$ are good and
$d(R_hv_x,v_{V_hx})\leq t$, then $W_hx=V_hx$, since the two centers
in question represent the same translated class. The probability of
either bad-point exception is at most $2\varepsilon/t^2$ for every
$h$, by bijectivity of $V_h$. For independent $h\sim\nu$, $x\sim X$,
the third exception has probability at most $\varepsilon_\nu/t$ by
Markov's inequality and \cref{eq:flexible-orbit-defect}. These estimates
give \cref{eq:flexible-permutation-stability} for every law $\nu$,
with the same $X'$ and $W$.
\end{proof}

\clearpage
\begingroup
\small
\phantomsection
\addcontentsline{toc}{section}{References}
\newcommand{\etalchar}[1]{$^{#1}$}

\endgroup

\end{document}